\pdfoutput=1
\documentclass[
 amsmath,amssymb,
 aps,
 showkeys,
]{revtex4-2}
\usepackage{graphicx}
\usepackage{bm}
\usepackage{braket}
\usepackage[colorlinks=true,allcolors=blue]{hyperref}

\begin{document}

\title{All-electron \texorpdfstring{$GW$}{GW} and BSE methods with numeric atom-centered orbitals: A review}

\author{Ruiyi Zhou}
 \affiliation{Department of Chemistry, University of North Carolina at Chapel Hill, NC, USA}
 \affiliation{Institute of Molecular Physical Science, ETH Z\"urich, 8093 Z\"urich, Switzerland}

\author{Min-Ye Zhang}%
\affiliation{Institute of Physics, Chinese Academy of Sciences, Beijing 100190, China}

\author{Xinguo Ren}
\email{renxg@iphy.ac.cn}
\affiliation{Institute of Physics, Chinese Academy of Sciences, Beijing 100190, China}

\author{Yosuke Kanai}
\email{ykanai@unc.edu}
\affiliation{Department of Chemistry, University of North Carolina at Chapel Hill, NC, USA}
\affiliation{Department of Physics and Astronomy, University of North Carolina at Chapel Hill, NC, USA}

\date{\today}

\begin{abstract}

Many-body perturbation theory based on Green's functions has become an established first-principles framework for excited states: the $GW$ approximation describes charged excitations, and the Bethe--Salpeter equation (BSE) describes neutral, optical excitations. Although these methods originated in condensed-matter physics, atom-centered basis sets enable direct comparison with quantum-chemistry methods and an explicit treatment of core electrons. This review summarizes the theoretical background of $GW$ and BSE and describes their all-electron formulation with numeric atom-centered orbitals (NAOs). We discuss key developments for periodic systems: the localized resolution of the identity, the treatment of the $\Gamma$-point Coulomb singularity, a space--time algorithm that lowers the scaling of periodic $GW$, and the reconstruction of the screened interaction from the irreducible Brillouin zone. Benchmarks for molecules and solids show that the all-electron NAO implementation is accurate and systematically improvable. We close by discussing open challenges, including starting-point dependence, vertex corrections, dynamical screening, and Brillouin-zone convergence.

\vskip 20 pt
\end{abstract}

\maketitle

\section{\label{sec:level1}Introduction}

The Green's function formalism is a particularly powerful approach in quantum many-body theory, and it has long played a foundational role in studying various many-body problems in condensed matter physics.
The diagrammatic description of the propagators by Feynman has a natural connection to this formalism, bridging the intuitive ``physical'' picture and rigorous mathematical formulations in quantum field theory.
In the mid-1980s, the Green's function approach was used in electronic structure theory to compute the band structures of real materials such as crystalline silicon from first principles~\cite{hybertsen1985first,hybertsen1986electron,godby1988self}.
Despite the approximations necessitated by the limited computational resources of the time, the Green's function approach provided a much improved description of the band structure over the popular Kohn--Sham (KS) density functional theory (DFT) description, spurring new excitement in the electronic structure community.
Historically, this was about a decade before DFT gained wide acceptance in the quantum chemistry community in the late 1990s, particularly with the introduction of the B3LYP exchange-correlation (XC) approximation~\cite{becke1993density,stephens1994ab}.
In practical calculations, the self-energy, which describes the frequency-dependent non-local interaction of a quantum particle with its surroundings, is perturbatively calculated from a ``non-interacting'' starting point by relying on the set of Hedin's equations.
By truncating the perturbative expansion in Hedin's equations and making suitable approximations, as often aided by examining Feynman diagrams, one can devise computationally convenient methods for performing first-principles calculations.
The so-called $GW$ approximation, in which the self-energy is expressed in terms of the one-particle Green's function $G$ and the screened Coulomb interaction $W$, has since become widely used to calculate quasiparticle band structures.
The quasiparticle description provided by $GW$ calculations is often in quantitative agreement with experimental measurements, such as angle-resolved photoemission spectroscopy (ARPES), for various semiconductors.
The quasiparticle energies describe charged excitations, because adding an electron to, or removing one from, these quasiparticle states results in a singly charged many-body state of the system.
Neutral optical excitations can be described in terms of an excited electron and the hole it leaves behind.
The Bethe--Salpeter equation (BSE) describes the correlated motion of this electron--hole pair through the two-particle Green's function~\cite{Salpeter1951,hanke1979many,hanke1980many,strinati1984effects,onida2002electronic}.
In BSE@$GW$ calculations, the $GW$ quasiparticle energies provide the electron--hole transition energies, while the BSE kernel accounts for the interaction between the electron and hole.
In the late 1990s,
several groups demonstrated that optical excitations in solids could be described by combining the BSE with $GW$ quasiparticle energies in first-principles calculations~\cite{albrecht1998ab,benedict1998optical,rohlfing1998electron}.
Starting with prototypical semiconductors such as silicon, the success in computing the optical absorption spectra of various materials has led to the widespread acceptance of this first-principles approach in condensed matter physics.

In the last decade or so, many-body perturbation theory (MBPT) based on the Green's function formalism has found its way into the quantum chemistry community from condensed matter physics.
By going beyond approximations well accepted for condensed matter systems (e.g., the plasmon-pole approximation), several groups have shown that $GW$ and BSE methods are promising for studying the excited-state properties of isolated molecules~\cite{van2013gw,leng2016gw,golze2019gw,blase2020bethe}.
For charged excitations, all-electron $G_0W_0$ implementations with localized basis functions~\cite{ren2012resolution,van2013gw,bruneval2016molgw}, together with a Gaussian and plane-wave implementation based on pseudopotentials~\cite{wilhelm2016gw}, made it possible to compare ionization potentials and electron affinities directly with quantum-chemistry references and with photoemission data for molecules.
The GW100 benchmark established $G_0W_0$ reference ionization energies and electron affinities for 100 small molecules and provides a standard test for comparing implementations~\cite{vansetten2015gw100}.
These studies also made clear that the ``one-shot'' $G_0W_0$ results depend noticeably on the mean-field starting point, particularly for molecules~\cite{bruneval2013benchmarking,golze2019gw}.
Such observations have motivated other $GW$ approaches like eigenvalue-only and quasiparticle self-consistent schemes~\cite{shishkin2007self,faleev2004all,vanschilfgaarde2006quasiparticle} as well as fully self-consistent $GW$~\cite{holm1998fully,caruso2012unified,caruso2013self}.
Additionally, core-level binding energies require an improved treatment of the frequency dependence of the self-energy~\cite{golze2018core,golze2020accurate}.

Following its success in condensed-matter systems~\cite{ping2013electronic,huser2013quasiparticle,marsili2017large,vorwerk2019bethe,deslippe2012berkeleygw,marini2009yambo,sangalli2019many}, the BSE has also been applied to neutral excitations in molecules~\cite{blase2020bethe}.
Early molecular BSE@$GW$ benchmarks assessed excitation energies against high-level reference data for Thiel's set of small organic molecules~\cite{Schreiber2008,bruneval2015systematic,jacquemin2015benchmarking}.
Later studies examined oscillator strengths~\cite{jacquemin2016assessment} and a broader range of valence, Rydberg, and charge-transfer excitations~\cite{jacquemin2017jctc}.
More recently, the QUEST database has provided high-accuracy reference excitation energies~\cite{loos2020quest,veril2021questdb}, which have also been used to benchmark molecular BSE@$GW$ calculations~\cite{loos2021ct,waide2024excited}.
$GW$/BSE methods are now widely recognized as a promising alternative~\cite{faber2014excited,jacquemin2017jctc,blase2018bethe} to DFT-based approaches such as linear-response time-dependent DFT (LR-TDDFT)~\cite{casida1995time,ullrich2011time} and to traditional wave-function-based methods such as equation-of-motion coupled-cluster (EOM-CC) theory~\cite{bartlett2012coupled,krylov2008equation}.

Even as they begin with the same set of formal equations, numerical implementations of electronic structure theories require substantially different mathematical formulations, depending particularly on the basis set employed.
$GW$/BSE methods are traditionally implemented in electronic structure software using a plane-wave (PW) basis, often in conjunction with pseudopotentials (PPs) or the related projector-augmented-wave (PAW) method, owing to their origins in theoretical condensed-matter physics.
By contrast, the computational quantum chemistry community has long adopted atom-centered orbitals as basis sets, most notably Gaussian-type orbitals and Slater-type orbitals.
Using atom-centered orbital bases, such as Gaussian-type orbitals, facilitates direct comparisons with high-level quantum-chemistry methods such as EOM-CC theory, including recent periodic extensions to solids~\cite{wang2021absorption,vo2024performance}. The importance of basis-set convergence is well recognized in quantum chemistry, alongside the level of theory~\cite{basis_comp}.
In addition, the ability to perform all-electron $GW$/BSE calculations, without the pseudopotentials that are usually required with plane-wave bases, is welcome as the field continues to push the limits of electronic structure theory.
At the same time, numerical implementations based on atom-centered orbitals can be more complicated than standard plane-wave implementations, particularly for extended periodic systems.

Most ``molecular'' implementations (i.e., without periodic boundary conditions and Brillouin-zone integration) of $GW$/BSE methods use Gaussian-type orbitals (GTOs) with an auxiliary basis for the two-electron integrals, including FIESTA~\cite{blase2011first,faber2012electron}, MOLGW~\cite{bruneval2016molgw}, CP2K~\cite{wilhelm2016gw,graml2026optical} and TURBOMOLE~\cite{van2013gw,holzer2019ionized,krause2017implementation}, while ADF uses Slater-type orbitals with pair-atomic density fitting~\cite{forster2020low,forster2022quasiparticle}.
In the FHI-aims code~\cite{blum2009ab,havu2009efficient,ren2012resolution,ren2021all}, we have instead pursued a formulation based on numeric atom-centered orbitals (NAOs).
Implementations of $GW$/BSE methods with atom-centered bases, including GTOs, for periodic systems
remain comparatively less developed~\cite{wilhelm2017periodic,zhu2021all,lei2022gaussian,yeh2022fully,graml2024low}.
The goal of this review is to provide a basic theoretical background and discuss the practical implementation we have developed for all-electron $GW$/BSE methods using NAOs as basis functions. The formulation presented here can also accommodate other atom-centered orbital bases, including Gaussian-type orbitals (GTOs) and Slater-type orbitals (STOs), because the required integrations are performed on numerical grids rather than analytically under assumptions about a particular mathematical form of the basis functions.
A distinctive feature of the all-electron NAO formulation of $GW$ and BSE as implemented in FHI-aims is that molecules and extended periodic systems are treated on an equal footing. The same NAO basis sets, the same resolution-of-identity (RI) technique for the Coulomb integrals, with auxiliary basis functions generated from the NAO basis, and the same explicit treatment of core electrons are used in both cases; for periodic systems, a localized variant of RI is employed (Sec.~\ref{sec:nao}). Results for molecules and solids are therefore directly comparable, without differences arising from pseudopotentials or from changing the basis-set type. Finite and extended systems, such as molecules and molecular crystals or molecules adsorbed on surfaces, can thus be described with one and the same set of numerical approximations.

\vskip 20 pt

\section{Quantum Many-Body Theory for Electrons}

We use Hartree atomic units ($\hbar = m_e = e = 1$) throughout. Composite arguments $1=(\mathbf x_1,t_1)$ collect the space--spin coordinate $\mathbf x=(\mathbf r,\sigma)$ and the time $t$, and $1^+$ denotes $t_1+0^+$. Single-particle states follow the convention used in the remainder of this review: $i,j$ label occupied (valence) orbitals, $a,b$ unoccupied (conduction) orbitals, and $p,r$ arbitrary orbitals, while $S$ labels a many-electron excited state. The symbol $\Sigma$ in this review denotes the exchange--correlation part of the self-energy, the Hartree contribution being kept explicit, as often done conveniently in the context of electronic structure theory.

\subsection{Green's Functions}
Rather than working directly with many-body wave functions, whose dimensionality grows exponentially with the number of electrons, Green's functions offer a more compact framework for describing the properties of interacting electrons in large molecules and extended solids~\cite{nobel_kohn}.
The $n$-particle Green's function is defined as
\begin{equation}
\label{eq:n_GF}
G_n(1\ldots n;1'\ldots n')
=
\frac{1}{i^n}
\operatorname{Tr}
\left[
\hat{\rho}\,\mathcal{T}
\left\{
\hat{\psi}(1)\cdots
\hat{\psi}(n)
\hat{\psi}^\dagger(n')
\cdots
\hat{\psi}^\dagger(1')
\right\}
\right],
\end{equation}
where $\mathcal{T}$ is the time-ordering operator, $\hat{\psi}$ is a field operator in the Heisenberg picture, and the trace runs over Fock space with the grand-canonical density matrix $\hat\rho$ associated with $\hat H-\mu_0\hat N$; in electronic structure theory one is usually interested in the zero-temperature limit.
The equation of motion for $G_n$ couples it to $G_{n+1}$, generating the Martin--Schwinger hierarchy, which must be truncated or approximated in practice.
Together with Wick's theorem and the diagrammatic language of Feynman, this hierarchy is the basis of the perturbation theories from which practical electronic structure methods for real materials are derived; comprehensive accounts can be found in Refs.~\citenum{onida2002electronic}, \citenum{golze2019gw}, \citenum{blase2018bethe}, \citenum{martin2016interacting} and \citenum{reining2018gw}.
The two lowest members are the ones that matter here: $G_1$ gives access to charged (quasiparticle) excitations, and $G_2$ to the neutral, optical excitations of the many-electron system.

\subsection{Hedin's Equations and the \texorpdfstring{$GW$}{GW} Approximation}\label{sec:gw}

For an $N$-electron system in the zero-temperature limit, the ground state is written as $|N,0\rangle$, with $\hat H|N,0\rangle=E_{N,0}|N,0\rangle$, and the one- and two-particle Green's functions read
\begin{equation}\label{eq:G1}
    iG_1(1,2)=\langle N,0|\,\mathcal{T}[\hat{\psi}(1)\hat{\psi}^\dagger(2)]\,|N,0\rangle ,
\end{equation}
\begin{equation}\label{eq:G2}
    i^2G_2(1,2;1^{\prime},2^{\prime})=\langle N,0|\,\mathcal{T}[\hat{\psi}(1)\hat{\psi}(2)\hat{\psi}^\dagger(2^{\prime})\hat{\psi}^\dagger(1^{\prime})]\,|N,0\rangle ,
\end{equation}
with $\hat{\psi}(1)=e^{i\hat{H}t_1}\hat{\psi}(\mathbf{x}_1)e^{-i\hat{H}t_1}$.
Projecting $G_1$ on a single-particle basis and Fourier transforming gives its Lehmann representation, which exposes the physical content of the one-particle Green's function,
\begin{align}\label{eq:G_lehmann}
G_{pr}(\omega)
=&
\sum_n
\frac{
\langle N,0|\hat{\psi}_p|N\!+\!1,n\rangle
\langle N\!+\!1,n|\hat{\psi}_r^\dagger|N,0\rangle
}
{\omega-(E_{N+1,n}-E_{N,0})+i0^+}
\nonumber\\
&+
\sum_m
\frac{
\langle N,0|\hat{\psi}_r^\dagger|N\!-\!1,m\rangle
\langle N\!-\!1,m|\hat{\psi}_p|N,0\rangle
}
{\omega+(E_{N-1,m}-E_{N,0})-i0^+} ,
\end{align}
whose poles are the electron addition and removal energies, i.e.\ the quasiparticle energies $\varepsilon^{\rm QP}_p$ measured in direct and inverse photoemission.

\begin{figure}
\centering
\includegraphics[scale=0.8]{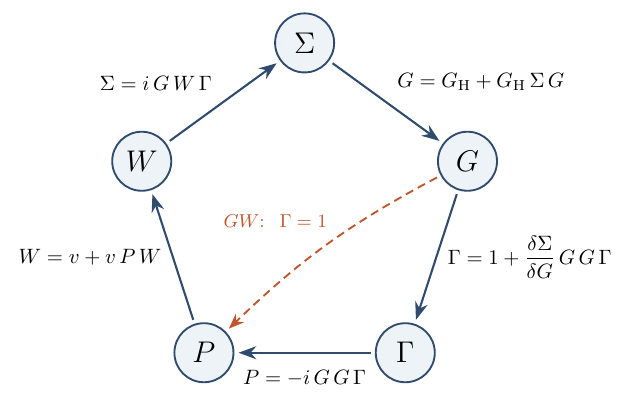}
    \caption{Hedin's pentagon, Eqs.~\ref{eq:dyson} and \ref{eq:hedin}. $\Sigma$ is the exchange--correlation self-energy, and the Hartree term is absorbed into $G_{\rm H}$ in the Dyson equation. The $GW$ approximation follows from setting $\Gamma(1,2;3)=\delta(1,2)\delta(1,3)$, which short-circuits the vertex corner.
    }
    \label{fig:Hedins}
\end{figure}

The interacting $G_1$, written simply as $G$ from here on, is linked to the Green's function $G_{\rm H}$ of the Hartree mean-field problem by the Dyson equation
\begin{equation}\label{eq:dyson}
G(1,2)=G_{\rm H}(1,2)+\int d(34)\,G_{\rm H}(1,3)\,\Sigma(3,4)\,G(4,2),
\end{equation}
where $\Sigma$ is the exchange--correlation self-energy.
It contains all many-body effects beyond the Hartree approximation and is non-local in space and time or, equivalently, non-local in space and frequency dependent.
Hedin showed that $\Sigma$ can be generated, together with $G$, from a closed set of coupled integral equations~\cite{hedin1965new},
\begin{subequations}\label{eq:hedin}
\begin{align}
\Sigma(1,2) &= i\int d(34)\,G(1,3)\,\Gamma(3,2;4)\,W(4,1^+), \label{eq:hedin_sigma}\\
W(1,2) &= v(1,2)+\int d(34)\,v(1,3)\,P(3,4)\,W(4,2), \label{eq:hedin_w}\\
P(1,2) &= -i\int d(34)\,G(1,3)\,G(4,1^+)\,\Gamma(3,4;2), \label{eq:hedin_p}\\
\Gamma(1,2;3) &= \delta(1,2)\delta(1,3)+\int d(4567)\,\frac{\delta\Sigma(1,2)}{\delta G(4,5)}\,G(4,6)\,G(7,5)\,\Gamma(6,7;3), \label{eq:hedin_gamma}
\end{align}
\end{subequations}
which, together with Eq.~\ref{eq:dyson}, form Hedin's pentagon (Fig.~\ref{fig:Hedins}).
Here $W$ is the dynamically screened Coulomb interaction, $P$ the irreducible polarizability, and $\Gamma$ the vertex function.
The equations are exact but have to be solved approximately in practice.
The same functional derivative $\delta\Sigma/\delta G$ that enters the vertex in Eq.~\ref{eq:hedin_gamma} reappears as the electron--hole interaction kernel of the BSE in Sec.~\ref{sec:bse}; the one-particle and two-particle problems are therefore two faces of the same theory.

The $GW$ approximation follows from the simplest choice of the vertex, $\Gamma(1,2;3)=\delta(1,2)\delta(1,3)$, which gives
\begin{equation}\label{eq:gw}
P(1,2)=-i\,G(1,2)\,G(2,1^+),\qquad
\Sigma(1,2)=i\,G(1,2)\,W(1^+,2).
\end{equation}
The polarizability is then the random-phase approximation (RPA), i.e.\ the screening of non-interacting electron--hole pairs, and the self-energy is the first-order term of an expansion in the screened, rather than the bare, interaction.
This resummation of the long-range Coulomb interaction is what makes $GW$ well suited for solids, where the bare-$v$ expansion underlying Hartree--Fock theory and low-order perturbation theory fails, and it also accounts for the orbital-relaxation and polarization effects that are important in molecules~\cite{aryasetiawan1998gw,onida2002electronic,golze2019gw}.
Writing $W=v+W^{\rm c}$ splits the self-energy into a static, Fock-like exchange part $\Sigma^{\rm x}=iGv$ and a frequency-dependent correlation part $\Sigma^{\rm c}(\omega)=iGW^{\rm c}$; the two are evaluated separately in practice (Sec.~\ref{sec:aux}).

In most practical calculations, the self-energy is evaluated non-self-consistently ($G_0W_0$), with $G$ and $W$ constructed from the orbitals $\psi_p$ and energies $\varepsilon_p$ of a mean-field reference, typically KS-DFT or a generalized KS (hybrid XC functional) calculation~\cite{hybertsen1986electron,godby1988self}.
Treating $\Sigma-v^{\rm xc}$ as a first-order correction to the reference Hamiltonian and neglecting its off-diagonal elements, the quasiparticle energies follow from
\begin{equation}\label{eq:qp_equation}
\varepsilon_p^{\rm QP}=\varepsilon_p+{\rm Re}\,\langle\psi_p|\Sigma(\varepsilon_p^{\rm QP})-v^{\rm xc}|\psi_p\rangle ,
\end{equation}
where $v^{\rm xc}$ is the exchange--correlation potential of the reference calculation; for a hybrid XC functional reference it includes the fraction of non-local exchange.
Equation~\ref{eq:qp_equation} is solved iteratively or after linearization around $\varepsilon_p$.
Because the result inherits the reference, $G_0W_0$ quasiparticle energies depend on the choice of the starting XC functional, typically by a few tenths of an eV between semilocal and hybrid XC functionals, and by more than 1~eV when the whole range from semilocal functionals to Hartree--Fock is considered~\cite{bruneval2013benchmarking,vansetten2015gw100,golze2019gw}.
Eigenvalue-only self-consistency (ev$GW$)~\cite{shishkin2007self}, quasiparticle self-consistent $GW$ (qs$GW$)~\cite{faleev2004all,vanschilfgaarde2006quasiparticle}, and fully self-consistent $GW$ (sc$GW$)~\cite{holm1998fully,caruso2012unified,caruso2013self} remove this dependence to different degrees, at increasing computational cost; their merits relative to vertex-corrected schemes are discussed in Sec.~\ref{sec:challenges}.
The $\varepsilon_p^{\rm QP}$ obtained in this way are the quasiparticle energies that enter the BSE in Sec.~\ref{sec:bse}.

In practice, $\Sigma^{\rm c}$ is rarely evaluated directly on the real frequency axis, where both $G$ and $W$ have poles infinitesimally close to the axis on the complex plane and the frequency convolution implied by Eq.~\ref{eq:gw} becomes numerically delicate.
On the imaginary axis, $G(i\omega)$ and $W^{\rm c}(i\omega)$ are smooth and decay quickly, so the convolution can be carried out accurately with a few tens of quadrature points~\cite{ren2012resolution,golze2019gw}.
The self-energy is then computed at imaginary frequencies and analytically continued to the real axis, most commonly with a multi-point Pad\'e approximant~\cite{vidberg1977solving}, which is accurate for valence and low-lying conduction states.
For states with complicated pole structure, notably deep core levels and states near strong satellites, analytic continuation often becomes unreliable, and contour-deformation techniques are used instead. These techniques evaluate $\Sigma^{\rm c}$ directly at real frequencies: the frequency integral is deformed onto the imaginary axis, and the residues of the poles of $G$ enclosed by the deformed contour are added explicitly, which requires $W$ only at a discrete set of real frequencies~\cite{golze2018core,golze2019gw,panades2023accelerating}.
The imaginary-axis formulation has two further advantages that are exploited later in this review.
First, the static screened interaction $W(\omega=0)$ required by the BSE kernel lies at the point shared by both axes, so the same imaginary-frequency machinery provides the BSE kernel at no extra cost.
Second, the imaginary-frequency quantities are related by Fourier transformation to imaginary-time quantities, in which the frequency convolutions for the RPA polarizability and the self-energy become simple products of two functions in time; this is the starting point of the space--time, low-scaling $GW$ algorithms~\cite{rojas1995space,Kaltak2014,Liu2016,Zhang2026} discussed in Sec.~\ref{sec:lowscaling}.

\subsection{Bethe--Salpeter Equation for Excitons}\label{sec:bse}

Optical excitations create correlated electron--hole pairs, and are therefore governed by the two-particle Green's function, $G_2$. It is convenient to work with the two-particle (or ``density'') correlation function ${\cal L}$, defined as the response of the one-particle Green's function, $G$, to a non-local external perturbation $U$,
\begin{equation}
\label{eq:L_derivative_def}
    {\cal L}(1,2;1^{\prime},2^{\prime})= \frac{\delta G(1, 1^{\prime})}{\delta U(2^{\prime},2)}
    =-G_2(1,2;1^{\prime},2^{\prime})+ G(1,1^{\prime})G(2,2^{\prime}) ,
\end{equation}
which describes the correlated propagation of an electron from $1^{\prime}$ to $2$ and of a hole from $1$ to $2^{\prime}$.
Inserting Eqs.~\ref{eq:G1} and \ref{eq:G2} into Eq.~\ref{eq:L_derivative_def}, resolving the identity over the excited states $|N,S\rangle$ of the $N$-electron system, and using time-translation invariance so that ${\cal L}$ depends only on $\tau=t_1-t_2$, one obtains after Fourier transformation the Lehmann representation

\begin{equation}\label{eq:chi_lehmann}
  {\cal L}\left(\mathbf{x}_1, \mathbf{x}_2; \mathbf{x}_1^{\prime}, \mathbf{x}_2^{\prime}; \omega\right)
=i\sum_{S \neq 0}\left[\frac{A_S(\mathbf{x}_1,\mathbf{x}_1^{\prime})A^*_S(\mathbf{x}_2^{\prime},\mathbf{x}_2)}{\omega-\omega_S+i 0^{+}}\right.
\left.-\frac{A_S(\mathbf{x}_2,\mathbf{x}_2^{\prime})A^*_S(\mathbf{x}_1^{\prime},\mathbf{x}_1)}{\omega+\omega_S-i 0^{+}}\right],
\end{equation}
where $0^+$ is a positive infinitesimal, $\omega_S=E_{N,S}-E_{N,0}$ is the excitation energy of the $S$-th excited state, and
$A_S(\mathbf{x},\mathbf{x}^{\prime})=-\langle N,0 |\hat{\psi}^{\dagger}(\mathbf{x}^{\prime})\hat{\psi}(\mathbf{x})|N,S\rangle$
is the corresponding electron--hole amplitude.
The excitation energies of the interacting system are thus the poles of ${\cal L}$, and the residues carry the exciton wave functions.

\begin{figure}
\centering
\includegraphics[width=0.88\linewidth]{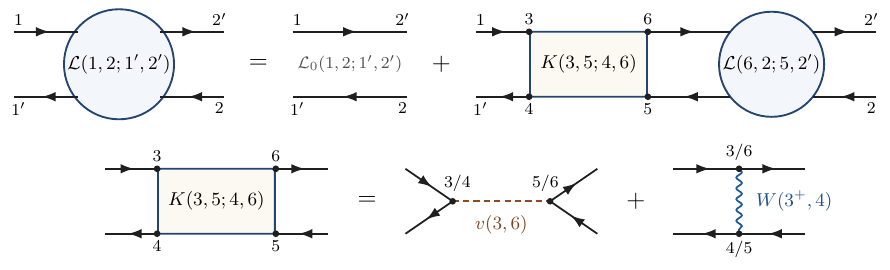}
    \caption{
    Diagrammatic representation of the Bethe--Salpeter equation (BSE) as seen in Eq.~\ref{eq:bse_general} and of the electron--hole interaction kernel within the $GW$ approximation (see Eq.~\ref{eq:K}). Arrowed lines denote one-particle Green's functions. The first term on the right-hand side of the BSE is the non-interacting pair propagator ${\cal L}_0 = GG$. The kernel $K$ consists of an exchange term mediated by the bare Coulomb interaction $v$ (dashed line) and a direct term mediated by the screened interaction $W$ (wavy line). In the static approximation to the BSE, $W$ is evaluated at $\omega=0$.
   }
    \label{fig:BSE}
\end{figure}

The Bethe--Salpeter equation (BSE, see Fig.~\ref{fig:BSE}) is a Dyson-like equation relating ${\cal L}$ to its non-interacting counterpart ${\cal L}_{0}$~\cite{Salpeter1951,nakanishi1969general},
\begin{equation} \label{eq:bse_general}
    {\cal L}(1,2;1^{\prime},2^{\prime})={}{\cal L}_{0}(1,2;1^{\prime},2^{\prime})+\int d(3456)\,{\cal L}_{0}(1,4;1^{\prime},3)\,K(3,5;4,6)\,{\cal L}(6,2;5,2^{\prime}) ,
\end{equation}
where ${\cal L}_{0}(1,2;1^{\prime},2^{\prime})=G(1,2^{\prime})G(2,1^{\prime})$, and the electron--hole interaction kernel is the functional derivative
\begin{equation}
\label{eq:K_def}
K(3,5;4,6)=\frac{\delta\left[v_{\rm H}(3)\delta(3,4)+\Sigma(3,4)\right]}{\delta G(6,5)} ,
\end{equation}
with $v_{\rm H}(1)=-i\int d2\, v(1,2)G(2,2^+)$ denoting the Hartree potential.
Adopting the $GW$ approximation, $\Sigma(3,4)= i G(3,4)W(3^+,4)$~\cite{hedin1965new}, and neglecting the derivative of $W$ with respect to $G$, the kernel becomes~\cite{rohlfing2000electron}
\begin{equation}\label{eq:K}
    K(3,5;4,6)=-i\,\delta(3,4)\delta(5^-,6)\,v(3,6)+i\,\delta(3,6)\delta(4,5)\,W(3^+,4) .
\end{equation}
The effect of further derivative terms in the electron--hole interaction kernel has been studied for a set of small molecules and found to be rather small~\cite{yamada2022}.
Although the frequency dependence of $W$ can be retained~\cite{rohlfing2000electron,romaniello2009double,sangalli2011double,loos2020dynamical,bintrim2022full,zhang2023effect}, most implementations invoke the static screening approximation, $W(\mathbf r,\mathbf r';\omega)\rightarrow W(\mathbf r,\mathbf r';\omega=0)\equiv W(\mathbf r,\mathbf r')$, which we adopt from here on and which reduces Eq.~\ref{eq:K} to two instantaneous, purely spatial interactions.
The kernel therefore contains two physically distinct contributions: an exchange term built from the bare Coulomb interaction $v$, and a direct term built from the statically screened interaction $W$ --- the opposite pairing of $v$ and $W$ to that found in the one-particle self-energy.
The direct term is attractive and is responsible for the formation of bound electron--hole (exciton) states, whereas the exchange term controls finer features of the spectrum such as the singlet--triplet splitting~\cite{rohlfing1998electron}. In the limit of vanishing screening, $W\rightarrow v$, with the quasiparticle energies replaced by Hartree--Fock eigenvalues, the BSE reduces to time-dependent Hartree--Fock theory.

For a first-principles implementation, the amplitudes of Eq.~\ref{eq:chi_lehmann} are expanded in the particle--hole basis,
\begin{equation}\label{eq:bse_basis}
A_S(\mathbf{x},\mathbf{x}^{\prime}) = \sum_{ia}\left[ X_{ia,S}\,\psi_a(\mathbf{x})\psi_i^*(\mathbf{x}^{\prime}) + Y_{ia,S}\,\psi_i(\mathbf{x})\psi_a^*(\mathbf{x}^{\prime})\right] ,
\end{equation}
where the two products are the resonant and anti-resonant particle--hole basis functions. In practice, the single-particle orbitals $\psi_p$ are taken from a mean-field calculation, e.g., Hartree--Fock (HF) or KS-DFT, consistent with the $G_0W_0$ treatment of the self-energy, and the coefficients $X_S$ and $Y_S$ are the quantities to be determined.

Applying to ${\cal L}_0$ the same steps that led to Eq.~\ref{eq:chi_lehmann} shows that its poles are the quasiparticle energy differences $\varepsilon^{\rm QP}_a-\varepsilon^{\rm QP}_i$. Introducing $z=\omega+i0^+{\rm sgn}(f_{p}-f_{r})$, with $f_p$ the occupation number of orbital $p$, ${\cal L}_0$ is diagonal in the particle--hole basis,
\begin{equation}\label{eq:chi_0_basis}
({\cal L}_0)_{pr;p'r'}(z) = i\,\frac{f_{p}-f_{r}}{z-(\varepsilon_{r}^{\rm QP}-\varepsilon_{p}^{\rm QP})}\,\delta_{pp'}\delta_{rr'} .
\end{equation}
Using ${\cal L}^{-1}(z)={\cal L}_0^{-1}(z)-K$, the BSE (Eq.~\ref{eq:bse_general}) takes the matrix form
\begin{equation}\label{eq:chi_matrix_rep}
    ({\cal L})_{pr;p'r'}(z) = \left[{\cal L}_0^{-1}(z) - K\right]^{-1}_{pr;p'r'} = i\left[H^{2p} - \mathbb{I}z\right]^{-1}_{pr;p'r'}\left(f_{r'} - f_{p'}\right) ,
\end{equation}
where $\mathbb{I}$ is the identity matrix and $H^{2p}$ is the two-particle Hamiltonian~\cite{martin2016interacting}
\begin{equation}\label{eq:H2p}
    (H^{2p})_{pr;p'r'}=(\varepsilon_{r}^{\rm QP}-\varepsilon_{p}^{\rm QP})\delta_{pp'}\delta_{rr'}+(f_{p}-f_{r})\left(\alpha^{\rm S/T} V-W\right)_{pr;p'r'} .
\end{equation}
The spin degree of freedom has been summed over at this point, which is what gives rise to the spin factor $\alpha^{\rm S}=2$ for singlet and $\alpha^{\rm T}=0$ for triplet excitations of a closed-shell system (with $f_p\in\{0,1\}$ denoting the single-spin spatial-orbital occupation); the explicit matrix elements of $V$ and $W$ are given in Sec.~\ref{sec:aux}.
Comparison of Eq.~\ref{eq:chi_matrix_rep} with Eq.~\ref{eq:chi_lehmann} shows that the eigenvalues of $H^{2p}$ are exactly the poles of ${\cal L}$, i.e.\ the excitation energies $\omega_S=E_{N,S}-E_{N,0}$, and that its eigenvectors are the amplitudes of Eq.~\ref{eq:bse_basis}.

Separating the composite index $(p,r)$ into resonant pairs $(i,a)$ and anti-resonant pairs $(a,i)$, and likewise $(p',r')$ into $(j,b)$ and $(b,j)$, the eigenvalue problem acquires the form familiar from quantum chemistry~\cite{strinati1984effects,rohlfing2000electron},
\begin{gather} \label{eq:BSE_eigenvalue}
 \begin{bmatrix} A & B \\ B^* & A^* \end{bmatrix}
 \begin{bmatrix} X_S \\  Y_S \end{bmatrix}
 =
 \omega_S
  \begin{bmatrix} \mathbb{I} & 0 \\ 0 & -\mathbb{I} \end{bmatrix}
\begin{bmatrix} X_S \\  Y_S \end{bmatrix} ,
\end{gather}
which casts the non-Hermitian eigenvalue problem for $H^{2p}$ (with blocks $A, B$ and $-B^*, -A^*$) into a generalized Hermitian form with metric $\mathrm{diag}(\mathbb{I},-\mathbb{I})$, with $A$ describing resonant transitions, $-A^*$ anti-resonant ones, and $B$, $-B^*$ their coupling. The blocks are
\begin{equation}\label{eq:AB_blocks}
\begin{split}
A_{ia}^{jb} &= (\varepsilon_{a}^{\rm QP} - \varepsilon_{i}^{\rm QP})\delta_{ij}\delta_{ab} + \alpha^{\rm S/T} \braket{ia|\hat{V}|jb} - \braket{ij|\hat{W}|ab} , \\
B_{ia}^{bj} &= \alpha^{\rm S/T} \braket{ia|\hat{V}|bj} - \braket{ib|\hat{W}|aj} ,
\end{split}
\end{equation}
where $\hat{V}$ and $\hat{W}$ are the bare and statically screened Coulomb operators. Their evaluation depends on the basis set in a non-trivial way and is the subject of Sec.~\ref{sec:nao}.
Equation~\ref{eq:BSE_eigenvalue} is formally analogous to the Casida equation of linear-response TDDFT~\cite{casida1995time}, even though the two have quite different theoretical origins.
The full eigenvalue problem is non-Hermitian, although $A$ and $-A^*$ are individually Hermitian.
Solving it is demanding for extended systems, which require Brillouin-zone (BZ) integration, and this has motivated the development of a range of dedicated eigensolvers~\cite{fuchs2008efficient,ljungberg2015cubic,shao2016bsepack,benner2017fast,benner2018improving}.
Most implementations, however, invoke the Tamm--Dancoff approximation (TDA), which neglects the coupling between resonant and anti-resonant transitions. The BSE eigenvalue equation then reduces to the Hermitian form
\begin{equation}
\label{eq:BSE_eigenvalue_TDA}
    A X_{S}=\omega_S X_{S} .
\end{equation}
The TDA is justified when the electron--hole interaction is small compared with the quasiparticle gap, and is known to perform particularly well for solids in the optical limit~\cite{rocca2014ab,ljungberg2015cubic,sander2015beyond,blase2020bethe}.
The same approximation is familiar in quantum chemistry in the context of LR-TDDFT and configuration interaction singles (CIS)~\cite{hirata1999time,chantzis2013tamm}.

For extended periodic systems the formalism is carried over to the BZ using Bloch states~\cite{rohlfing2000electron,onida2002electronic}, with occupied states at $\mathbf k$ coupled to unoccupied states at $\mathbf k+\mathbf Q$, where $\mathbf Q$ is the momentum transferred in the excitation
\begin{equation} \label{eq:eq_A}
\begin{split}
A_{ia\mathbf{k}}^{jb\mathbf{k}'} & = (\varepsilon_{a,\mathbf{k}+\mathbf{Q}}^{\rm QP} - \varepsilon_{i,\mathbf{k}}^{\rm QP})\,\delta_{ij}\delta_{ab}\delta_{\mathbf{k}\mathbf{k}'}
 + \alpha^{\rm S/T} \braket{i\mathbf{k}\,a\mathbf{k}\!+\!\mathbf{Q}|\hat{V}|j\mathbf{k}'\,b\mathbf{k}'\!+\!\mathbf{Q}}
 - \braket{i\mathbf{k}\,j\mathbf{k}'|\hat{W}|a\mathbf{k}\!+\!\mathbf{Q}\,b\mathbf{k}'\!+\!\mathbf{Q}} .
\end{split}
\end{equation}
For optical absorption spectra in the absence of electron--phonon coupling,
only vertical transitions contribute, so that only $\mathbf Q=0$ is relevant in practice.
The two kernel matrix elements in Eq.~\ref{eq:eq_A} then simplify to
\begin{equation}\label{eq:bse_kernel_V}
\braket{i\mathbf{k}\,a\mathbf{k}|\hat{V}|j\mathbf{k}'\,b\mathbf{k}'} = \iint d\mathbf{r}\, d\mathbf{r}'\, \psi_{i,\mathbf{k}}(\mathbf{r}) \psi_{a,\mathbf{k}}^{*}(\mathbf{r})\,v(\mathbf{r},\mathbf{r}')\, \psi_{j,\mathbf{k}'}^{*}(\mathbf{r}') \psi_{b,\mathbf{k}'}(\mathbf{r}') ,
\end{equation}
\begin{equation}\label{eq:BSE_kernel_W}
\braket{i\mathbf{k}\,j\mathbf{k}'|\hat{W}|a\mathbf{k}\,b\mathbf{k}'} = \iint d\mathbf{r}\, d\mathbf{r}'\, \psi_{i,\mathbf{k}}(\mathbf{r}) \psi_{j,\mathbf{k}'}^{*}(\mathbf{r})\,W(\mathbf{r},\mathbf{r}')\, \psi_{a,\mathbf{k}}^{*}(\mathbf{r}') \psi_{b,\mathbf{k}'}(\mathbf{r}') .
\end{equation}
Note that the exchange term involves zero momentum transfer, whereas the direct term samples all differences $\mathbf q=\mathbf k'-\mathbf k$; this is the origin of the computational bottleneck addressed in Sec.~\ref{sec:nao}.

\begin{figure}
\centering
\includegraphics[width=0.98\linewidth]{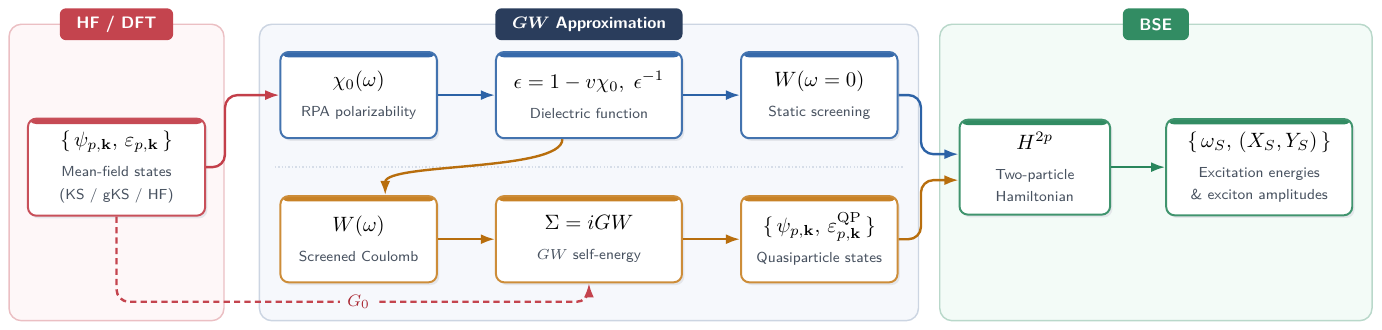}
    \caption{
    Schematic workflow of a BSE@$GW$ calculation. Single-particle orbitals and energies $\{\psi_{p,\mathbf{k}}, \varepsilon_{p,\mathbf{k}}\}$ from a (generalized) Kohn--Sham or Hartree--Fock calculation (red) are used to build the RPA polarizability $\chi_0(\omega)$ and the dielectric function $\epsilon = 1 - v\chi_0$. The inverse dielectric function yields the screened Coulomb interaction $W(\omega)$, which enters the $GW$ self-energy $\Sigma = iGW$ (together with $G_0$) to give quasiparticle energies $\varepsilon^{\mathrm{QP}}_{p,\mathbf{k}}$ (amber). The quasiparticle states and the statically screened interaction $W(\omega=0)$ (blue) define the two-particle Hamiltonian $H^{2p}$ (Eq.~\ref{eq:H2p}). Its eigenvalues and eigenvectors give the excitation energies $\omega_S$ and exciton amplitudes $(X_S, Y_S)$ (green).
    }
    \label{fig:flowchart}
\end{figure}

Finally, the imaginary part of the macroscopic dielectric function, which determines the optical absorption spectrum, follows from the eigenvalues and eigenvectors of Eq.~\ref{eq:BSE_eigenvalue_TDA} (for singlet excitations of a spin-unpolarized system) as
\begin{equation}\label{eq:absorption_spectrum_eh}
    \epsilon_2(\omega)=\frac{8\pi^2}{N_{\mathbf{k}}\Omega\,\omega^2}\sum_{S}\left|\sum_{ia\mathbf{k}}\mathbf{e}\cdot \langle i\mathbf{k}|\hat{\mathbf{v}}|a\mathbf{k}\rangle\, X_{ia\mathbf{k},S}\right|^2\delta(\omega-\omega_S) ,
\end{equation}
where $\Omega$ is the unit-cell volume, $N_{\mathbf{k}}$ is the number of $\mathbf{k}$ points in the Brillouin zone, $\mathbf{e}$ is the polarization direction of the light (treated as a classical electromagnetic field), and $\hat{\mathbf{v}} = i[\hat{H}, \hat{\mathbf{r}}]$ is the velocity operator.
Figure~\ref{fig:flowchart} schematically shows a typical workflow in which a mean-field calculation (HF or DFT) provides the input for the $GW$ and BSE calculations; the details depend on the particular approximations employed.

\section{Formulation with Numeric Atom-Centered Orbitals}\label{sec:nao}
We now discuss the numerical implementation of the general $GW$/BSE formalism in a numeric atom-centered orbital (NAO) basis.
The $GW$/BSE methods discussed here are implemented in the LibRPA~\cite{Shi2025,librpa-repo} and LibBSE~\cite{libbse_paper,libbse-repo} libraries, interfaced with the all-electron NAO-based DFT package FHI-aims~\cite{blum2009ab,blum2026roadmap}.
In this review, we use the indices $i,j$ for occupied/valence-band KS (or other single-particle molecular) orbitals, $a,b$ for unoccupied/conduction-band KS orbitals, and $p,r$ for arbitrary KS orbitals.
The indices $m,n$ label the basis functions of the primary atom-centered NAO basis, whereas $\mu,\nu,\alpha,\beta$ label atom-centered auxiliary basis functions (ABFs).
The BZ sampling vectors associated with KS states are denoted by $\mathbf{k}$ and $\mathbf{k}'$, while $\mathbf{q}=\mathbf{k}'-\mathbf{k}$ is the corresponding BZ sampling vector used to represent the Bloch-adapted ABFs.

For a molecular system, individual KS orbitals $\psi_p$ are expanded in the primary NAO basis $\varphi_m$ as
\begin{equation}\label{eq:ks_orbital_mol}
\psi_p(\mathbf r)=\sum_m c_{mp}\varphi_m(\mathbf r-\boldsymbol{\tau}_m),
\end{equation}
where $c_{mp}$ is the expansion coefficient for state $p$ and $\boldsymbol{\tau}_m$ specifies the center of NAO $m$.
For an extended periodic system, the KS Bloch orbital is expanded in Bloch-adapted NAOs,
\begin{equation}\label{eq:ks_orbital_periodic}
\psi_{p,\mathbf k}(\mathbf r)
=\sum_m c_{mp}(\mathbf k)\varphi_m^{\mathbf k}(\mathbf r)
\end{equation}
with
\begin{equation}\label{eq:bloch_nao}
\varphi_m^{\mathbf k}(\mathbf r)
=\sum_{\mathbf R}
e^{i\mathbf k\cdot\mathbf R}
\varphi_m(\mathbf r-\mathbf R-\boldsymbol{\tau}_m).
\end{equation}
Here $\mathbf R$ runs over the $N_{\mathbf R}$ lattice vectors of the Born--von K\'arm\'an supercell; $\mathbf 0$ denotes the reference cell.
The BvK supercell is commensurate with the $\Gamma$-centered $\mathbf k$ mesh used for BZ sampling, so that $N_{\mathbf R}=N_{\mathbf k}$. The Bloch sums are not normalized; instead, the KS orbitals are normalized to unity within the unit cell, so that BZ sums carry the explicit weight $w_{\mathbf k}=1/N_{\mathbf k}$.

\subsection{Auxiliary-Basis Representation of \texorpdfstring{$GW$}{GW} and BSE}\label{sec:aux}
The computational bottleneck in NAO-based $GW$/BSE calculations arises from the four-center Coulomb integrals over products of NAOs.
The RI approximation replaces these products by expansions in a second set of atom-centered auxiliary basis functions (ABFs), converting the relevant quantities into matrix operations in the auxiliary basis.
For a molecular system, this approximation reads
\begin{equation}
\label{eq:def_aux_mol}
\varphi_m^*(\mathbf{r})\varphi_n(\mathbf{r})
\simeq \sum_{\mu=1}^{N_{\rm aux}} C_{mn}^{\mu}P_{\mu}(\mathbf{r}),
\end{equation}
where $N_{\rm aux}$ is the number of atom-centered ABFs and $C_{mn}^{\mu}$ is the RI expansion coefficient. The accuracy of the RI approximation and the algorithms used to determine \(C_{mn}^{\mu}\) are discussed in the following subsection.

Under periodic boundary conditions, both atom-centered basis sets are Bloch adapted. The product of two Bloch-adapted NAOs is then expanded in Bloch-adapted atom-centered ABFs as
\begin{equation}
\label{eq:def_aux}
\varphi_m^{\mathbf{k}*}(\mathbf{r})\varphi_n^{\mathbf{k}'}(\mathbf{r})
\simeq \sum_{\mu=1}^{N_{\rm aux}}
C_{mn}^{\mu}(\mathbf{k},\mathbf{k}')P_{\mu}^{\mathbf{q}}(\mathbf{r}),
\qquad \mathbf q=\mathbf k'-\mathbf k,
\end{equation}
where $N_{\rm aux}$ now denotes the number of ABFs per unit cell. The Bloch vector of the ABFs is not independent: because the product of two Bloch functions with wave vectors $-\mathbf k$ and $\mathbf k'$ transforms under lattice translations with $\mathbf q=\mathbf k'-\mathbf k$, only ABFs with this wave vector (modulo a reciprocal-lattice vector) contribute to the expansion.
A Bloch-adapted ABF is defined as
\begin{equation}
P_{\mu}^{\mathbf{q}}(\mathbf{r})
=\sum_{\mathbf{R}}
e^{i\mathbf{q}\cdot\mathbf{R}}
P_{\mu}(\mathbf{r}-\mathbf{R}-\boldsymbol{\tau}_{\mu}),
\label{eq:bloch_abf}
\end{equation}
where the sum runs over the same $N_{\mathbf R}$ lattice vectors as in Eq.~\ref{eq:bloch_nao} and $\boldsymbol{\tau}_{\mu}$ is the position of the ABF center within the reference cell~\cite{bloch1929quantenmechanik}.
Using the periodic KS-orbital expansion in Eq.~\ref{eq:ks_orbital_periodic}, the product of two KS orbitals is represented as
\begin{equation}\label{eq:def_aux_mo}
\psi_{p,\mathbf{k}}^*(\mathbf{r})\psi_{r,\mathbf{k}'}(\mathbf{r})
\simeq \sum_{\mu=1}^{N_{\rm aux}}
\widetilde{C}_{pr}^{\mu}(\mathbf{k},\mathbf{k}')
P_{\mu}^{\mathbf{q}}(\mathbf{r}),
\end{equation}
where the KS-based RI coefficients and the NAO-based RI coefficients are related through
\begin{equation}\label{eq:def_mo_coeff}
\widetilde{C}_{pr}^{\mu}(\mathbf{k},\mathbf{k}')
=\sum_{mn}c_{mp}^*(\mathbf{k})c_{nr}(\mathbf{k}')
C_{mn}^{\mu}(\mathbf{k},\mathbf{k}').
\end{equation}
The same transformation applies to occupied--occupied, occupied--unoccupied, and unoccupied--unoccupied pairs; only the ranges of \(p\) and \(r\) differ.

Following Refs.~\citenum{ren2012resolution} and \citenum{ren2021all}, the bare and screened Coulomb interactions are represented in the ABF basis as
\begin{equation}\label{eq:coulmb_aux}
\begin{split}
V_{\mu\nu}(\mathbf{q})
&=\iint d\mathbf{r}\,d\mathbf{r}'\,
P_{\mu}^{\mathbf{q}*}(\mathbf{r})
\frac{1}{|\mathbf{r}-\mathbf{r}'|}
P_{\nu}^{\mathbf{q}}(\mathbf{r}'),\\
W_{\mu\nu}(\mathbf{q};i\omega)
&=\iint d\mathbf{r}\,d\mathbf{r}'\,
P_{\mu}^{\mathbf{q}*}(\mathbf{r})
W(\mathbf{r},\mathbf{r}';i\omega)
P_{\nu}^{\mathbf{q}}(\mathbf{r}').
\end{split}
\end{equation}
Here and below, $\mathbf r$ is integrated over the unit cell and $\mathbf r'$ over the BvK supercell.
Frequency-dependent quantities are represented on the imaginary frequency axis. As discussed at the end of Sec.~\ref{sec:gw}, $G$ and $W^{\rm c}$ are smooth there, so the frequency convolutions can be carried out with a modest number of grid points, and the static limit $W(\omega=0)$ needed for the BSE kernel lies on this axis.
For definiteness, we state the conventions used in the working equations.
Imaginary-frequency quantities are obtained from the time-ordered real-frequency quantities of Sec.~II by analytic continuation, $\omega\to i\omega$, with frequencies measured from the chemical potential $\mu_0$.
Equivalently, they are related to imaginary-time quantities through
\begin{equation}\label{eq:ft_imag}
\tilde A(i\omega)=\int_{-\infty}^{\infty}d\tau\,A(i\tau)\,e^{i\omega\tau},\qquad
A(i\tau)=\int_{-\infty}^{\infty}\frac{d\omega}{2\pi}\,\tilde A(i\omega)\,e^{-i\omega\tau}.
\end{equation}
In this convention, the non-interacting Green's function of a KS state is $G^0_{p\mathbf k}(i\omega)=1/(i\omega+\mu_0-\varepsilon_{p,\mathbf k})$, the independent-particle response function per spin channel is $\chi_0(\mathbf r,\mathbf r';i\tau)=G^0(\mathbf r,\mathbf r';i\tau)\,G^0(\mathbf r',\mathbf r;-i\tau)$, and the $G_0W_0$ self-energy is the product $\Sigma(\mathbf r,\mathbf r';i\tau)=-G^0(\mathbf r,\mathbf r';i\tau)\,W(\mathbf r,\mathbf r';i\tau)$.
Both $\chi_0(\mathbf q;i\omega)$ and $W(\mathbf q;i\omega)$ are even in $\omega$ and Hermitian in the ABF indices, so only $\omega\ge0$ needs to be computed.
The imaginary-time form is the starting point of the low-scaling algorithms discussed in Sec.~\ref{sec:lowscaling}.

Within the RPA, the symmetrized dielectric matrix is given by
\begin{equation}\label{eq:dielectric_aux}
\tilde\epsilon_{\mu\nu}(\mathbf{q};i\omega)
=\delta_{\mu\nu}
-\sum_{\alpha\beta}V_{\mu\alpha}^{1/2}(\mathbf{q})
\chi_{0,\alpha\beta}(\mathbf{q};i\omega)
V_{\beta\nu}^{1/2}(\mathbf{q}),
\end{equation}
where $V^{1/2}$ is the positive square root of the Coulomb matrix and $\chi_{0,\alpha\beta}$ is the independent-particle response function in the ABF basis. The screened interaction then follows from the inverse dielectric matrix,
\begin{equation}\label{eq:screen_aux}
W_{\mu\nu}(\mathbf{q};i\omega)
=\sum_{\alpha\beta}V_{\mu\alpha}^{1/2}(\mathbf{q})
\tilde\epsilon_{\alpha\beta}^{-1}(\mathbf{q};i\omega)
V_{\beta\nu}^{1/2}(\mathbf{q}).
\end{equation}
Note that, in the standard \textit{static} BSE method, the BSE kernel includes only the static interaction limit, $W_{\mu\nu}(\mathbf{q};\omega=0)$.
In the ABF basis, the Adler--Wiser expression for the independent-particle response function can be written compactly as
\begin{equation}\label{eq:chi0_aux}
\chi_{0,\mu\nu}(\mathbf{q};i\omega)
=2\sum_{\mathbf{k}}w_{\mathbf{k}}\sum_{pr}
\frac{f_{p,\mathbf{k}}-f_{r,\mathbf{k}+\mathbf{q}}}
{i\omega+\varepsilon_{p,\mathbf{k}}-\varepsilon_{r,\mathbf{k}+\mathbf{q}}}
\widetilde{C}_{pr}^{\mu}(\mathbf{k},\mathbf{k}+\mathbf{q})
\widetilde{C}_{pr}^{\nu *}(\mathbf{k},\mathbf{k}+\mathbf{q}),
\end{equation}
where the factor of two accounts for spin degeneracy, and $f_{p,\mathbf{k}}$ and $\varepsilon_{p,\mathbf{k}}$ are the occupation and the KS eigenvalue, respectively~\cite{adler1962quantum,wiser1963dielectric}.
Within the \(G_0W_0\) approximation, the self-energy is split into its exchange and correlation parts, $\Sigma=\Sigma^{\rm x}+\Sigma^{\rm c}$ (Sec.~\ref{sec:gw}), and the correlation part is built from $W^{\rm c}_{\mu\nu}(\mathbf q;i\omega)=W_{\mu\nu}(\mathbf q;i\omega)-V_{\mu\nu}(\mathbf q)$.
The diagonal matrix elements for a KS state $\left| \psi_{p,\mathbf{k}} \right\rangle$ are
\begin{equation}\label{eq:self_energy_x_aux}
\Sigma^{\rm x}_{p,\mathbf{k}}
= -\frac{1}{N_{\mathbf k}}\sum_{\mathbf{q}}\sum_{i}\sum_{\mu ,\nu}
\widetilde{C}_{pi}^{\mu}(\mathbf{k},\mathbf{k-q})\,V_{\mu\nu}(\mathbf{q})\,\widetilde{C}_{ip}^{\nu}(\mathbf{k-q},\mathbf{k}),
\end{equation}
\begin{equation}\label{eq:self_energy_aux}
\Sigma^{\rm c}_{p,\mathbf{k}}(i\omega)
= -\frac{1}{2\pi}\frac{1}{N_{\mathbf k}}\sum_{\mathbf{q}}\sum_{r}\sum_{\mu ,\nu}\int_{-\infty }^{\infty } d\omega'  \frac{\widetilde{C}_{pr}^{\mu}(\mathbf{k},\mathbf{k-q})\,W^{\rm c}_{\mu\nu}(\mathbf{q};i\omega')\,\widetilde{C}_{rp}^{\nu}(\mathbf{k-q},\mathbf{k})}{i\omega-i\omega^{\prime}+\mu_0-\varepsilon_{r,\mathbf{k-q}}},
\end{equation}
where $\mu_0$ is the chemical potential, the sum over $i$ in Eq.~\ref{eq:self_energy_x_aux} runs over occupied states, and the sum over $r$ in Eq.~\ref{eq:self_energy_aux} runs over all states.
Because the RI coefficients and the ABF-represented interactions are computed once, Eqs.~\ref{eq:self_energy_x_aux} and \ref{eq:self_energy_aux} reduce the four-center integrals of the self-energy to contractions over ABF indices.
The frequency integral in Eq.~\ref{eq:self_energy_aux} is performed with a modified Gauss--Legendre grid along the imaginary axis, and $\Sigma^{\rm c}_{p,\mathbf k}(i\omega)$ is then continued analytically to the real axis with a Pad\'e approximant~\cite{vidberg1977solving} before Eq.~\ref{eq:qp_equation} is solved.
For core levels in molecules, a contour-deformation alternative is also available within the same NAO framework~\cite{golze2018core,panades2023accelerating}.
In periodic systems, the $\mathbf q\to 0$ terms of Eqs.~\ref{eq:self_energy_x_aux} and \ref{eq:self_energy_aux} are singular and require the special treatment described in Sec.~\ref{sec:gamma}.
The bare exchange and statically screened direct terms of the BSE kernel, Eqs.~\ref{eq:bse_kernel_V} and \ref{eq:BSE_kernel_W}, are evaluated as
\begin{equation} \label{eq:eq_V2}
\braket{i\mathbf{k}\,a\mathbf{k}|\hat{V}|j\mathbf{k}'\,b\mathbf{k}'}
={}\frac{1}{N_{\mathbf k}}\sum_{\mu\nu}
\widetilde{C}_{ia}^{\mu *}(\mathbf{k},\mathbf{k})
V_{\mu\nu}(\mathbf{0})
\widetilde{C}_{jb}^{\nu}(\mathbf{k}',\mathbf{k}'),
\end{equation}
\begin{equation} \label{eq:eq_W2}
\braket{i\mathbf{k}\,j\mathbf{k}'|\hat{W}(\omega=0)|a\mathbf{k}\,b\mathbf{k}'}
={}\frac{1}{N_{\mathbf k}}\sum_{\mu\nu}
\widetilde{C}_{ij}^{\mu *}(\mathbf{k},\mathbf{k}')
W_{\mu\nu}(\mathbf{k}'-\mathbf{k};\omega=0)
\widetilde{C}_{ab}^{\nu}(\mathbf{k},\mathbf{k}').
\end{equation}
Thus, the number of $\mathbf{q}$ points available in the BSE calculation is given by the number of $\mathbf{k}$ points used for the BZ sampling. In practice, the explicit $\mathbf{q}$ dependence of the screened Coulomb interaction $W_{\mu\nu}(\mathbf{q})$ (Eqs.~\ref{eq:coulmb_aux}--\ref{eq:screen_aux}) represents a significant computational bottleneck, because converging the BSE absorption spectrum typically requires a very dense sampling of the BZ. This issue is of particular practical concern and is discussed in Sec.~\ref{sec:bz_bse}.
\subsection{Localized Resolution of the Identity (LRI) Scheme}\label{sec:lri}
We next discuss how the RI coefficients introduced in
Eqs.~\ref{eq:def_aux_mol} and \ref{eq:def_aux} are obtained by minimizing the
fitting error in the Coulomb metric, and how locality is imposed in periodic
$GW$ and BSE calculations.
For two functions \(f\) and \(g\) represented in real space, we introduce the
compact notation
\begin{equation}
(f|g)\equiv\iint d\mathbf r\,d\mathbf r'\,
f^*(\mathbf r)\frac{1}{|\mathbf r-\mathbf r'|}g(\mathbf r').
\end{equation}
For a molecular (i.e., non-periodic) NAO product
\(\rho_{mn}(\mathbf r)=\varphi_m^*(\mathbf r)\varphi_n(\mathbf r)\),
the conventional Coulomb-metric fit, referred to as ``RI-V'', is
\begin{equation}\label{eq:RI-V}
C_{mn}^{\mu}
=\sum_{\nu}(V^{-1})_{\mu\nu}B_{\nu,mn},
\qquad
B_{\nu,mn}=(P_\nu|\rho_{mn}),\quad
V_{\mu\nu}=(P_\mu|P_\nu).
\end{equation}
This global RI procedure uses the complete ABF space and has been found to be accurate and robust for molecular \(GW\) and BSE calculations~\cite{ren2012resolution,liu2020all}.
However, this standard RI-V method scales unfavorably with increasing system size.
This limitation is particularly severe for extended periodic systems, where
the need to construct and store
\(C_{mn}^{\mu}(\mathbf k,\mathbf k')\) for all pairs of BZ sampling
points incurs substantial computational and memory costs because of the long-range nature of the Coulomb interaction~\cite{sun2017gaussian,ye2021fast}.

The purpose of the LRI scheme is to approximate each NAO pair density in a local
auxiliary space while retaining the Coulomb-metric fitting criterion of RI-V.
For a pair formed by an NAO on atom $M$ in the reference cell and an NAO on
atom $N$ in cell $\mathbf R$, the auxiliary space contains only ABFs on these
same two atom/cell centers.
This restriction replaces
the global metric
inversion with a smaller pair-centered one.
This approximation is often referred to as RI-LVL in the FHI-aims literature~\cite{ihrig2015accurate} and as pair-atomic RI (PARI) elsewhere~\cite{merlot2013attractive,wirz2017resolution}.
Let us introduce the following notation for brevity,
\begin{equation}\label{eq:LRI-local-functions}
\varphi_{m\mathbf R_m}(\mathbf r)
\equiv\varphi_m(\mathbf r-\mathbf R_m-\boldsymbol{\tau}_m),
\qquad
P_{\mu\mathbf R_\mu}(\mathbf r)
\equiv P_\mu(\mathbf r-\mathbf R_\mu-\boldsymbol{\tau}_\mu),
\end{equation}
where $m\in M$ and $n\in N$. Fixing the first NAO on atom $M$ in the
reference cell $\mathbf 0$ and the second on atom $N$ in cell $\mathbf R$ defines the pair
density,
\begin{equation}\label{eq:LRI-pair-density}
\rho_{m\mathbf 0,n\mathbf R}(\mathbf r)
\equiv
\varphi_{m\mathbf 0}^*(\mathbf r)\varphi_{n\mathbf R}(\mathbf r).
\end{equation}
The LRI expansion approximates
\begin{equation}\label{eq:LRI-real}
\rho_{m\mathbf 0,n\mathbf R}(\mathbf r)
\simeq
\sum_{\mu\in M}C_{m\mathbf 0,n\mathbf R}^{\mu\mathbf 0}
P_{\mu\mathbf 0}(\mathbf r)
+\sum_{\nu\in N}C_{m\mathbf 0,n\mathbf R}^{\nu\mathbf R}
P_{\nu\mathbf R}(\mathbf r).
\end{equation}
The first sum is over the ABFs on atom $M$ in the reference
cell, whereas the second sum is over the ABFs on atom $N$ in cell
$\mathbf R$.
To write the fitting equations compactly, let
\(\mathcal A_{MN}(\mathbf R)\) contain the ABFs on \(M\) in the
reference cell $\mathbf 0$ and on \(N\) in cell \(\mathbf R\), and let
\(\mathbf R_\mu\) denote the cell containing ABF \(\mu\).
Explicitly, this pair-local auxiliary domain is
\begin{equation}\label{eq:LRI-domain}
\mathcal A_{MN}(\mathbf R)
\equiv
\{(\mu,\mathbf 0):\mu\in M\}
\cup
\{(\nu,\mathbf R):\nu\in N\}.
\end{equation}
Thus, the cell component of every ABF index is fixed to
either $\mathbf0$ or $\mathbf R$.
For an on-site pair, $M=N$ and $\mathbf R=\mathbf 0$, the two sets in Eq.~\ref{eq:LRI-domain} coincide. In this case, the fit of Eq.~\ref{eq:LRI-coeff} is carried out once in the ABFs of atom $M$, and the resulting coefficients are split equally between the two sums in Eq.~\ref{eq:LRI-real}, i.e.\ $C_{m\mathbf 0,n\mathbf 0}^{\mu\mathbf 0}$ in each sum is one half of the fitted value.
With this convention, Eqs.~\ref{eq:LRI-real}--\ref{eq:LRI-Bloch-map} hold without modification, and the expansion remains symmetric under $m\leftrightarrow n$.
Minimizing the fitting error in the same Coulomb metric as in
Eq.~\ref{eq:RI-V} gives
\begin{equation}\label{eq:LRI-coeff}
C_{m\mathbf 0,n\mathbf R}^{\mu\mathbf R_\mu}
={}\sum_{(\lambda,\mathbf R_\lambda)\in\mathcal A_{MN}(\mathbf R)}
\left[\big(V^{MN}(\mathbf R)\big)^{-1}\right]_{
\mu\mathbf R_\mu,\lambda\mathbf R_\lambda}
\big(P_{\lambda\mathbf R_\lambda}\big|
\rho_{m\mathbf 0,n\mathbf R}\big),
\end{equation}
where the pair-local Coulomb metric is
\begin{equation}
V_{\mu\mathbf R_\mu,\lambda\mathbf R_\lambda}^{MN}(\mathbf R)
=\big(P_{\mu\mathbf R_\mu}\big|P_{\lambda\mathbf R_\lambda}\big).
\end{equation}
Setting
$\mathbf R_\mu=\mathbf0$ and $\mathbf R_\mu=\mathbf R$ in Eq.~\ref{eq:LRI-coeff} yields the coefficients
for the first sum and the second sum in Eq.~\ref{eq:LRI-real}, respectively.
Only the metric
$V^{MN}(\mathbf R)$ over the composite indices in
$\mathcal A_{MN}(\mathbf R)$ is inverted, instead of the full ABF metric $V_{\mu\nu}$ of Eq.~\ref{eq:RI-V}.
The accuracy of this RI-LVL scheme is therefore
controlled by the completeness of the ABFs on the two selected centers and by the range of NAO pairs retained in the calculation~\cite{ihrig2015accurate}.

Translational symmetry allows every NAO pair to be written in the form
$(m\mathbf0,n\mathbf R)$; hence $\mathbf R$ is the only independent real-space
cell label.
Following the derivation in Ref.~\citenum{ren2021all}, and with the Bloch sums of Eqs.~\ref{eq:bloch_nao} and \ref{eq:bloch_abf}, the coefficients on the two atom--cell centers transform
as

\begin{equation}\label{eq:LRI-Fourier}
\begin{split}
\mathcal C_{mn}^{\mu,M}(\mathbf k')
&=\sum_{\mathbf R}
e^{i\mathbf k'\cdot\mathbf R}
C_{m\mathbf0,n\mathbf R}^{\mu\mathbf0},
\qquad \mu\in M,\\
\mathcal C_{mn}^{\nu,N}(\mathbf k)
&=\sum_{\mathbf R}
e^{i\mathbf k\cdot\mathbf R}
C_{m\mathbf0,n\mathbf R}^{\nu\mathbf R},
\qquad \nu\in N.
\end{split}
\end{equation}
Substituting them into the Bloch sums of Eqs.~\ref{eq:bloch_nao} and
\ref{eq:bloch_abf} gives, for
$\mathbf q=\mathbf k'-\mathbf k$,

\begin{equation}\label{eq:LRI-Bloch}
\varphi_m^{\mathbf k*}(\mathbf r)\varphi_n^{\mathbf k'}(\mathbf r)
\simeq{}
\sum_{\mu\in M}\mathcal C_{mn}^{\mu,M}(\mathbf k')
P_\mu^{\mathbf q}(\mathbf r)
+\sum_{\nu\in N}\mathcal C_{mn}^{\nu,N}(\mathbf k)
P_\nu^{\mathbf q}(\mathbf r).
\end{equation}
Comparing this equation with Eq.~\ref{eq:def_aux} yields the explicit mapping
\begin{equation}\label{eq:LRI-Bloch-map}
C_{mn}^{\lambda}(\mathbf k,\mathbf k')=
\sum_{\mu\in M}\delta_{\lambda\mu}
\mathcal C_{mn}^{\mu,M}(\mathbf k')
+\sum_{\nu\in N}\delta_{\lambda\nu}
\mathcal C_{mn}^{\nu,N}(\mathbf k).
\end{equation}
Equation~\ref{eq:LRI-Bloch-map} is the final expression of this derivation, and two of its properties are responsible for the efficiency of periodic LRI.
First, the Kronecker deltas restrict $C_{mn}^{\lambda}(\mathbf k,\mathbf k')$ to ABF indices $\lambda$ centered on atom $M$ or on atom $N$; of the $N_{\rm aux}$ terms in the global expansion of Eq.~\ref{eq:def_aux}, only those belonging to the two parent atoms survive, so that the number of coefficients to be evaluated grows linearly rather than quadratically with system size.
Second, each of the two partial coefficients defined in Eq.~\ref{eq:LRI-Fourier} depends on a single BZ sampling vector, $\mathcal C_{mn}^{\mu,M}$ on $\mathbf k'$ and $\mathcal C_{mn}^{\nu,N}$ on $\mathbf k$, whereas $C_{mn}^{\mu}(\mathbf k,\mathbf k')$ nominally depends on both. The storage therefore scales with the number of $\mathbf k$ points rather than with the number of $(\mathbf k,\mathbf k')$ pairs, which results in substantial savings for the dense BZ grids that BSE calculations require.
As a by-product, when $M$ and $N$ are periodic images of the same atom ($M=N$, including the on-site case $\mathbf R=\mathbf 0$ with the factor $1/2$ above), the two Kronecker deltas select the same index and Eq.~\ref{eq:LRI-Bloch-map} adds the two contributions automatically.
The NAO-based $C_{mn}^{\lambda}(\mathbf k,\mathbf k')$ given by Eq.~\ref{eq:LRI-Bloch-map} are translated into the KS basis by the transformation of Eq.~\ref{eq:def_mo_coeff}, giving the orbital-pair expansion of Eq.~\ref{eq:def_aux_mo}; the resulting $\widetilde C_{pr}^{\mu}(\mathbf k,\mathbf k')$ then enter the independent-particle response function (Eq.~\ref{eq:chi0_aux}), the $G_0W_0$ self-energy (Eq.~\ref{eq:self_energy_aux}), and the bare and screened terms of the BSE kernel (Eqs.~\ref{eq:eq_V2} and \ref{eq:eq_W2}).
Note that the LRI replaces only the fitting procedure: it changes how the expansion coefficients are obtained but leaves the many-body expressions of Sec.~\ref{sec:aux} formally unchanged. This procedure makes the LRI a convenient building block for performing periodic $GW$ and BSE calculations efficiently.

Despite its utility, LRI must be used with some care in practice.
Because each pair density is expanded only in the ABFs of its two parent atoms, LRI needs a richer auxiliary space than global RI-V to reach the same accuracy, particularly at higher angular momenta~\cite{ihrig2015accurate,ren2021all}.
In FHI-aims, this space is enlarged systematically by supplementing the one-electron orbital basis set (OBS) with additional higher-angular-momentum NAOs, which are used only to generate ABFs and do not enter the preceding KS calculation.
Extending this enhanced orbital basis (OBS+) systematically reduces the auxiliary-basis error and the LRI error together, and it therefore provides a controlled route to converged periodic $GW$ and BSE results~\cite{Zhou2025}.
The same pair-local strategy underlies NAO-based implementations of hybrid density functionals, MP2, and RPA~\cite{levchenko2015hybrid,zhang2019main,shi2024subquadratic,kokott2024efficient}, and thus the auxiliary-basis considerations discussed here are relevant to those methods as well.

\subsection{Treatment of the \texorpdfstring{$\Gamma$}{Gamma}-Point Singularity}\label{sec:gamma}

In periodic systems, the long range of the Coulomb interaction makes the ABF Coulomb matrix $V_{\mu\nu}(\mathbf q)$ of Eq.~\ref{eq:coulmb_aux} singular as $\mathbf q\to0$.
In three dimensions, the leading term of the lattice sum behaves as $|\mathbf q|^{L-2}$ with $L=l_\mu+l_\nu$, the sum of the angular momenta of the two ABFs~\cite{Zhang2026}.
Matrix elements between two $s$-type ABFs therefore diverge as $|\mathbf q|^{-2}$, and those between an $s$- and a $p$-type ABF as $|\mathbf q|^{-1}$.
The divergence cancels against the $|\mathbf q|^2$ behavior of $\chi_0$ in the dielectric matrix of Eq.~\ref{eq:dielectric_aux}, which is formally finite, but the cancellation has to be handled explicitly to obtain stable numbers.
Simply omitting $\mathbf q=0$ from the BZ sum avoids the problem but leads to an error that decays only as $N_{\mathbf k}^{-1/3}$, which is unacceptably slow for the $\mathbf k$ meshes affordable in correlated calculations.

Instead of subtracting an analytically integrable compensating function from the integrand~\cite{gygi1986self,broqvist2009hybrid}, our NAO implementations follow Coulomb-truncation strategies~\cite{ismail2006truncation,rozzi2006exact,spencer2008efficient,huser2013dielectric} and replace the bare Coulomb kernel by a truncated one~\cite{ren2021all,Zhang2026,gong2026}.
Rather than an abrupt spherical cutoff, a smoothly attenuated form,
\begin{equation}\label{eq:v_trunc}
v^{\rm cut}(r)=\frac{{\rm erfc}(\eta r)}{r}+\frac{{\rm erf}(\eta r)}{2r}\,{\rm erfc}\!\left[\frac{\ln r-\ln R_{\rm cut}}{\ln R_{\rm w}}\right],
\end{equation}
is used to keep the real-space grid integration numerically stable. Here $\eta$ and $R_{\rm w}$ control the short-range splitting and the width of the cutoff region, and the cutoff radius $R_{\rm cut}$ is chosen as the radius of the sphere inscribed in the Born--von K\'arm\'an supercell.
As the $\mathbf k$ mesh becomes denser, $R_{\rm cut}$ increases and the full Coulomb interaction is recovered.
The resulting ABF Coulomb matrix $V^{\rm cut}_{\mu\nu}(\mathbf q)$ is regular at $\mathbf q=0$.
It is used in place of $V$ in the exchange self-energy and in the numerator of Eq.~\ref{eq:screen_aux}, giving a truncated screened interaction $W^{\rm cut}$. The symmetrized dielectric matrix $\tilde\epsilon$ of Eq.~\ref{eq:dielectric_aux}, however, is still built with the full Coulomb matrix.
The remaining task is therefore to evaluate $\tilde\epsilon(\mathbf q)$ at $\mathbf q=0$, which proceeds in three steps.

First, $V^{\rm cut}(\mathbf 0)$ is diagonalized, $V^{\rm cut}_{\mu\nu}(\mathbf 0)=\sum_\lambda U_{\mu\lambda}\,v_\lambda\,U^*_{\nu\lambda}$, with eigenvalues $v_\lambda$ ordered such that $\lambda=1$ represents the largest.
The $\lambda=1$ eigenvector plays the role of the $\mathbf G=0$ plane wave; its eigenvalue grows without bound as $R_{\rm cut}$ increases, while all others stay finite.
The divergent part of the full $V(\mathbf q\to0)$ is carried almost entirely by this eigenvector, so the same basis also serves for the full Coulomb matrix.
Second, $\tilde\epsilon$ is transformed into this eigenbasis, where the head and wing elements can be identified as in a plane-wave representation.
Third, close to $\mathbf q=0$, $\tilde\epsilon$ in this basis takes the block form~\cite{ren2021all,gong2026}
\begin{equation}\label{eq:eps_block}
\tilde\epsilon(\mathbf q\to0;i\omega)=
\begin{pmatrix}
H(\hat{\mathbf q}) & \mathbf w^\dagger(\hat{\mathbf q})\\
\mathbf w(\hat{\mathbf q}) & \mathbf B
\end{pmatrix},
\end{equation}
where $\hat{\mathbf q}=\mathbf q/|\mathbf q|$ is the direction along which $\mathbf q$ approaches zero.
In the symmetrized form $v^{1/2}\chi_0v^{1/2}$, the divergence of the Coulomb matrix is canceled by $\chi_0$, so all elements remain finite; however, the head $H$ and wings $\mathbf w$ depend on $\hat{\mathbf q}$, whereas the body $\mathbf B$ does not.
Head and wings are obtained analytically from $\mathbf k\cdot\mathbf p$ perturbation theory~\cite{lewyanvoon2009}. For an insulator (spin-unpolarized), with $\Delta_{ia}^{\mathbf k}=\varepsilon_{a,\mathbf k}-\varepsilon_{i,\mathbf k}>0$,
\begin{equation}\label{eq:head_kp}
H(\hat{\mathbf q})=\hat{\mathbf q}^{\rm T}\mathbf H\hat{\mathbf q},\qquad
H_{\alpha\beta}(i\omega)=\delta_{\alpha\beta}+\frac{16\pi}{N_{\mathbf k}\Omega}\sum_{\mathbf k}\sum_{i,a}
\frac{v^{\mathbf k*}_{\alpha,ia}\,v^{\mathbf k}_{\beta,ia}}{\Delta_{ia}^{\mathbf k}\left[(\Delta_{ia}^{\mathbf k})^2+\omega^2\right]},
\end{equation}
\begin{equation}\label{eq:wing_kp}
w_\lambda(\hat{\mathbf q})=\sum_\alpha w_{\lambda\alpha}\hat q_\alpha,\qquad
w_{\lambda\alpha}(i\omega)=-\sqrt{\frac{4\pi}{\Omega}}\,\frac{4\sqrt{v_\lambda}}{N_{\mathbf k}}\sum_{\mu}U^*_{\mu\lambda}\sum_{\mathbf k}\sum_{i,a}
\frac{\widetilde C^{\mu*}_{ia}(\mathbf k,\mathbf k)\,v^{\mathbf k*}_{\alpha,ai}}{(\Delta_{ia}^{\mathbf k})^2+\omega^2},
\end{equation}
where $\Omega$ is the unit-cell volume and $v^{\mathbf k}_{\alpha,pr}=i\langle\psi_{p,\mathbf k}|[\hat H,\hat r_\alpha]|\psi_{r,\mathbf k}\rangle$ are matrix elements of the velocity operator.
For a local potential, these reduce to momentum matrix elements, $-i\langle\psi_{p,\mathbf k}|\nabla_\alpha|\psi_{r,\mathbf k}\rangle$.
In the present implementation, momentum matrix elements are used also for hybrid-functional references, which neglects the contribution of the non-local exact exchange to $[\hat H,\hat r_\alpha]$.
For metals, an intraband (Drude) term proportional to $f'(\varepsilon_{p,\mathbf k})\,v^{\mathbf k*}_{\alpha,pp}v^{\mathbf k}_{\beta,pp}/\omega^2$ is added to $H_{\alpha\beta}$.

Because $H$ and $\mathbf w$ depend on $\hat{\mathbf q}$, the singular contribution cannot be represented by a single matrix at $\mathbf q=0$.
Following Freysoldt \textit{et al.}~\cite{freysoldt2007dielectric}, the BZ integral is split into a small region $\gamma$ around $\Gamma$, with volume $V_\gamma$, and the rest of the BZ, which is sampled on the regular mesh.
Because $V^{\rm cut}$ is regular at $\mathbf q=0$, it suffices to average the inverse dielectric matrix analytically within $\gamma$. Block inversion of Eq.~\ref{eq:eps_block} gives~\cite{gong2026}
\begin{equation}\label{eq:eps_inv_avg}
\begin{split}
\overline{\left(\tilde\epsilon^{-1}\right)}_{11}&=\frac{1}{V_\gamma}\int d\hat{\mathbf q}\,\frac{1}{\hat{\mathbf q}^{\rm T}\mathbf L\hat{\mathbf q}}\int_0^{q_\gamma(\hat{\mathbf q})}dq\,q^2,\\
\overline{\left(\tilde\epsilon^{-1}\right)}_{\lambda\lambda'}&=B^{-1}_{\lambda\lambda'}+\frac{1}{V_\gamma}\int d\hat{\mathbf q}\,\frac{[\mathbf B^{-1}\mathbf w(\hat{\mathbf q})]_\lambda\,[\mathbf w^\dagger(\hat{\mathbf q})\mathbf B^{-1}]_{\lambda'}}{\hat{\mathbf q}^{\rm T}\mathbf L\hat{\mathbf q}}\int_0^{q_\gamma(\hat{\mathbf q})}dq\,q^2,\qquad \lambda,\lambda'>1,
\end{split}
\end{equation}
with the wing-corrected head tensor $\mathbf L=\mathbf H-\mathbf w^\dagger\mathbf B^{-1}\mathbf w$; here $\mathbf w$ is understood as the $(N_{\rm aux}-1)\times3$ matrix $w_{\lambda\alpha}$.
The averaged wings of $\tilde\epsilon^{-1}$ vanish because they are odd in $\hat{\mathbf q}$.
The wings therefore enter the result in two places: they reduce the effective head through $\mathbf L$, and they add a positive-definite correction to the body of $\tilde\epsilon^{-1}$.
The averaged $\tilde\epsilon^{-1}$ is then rotated back to the ABF basis and combined with $V^{\rm cut}$ to give $W^{\rm cut}$, which can then be used throughout the BZ with standard $\mathbf q$ sampling.
Retaining the full $\hat{\mathbf q}$ dependence of head and wings is essential for anisotropic and low-dimensional materials.

The BSE kernel requires the same care.
The exchange term, Eq.~\ref{eq:eq_V2}, involves the Coulomb matrix only at $\mathbf q=0$.
For optical absorption, only the short-range part $\bar v$ of the Coulomb interaction, i.e., without its long-range ($\mathbf G=0$) component, should enter this term, because the long-range part generates the macroscopic field already accounted for in the macroscopic dielectric function $\epsilon_{\rm M}$~\cite{onida2002electronic}.
In the NAO implementation, Eq.~\ref{eq:eq_V2} is evaluated directly with $V^{\rm cut}(\mathbf 0)$~\cite{Zhou2025}.
The pair densities $\psi^*_{i,\mathbf k}\psi_{a,\mathbf k}$ carry no net charge, so their projection onto the $\lambda=1$ eigenvector vanishes up to the residual charge error of the LRI fit, and the $\mathbf G=0$ component drops out without being removed explicitly.
The direct term, Eq.~\ref{eq:eq_W2}, uses $W^{\rm cut}(\mathbf q)$ on the $\mathbf q=\mathbf k'-\mathbf k$ mesh.
Its $\mathbf q=0$ element (the diagonal blocks $\mathbf k=\mathbf k'$) represents the contribution of the whole $\gamma$ region and is therefore built from the averaged $\tilde\epsilon^{-1}$ of Eq.~\ref{eq:eps_inv_avg}, exactly as in $GW$.
In the original implementation, only the head was treated at $\mathbf q=0$; the wing contributions have since become available in the same framework.

This same truncated kernel also makes the lattice sums over cells converge in the real-space formulation used for low-scaling $GW$ (Sec.~\ref{sec:lowscaling}).
With these corrections, $G_0W_0$ band gaps of three-dimensional semiconductors and insulators converge to within a few meV at $\mathbf k$ meshes of about $7\times7\times7$ for cubic unit cells~\cite{ren2021all}.

\subsection{Low-Scaling Methods for \texorpdfstring{$GW$}{GW}}\label{sec:lowscaling}

The canonical $\mathbf k$-space algorithm of Sec.~\ref{sec:aux} scales as $\mathcal O(N^4)$ with the number of atoms $N$.
The space--time formulation~\cite{rojas1995space} lowers this scaling by evaluating $\chi_0$ and $\Sigma$ in real space and in imaginary time, where these quantities become products of two functions (Sec.~\ref{sec:gw}).
In plane-wave implementations, ``real space'' means a uniform grid spanning the Born--von K\'arm\'an supercell: $G(\mathbf r,\mathbf r';i\tau)$ is stored on this grid, $\chi_0$ and $\Sigma$ are obtained by pointwise multiplication, and fast Fourier transforms connect the grid to the plane-wave representation. Combined with compact imaginary-time and imaginary-frequency grids, this approach yields cubic scaling~\cite{Kaltak2014,Liu2016}, but the dense real-space grid makes memory a major bottleneck.

In the NAO formulation, the real-space representation is spanned by the Bravais lattice vectors $\mathbf R$ together with the atom-centered orbital and auxiliary basis functions~\cite{Zhang2026}.
The Green's function is represented by matrix elements $G_{m\mathbf 0,n\mathbf R}(i\tau)$ between NAOs in the reference cell and in cell $\mathbf R$, while the response function $\chi_{0,\mu\nu}(\mathbf R;i\tau)$ is represented in the auxiliary basis.
Instead of evaluating pointwise products on a uniform real-space grid, $\chi_0$ is obtained through tensor contractions of Green's-function blocks and the LRI coefficients (see Sec.~\ref{sec:lri}).
For each pair of auxiliary-function centers, LRI restricts the sums over the remaining orbital centers to their local neighborhoods.
As the system grows, the number of contributing neighbors plateaus, reducing the formal scaling of $\chi_0$ to $\mathcal O(N_a^2N_{\mathbf k})$, where $N_a$ is the number of atoms in the unit cell.
Discarding negligible atom-pair blocks in $G$ can reduce the cost further.

To construct the screened interaction, $\chi_0(\mathbf R;i\tau)$ is first transformed to imaginary frequency and then Fourier transformed from real space to momentum space.
The resulting $\chi_0(\mathbf q;i\omega)$ is used to obtain $W(\mathbf q;i\omega)$, as described in Sec.~\ref{sec:aux}.
The correlation part $W^{\rm c}=W-V$ is then transformed to imaginary time and real space, where it is combined with $G$ to evaluate the correlation self-energy $\Sigma^{\rm c}(\mathbf R;i\tau)$:
\begin{equation}
\label{eq:trans}
\chi_0(\mathbf R;i\tau)\longrightarrow\chi_0(\mathbf q;i\omega)\longrightarrow W^{\rm c}(\mathbf q;i\omega)\longrightarrow W^{\rm c}(\mathbf R;i\tau)\longrightarrow\Sigma^{\rm c}(\mathbf R;i\tau).
\end{equation}
The transformations between imaginary time and imaginary frequency use compact minimax grids.
These nonuniform points and weights are optimized to minimize the maximum quadrature error over a range of energy differences between occupied and unoccupied states~\cite{AziziM2023}.
Such grids yield accurate results with relatively few points, and in our work they are provided by the GreenX library~\cite{AziziM2023}.
Finally, $\Sigma^{\rm c}(\mathbf R;i\tau)$ is transformed to imaginary frequency,
and the real-space self-energy can be Fourier transformed to obtain quasiparticle band structures along a chosen $\mathbf k$-path.
This approach builds on an earlier sub-quadratic algorithm for the RPA correlation energy~\cite{shi2024subquadratic,Shi2025} and has been implemented for all-electron $G_0W_0$ calculations in LibRPA, interfaced with FHI-aims~\cite{Zhang2026}.
The tensor contractions are performed by LibRI~\cite{libri-repo}.
For diamond supercells containing up to 512 atoms, the measured scaling is about $\mathcal O(N^{2.5})$ for $\chi_0$ and $\mathcal O(N^{2.3})$ for $\Sigma^{\rm c}$; the cost grows linearly with $N_{\mathbf k}$ for dense meshes, and the quasiparticle energies agree with those of the canonical algorithm (Sec.~\ref{sec:bands}) to within a few tens of meV.
The construction of $W$ from $\chi_0$ involves dense matrix inversions in the ABF basis and remains cubic; it is the main remaining bottleneck (Sec.~\ref{sec:challenges}).

\subsection{Brillouin-Zone Convergence for BSE}\label{sec:bz_bse}
\begin{figure}[tb]
\centering
\includegraphics[width=0.6\linewidth]{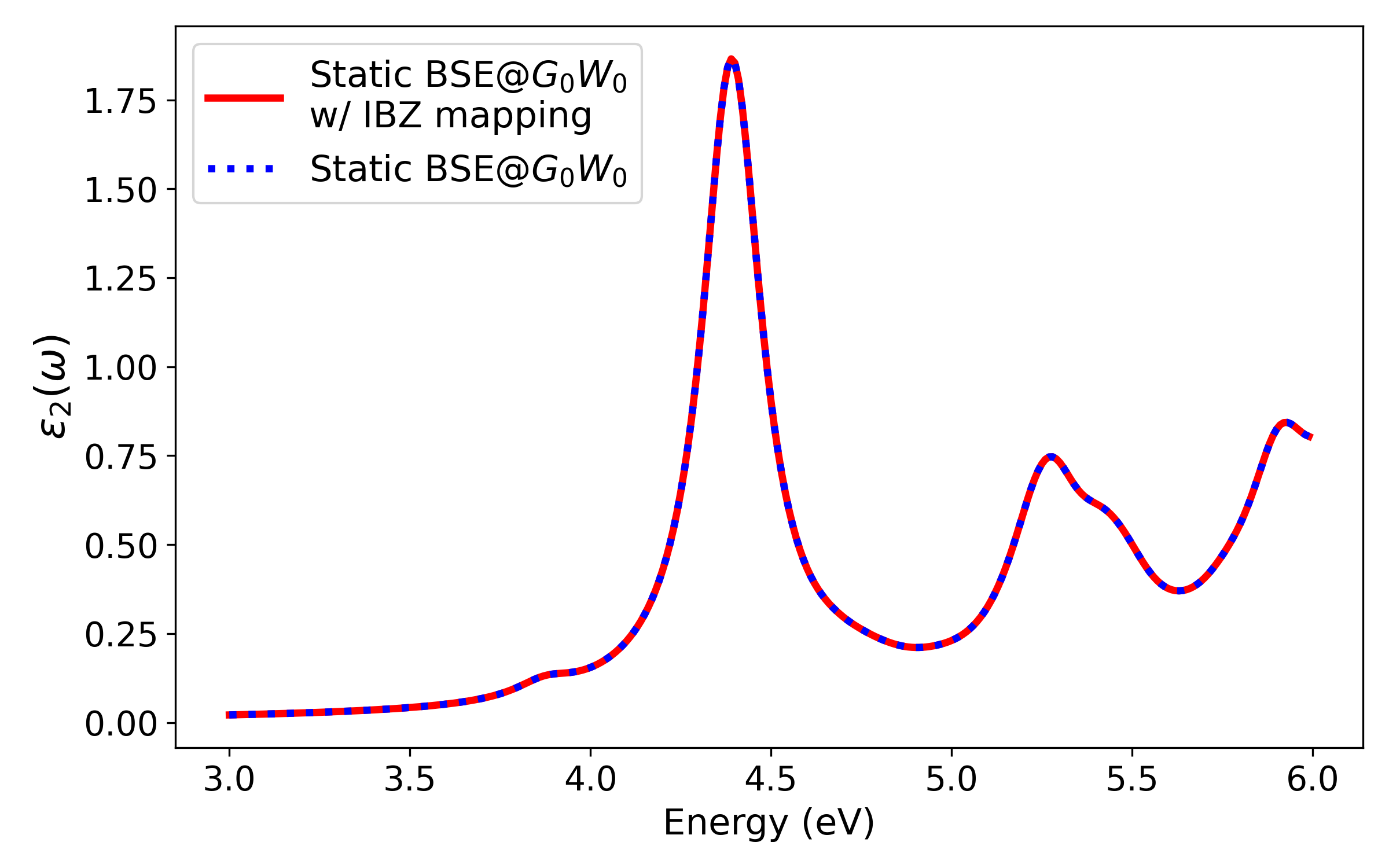}
    \caption{
    BSE@$G_0W_0$ optical absorption spectrum $\epsilon_2(\omega)$ of crystalline naphthalene for light polarized along the $b$ axis, computed with (solid red) and without (dotted blue) the symmetry reconstruction of $W(\mathbf{q})$ from the irreducible Brillouin zone (Eq.~\ref{eq:W_symmetry_map}). Both calculations use a $\Gamma$-centered $5\times7\times5$ $\mathbf{k}$-point grid, but $W(\mathbf{q})$ is computed explicitly at only 52 of the 175 $\mathbf{q}$ points with the symmetry reconstruction. Adapted with permission from Ref.~\citenum{zhou2026all}. Copyright 2026 American Chemical Society.
    }
    \label{fig:IBZ_compare}
\end{figure}

Even with the LRI scheme, obtaining an accurate optical spectrum for extended systems poses a great practical challenge, because the screened interaction $W_{\mu\nu}(\mathbf q)$ has to be evaluated on a dense $\mathbf q$ grid~\cite{deslippe2012berkeleygw,kammerlander2012speeding,sander2015beyond,gillet2016efficient}.
The most expensive step is the calculation of the polarizability and the dielectric matrix, whereas the algebraic transformations of these matrices cost comparatively little.
Because $W$ inherits the symmetry of the crystal, the dielectric screening needs to be evaluated explicitly only at the symmetry-inequivalent $\mathbf q$ points: the screened interaction at any $\mathbf q$ point of the full BZ can be generated algebraically from its counterpart in the irreducible BZ (IBZ), $\mathbf q_{\mathrm{IBZ}}$, provided that the transformation of the auxiliary basis under the space group is known.
Let $\hat S=\{R|\mathbf f\}$ be a space-group operation with rotational part $R$ and fractional translation $\mathbf f$. For $\mathbf q=\hat S\mathbf q_{\mathrm{IBZ}}+\mathbf G$, where $\mathbf G$ is a reciprocal-lattice vector, the Bloch-adapted ABFs obey
\begin{equation}\label{eq:abf_symmetry}
\hat S P_{\nu}^{\mathbf q_{\mathrm{IBZ}}}(\mathbf r)
=\sum_{\mu}\mathcal D_{\mu\nu}(\hat S,\mathbf q)
P_{\mu}^{\mathbf q}(\mathbf r).
\end{equation}
For the composite ABF indices $\mu\equiv\{I,l,m\}$ and $\nu\equiv\{J,l',m'\}$, in which $I$ and $J$ label atoms and $\{l,m\}$ the angular momentum channel, the transformation matrix factorizes into an atom permutation, a real Wigner rotation matrix, and a Bloch phase~\cite{cao2025applying},
\begin{equation}\label{eq:abf_symmetry_matrix}
\mathcal D_{\mu\nu}(\hat S,\mathbf q)
=\delta_{I,\hat S(J)}\delta_{ll'}\mathcal R^{l}_{mm'}(R)
e^{-i\mathbf q\cdot\mathbf R_{\mathrm{shift}}},
\end{equation}
where $\hat S(J)$ denotes the atom onto which $J$ is mapped by $\hat S$, $\mathcal R^{l}_{mm'}(R)$ is the Wigner rotation matrix in the basis of real spherical harmonics, and $\mathbf R_{\mathrm{shift}}=R\boldsymbol\tau_J+\mathbf f-\boldsymbol\tau_I$ accounts for the lattice translation connecting the rotated atomic position to the reference one. Because $\mathcal D$ is block diagonal in $l$ and also unitary, the screened interaction at the desired $\mathbf q$ point in the full BZ follows from a single similarity transformation,
\begin{equation}\label{eq:W_symmetry_map}
W_{\mu\nu}(\mathbf q)
=\sum_{\alpha\beta}\mathcal D_{\mu\alpha}(\hat S,\mathbf q)
W_{\alpha\beta}(\mathbf q_{\mathrm{IBZ}})
\mathcal D^*_{\nu\beta}(\hat S,\mathbf q).
\end{equation}
With Eq.~\ref{eq:W_symmetry_map}, $W(\mathbf q)$ at the remaining $\mathbf q$ points is recovered by matrix multiplications of dimension $N_{\rm aux}$, whose cost is negligible compared with that of computing the polarizability and the dielectric matrix. The achievable saving in the computational cost is set by the space group of the system, and it approaches the order of the point group for high-symmetry crystals.
Equation~\ref{eq:W_symmetry_map} is exact up to the numerical accuracy with which the symmetry operations are represented.
This distinguishes it from dual-$\mathbf k$-mesh schemes, which compute $W$ on a coarse grid and Fourier-interpolate it in real space onto a dense grid~\cite{kammerlander2012speeding,gillet2016efficient,guan2026efficient}, and whose accuracy therefore has to be converged with respect to the coarse grid.
Zhou \textit{et al.} demonstrated this BZ reconstruction strategy in practical calculations for crystalline naphthalene, a monoclinic organic crystal of $C_{2h}$ point-group symmetry~\cite{zhou2026all}.
With this method, the screened Coulomb matrix on the $\Gamma$-centered $5\times7\times5$ grid needs to be evaluated only at 52 $\mathbf q$ points instead of 175. Figure~\ref{fig:IBZ_compare} shows that the BSE@$G_0W_0$ absorption spectrum using this IBZ mapping approach is identical to the one obtained by evaluating $W(\mathbf q)$ explicitly over the full BZ.

\section{Benchmarks}\label{sec:benchmarks}
In the all-electron NAO implementations of $GW$ and BSE described above, all electrons are treated explicitly, eliminating the need for pseudopotentials. In this section, we summarize benchmarks of these implementations for quasiparticle energies and for neutral (valence and core-level) excitations of molecules and extended periodic systems.

\subsection{Quasiparticle Energies of Molecules}\label{sec:qp_mol}
\begin{figure}
\centering
\includegraphics[width=260bp]{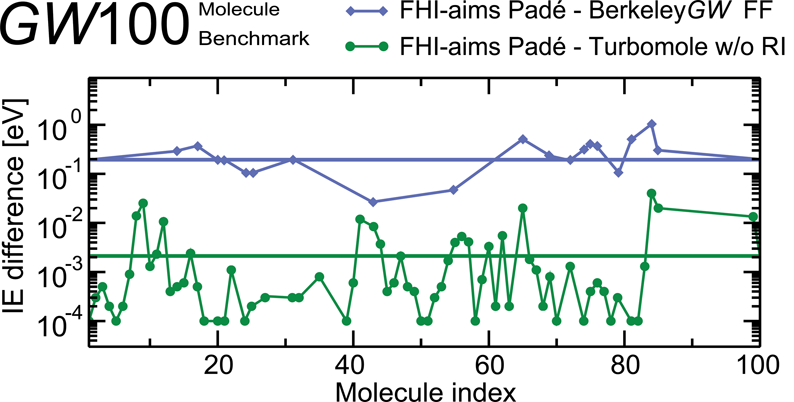}
    \caption{
    Absolute differences in the $G_0W_0$@PBE ionization energies (HOMO quasiparticle energies) of the GW100 molecules between the all-electron NAO implementation in FHI-aims (Pad\'e analytic continuation) and two other codes: the all-electron GTO implementation in TURBOMOLE without RI (green; same def2-QZVP basis set), and the plane-wave pseudopotential code BerkeleyGW with full-frequency integration (blue). Horizontal lines indicate the mean absolute differences. Note the logarithmic scale. Reproduced from Ref.~\citenum{vansetten2015gw100} under the Creative Commons Attribution (CC BY) license. Copyright 2015 The Authors, published by American Chemical Society.
    }
    \label{fig:GW100}
\end{figure}

All-electron calculations with atom-centered basis functions have proved to be reliable references for molecular $GW$.
The molecular $G_0W_0$ implementation in FHI-aims~\cite{ren2012resolution} was one of the three codes used to establish the GW100 benchmark~\cite{vansetten2015gw100}.
GW100 is a set of 100 molecules for comparing $GW$ ionization energies and electron affinities obtained with different
methodologies and implementations.
Figure~\ref{fig:GW100} compares the all-electron NAO implementation in FHI-aims with the
plane-wave pseudopotential implementation in BerkeleyGW~\cite{deslippe2012berkeleygw} and with the all-electron GTO implementation in TURBOMOLE~\cite{van2013gw}.
The two independent all-electron implementations, FHI-aims and TURBOMOLE, use different numerical techniques. With the same basis set, they agreed to within a few meV for the quasiparticle HOMO energies, and the results could be extrapolated systematically to the complete-basis-set limit.
These converged all-electron values have since served as the reference for validating other $GW$ implementations, including plane-wave pseudopotential codes.
The same all-electron NAO framework, with a contour-deformation treatment of the self-energy~\cite{golze2018core,golze2020accurate}, also underlies the core-level calculations of Sec.~\ref{sec:core_mol}, and it provides a well-tested basis for the BSE results of Sec.~\ref{sec:opt_mol}.

\subsection{Optical Excitation of Molecules}\label{sec:opt_mol}
The accuracy of the BSE@$GW$ method has been systematically assessed for molecular systems in several works.
Bruneval \textit{et al.}, using GTO basis sets, provided one of the first systematic assessments of BSE excitation energies for Thiel's set~\cite{Schreiber2008}, including both singlet and triplet states, and examined the dependence on the starting XC functional in the standard BSE@$G_0W_0$ approach~\cite{bruneval2015systematic}.
Notably, an explicit frequency integration was used instead of the plasmon-pole model often employed for extended materials.
Similarly, Jacquemin \textit{et al.} benchmarked BSE vertical excitation energies for Thiel's set and additional small dye-like molecules, examined the XC-functional dependence of BSE@$G_0W_0$, and showed that ev$GW$ improves the agreement with high-level reference data~\cite{jacquemin2015benchmarking}.
They subsequently extended the assessment to oscillator strengths~\cite{jacquemin2016assessment} and
to a broader molecular benchmark set containing valence, Rydberg, charge-transfer, and triplet excitations, reporting that BSE@$GW$ can achieve an accuracy comparable to CASPT2 and EOM-CCSD for singlet excitations~\cite{jacquemin2017jctc}. However, they also found that standard BSE@$GW$ is less reliable for triplet states.

\begin{figure}
\centering
\includegraphics[scale=0.2]{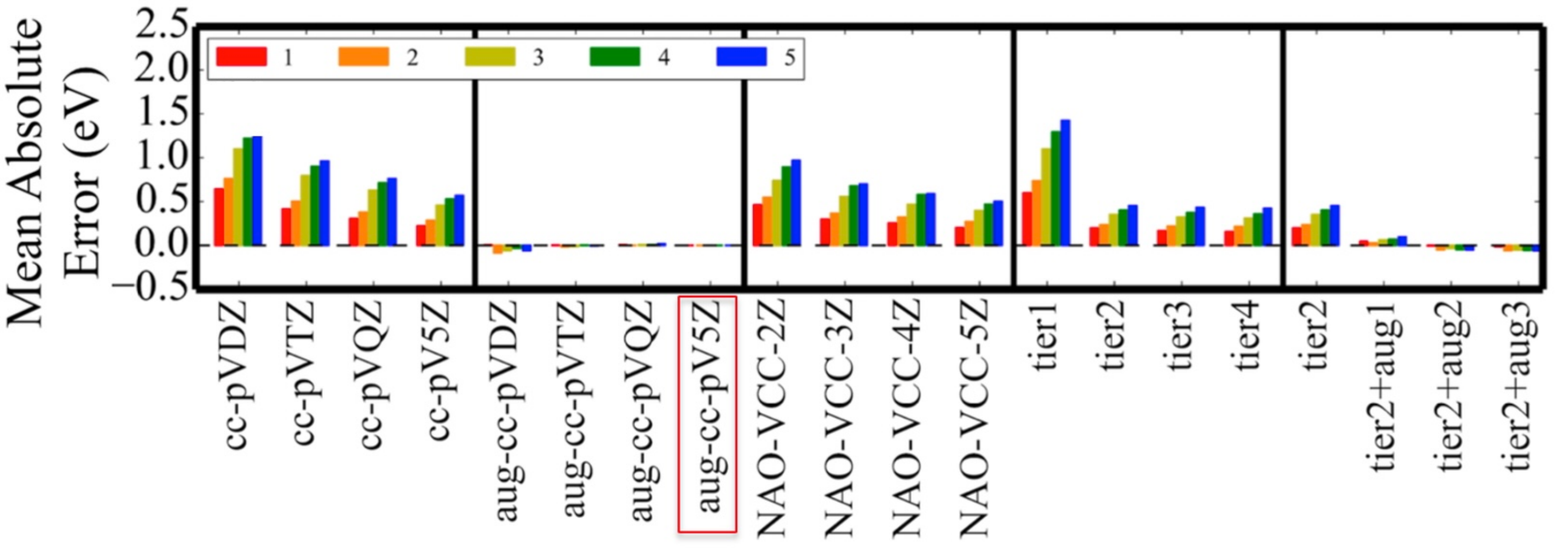}
    \caption{
    Mean signed errors (labeled ``Mean Absolute Error'' in the original figure) of the five lowest singlet BSE@$G_0W_0$@PBE excitation energies for Thiel's set, averaged over the molecules and evaluated with the TDA. Results obtained using GTO (cc-pV$n$Z, aug-cc-pV$n$Z) and NAO (NAO-VCC-$n$Z~\cite{zhang2013numeric}, \textit{tier}~$n$, \textit{tier}~2+aug$n$) basis sets are compared with the aug-cc-pV5Z reference, which is boxed in red. Colors 1--5 denote the five lowest singlet excitation energies. Adapted with permission from Ref.~\citenum{liu2020all}. Copyright 2020 AIP Publishing.}

    \label{fig:BSE_mol}
\end{figure}

Focusing specifically on the accuracy of the NAO implementation, the topic of this review, Liu \textit{et al.} assessed its performance at the BSE@$G_0W_0$ level of theory using Thiel's benchmark set of small organic molecules~\cite{liu2020all}.
Using the same GTO-type TZVP basis set and $G_0W_0$ quasiparticle energies, the BSE as implemented in FHI-aims yields state-resolved mean absolute errors of approximately 1~meV or less relative to the MOLGW reference.
Figure~\ref{fig:BSE_mol} shows the mean signed errors of the excitation energies for Thiel's set using various GTO and NAO basis sets, with aug-cc-pV5Z as the reference.
The study examined the basis-set convergence of the excitation energies for both correlation-consistent GTO and NAO basis sets.
While increasing the NAO basis~\cite{blum2009ab} from \textit{tier}~1 to \textit{tier}~2 improves the results, further enlargement to \textit{tier}~3 and \textit{tier}~4 provides comparatively little improvement.
As also seen for GTO basis sets, the inclusion of diffuse augmentation functions is important for converging low-lying excitation energies with the NAO basis.
For these molecules, the \textit{tier}~2+aug2 basis yields low-lying excitation energies within about 0.1~eV of the aug-cc-pV5Z reference~\cite{liu2020all,blum2026roadmap}, which demonstrates that the NAO implementation provides a reliable and systematically improvable representation for all-electron BSE@$GW$ calculations for molecular systems.

\subsection{Core-Electron Excitation of Molecules}\label{sec:core_mol}
\begin{figure}
\centering
\includegraphics[scale=0.5]{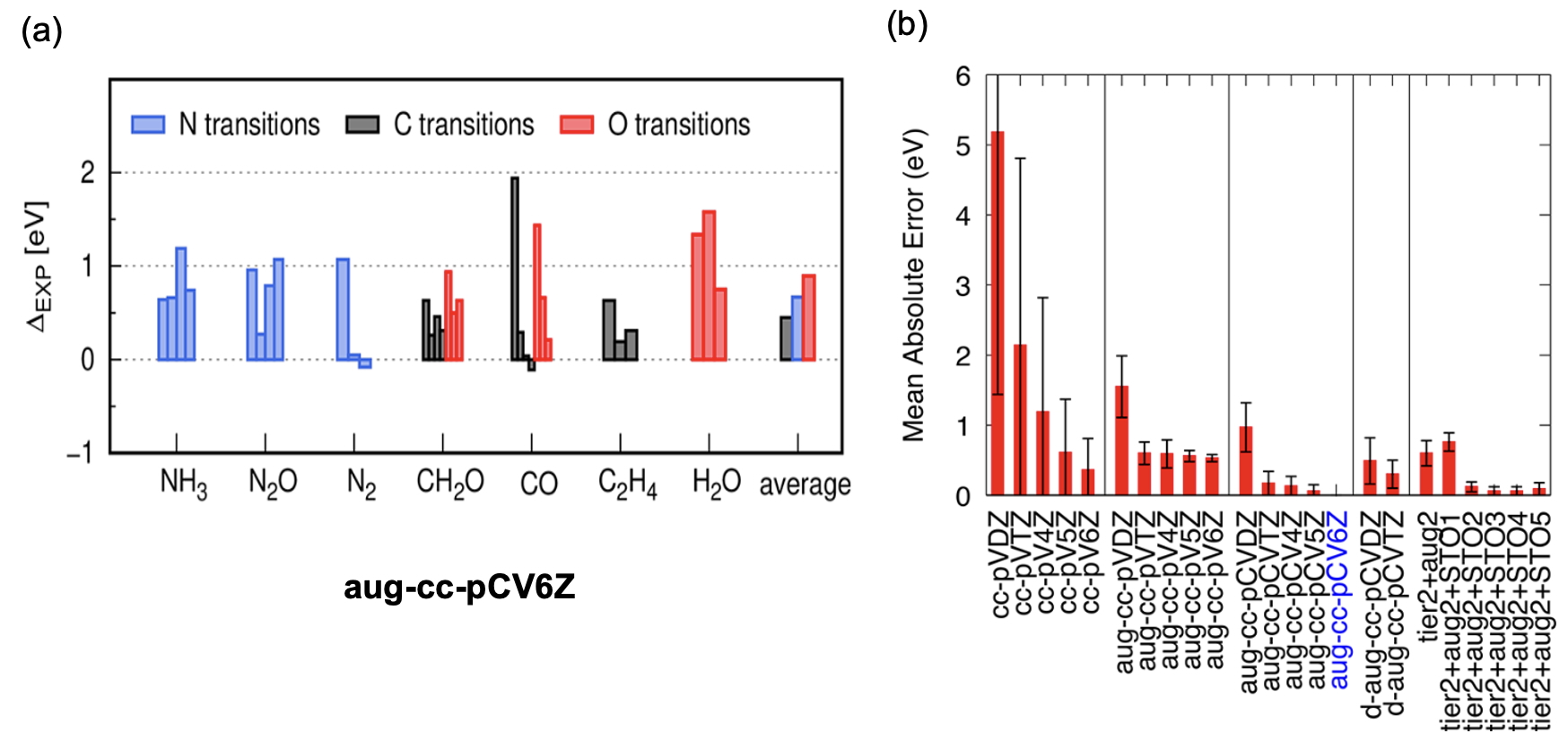}
    \caption{
    All-electron BSE@$GW$ K-edge core excitation energies of small molecules in the K-31 benchmark set. (a) Deviations $\Delta_\mathrm{EXP}$ from experiment for N (blue), C (gray), and O (red) 1s excitations of NH$_3$, N$_2$O, N$_2$, CH$_2$O, CO, C$_2$H$_4$, and H$_2$O, and their average, computed with the aug-cc-pCV6Z basis set. (b) Mean absolute errors relative to aug-cc-pCV6Z (highlighted in blue) for GTO (cc-pV$n$Z, aug-cc-pV$n$Z, aug-cc-pCV$n$Z, d-aug-cc-pCV$n$Z) and NAO-based (\textit{tier}~2+aug2, \textit{tier}~2+aug2+STO$n$) basis sets; error bars indicate the standard deviation of the absolute errors. Adapted with permission from Ref.~\citenum{yao2022all}. Copyright 2022 American Chemical Society.
    }
    \label{fig:BSE_core}
\end{figure}

The all-electron NAO implementation is also well suited for BSE@$GW$ calculations of core-electron excitations, as both core and valence electrons are treated explicitly.
At the same time, such calculations pose several practical challenges.
Golze and co-workers developed a full-frequency, contour-deformation formulation, making it possible to treat the complicated pole structure of the $GW$ self-energy for deep core states~\cite{golze2018core,golze2020accurate,panades2023accelerating}.
The work by Yao \textit{et al.} further examined various practical approximations in the context of BSE@$GW$ by calculating molecular K-edge core-electron excitation energies for a set of small organic molecules, for which accurate experimental values are available~\cite{yao2022all}.
The work examined various aspects of the numerical calculations including the numerical frequency integration for the $GW$ self-energy, the starting-point dependence, the TDA, and relativistic corrections.
The basis-set analysis highlighted the importance of both localized core functions and diffuse augmentation functions.
These analyses highlight the sensitivity of core-excitation calculations to basis-set completeness, numerical convergence, and the treatment of the initial electronic structure. The method was assessed for a benchmark set of small organic molecules (K-31 benchmark set) and for a larger sulfur-containing molecule.
The calculated K-edge excitation energies showed good agreement with experiment, with a mean absolute error of approximately 0.63 eV for the K-31 benchmark set and errors below 1 eV for dibenzothiophene.
Figure~\ref{fig:BSE_core} illustrates the comparison with experiment and the basis-set dependence of the calculated core-excitation energies.
The results demonstrate that all-electron BSE@$GW$ can provide accurate molecular core-excitation energies, comparable to high-level EOM-CC approaches, while emphasizing that careful treatment of the basis functions as well as the numerical evaluation of the self-energy on the complex contour is essential.
Extending the accurate core-level BSE@$GW$ approach to extended periodic systems, such as inorganic semiconductors, is an important future direction.

\subsection{Band Structures of Extended Periodic Systems}\label{sec:bands}

The all-electron NAO implementation of periodic $G_0W_0$~\cite{ren2021all} combines the LRI scheme of Sec.~\ref{sec:lri} with the $\Gamma$-point treatment of Sec.~\ref{sec:gamma}.
All-electron augmented-plane-wave implementations such as SPEX~\cite{friedrich2010efficient} and FHI-gap~\cite{jiang2013fhi} provide natural references for periodic solids; in Ref.~\citenum{ren2021all}, the NAO implementation was benchmarked against FHI-gap for a set of prototypical semiconductors and insulators.
Both all-electron codes used PBE as the starting XC functional for the $G_0W_0$ calculations, allowing the basis representations and numerical techniques to be compared without introducing pseudopotentials.
The two sets of $G_0W_0$@PBE band gaps agree to within 170 meV on average.
As in the case of molecules, the remaining uncertainty is dominated by convergence with respect to unoccupied states.
In contrast to plane-wave implementations, where the number of unoccupied states is a separate convergence parameter, in the NAO framework the unoccupied-state space is fixed by the size of the orbital basis set. Convergence with respect to unoccupied states is therefore governed by the basis set itself.
Because of the LRI approximation, the auxiliary basis must also be examined. The LRI error in $GW$ can be reduced systematically by generating additional auxiliary basis functions from an enhanced orbital basis set, OBS+ (Sec.~\ref{sec:lri})~\cite{ihrig2015accurate}. In these periodic $G_0W_0$ benchmarks, the OBS+ was formed by adding 4f and 5g hydrogen-like functions (effective nuclear charge $Z=3.0$) to the orbital basis, and the auxiliary basis was generated from it.

\begin{figure}
\centering
\includegraphics[width=0.85\linewidth]{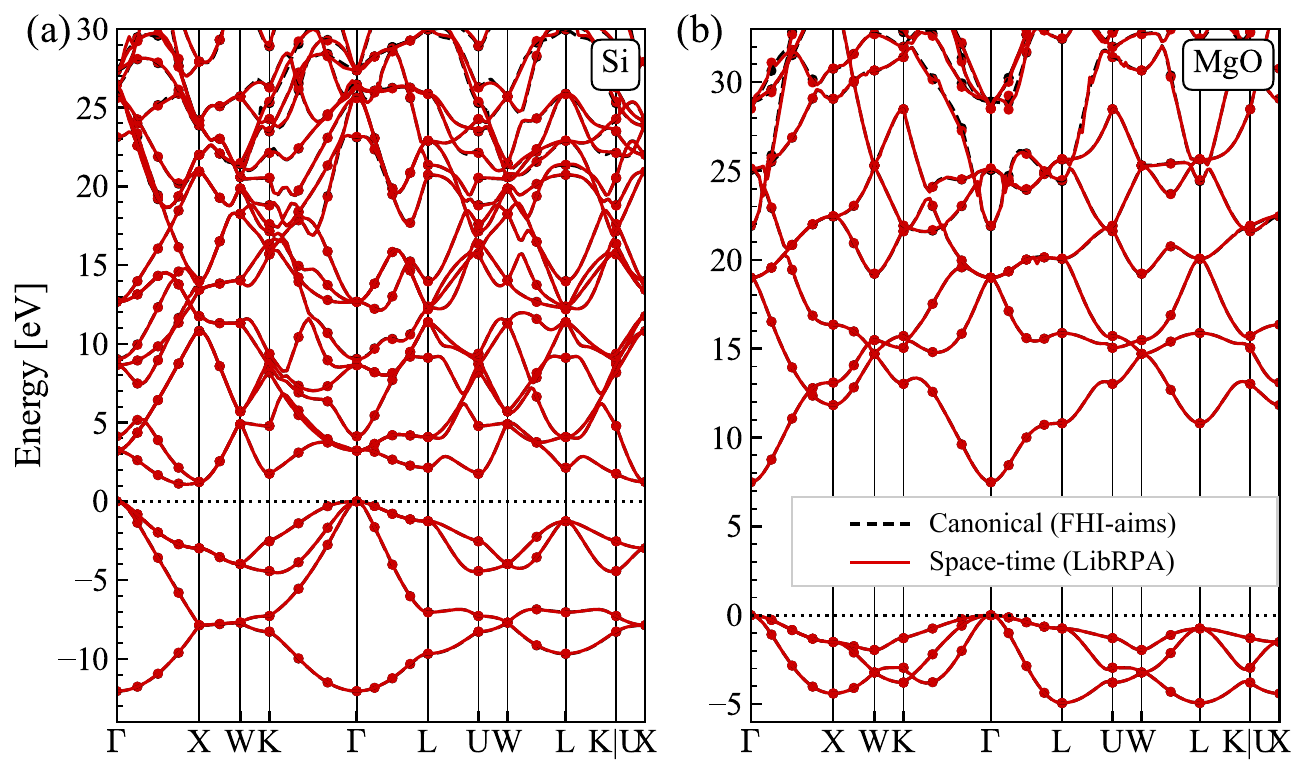}
\caption{$G_0W_0$@PBE quasiparticle band structures of (a) Si and (b) MgO. The canonical $\mathbf k$-space implementation in FHI-aims is shown by black dashed lines, and the low-scaling space--time implementation in LibRPA is shown by red solid lines. Dots indicate quasiparticle energies on the uniform $\mathbf k$-grids. Both calculations use the \texttt{intermediate\_gw} basis and an $8\times8\times8$ $\mathbf k$-grid. The canonical and LibRPA calculations use 60 modified Gauss--Legendre frequency points and 32 minimax time/frequency points, respectively. Energies are aligned to the valence-band maximum. Adapted with permission from Ref.~\citenum{Zhang2026}. Copyright 2026 American Chemical Society.}
\label{fig:librpa_bands}
\end{figure}

The canonical $\mathbf k$-space $GW$ algorithm scales as $\mathcal O(N^4)$ with the number of atoms and as $\mathcal O(N_{\mathbf k}^2)$ with the number of $\mathbf k$ points. To reduce this cost, a space--time $G_0W_0$ implementation is available in LibRPA, interfaced with FHI-aims (Sec.~\ref{sec:lowscaling})~\cite{Zhang2026}. Its accuracy was assessed against the canonical FHI-aims implementation for 24 semiconductors and insulators. Using 32 minimax time and frequency points, the calculated band gaps agree to within 5~meV for 21 of the 24 materials, with the largest difference of 24.8~meV found for GaAs.
The quasiparticle band structures can be obtained by Fourier interpolation using the real-space self-energy. Figure~\ref{fig:librpa_bands} compares the Si and MgO band structures obtained from the low-scaling space--time implementation with those from the canonical $\mathbf k$-space implementation. These two band structures agree closely near the valence-band maximum and up to approximately 30~eV above it. We note also that the real-space formulation provides the full self-energy matrix, including the off-diagonal elements needed for quasiparticle self-consistent $GW$.

Overall, for the materials tested so far, the all-electron NAO-based $G_0W_0$ band structures are numerically on par with all-electron LAPW results, and the low-scaling algorithm extends their reach to unit cells of several hundred atoms at controlled accuracy.
A quasiparticle self-consistent $GW$ implementation in the same NAO framework~\cite{jia2026} and a pseudopotential-based NAO implementation in the ABACUS code~\cite{gong2026} have also been reported recently.

\subsection{Optical Excitation of Extended Periodic Systems}\label{sec:opt_solid}
\begin{figure*}
\centering
\begin{minipage}[t]{0.45\textwidth}\raggedright\textbf{(a)}\\\includegraphics[width=\linewidth]{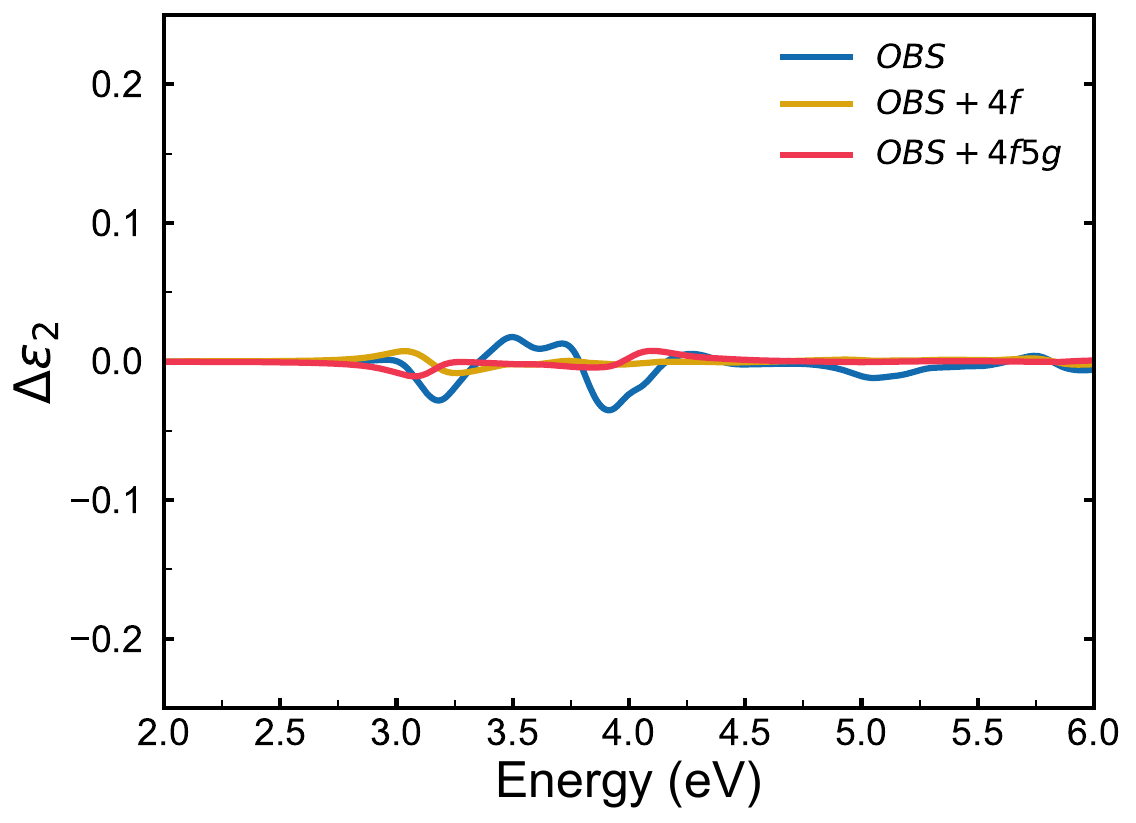}\end{minipage}\hfill
\begin{minipage}[t]{0.45\textwidth}\raggedright\textbf{(b)}\\\includegraphics[width=\linewidth]{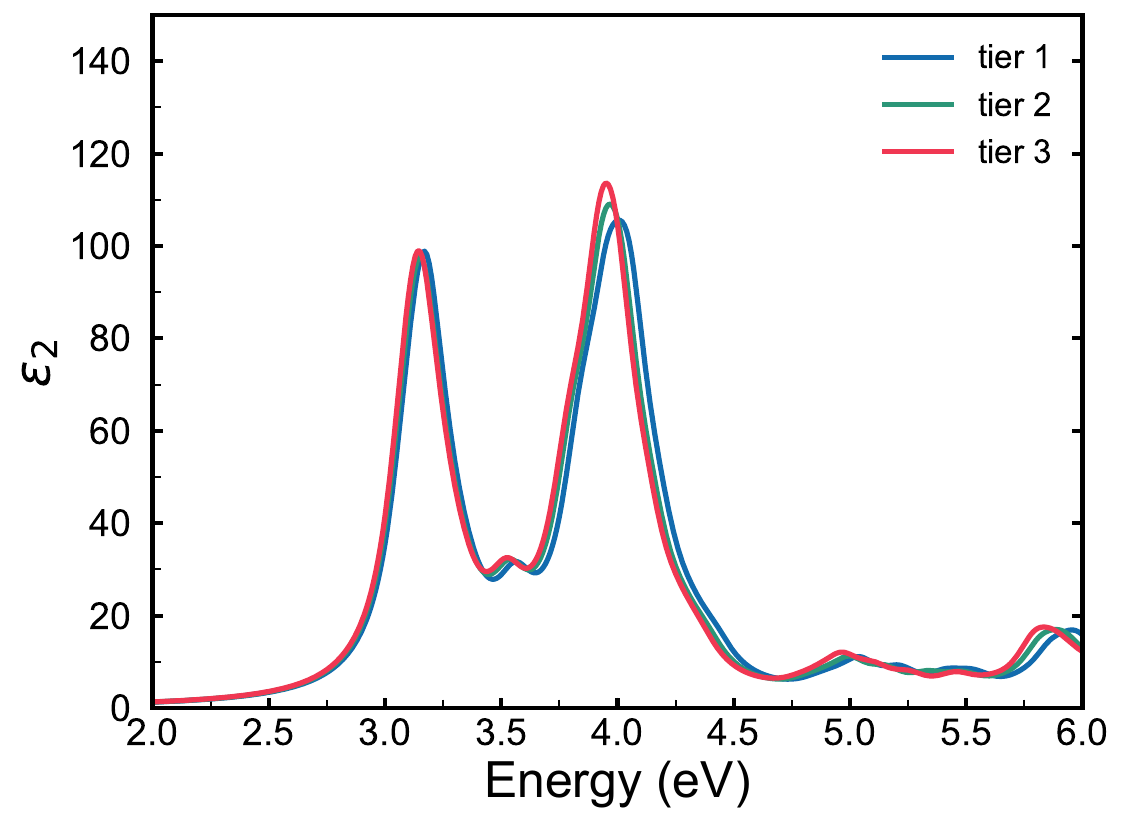}\end{minipage}\\[4pt]
\begin{minipage}[t]{0.45\textwidth}\raggedright\textbf{(c)}\\\includegraphics[width=\linewidth]{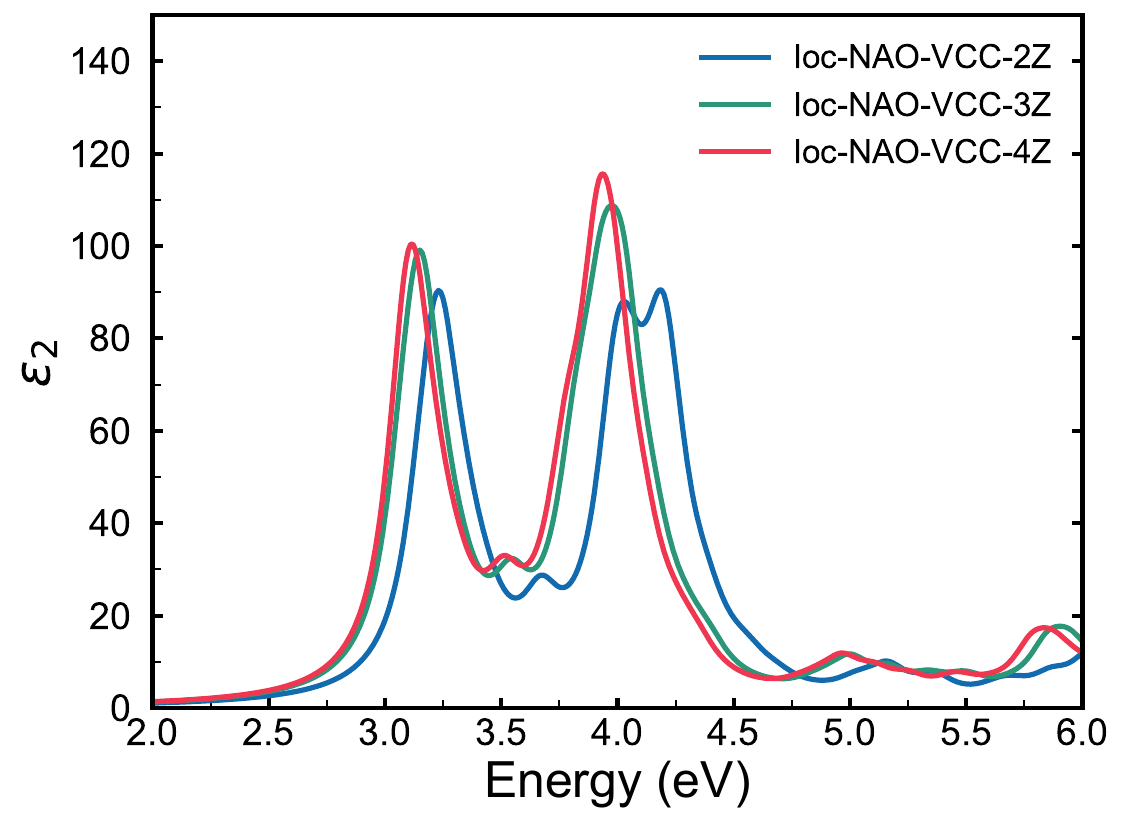}\end{minipage}\hfill
\begin{minipage}[t]{0.45\textwidth}\raggedright\textbf{(d)}\\\includegraphics[width=\linewidth]{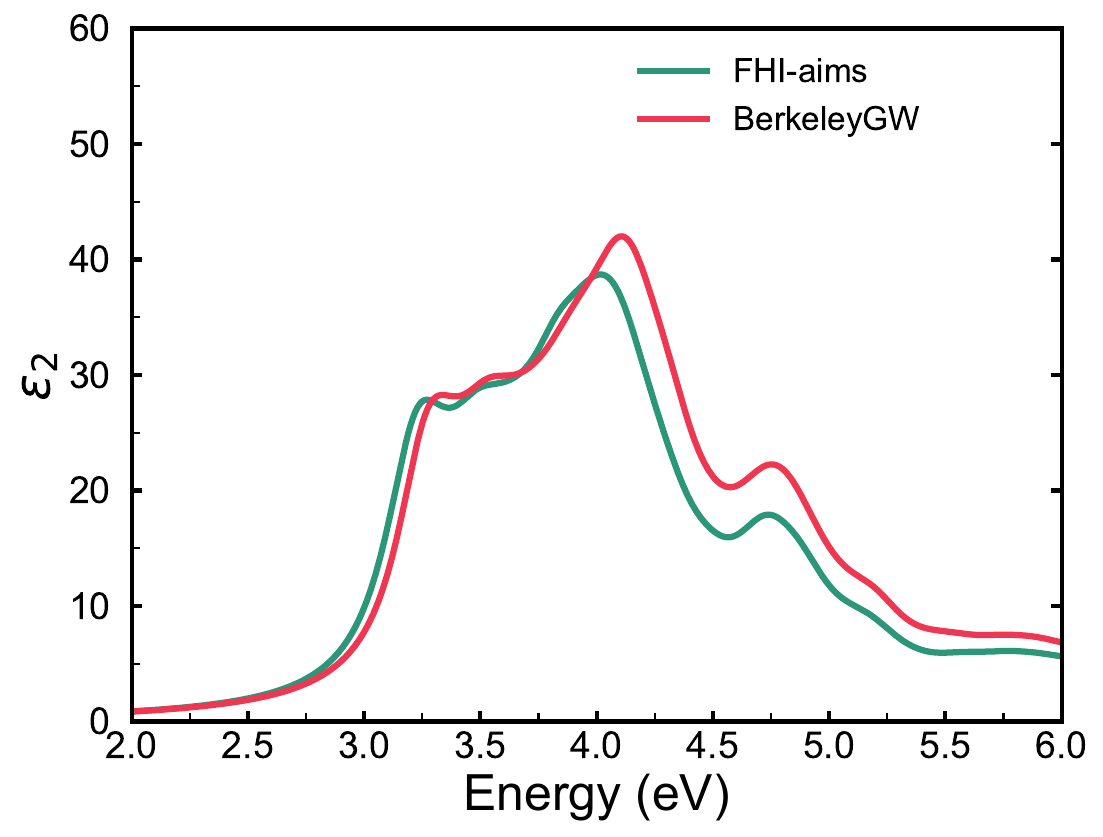}\end{minipage}
    \caption{
    BSE@$G_0W_0$ optical absorption spectrum $\epsilon_2(\omega)$ of crystalline Si. (a) Deviation $\Delta\epsilon_2$ for auxiliary basis functions generated from OBS, OBS+4f, and OBS+4f5g, relative to the OBS+4f5g6h reference (\textit{tier}~2 NAO basis, $8\times8\times8$ grid for Brillouin-zone sampling). (b) \textit{Tier}~$n$ ($n=1,2,3$) and (c) loc-NAO-VCC-$n$Z ($n=2,3,4$) NAO basis sets with the OBS+4f auxiliary basis ($7\times7\times7$ grid, Lorentzian broadening 0.10~eV). (d) All-electron NAO result (FHI-aims) compared with the plane-wave pseudopotential result (BerkeleyGW) on a $14\times14\times14$ grid, using the \textit{tier}~2 NAO basis and the OBS+4f auxiliary basis (Lorentzian broadening 0.15~eV). All Brillouin-zone grids are $\Gamma$-centered. Adapted with permission from Ref.~\citenum{Zhou2025}. Copyright 2025 American Chemical Society.
    }
    \label{fig:Si}
\end{figure*}

Convergence with respect to BZ sampling is a particularly important practical challenge for
periodic BSE@$GW$ calculations~\cite{deslippe2012berkeleygw,kammerlander2012speeding,sander2015beyond,gillet2016efficient}, unlike for
molecules, for which the basis set primarily determines the computational cost.
Zhou \textit{et al.} demonstrated the all-electron NAO implementation for extended systems using crystalline silicon and magnesium oxide (MgO) as examples~\cite{Zhou2025}.
The optical absorption spectrum of silicon, an indirect-gap semiconductor, is particularly sensitive to the band dispersion, whereas MgO exhibits a rather strong excitonic effect for an inorganic solid, with an exciton binding energy of approximately 0.39~eV.
Using the same strategy as in Sec.~\ref{sec:bands}~\cite{ihrig2015accurate} to enlarge the auxiliary basis, we examined the convergence of the BSE spectrum for crystalline silicon~\cite{Zhou2025}. The auxiliary basis generated from the \textit{tier}~2 OBS gives an optical gap of 3.083~eV, only 1~meV from the OBS+4f5g6h reference, while the peak intensities require the larger OBS+4f basis to converge [Fig.~\ref{fig:Si}(a)]. Compared with the $G_0W_0$ results discussed in Sec.~\ref{sec:bands}, the BSE spectrum shows a weaker dependence on the auxiliary basis.
Convergence with respect to the primary NAO basis is similarly rapid [Fig.~\ref{fig:Si}(b) and (c)].
The first peak in the optical absorption spectrum red-shifts only by 0.021 eV as the NAO basis set size is increased from the standard FHI-aims basis of \textit{tier}~1 to \textit{tier}~3, and the result obtained with the \textit{tier}~3 NAO basis agrees with that of the largest loc-NAO-VCC-4Z basis~\cite{zhang2019main} to within 30~meV.
Unlike molecular BSE@$GW$ calculations, where diffuse augmentation functions are important~\cite{liu2020all}, the optical absorption spectrum of crystalline silicon converges without them.
This difference is likely due to the overlap of basis functions centered in neighboring unit cells, which provides a denser spatial representation than in an isolated molecule.

For crystalline silicon, the NAO-based results were compared with plane-wave pseudopotential calculations using BerkeleyGW on the same $14\times14\times14$ $\mathbf{k}$-point grid~\cite{Zhou2025,deslippe2012berkeleygw,giannozzi2009quantum}. The quasiparticle gaps agree to within 6~meV and the BSE excitation energies to within 28~meV on average, with some differences in peak intensities [Fig.~\ref{fig:Si}(d)]. These differences reflect the different basis representations, the use of a non-local pseudopotential, and the treatment of the $GW$ self-energy. A $7\times7\times7$ $\mathbf{k}$-point grid for the dielectric matrix is sufficient to converge the $G_0W_0$ quasiparticle energies to within approximately 5~meV, whereas the BSE optical spectrum requires denser sampling of the BZ. Although the spectrum approaches convergence as the BZ grid is increased to $14\times14\times14$, even denser sampling may be needed for full convergence~\cite{sander2015beyond}.
Dense BZ sampling for the BSE is expensive partly because quasiparticle energies are needed at every $\mathbf{k}$-point of the BSE grid. One way to lower this cost is to compute the screened interaction $W$ in the $GW$ self-energy on a coarser $\mathbf{k}$-grid, converged separately, and use it to get the quasiparticle energies on the denser BSE grid~\cite{zhou2026all}. This approach is discussed in Sec.~\ref{sec:challenges}.

\begin{figure}
\centering
\includegraphics[scale=0.5]{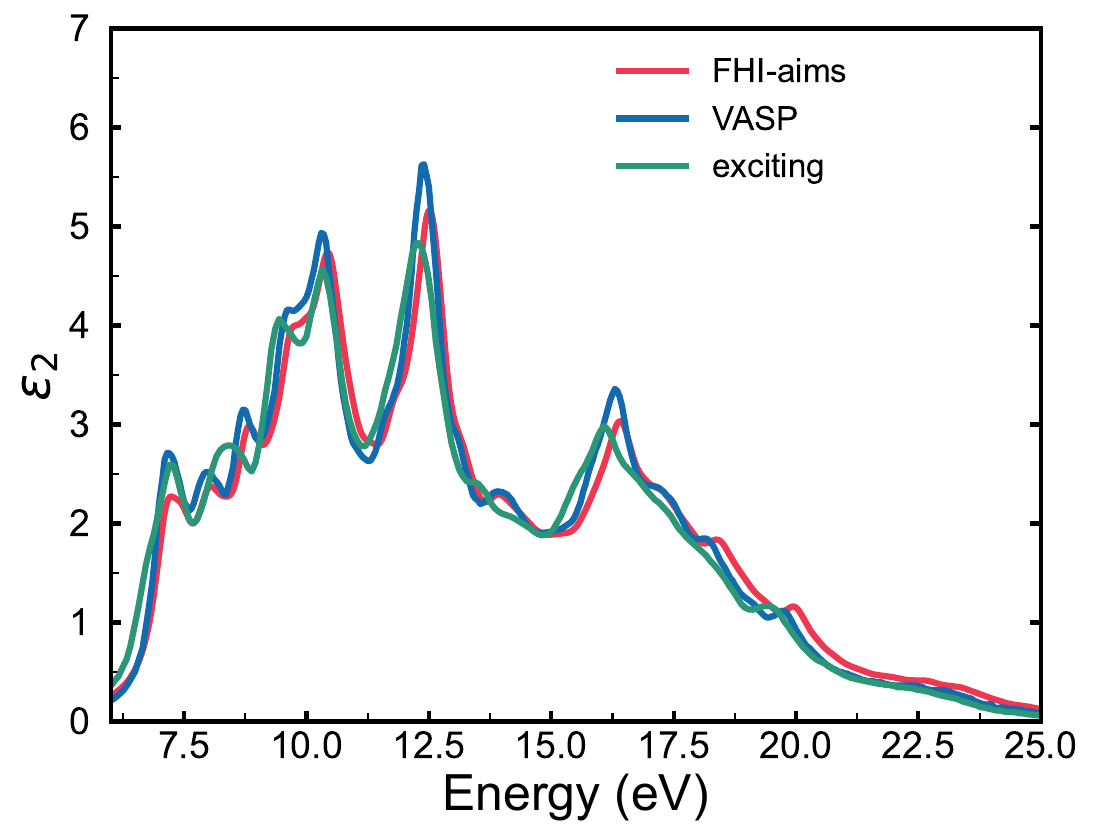}
    \caption{
    BSE@$G_0W_0$ optical absorption spectrum $\epsilon_2(\omega)$ of MgO. The all-electron NAO result obtained with FHI-aims on a $15\times15\times15$ $\Gamma$-centered grid (Ref.~\citenum{Zhou2025}) is compared with the PW+PAW (VASP) and LAPW+lo (exciting) results of Ref.~\citenum{begum2021theoretical}. A Lorentzian broadening of 0.30~eV is applied in all three calculations. Adapted with permission from Ref.~\citenum{Zhou2025}. Copyright 2025 American Chemical Society.
    }
    \label{fig:MgO}
\end{figure}

MgO is a representative inorganic solid with significant excitonic effects. Its BSE optical absorption spectrum approaches convergence on a $15\times15\times15$ Brillouin-zone sampling grid~\cite{Zhou2025}. The exciton binding energy is obtained as the difference between the quasiparticle gap and the lowest optical excitation energy. The NAO-based BSE@$GW$ calculation yields an exciton binding energy of 385~meV, compared with 442~meV from the PW+PAW calculation and 435~meV from the LAPW+lo calculation~\cite{begum2021theoretical}.
Figure~\ref{fig:MgO} compares the three spectra: the peak positions agree closely, while the amplitudes of some prominent peaks differ.
Similar differences in peak intensity are also observed in the independent-particle spectra based on the KS states, suggesting that differences in high-lying unoccupied states and the corresponding transition matrix elements contribute to the variation between the BSE results~\cite{Huhn2017}.

\section{Challenges at Frontiers}\label{sec:challenges}
This review has focused on the all-electron NAO-based implementation of $GW$/BSE methods. We close by discussing some of the current challenges, paying particular attention to issues specific to atom-centered-orbital implementations such as ours.
Broadly speaking, these challenges fall into three groups: approximations in the underlying many-body theory, computational challenges in studying complex systems, and the computation of novel excited-state properties that lie outside ``routine'' applications of the present methods.

\vskip 10 pt
\noindent
\textbf{Improving Approximations to Theory:}
As discussed in Sec.~\ref{sec:gw}, $G_0W_0$ results depend on the mean-field starting point~\cite{bruneval2013benchmarking,gui2018accuracy}.
This dependence carries over to BSE excitation energies through the quasiparticle energies and the screened interaction $W$.
Self-consistent $GW$ schemes reduce the starting-point dependence by iteratively updating the Green's function $G$, the screened interaction $W$, or both.
In eigenvalue-self-consistent $GW$ (ev$GW$), the quasiparticle energies in $G$ and $W$ are updated while the reference orbitals remain fixed~\cite{shishkin2007self}.
Quasiparticle self-consistent $GW$ (qs$GW$) instead constructs a frequency-independent effective single-particle Hamiltonian using the $GW$ self-energy and iteratively updates its eigenvalues and orbitals~\cite{faleev2004all,vanschilfgaarde2006quasiparticle}.
Fully self-consistent $GW$ (sc$GW$) iterates the interacting Green's function through the Dyson equation and updates $W$ until self-consistency is reached~\cite{yeh2022fully}.
Within the all-electron NAO framework, sc$GW$ has been applied to molecular properties~\cite{caruso2012unified,caruso2013self}.
More recently, qs$GW$ has been implemented for both molecules and periodic systems~\cite{jia2026}.
Among these self-consistent schemes, ev$GW$ reduces but does not eliminate the starting-point dependence, whereas qs$GW$ and sc$GW$ can yield results independent of the mean-field starting point (e.g., a DFT calculation).

However, self-consistency does not necessarily improve agreement with experiment.
Although sc$GW$ is a conserving approximation~\cite{baym1961conservation,baym1962self}, its description of the spectral properties of the homogeneous electron gas, for example, has been found to be less accurate than that of $G_0W_0$~\cite{holm1998fully}.
One limitation concerns the screened interaction $W$, which is determined by the polarizability $P$ (Eq.~\ref{eq:hedin_w}; see also Fig.~\ref{fig:Hedins}).
In the RPA, $P$ is constructed from a product of two Green's functions (Eq.~\ref{eq:gw}) and does not include explicit electron--hole interactions.
For semiconductors and insulators, qs$GW$ with RPA screening has been found to overestimate band gaps by approximately 10--20\%~\cite{vanschilfgaarde2006quasiparticle,Cunningham2023}.
To improve the screening, vertex corrections can be included in $P$ to account for electron--hole interactions~\cite{shishkin2007accurate}.
For example, the QS$G\hat{W}$ approach solves the BSE for the polarizability and uses the resulting screened interaction in the self-consistent $GW$ calculation.
This approach improves both band gaps and dielectric properties for a range of insulators~\cite{Cunningham2023}.
Extending vertex-corrected screening to periodic systems within the all-electron NAO framework remains a direction for future work.

Vertex corrections can also be included explicitly in the self-energy by going beyond the $GW$ approximation (i.e., $\Sigma = iGW\Gamma$; see also Fig.~\ref{fig:Hedins}).
For molecules, second-order screened exchange and the full second-order screened self-energy have been investigated within the all-electron NAO framework~\cite{ren2015beyond,wang2021assessing}.
For the GW100 and Acceptor24 test sets, these corrections improved the ionization potentials and also reduced their sensitivity to the starting point~\cite{wang2021assessing}.
For optical spectra, Kuwahara \textit{et al.} combined self-consistent $GW\Gamma$ with the BSE and obtained improved photoabsorption spectra for small atomic and molecular systems compared with BSE@$G_0W_0$~\cite{Kuwahara2016}.

Renormalized-singles $GW$ offers another approach to reducing the starting-point dependence, based on Brillouin's theorem~\cite{jin2019renormalized}.
It constructs a reference Green's function by diagonalizing a Hartree--Fock Hamiltonian built from the DFT density matrix separately in the occupied and virtual orbital subspaces~\cite{jin2019renormalized,Li2022}.
The resulting approach has been combined with the BSE to calculate molecular excitation energies~\cite{Li2022} and has been applied successfully to describe difficult charge-transfer excitations in molecular complexes~\cite{Bhattacharya2024}.

Beyond the issue of the starting-point dependence, strong electron correlation presents another challenge.
Conventional $GW$ can describe molecular systems with multi-reference character, although its accuracy depends on the reference state and the level of self-consistency~\cite{ammar2024multireference}.
To address this challenge, a recently developed multi-reference $GW$ approach starts from an interacting active-space reference.
This approach was found to capture satellite structures in the Be atom and stretched H$_2$ and restores the correct ordering of the ionized states of O$_3$~\cite{wang2026diagrammatic}.

\vskip 10 pt
BSE calculations typically use the quasiparticle energies from $G_0W_0$, a static, RPA-screened kernel, and the optical limit $\mathbf Q\to 0$.
As discussed in Sec.~\ref{sec:bse}, the Tamm--Dancoff approximation (TDA) is also commonly employed, neglecting the coupling between resonant and anti-resonant transitions.
While the TDA generally performs well for the optical spectra of bulk semiconductors~\cite{sander2015beyond}, its effect on excitation energies and spectra depends on the system and should be assessed against the full BSE when necessary~\cite{Gruning2009,rangel2017assessment}.

A separate approximation concerns the frequency dependence of the screened electron--hole interaction. In most BSE calculations, the direct term is evaluated using the static screened interaction $W(\omega=0)$. Dynamical screening effects on optical spectra have been studied previously~\cite{Bechstedt1997,Marini2003}, including through perturbative corrections~\cite{Strinati1988,rohlfing2000electron} and effective-screening approaches~\cite{bechstedt2015,zhang2023effect}.
Such effects can be important in doped two-dimensional semiconductors~\cite{gao2016dynamical} and in organic crystals with strongly bound excitons.
In this context, Zhang \textit{et al.} developed a computationally efficient effective dielectric function approach and demonstrated it for crystalline naphthalene using a plane-wave projector-augmented-wave (PAW) framework~\cite{zhang2023effect}.
Building on that work, we recently formulated and implemented this effective dielectric function approach within the all-electron NAO-based BSE@$GW$ framework for extended systems~\cite{zhou2026all}.
For naphthalene, the resulting dynamical BSE@$G_0W_0$ calculation shows a redshift of approximately 0.12~eV in the excitonic peaks relative to the standard static BSE@$G_0W_0$ calculation.

Extending the formalism from the $\mathbf Q=0$ limit to finite $\mathbf{Q}$ gives exciton band
structures, which are needed for studying exciton transport, phonon-assisted processes,
momentum-resolved electron energy-loss spectroscopy (EELS), and inelastic X-ray scattering~\cite{GattiSottile2013}.
Finite-$\mathbf Q$ BSE calculations, for example, have been employed, together with EELS, to identify the lowest longitudinal exciton of h-BN and its anisotropic dispersion measured by resonant inelastic X-ray scattering (RIXS) at the B and N K-edges~\cite{Nicolaou2025}, and all-electron BSE calculations connect RIXS with X-ray absorption and X-ray Raman spectra at the Al K- and L$_1$-edges of $\alpha$-Al$_2$O$_3$~\cite{Urquiza2024}.
A finite-$\mathbf Q$ formulation can also expose the longitudinal--transverse (L--T) splitting of excitons, which originates from the long-range ($\mathbf G=0$) part of the exchange term. Optical absorption probes only transverse excitons, for which this long-range part is already excluded in BSE calculations through $\bar v$ (see Sec.~\ref{sec:gamma}), whereas EELS and RIXS probe longitudinal excitons.
The energy difference between transverse and longitudinal excitons gives the L--T splitting, which depends on the direction along which $\mathbf Q\to0$ is probed~\cite{onida2002electronic}.
In two-dimensional materials, the same $\mathbf G=0$ exchange makes the dispersion of the bright exciton nonanalytic and linear in $|\mathbf Q|$ at small momentum~\cite{qiu2015nonanalyticity,cudazzo2016exciton}.
In the NAO/LRI formulation, the long-range component corresponds to the $\lambda=1$ eigenvector of the Coulomb matrix (see Sec.~\ref{sec:gamma}), whose contribution to the exchange term vanishes at $\mathbf Q=0$; treating it explicitly as $\mathbf Q\to0$ would give both longitudinal and transverse excitons within the same framework.

Spin--orbit coupling (SOC) splits and mixes singlet and triplet excitons and is often essential for modeling heavy-element compounds and $L$-edge core excitations, where an all-electron treatment avoids pseudopotential ambiguities. A fully spinorial BSE in a two-component basis doubles the transition space and has been demonstrated in both molecular GTO~\cite{holzer2019ionized} and periodic plane-wave~\cite{marsili2021spinorial} implementations.
A lower-cost alternative would be to keep the scalar-relativistic BSE kernel and include SOC only in the quasiparticle states, using the second-variational treatment~\cite{Huhn2017}. This approach is adequate when the spin--orbit splitting is small compared with the exciton binding energy.
Extending the all-electron $GW$/BSE to full two-component spinors remains an attractive direction for future work.

Lastly, the BSE formulation discussed in this review describes neutral excitations through the propagation of an electron--hole pair.
The particle--particle BSE (pp-BSE), in contrast, describes the propagation of two electrons or two holes and can be used to calculate double electron affinities and double ionization potentials.
Kernels for the pp-BSE can be derived from different self-energy approximations, including $GW$, and have been applied to valence double ionization potentials and double core-hole states in molecules~\cite{marie2025anomalous}.
Adapting the NAO/LRI techniques discussed in Sec.~\ref{sec:nao} to the pp-BSE may provide a direction for future work.

\vskip 10 pt \noindent
\textbf{Computational Challenges:}
As first-principles electronic-structure theories are applied to increasingly complex condensed matter systems, the computational cost of $GW$/BSE calculations remains a key practical challenge.
The computation of the $GW$ self-energy scales nominally as $\mathcal O(N^4)$; the BSE Hamiltonian, whose dimension is given by the number of electron--hole pairs, costs $\mathcal O(N^4)$ to store in memory and $\mathcal O(N^6)$ to diagonalize directly.
Considerable effort has been devoted to reducing these scalings.
For $GW$ methods, interpolative separable density fitting (ISDF)~\cite{hu2017interpolative,yeh2024low}, space--time algorithms with localized basis functions~\cite{wilhelm2018toward,forster2020low,duchemin2021cubic,graml2024low}, dynamical quantum embedding~\cite{venturella2026low}, formulations that avoid explicit summation over empty states~\cite{ping2013electronic,govoni2015large}, and stochastic sampling of the self-energy~\cite{neuhauser2014breaking,vlcek2018swift,thomas2026stochasticgw} reduce the cost substantially; the latter has been applied on GPUs to molecules of more than ten thousand atoms. Stochastic methods have also been extended to include vertex corrections in the screened interaction and the self-energy~\cite{vlcek2019stochastic}. For interfaces and point defects, the screening of the substrate or of the pristine host can be reused to construct $W$ at a much reduced cost~\cite{liu2019accelerating,liu2020dielectric,guo2020substrate,li2023accelerating}. For periodic all-electron $G_0W_0$ with NAOs, the space--time algorithm of Sec.~\ref{sec:lowscaling} can reduce the scaling to $\mathcal O(N^{2.5})$.
The remaining bottleneck is the construction of $W$ from $\chi_0$. This step involves dense matrix inversions in the auxiliary basis, and it scales cubically. GPU acceleration could provide a further speedup for this matrix operation.

For BSE calculations in general, the main computational difficulty is the size of the electron--hole basis.
The dimension of the Hamiltonian, $N_vN_cN_{\mathbf k}$ for $N_v$ valence bands, $N_c$ conduction bands and $N_{\mathbf k}$ $\mathbf k$ points, grows rapidly with the system size, and direct diagonalization scales as $\mathcal O(N^6)$.
At the same time, the BSE optical spectrum can be obtained without explicitly forming the entire excitonic Hamiltonian (Eq.~\ref{eq:BSE_eigenvalue}) by resorting to methods such as Lanczos recursion~\cite{rocca2012solution,ljungberg2015cubic}, stochastic sampling~\cite{Bradbury2023}, or by restricting the solution to a narrower energy window~\cite{Hillenbrand2025}, while dedicated eigensolvers~\cite{shao2016bsepack,benner2017fast,Penke2020} and GPU implementations~\cite{Yu2024} extend the energy range over which individual excitonic states are still resolved. The use of maximally localized Wannier functions offers another route for reducing the computational cost: they make the exciton Hamiltonian sparse in real space, so that the spectrum can be computed in the time domain at a cost that grows linearly with system size~\cite{merkel2024linear}.
These iterative methods require only products of the Hamiltonian with a vector.
In the all-electron NAO implementation, the LRI factorization of the kernel (Sec.~\ref{sec:nao}) allows this product to be evaluated without forming the full kernel matrix, which can further reduce the cost and its scaling with system size.
These approaches reduce the cost of treating the electron--hole basis, which grows with the number of occupied and unoccupied states.

For extended periodic systems, a dense $\mathbf k$ grid is needed to build the kernel and to converge excitation energies and oscillator strengths, which makes systematic convergence studies on uniform Monkhorst--Pack grids expensive and sometimes impractical (see Sec.~\ref{sec:opt_solid}).
The dimension of the Hamiltonian grows linearly with $N_{\mathbf k}$, so that direct diagonalization scales as $\mathcal O(N_{\mathbf k}^3)$, and even an iterative solver requires $\mathcal O(N_{\mathbf k}^2)$ operations per matrix--vector product, because the kernel couples every $\mathbf k$ with every $\mathbf k'$.
The central question is therefore how to obtain the BSE spectrum at a cost that scales more favorably with $N_{\mathbf k}$, and several strategies address it.
The symmetry reconstruction discussed in Sec.~\ref{sec:bz_bse} evaluates the dielectric response only at the irreducible $\mathbf q$ points; this lowers the cost of obtaining $W$ by up to roughly the order of the point group, but it does not change how this cost scales with $N_{\mathbf k}$. Crystal symmetry can be used likewise to block-diagonalize the BSE Hamiltonian, which, in an all-electron FLAPW implementation, has been shown to reduce the computational time needed for diagonalization by
approximately two orders of magnitude
for crystalline silicon~\cite{stoehler2026}.
Interpolation from a coarse to a dense $\mathbf k$ grid decouples the most expensive steps from the dense grid: the quasiparticle corrections and the screened interaction or kernel are computed only on a coarse grid, so that their cost no longer grows with the dense $N_{\mathbf k}$, and are then interpolated onto the dense grid, on which the BSE Hamiltonian is constructed and solved~\cite{rohlfing2000electron,hamann2009maximally,kammerlander2012speeding,gillet2016efficient,Alliati2022,haber2023maximally}.
Neither symmetry nor interpolation, however, changes the scaling associated with solving the BSE eigenvalue problem.
This scaling can be lowered by exploiting the fact that the screened direct term depends only on the momentum transfer $\mathbf k-\mathbf k'$. Henneke \textit{et al.}, for example, compressed the exchange and direct kernels by ISDF, which turns the direct term into a discrete convolution over $\mathbf k$ that can be evaluated by fast Fourier transforms; combined with Lanczos iterations, this reduces the cost to $\mathcal O(N_{\mathbf k}\log N_{\mathbf k})$~\cite{henneke2020fast,maurer2026low}.
Instead of accelerating the calculation on a given uniform $\mathbf k$ grid, non-uniform sampling, which concentrates $\mathbf k$ points near the band extrema where bound excitons reside, can effectively reduce the number of $\mathbf k$ points itself~\cite{dajornada2017nonuniform,Alvertis2023}.
Most of these computational methods have been developed for plane-wave implementations.
In the NAO framework, the locality of the basis makes real-space interpolation particularly natural, and Fourier interpolation of $W$ and of the quasiparticle corrections has already been demonstrated with pseudopotentials~\cite{guan2026efficient}; its adaptation to the all-electron NAO implementation is in progress.

Machine learning (ML) has recently emerged as a means to accelerate $GW$/BSE calculations and to predict electronic excitation properties.
ML models have been developed for the density--density response function and the dielectric screening required to construct the screened Coulomb interaction~\cite{zauchner2023accelerating,dong2021machine}; using the predicted response function, Zauchner \textit{et al.} computed quasiparticle energies of hydrogenated silicon clusters~\cite{zauchner2023accelerating}.
ML has likewise been applied to the $GW$ self-energy, both to reduce the number of explicit self-energy evaluations required to solve the quasiparticle equation~\cite{tirimbo2020machine} and to predict many-body Green's functions and molecular excitation spectra~\cite{venturella2024machine,venturella2025unified}.
More recently, the DeepH-$GW$ approach was introduced to predict an effective quasiparticle Hamiltonian, and hence the band structure, directly from atomic configurations~\cite{gong2026deephgw}.
For neutral excitations, models trained on $GW$/BSE data have been used to predict molecular excitation energies and exciton binding energies in solids~\cite{baum2026transfer,biswas2025manybody}.
In an all-electron NAO framework, Golze \textit{et al.} combined $GW$ reference calculations with ML to predict core-level binding energies and X-ray photoelectron spectra~\cite{golze2022machine}.
The availability and quality of training data remain a key limitation, which has motivated the recent release of large molecular $GW$/BSE datasets~\cite{baum2026qsgw}.

\vskip 10 pt \noindent
\textbf{Novel Properties and Phenomena:}
As the starting point of electronic structure theories, atomic nuclei are generally treated as classical point charges at fixed positions (i.e., clamped nuclei, neglecting thermal and zero-point motion).
At the same time, it has long been recognized that finite-temperature and nuclear-dynamical effects on the electronic structure can be important, which has prompted the development of computational methods such as Car--Parrinello molecular dynamics~\cite{cpmd1985} and density functional perturbation theory (DFPT)~\cite{dfpt_rmp}.
This holds not only for ground-state properties but also for excited-state properties such as
exciton linewidths, absorption edges, Stokes shifts, and self-trapped excitons.
Early first-principles work coupled the BSE to lattice vibrations to capture finite-temperature excitonic shifts and lifetimes~\cite{marini2008ab}, while one-shot special-displacement supercell methods enabled efficient calculations of temperature-dependent optical spectra~\cite{zacharias2016one}; more recently, Antonius and Louie~\cite{antonius2022theory} derived a formulation for modeling the exciton self-energy due to phonons within the two-particle framework of the BSE.
Phonons also screen the electron--hole interaction, an effect that the static electronic $W$ approximation in BSE omits entirely; neglecting it can substantially overestimate the exciton binding energies in polar semiconductors such as the halide perovskites~\cite{filip2021phonon}, and the analysis carries over to finite temperature and to the thermal dissociation of excitons~\cite{alvertis2024phonon}.
Where the coupling to phonons is strong, the exciton distorts the lattice around itself and localizes, giving excitonic polarons and self-trapped excitons; these phenomena can be described by combining the BSE with DFPT, without explicit supercell calculations~\cite{dai2024excitonic}.
Incorporating these recent developments into the all-electron NAO formulation of $GW$/BSE methods would be of great interest.

As noted above, the atomic nuclei are typically treated as classical point charges in electronic structure theories.
This approximation can be problematic for light elements such as hydrogen.
As in first-principles molecular dynamics, the path-integral (PI) approach can be employed to incorporate nuclear quantum effects into electronic and optical absorption spectra computed with $GW$/BSE methods~\cite{tang2021nuclear,tang2022many,gorelov2024prb}.
Alternatively, the so-called nuclear electronic orbital (NEO) method can be used to treat selected nuclei quantum mechanically within the electronic structure calculation itself~\cite{webb2002multiconfigurational,hammes2021nuclear,xu2022nuclear,xu2023first}.
This method has also been combined with BSE@$GW$ to investigate the optical absorption spectra of hydrogen-bonded organic materials, with the protons treated in their quantum-mechanical ground state~\cite{bhattacharya2026proton}.
Further work would allow the coupling between electronic and protonic excitations to be taken into account.

Excited-state geometry optimization and nonadiabatic dynamics (e.g., surface hopping~\cite{tully1990molecular}) generally require analytical energy gradients. Although ML models could potentially circumvent this requirement, computing the gradient of BSE excitation energies with respect to the atomic positions is significantly more complicated than its ground-state DFT counterpart, because the quasiparticle energies and the screened Coulomb interaction both depend on the atomic positions.
Early work by Ismail-Beigi and Louie demonstrated the calculation of the excited-state forces in the Green's function formalism~\cite{ismail2003excited} in which the change of the screened interaction with the atomic positions was neglected and the quasiparticle correction $\Sigma-v^{\rm xc}$ was treated as a constant shift. A Lagrangian $Z$-vector formulation later clarified which of the usual approximations remain in the differentiation~\cite{villalobos2023lagrangian}.
Fully analytic formulations that also differentiate $W$ and the quasiparticle corrections have appeared only recently: for $G_0W_0$~\cite{toelle2025g0w0}, for the BSE~\cite{toelle2025bse}, and through a similarity-transformed equation-of-motion coupled-cluster route~\cite{kitsaras2026analytic}.
Excited-state forces have also been obtained through the Hellmann--Feynman theorem, with the derivative of the excitonic Hamiltonian taken by finite differences~\cite{alrahamneh2025excited}.
Nonadiabatic couplings between excited states have also been formulated within many-body Green's function theory and used to follow the conversion between localized and charge-transfer excitations~\cite{tirimbo2024non}, and surface-hopping simulations driven by $GW$/BSE have also been demonstrated for molecular dyads~\cite{chen2021gw}.
With atom-centered basis functions, as in the all-electron NAO formulation, Pulay terms also arise in $GW$/BSE gradients, as is well known from DFT~\cite{lin2025efficient}, adding a further complication in practice.

Real-time propagation offers a route to nonlinear optical responses and nonequilibrium excited-state dynamics.
Several related methods, known as real-time BSE or time-dependent $GW$, have been developed, and they differ mainly in how they treat the screened interaction.
In the real-time BSE of Attaccalite \textit{et al.}, the one-particle density matrix is propagated within an adiabatic approximation, in which the screened electron--hole interaction acts instantaneously~\cite{Attaccalite2011}.
In the linear-response limit, this scheme reduces to the conventional static-screened BSE for optical excitations.
Marek \textit{et al.} applied real-time BSE to the linear and nonlinear optical properties of molecules~\cite{Marek2025}.
In extended systems, the closely related time-dependent adiabatic $GW$ (TD-a$GW$) method has been used to study exciton-enhanced shift currents in monolayer GeS and moir\'e heterobilayers~\cite{Chan2021,Hu2023}, high-harmonic generation in monolayer MoS$_2$~\cite{ChangLee2024}, and phonon-mediated intervalley exciton dynamics in monolayer WSe$_2$~\cite{zheng2026ab}, complementing real-time TDDFT and first-principles density-matrix studies of exciton and ultrafast spin dynamics in solids~\cite{sun2021real,xu2021ab}.

Going beyond the adiabatic approximation, nonequilibrium $GW$ can capture dynamical screening and memory effects.
In the two-time formulation, however, the Green's function and self-energy depend on two time arguments, which makes real-time propagation computationally expensive.
The generalized Kadanoff--Baym ansatz, together with a time-local reformulation, reduces the scaling with propagation time while retaining dynamical screening~\cite{lipavsky1986generalized,schlunzen2020achieving}.
This real-time $GW$ approach has been applied to carrier and exciton dynamics in two-dimensional materials~\cite{perfetto2022real}.
Extending these real-time methods to the all-electron NAO framework remains a direction for future work.

\section{Conclusion}
Many-body perturbation theory based on Green's functions has become an
established first-principles framework for excited states. The $GW$
approximation describes charged (quasiparticle) excitations, and the
Bethe--Salpeter equation (BSE) describes neutral, optical excitations.
In this review, we have summarized the theoretical background of
both methods and described their all-electron formulation with numeric
atom-centered orbitals (NAOs).
These methods are implemented in FHI-aims together with the LibRPA and LibBSE libraries.
The all-electron NAO formulation differs from the widely used implementations of
$GW$ and BSE methods for extended systems, which employ plane waves and usually pseudopotentials.
While all-electron $GW$/BSE methods with atom-centered basis sets such as GTOs have become widely available in quantum chemistry in recent years, several numerical developments make the all-electron NAO framework practical for
extended systems:
\begin{itemize}
  \item The localized resolution of the identity (LRI) expands each orbital
        pair only in auxiliary functions on its two parent atoms. The
        number of fitting coefficients therefore grows linearly with
        system size, and their storage scales with the number of
        $\mathbf{k}$ points rather than with the number of
        $(\mathbf{k},\mathbf{k}')$ pairs.
  \item A truncated Coulomb kernel, combined with an analytic treatment
        of the head and wings of the dielectric matrix, handles the
        $\Gamma$-point singularity consistently in both the $GW$
        self-energy and the BSE kernel.
  \item The space--time algorithm lowers the scaling of periodic
        $G_0W_0$ to about $\mathcal O(N^{2.5})$.
  \item Reconstructing $W(\mathbf{q})$ from the irreducible Brillouin
        zone reduces the number of explicitly computed $\mathbf{q}$
        points without loss of accuracy.
\end{itemize}

The benchmarks reviewed here show that the NAO implementation is
reliable and systematically improvable.
\begin{itemize}
  \item \textbf{Molecules.} $G_0W_0$ ionization energies agree with an
        independent all-electron Gaussian-basis implementation to within
        a few meV, and these values helped establish the GW100
        reference. BSE excitation energies for Thiel's set converge
        systematically with basis size and agree with GTO-based
        results to about 1~meV. Core-level K-edge excitation energies
        reach a mean absolute error of about 0.6~eV with respect to
        experiment.
  \item \textbf{Extended systems.} Periodic $G_0W_0$ band gaps are on par with
        all-electron LAPW results, and the low-scaling algorithm
        reproduces the canonical results to within a few meV for most
        materials tested. BSE@$G_0W_0$ excitation
        energies agree with plane-wave pseudopotential results to within
        a few tens of meV for the standard benchmark system of crystalline silicon.
        For MgO, a representative material with strong excitonic effects, the spectrum closely matches the PAW and
        LAPW results in peak positions, and the exciton binding energy (0.385~eV) agrees with the PAW and LAPW values to within approximately 50--60~meV.
\end{itemize}

These studies also yielded practical lessons. The auxiliary-basis requirement for LRI is milder for the BSE than for $GW$. Diffuse augmentation functions, which are important for molecules, were not needed to converge the BSE spectrum of crystalline silicon.
For periodic BSE calculations, Brillouin-zone sampling rather
than the basis set is the dominant convergence issue.
Important challenges nevertheless remain.
\begin{itemize}
  \item \textbf{Theory.} The starting-point dependence of $G_0W_0$
        should be removed without sacrificing accuracy. One promising
        route is to treat electron--hole interactions consistently in
        the screened interaction and in the BSE kernel, since both
        derive from the same $\delta\Sigma/\delta G$. Static screening
        is also questionable for systems with strongly bound excitons, such as many organic
        crystals.
  \item \textbf{Computation.} The cubic construction of $W$ remains a
        bottleneck, together with the size of the electron--hole basis
        and the dense $\mathbf{k}$ meshes required for optical spectra.
        The locality of NAOs makes real-space interpolation and
        LRI-factorized matrix--vector products natural routes forward.
        Machine-learning
        approaches might also contribute to reducing the computational cost.
  \item \textbf{Novel properties and phenomena.} Exciton--phonon
        coupling, nuclear quantum effects, excited-state forces, and
        real-time propagation lie largely outside routine BSE@$GW$
        applications today. Each poses specific difficulties for an
        atom-centered basis, such as Pulay terms in analytic gradients.
\end{itemize}

Because the all-electron NAO framework describes core and valence
electrons, and molecules and solids, within one consistent set of
numerical approximations, it is well positioned to serve both as a useful
reference for other implementations and as a platform for these
developments. As these developments mature, we expect all-electron
BSE@$GW$ to become an increasingly routine and predictive tool for
excited states in complex molecular and condensed-matter systems.

\begin{acknowledgments}
We thank Dorothea Golze and
Volker Blum for helpful discussions on $GW$/BSE and NAO methodologies at FHI-aims meetings.

\end{acknowledgments}

\section*{Conflict of Interest}
\noindent The authors declare no conflict of interest.

\section*{Data Availability Statement}
\noindent Data sharing is not applicable to this article as no new data were created or analyzed in this review.
The methods discussed in this work are available through software packages, FHI-aims~\cite{blum2009ab,blum2026roadmap}, LibRPA~\cite{librpa-repo} and LibBSE repositories~\cite{libbse_paper,libbse-repo}.

\section*{Author Biographies}

\noindent\textbf{Ruiyi Zhou} is a postdoctoral researcher at ETH Z\"urich. He earned his B.Sc. from The University of Hong Kong in 2018 and Ph.D. in Theoretical Chemistry from the University of North Carolina at Chapel Hill in 2024. He received the Bost Fellowship and the ACS COMP CCG Excellence Award. His current research focuses on first-principles excited-state methods and quantum dynamics, including all-electron $GW$/BSE, real-time TDDFT, nuclear--electronic orbital approaches, and nonadiabatic molecular dynamics.

\medskip
\noindent\textbf{Min-Ye Zhang} is a postdoctoral researcher at the Institute of Physics, Chinese Academy of Sciences. He earned his B.Sc. (2015) in Chemistry and Ph.D. (2021) from Peking University. He develops low-scaling many-body methods and software to study electronic excitations in materials.

\medskip
\noindent\textbf{Xinguo Ren}
is an associate professor at the Institute of Physics, Chinese Academy of Sciences. After a Ph.D. from the University of Augsburg (2006), he was a postdoc at the Fritz Haber Institute (2006--2012) and an associate professor at USTC (2013--2019). His research focuses on density-functional theory, particularly RPA-based functionals and beyond, Green's-function methods for excited states, and software for large-scale ab initio simulations.
\medskip

\noindent\textbf{Yosuke Kanai} is a Professor in the Department of Chemistry and an Adjunct Professor in the Department of Physics and Astronomy at the University of North Carolina at Chapel Hill. He received his Ph.D. from Princeton University and was a BNNI Postdoctoral Scholar at UC Berkeley. He then worked as a Lawrence Fellow at Lawrence Livermore National Laboratory before joining UNC Chapel Hill in 2011. He is a Fellow of the American Physical Society.

\bibliography{gw_bse}

\begin{thebibliography}{243}%
\makeatletter
\providecommand \@ifxundefined [1]{%
 \@ifx{#1\undefined}
}%
\providecommand \@ifnum [1]{%
 \ifnum #1\expandafter \@firstoftwo
 \else \expandafter \@secondoftwo
 \fi
}%
\providecommand \@ifx [1]{%
 \ifx #1\expandafter \@firstoftwo
 \else \expandafter \@secondoftwo
 \fi
}%
\providecommand \natexlab [1]{#1}%
\providecommand \enquote  [1]{``#1''}%
\providecommand \bibnamefont  [1]{#1}%
\providecommand \bibfnamefont [1]{#1}%
\providecommand \citenamefont [1]{#1}%
\providecommand \href@noop [0]{\@secondoftwo}%
\providecommand \href [0]{\begingroup \@sanitize@url \@href}%
\providecommand \@href[1]{\@@startlink{#1}\@@href}%
\providecommand \@@href[1]{\endgroup#1\@@endlink}%
\providecommand \@sanitize@url [0]{\catcode `\\12\catcode `\$12\catcode
  `\&12\catcode `\#12\catcode `\^12\catcode `\_12\catcode `\%12\relax}%
\providecommand \@@startlink[1]{}%
\providecommand \@@endlink[0]{}%
\providecommand \url  [0]{\begingroup\@sanitize@url \@url }%
\providecommand \@url [1]{\endgroup\@href {#1}{\urlprefix }}%
\providecommand \urlprefix  [0]{URL }%
\providecommand \Eprint [0]{\href }%
\providecommand \doibase [0]{https://doi.org/}%
\providecommand \selectlanguage [0]{\@gobble}%
\providecommand \bibinfo  [0]{\@secondoftwo}%
\providecommand \bibfield  [0]{\@secondoftwo}%
\providecommand \translation [1]{[#1]}%
\providecommand \BibitemOpen [0]{}%
\providecommand \bibitemStop [0]{}%
\providecommand \bibitemNoStop [0]{.\EOS\space}%
\providecommand \EOS [0]{\spacefactor3000\relax}%
\providecommand \BibitemShut  [1]{\csname bibitem#1\endcsname}%
\let\auto@bib@innerbib\@empty
%</preamble>
\bibitem [{\citenamefont {Hybertsen}\ and\ \citenamefont
  {Louie}(1985)}]{hybertsen1985first}%
  \BibitemOpen
  \bibfield  {author} {\bibinfo {author} {\bibfnamefont {M.~S.}\ \bibnamefont
  {Hybertsen}}\ and\ \bibinfo {author} {\bibfnamefont {S.~G.}\ \bibnamefont
  {Louie}},\ }\bibfield  {title} {\bibinfo {title} {First-principles theory of
  quasiparticles: calculation of band gaps in semiconductors and insulators},\
  }\href@noop {} {\bibfield  {journal} {\bibinfo  {journal} {Physical review
  letters}\ }\textbf {\bibinfo {volume} {55}},\ \bibinfo {pages} {1418}
  (\bibinfo {year} {1985})}\BibitemShut {NoStop}%
\bibitem [{\citenamefont {Hybertsen}\ and\ \citenamefont
  {Louie}(1986)}]{hybertsen1986electron}%
  \BibitemOpen
  \bibfield  {author} {\bibinfo {author} {\bibfnamefont {M.~S.}\ \bibnamefont
  {Hybertsen}}\ and\ \bibinfo {author} {\bibfnamefont {S.~G.}\ \bibnamefont
  {Louie}},\ }\bibfield  {title} {\bibinfo {title} {Electron correlation in
  semiconductors and insulators: Band gaps and quasiparticle energies},\
  }\href@noop {} {\bibfield  {journal} {\bibinfo  {journal} {Physical Review
  B}\ }\textbf {\bibinfo {volume} {34}},\ \bibinfo {pages} {5390} (\bibinfo
  {year} {1986})}\BibitemShut {NoStop}%
\bibitem [{\citenamefont {Godby}\ \emph {et~al.}(1988)\citenamefont {Godby},
  \citenamefont {Schl{\"u}ter},\ and\ \citenamefont {Sham}}]{godby1988self}%
  \BibitemOpen
  \bibfield  {author} {\bibinfo {author} {\bibfnamefont {R.~W.}\ \bibnamefont
  {Godby}}, \bibinfo {author} {\bibfnamefont {M.}~\bibnamefont
  {Schl{\"u}ter}},\ and\ \bibinfo {author} {\bibfnamefont {L.~J.}\ \bibnamefont
  {Sham}},\ }\bibfield  {title} {\bibinfo {title} {Self-energy operators and
  exchange-correlation potentials in semiconductors},\ }\href
  {https://doi.org/10.1103/PhysRevB.37.10159} {\bibfield  {journal} {\bibinfo
  {journal} {Phys. Rev. B}\ }\textbf {\bibinfo {volume} {37}},\ \bibinfo
  {pages} {10159} (\bibinfo {year} {1988})}\BibitemShut {NoStop}%
\bibitem [{\citenamefont {Becke}(1993)}]{becke1993density}%
  \BibitemOpen
  \bibfield  {author} {\bibinfo {author} {\bibfnamefont {A.~D.}\ \bibnamefont
  {Becke}},\ }\bibfield  {title} {\bibinfo {title} {Density-functional
  thermochemistry. {III}. {The} role of exact exchange},\ }\href@noop {}
  {\bibfield  {journal} {\bibinfo  {journal} {The Journal of chemical physics}\
  }\textbf {\bibinfo {volume} {98}},\ \bibinfo {pages} {5648} (\bibinfo {year}
  {1993})}\BibitemShut {NoStop}%
\bibitem [{\citenamefont {Stephens}\ \emph {et~al.}(1994)\citenamefont
  {Stephens}, \citenamefont {Devlin}, \citenamefont {Chabalowski},\ and\
  \citenamefont {Frisch}}]{stephens1994ab}%
  \BibitemOpen
  \bibfield  {author} {\bibinfo {author} {\bibfnamefont {P.~J.}\ \bibnamefont
  {Stephens}}, \bibinfo {author} {\bibfnamefont {F.~J.}\ \bibnamefont
  {Devlin}}, \bibinfo {author} {\bibfnamefont {C.~F.}\ \bibnamefont
  {Chabalowski}},\ and\ \bibinfo {author} {\bibfnamefont {M.~J.}\ \bibnamefont
  {Frisch}},\ }\bibfield  {title} {\bibinfo {title} {Ab initio calculation of
  vibrational absorption and circular dichroism spectra using density
  functional force fields},\ }\href@noop {} {\bibfield  {journal} {\bibinfo
  {journal} {The Journal of physical chemistry}\ }\textbf {\bibinfo {volume}
  {98}},\ \bibinfo {pages} {11623} (\bibinfo {year} {1994})}\BibitemShut
  {NoStop}%
\bibitem [{\citenamefont {Salpeter}\ and\ \citenamefont
  {Bethe}(1951)}]{Salpeter1951}%
  \BibitemOpen
  \bibfield  {author} {\bibinfo {author} {\bibfnamefont {E.~E.}\ \bibnamefont
  {Salpeter}}\ and\ \bibinfo {author} {\bibfnamefont {H.~A.}\ \bibnamefont
  {Bethe}},\ }\bibfield  {title} {\bibinfo {title} {A relativistic equation for
  bound-state problems},\ }\href {https://doi.org/10.1103/PhysRev.84.1232}
  {\bibfield  {journal} {\bibinfo  {journal} {Phys. Rev.}\ }\textbf {\bibinfo
  {volume} {84}},\ \bibinfo {pages} {1232} (\bibinfo {year}
  {1951})}\BibitemShut {NoStop}%
\bibitem [{\citenamefont {Hanke}\ and\ \citenamefont
  {Sham}(1979)}]{hanke1979many}%
  \BibitemOpen
  \bibfield  {author} {\bibinfo {author} {\bibfnamefont {W.}~\bibnamefont
  {Hanke}}\ and\ \bibinfo {author} {\bibfnamefont {L.}~\bibnamefont {Sham}},\
  }\bibfield  {title} {\bibinfo {title} {Many-particle effects in the optical
  excitations of a semiconductor},\ }\href@noop {} {\bibfield  {journal}
  {\bibinfo  {journal} {Physical Review Letters}\ }\textbf {\bibinfo {volume}
  {43}},\ \bibinfo {pages} {387} (\bibinfo {year} {1979})}\BibitemShut
  {NoStop}%
\bibitem [{\citenamefont {Hanke}\ and\ \citenamefont
  {Sham}(1980)}]{hanke1980many}%
  \BibitemOpen
  \bibfield  {author} {\bibinfo {author} {\bibfnamefont {W.}~\bibnamefont
  {Hanke}}\ and\ \bibinfo {author} {\bibfnamefont {L.}~\bibnamefont {Sham}},\
  }\bibfield  {title} {\bibinfo {title} {Many-particle effects in the optical
  spectrum of a semiconductor},\ }\href@noop {} {\bibfield  {journal} {\bibinfo
   {journal} {Physical Review B}\ }\textbf {\bibinfo {volume} {21}},\ \bibinfo
  {pages} {4656} (\bibinfo {year} {1980})}\BibitemShut {NoStop}%
\bibitem [{\citenamefont {Strinati}(1984)}]{strinati1984effects}%
  \BibitemOpen
  \bibfield  {author} {\bibinfo {author} {\bibfnamefont {G.}~\bibnamefont
  {Strinati}},\ }\bibfield  {title} {\bibinfo {title} {Effects of dynamical
  screening on resonances at inner-shell thresholds in semiconductors},\ }\href
  {https://doi.org/10.1103/PhysRevB.29.5718} {\bibfield  {journal} {\bibinfo
  {journal} {Physical Review B}\ }\textbf {\bibinfo {volume} {29}},\ \bibinfo
  {pages} {5718} (\bibinfo {year} {1984})}\BibitemShut {NoStop}%
\bibitem [{\citenamefont {Onida}\ \emph {et~al.}(2002)\citenamefont {Onida},
  \citenamefont {Reining},\ and\ \citenamefont {Rubio}}]{onida2002electronic}%
  \BibitemOpen
  \bibfield  {author} {\bibinfo {author} {\bibfnamefont {G.}~\bibnamefont
  {Onida}}, \bibinfo {author} {\bibfnamefont {L.}~\bibnamefont {Reining}},\
  and\ \bibinfo {author} {\bibfnamefont {A.}~\bibnamefont {Rubio}},\ }\bibfield
   {title} {\bibinfo {title} {Electronic excitations: density-functional versus
  many-body {Green's}-function approaches},\ }\href
  {https://doi.org/10.1103/RevModPhys.74.601} {\bibfield  {journal} {\bibinfo
  {journal} {Reviews of modern physics}\ }\textbf {\bibinfo {volume} {74}},\
  \bibinfo {pages} {601} (\bibinfo {year} {2002})}\BibitemShut {NoStop}%
\bibitem [{\citenamefont {Albrecht}\ \emph {et~al.}(1998)\citenamefont
  {Albrecht}, \citenamefont {Reining}, \citenamefont {Del~Sole},\ and\
  \citenamefont {Onida}}]{albrecht1998ab}%
  \BibitemOpen
  \bibfield  {author} {\bibinfo {author} {\bibfnamefont {S.}~\bibnamefont
  {Albrecht}}, \bibinfo {author} {\bibfnamefont {L.}~\bibnamefont {Reining}},
  \bibinfo {author} {\bibfnamefont {R.}~\bibnamefont {Del~Sole}},\ and\
  \bibinfo {author} {\bibfnamefont {G.}~\bibnamefont {Onida}},\ }\bibfield
  {title} {\bibinfo {title} {Ab initio calculation of excitonic effects in the
  optical spectra of semiconductors},\ }\href@noop {} {\bibfield  {journal}
  {\bibinfo  {journal} {Physical review letters}\ }\textbf {\bibinfo {volume}
  {80}},\ \bibinfo {pages} {4510} (\bibinfo {year} {1998})}\BibitemShut
  {NoStop}%
\bibitem [{\citenamefont {Benedict}\ \emph {et~al.}(1998)\citenamefont
  {Benedict}, \citenamefont {Shirley},\ and\ \citenamefont
  {Bohn}}]{benedict1998optical}%
  \BibitemOpen
  \bibfield  {author} {\bibinfo {author} {\bibfnamefont {L.~X.}\ \bibnamefont
  {Benedict}}, \bibinfo {author} {\bibfnamefont {E.~L.}\ \bibnamefont
  {Shirley}},\ and\ \bibinfo {author} {\bibfnamefont {R.~B.}\ \bibnamefont
  {Bohn}},\ }\bibfield  {title} {\bibinfo {title} {Optical absorption of
  insulators and the electron-hole interaction: An ab initio calculation},\
  }\href@noop {} {\bibfield  {journal} {\bibinfo  {journal} {Physical Review
  Letters}\ }\textbf {\bibinfo {volume} {80}},\ \bibinfo {pages} {4514}
  (\bibinfo {year} {1998})}\BibitemShut {NoStop}%
\bibitem [{\citenamefont {Rohlfing}\ and\ \citenamefont
  {Louie}(1998)}]{rohlfing1998electron}%
  \BibitemOpen
  \bibfield  {author} {\bibinfo {author} {\bibfnamefont {M.}~\bibnamefont
  {Rohlfing}}\ and\ \bibinfo {author} {\bibfnamefont {S.~G.}\ \bibnamefont
  {Louie}},\ }\bibfield  {title} {\bibinfo {title} {Electron-hole excitations
  in semiconductors and insulators},\ }\href@noop {} {\bibfield  {journal}
  {\bibinfo  {journal} {Physical review letters}\ }\textbf {\bibinfo {volume}
  {81}},\ \bibinfo {pages} {2312} (\bibinfo {year} {1998})}\BibitemShut
  {NoStop}%
\bibitem [{\citenamefont {van Setten}\ \emph {et~al.}(2013)\citenamefont {van
  Setten}, \citenamefont {Weigend},\ and\ \citenamefont {Evers}}]{van2013gw}%
  \BibitemOpen
  \bibfield  {author} {\bibinfo {author} {\bibfnamefont {M.~J.}\ \bibnamefont
  {van Setten}}, \bibinfo {author} {\bibfnamefont {F.}~\bibnamefont
  {Weigend}},\ and\ \bibinfo {author} {\bibfnamefont {F.}~\bibnamefont
  {Evers}},\ }\bibfield  {title} {\bibinfo {title} {The {GW}-method for quantum
  chemistry applications: Theory and implementation},\ }\href@noop {}
  {\bibfield  {journal} {\bibinfo  {journal} {Journal of chemical theory and
  computation}\ }\textbf {\bibinfo {volume} {9}},\ \bibinfo {pages} {232}
  (\bibinfo {year} {2013})}\BibitemShut {NoStop}%
\bibitem [{\citenamefont {Leng}\ \emph {et~al.}(2016)\citenamefont {Leng},
  \citenamefont {Jin}, \citenamefont {Wei},\ and\ \citenamefont
  {Ma}}]{leng2016gw}%
  \BibitemOpen
  \bibfield  {author} {\bibinfo {author} {\bibfnamefont {X.}~\bibnamefont
  {Leng}}, \bibinfo {author} {\bibfnamefont {F.}~\bibnamefont {Jin}}, \bibinfo
  {author} {\bibfnamefont {M.}~\bibnamefont {Wei}},\ and\ \bibinfo {author}
  {\bibfnamefont {Y.}~\bibnamefont {Ma}},\ }\bibfield  {title} {\bibinfo
  {title} {{GW} method and {Bethe--Salpeter} equation for calculating
  electronic excitations},\ }\href@noop {} {\bibfield  {journal} {\bibinfo
  {journal} {Wiley Interdisciplinary Reviews: Computational Molecular Science}\
  }\textbf {\bibinfo {volume} {6}},\ \bibinfo {pages} {532} (\bibinfo {year}
  {2016})}\BibitemShut {NoStop}%
\bibitem [{\citenamefont {Golze}\ \emph {et~al.}(2019)\citenamefont {Golze},
  \citenamefont {Dvorak},\ and\ \citenamefont {Rinke}}]{golze2019gw}%
  \BibitemOpen
  \bibfield  {author} {\bibinfo {author} {\bibfnamefont {D.}~\bibnamefont
  {Golze}}, \bibinfo {author} {\bibfnamefont {M.}~\bibnamefont {Dvorak}},\ and\
  \bibinfo {author} {\bibfnamefont {P.}~\bibnamefont {Rinke}},\ }\bibfield
  {title} {\bibinfo {title} {The {GW} compendium: A practical guide to
  theoretical photoemission spectroscopy},\ }\href@noop {} {\bibfield
  {journal} {\bibinfo  {journal} {Frontiers in chemistry}\ }\textbf {\bibinfo
  {volume} {7}},\ \bibinfo {pages} {377} (\bibinfo {year} {2019})}\BibitemShut
  {NoStop}%
\bibitem [{\citenamefont {Blase}\ \emph {et~al.}(2020)\citenamefont {Blase},
  \citenamefont {Duchemin}, \citenamefont {Jacquemin},\ and\ \citenamefont
  {Loos}}]{blase2020bethe}%
  \BibitemOpen
  \bibfield  {author} {\bibinfo {author} {\bibfnamefont {X.}~\bibnamefont
  {Blase}}, \bibinfo {author} {\bibfnamefont {I.}~\bibnamefont {Duchemin}},
  \bibinfo {author} {\bibfnamefont {D.}~\bibnamefont {Jacquemin}},\ and\
  \bibinfo {author} {\bibfnamefont {P.-F.}\ \bibnamefont {Loos}},\ }\bibfield
  {title} {\bibinfo {title} {The {Bethe--Salpeter} equation formalism: From
  physics to chemistry},\ }\href {https://doi.org/10.1021/acs.jpclett.0c01875}
  {\bibfield  {journal} {\bibinfo  {journal} {The Journal of Physical Chemistry
  Letters}\ }\textbf {\bibinfo {volume} {11}},\ \bibinfo {pages} {7371}
  (\bibinfo {year} {2020})}\BibitemShut {NoStop}%
\bibitem [{\citenamefont {Ren}\ \emph {et~al.}(2012)\citenamefont {Ren},
  \citenamefont {Rinke}, \citenamefont {Blum}, \citenamefont {Wieferink},
  \citenamefont {Tkatchenko}, \citenamefont {Sanfilippo}, \citenamefont
  {Reuter},\ and\ \citenamefont {Scheffler}}]{ren2012resolution}%
  \BibitemOpen
  \bibfield  {author} {\bibinfo {author} {\bibfnamefont {X.}~\bibnamefont
  {Ren}}, \bibinfo {author} {\bibfnamefont {P.}~\bibnamefont {Rinke}}, \bibinfo
  {author} {\bibfnamefont {V.}~\bibnamefont {Blum}}, \bibinfo {author}
  {\bibfnamefont {J.}~\bibnamefont {Wieferink}}, \bibinfo {author}
  {\bibfnamefont {A.}~\bibnamefont {Tkatchenko}}, \bibinfo {author}
  {\bibfnamefont {A.}~\bibnamefont {Sanfilippo}}, \bibinfo {author}
  {\bibfnamefont {K.}~\bibnamefont {Reuter}},\ and\ \bibinfo {author}
  {\bibfnamefont {M.}~\bibnamefont {Scheffler}},\ }\bibfield  {title} {\bibinfo
  {title} {Resolution-of-identity approach to {Hartree--Fock}, hybrid density
  functionals, {RPA}, {MP2} and {GW} with numeric atom-centered orbital basis
  functions},\ }\href@noop {} {\bibfield  {journal} {\bibinfo  {journal} {New
  Journal of Physics}\ }\textbf {\bibinfo {volume} {14}},\ \bibinfo {pages}
  {053020} (\bibinfo {year} {2012})}\BibitemShut {NoStop}%
\bibitem [{\citenamefont {Bruneval}\ \emph {et~al.}(2016)\citenamefont
  {Bruneval}, \citenamefont {Rangel}, \citenamefont {Hamed}, \citenamefont
  {Shao}, \citenamefont {Yang},\ and\ \citenamefont
  {Neaton}}]{bruneval2016molgw}%
  \BibitemOpen
  \bibfield  {author} {\bibinfo {author} {\bibfnamefont {F.}~\bibnamefont
  {Bruneval}}, \bibinfo {author} {\bibfnamefont {T.}~\bibnamefont {Rangel}},
  \bibinfo {author} {\bibfnamefont {S.~M.}\ \bibnamefont {Hamed}}, \bibinfo
  {author} {\bibfnamefont {M.}~\bibnamefont {Shao}}, \bibinfo {author}
  {\bibfnamefont {C.}~\bibnamefont {Yang}},\ and\ \bibinfo {author}
  {\bibfnamefont {J.~B.}\ \bibnamefont {Neaton}},\ }\bibfield  {title}
  {\bibinfo {title} {{MOLGW} 1: Many-body perturbation theory software for
  atoms, molecules, and clusters},\ }\href@noop {} {\bibfield  {journal}
  {\bibinfo  {journal} {Computer Physics Communications}\ }\textbf {\bibinfo
  {volume} {208}},\ \bibinfo {pages} {149} (\bibinfo {year}
  {2016})}\BibitemShut {NoStop}%
\bibitem [{\citenamefont {Wilhelm}\ \emph {et~al.}(2016)\citenamefont
  {Wilhelm}, \citenamefont {Del~Ben},\ and\ \citenamefont
  {Hutter}}]{wilhelm2016gw}%
  \BibitemOpen
  \bibfield  {author} {\bibinfo {author} {\bibfnamefont {J.}~\bibnamefont
  {Wilhelm}}, \bibinfo {author} {\bibfnamefont {M.}~\bibnamefont {Del~Ben}},\
  and\ \bibinfo {author} {\bibfnamefont {J.}~\bibnamefont {Hutter}},\
  }\bibfield  {title} {\bibinfo {title} {{GW} in the {Gaussian} and plane waves
  scheme with application to linear acenes},\ }\href@noop {} {\bibfield
  {journal} {\bibinfo  {journal} {Journal of Chemical Theory and Computation}\
  }\textbf {\bibinfo {volume} {12}},\ \bibinfo {pages} {3623} (\bibinfo {year}
  {2016})}\BibitemShut {NoStop}%
\bibitem [{\citenamefont {van Setten}\ \emph {et~al.}(2015)\citenamefont {van
  Setten}, \citenamefont {Caruso}, \citenamefont {Sharifzadeh}, \citenamefont
  {Ren}, \citenamefont {Scheffler}, \citenamefont {Liu}, \citenamefont
  {Lischner}, \citenamefont {Lin}, \citenamefont {Deslippe}, \citenamefont
  {Louie}, \citenamefont {Yang}, \citenamefont {Weigend}, \citenamefont
  {Neaton}, \citenamefont {Evers},\ and\ \citenamefont
  {Rinke}}]{vansetten2015gw100}%
  \BibitemOpen
  \bibfield  {author} {\bibinfo {author} {\bibfnamefont {M.~J.}\ \bibnamefont
  {van Setten}}, \bibinfo {author} {\bibfnamefont {F.}~\bibnamefont {Caruso}},
  \bibinfo {author} {\bibfnamefont {S.}~\bibnamefont {Sharifzadeh}}, \bibinfo
  {author} {\bibfnamefont {X.}~\bibnamefont {Ren}}, \bibinfo {author}
  {\bibfnamefont {M.}~\bibnamefont {Scheffler}}, \bibinfo {author}
  {\bibfnamefont {F.}~\bibnamefont {Liu}}, \bibinfo {author} {\bibfnamefont
  {J.}~\bibnamefont {Lischner}}, \bibinfo {author} {\bibfnamefont
  {L.}~\bibnamefont {Lin}}, \bibinfo {author} {\bibfnamefont {J.~R.}\
  \bibnamefont {Deslippe}}, \bibinfo {author} {\bibfnamefont {S.~G.}\
  \bibnamefont {Louie}}, \bibinfo {author} {\bibfnamefont {C.}~\bibnamefont
  {Yang}}, \bibinfo {author} {\bibfnamefont {F.}~\bibnamefont {Weigend}},
  \bibinfo {author} {\bibfnamefont {J.~B.}\ \bibnamefont {Neaton}}, \bibinfo
  {author} {\bibfnamefont {F.}~\bibnamefont {Evers}},\ and\ \bibinfo {author}
  {\bibfnamefont {P.}~\bibnamefont {Rinke}},\ }\bibfield  {title} {\bibinfo
  {title} {{GW}100: Benchmarking ${G_0W_0}$ for molecular systems},\ }\href
  {https://doi.org/10.1021/acs.jctc.5b00453} {\bibfield  {journal} {\bibinfo
  {journal} {J. Chem. Theory Comput.}\ }\textbf {\bibinfo {volume} {11}},\
  \bibinfo {pages} {5665} (\bibinfo {year} {2015})}\BibitemShut {NoStop}%
\bibitem [{\citenamefont {Bruneval}\ and\ \citenamefont
  {Marques}(2013)}]{bruneval2013benchmarking}%
  \BibitemOpen
  \bibfield  {author} {\bibinfo {author} {\bibfnamefont {F.}~\bibnamefont
  {Bruneval}}\ and\ \bibinfo {author} {\bibfnamefont {M.~A.~L.}\ \bibnamefont
  {Marques}},\ }\bibfield  {title} {\bibinfo {title} {Benchmarking the starting
  points of the {GW} approximation for molecules},\ }\href
  {https://doi.org/10.1021/ct300835h} {\bibfield  {journal} {\bibinfo
  {journal} {J. Chem. Theory Comput.}\ }\textbf {\bibinfo {volume} {9}},\
  \bibinfo {pages} {324} (\bibinfo {year} {2013})}\BibitemShut {NoStop}%
\bibitem [{\citenamefont {Shishkin}\ and\ \citenamefont
  {Kresse}(2007)}]{shishkin2007self}%
  \BibitemOpen
  \bibfield  {author} {\bibinfo {author} {\bibfnamefont {M.}~\bibnamefont
  {Shishkin}}\ and\ \bibinfo {author} {\bibfnamefont {G.}~\bibnamefont
  {Kresse}},\ }\bibfield  {title} {\bibinfo {title} {Self-consistent {GW}
  calculations for semiconductors and insulators},\ }\href
  {https://doi.org/10.1103/PhysRevB.75.235102} {\bibfield  {journal} {\bibinfo
  {journal} {Phys. Rev. B}\ }\textbf {\bibinfo {volume} {75}},\ \bibinfo
  {pages} {235102} (\bibinfo {year} {2007})}\BibitemShut {NoStop}%
\bibitem [{\citenamefont {Faleev}\ \emph {et~al.}(2004)\citenamefont {Faleev},
  \citenamefont {van Schilfgaarde},\ and\ \citenamefont
  {Kotani}}]{faleev2004all}%
  \BibitemOpen
  \bibfield  {author} {\bibinfo {author} {\bibfnamefont {S.~V.}\ \bibnamefont
  {Faleev}}, \bibinfo {author} {\bibfnamefont {M.}~\bibnamefont {van
  Schilfgaarde}},\ and\ \bibinfo {author} {\bibfnamefont {T.}~\bibnamefont
  {Kotani}},\ }\bibfield  {title} {\bibinfo {title} {All-electron
  self-consistent {GW} approximation: Application to {Si}, {MnO}, and {NiO}},\
  }\href {https://doi.org/10.1103/PhysRevLett.93.126406} {\bibfield  {journal}
  {\bibinfo  {journal} {Phys. Rev. Lett.}\ }\textbf {\bibinfo {volume} {93}},\
  \bibinfo {pages} {126406} (\bibinfo {year} {2004})}\BibitemShut {NoStop}%
\bibitem [{\citenamefont {van Schilfgaarde}\ \emph {et~al.}(2006)\citenamefont
  {van Schilfgaarde}, \citenamefont {Kotani},\ and\ \citenamefont
  {Faleev}}]{vanschilfgaarde2006quasiparticle}%
  \BibitemOpen
  \bibfield  {author} {\bibinfo {author} {\bibfnamefont {M.}~\bibnamefont {van
  Schilfgaarde}}, \bibinfo {author} {\bibfnamefont {T.}~\bibnamefont
  {Kotani}},\ and\ \bibinfo {author} {\bibfnamefont {S.}~\bibnamefont
  {Faleev}},\ }\bibfield  {title} {\bibinfo {title} {Quasiparticle
  self-consistent {GW} theory},\ }\href
  {https://doi.org/10.1103/PhysRevLett.96.226402} {\bibfield  {journal}
  {\bibinfo  {journal} {Phys. Rev. Lett.}\ }\textbf {\bibinfo {volume} {96}},\
  \bibinfo {pages} {226402} (\bibinfo {year} {2006})}\BibitemShut {NoStop}%
\bibitem [{\citenamefont {Holm}\ and\ \citenamefont {von
  Barth}(1998)}]{holm1998fully}%
  \BibitemOpen
  \bibfield  {author} {\bibinfo {author} {\bibfnamefont {B.}~\bibnamefont
  {Holm}}\ and\ \bibinfo {author} {\bibfnamefont {U.}~\bibnamefont {von
  Barth}},\ }\bibfield  {title} {\bibinfo {title} {Fully self-consistent {GW}
  self-energy of the electron gas},\ }\href
  {https://doi.org/10.1103/PhysRevB.57.2108} {\bibfield  {journal} {\bibinfo
  {journal} {Phys. Rev. B}\ }\textbf {\bibinfo {volume} {57}},\ \bibinfo
  {pages} {2108} (\bibinfo {year} {1998})}\BibitemShut {NoStop}%
\bibitem [{\citenamefont {Caruso}\ \emph {et~al.}(2012)\citenamefont {Caruso},
  \citenamefont {Rinke}, \citenamefont {Ren}, \citenamefont {Scheffler},\ and\
  \citenamefont {Rubio}}]{caruso2012unified}%
  \BibitemOpen
  \bibfield  {author} {\bibinfo {author} {\bibfnamefont {F.}~\bibnamefont
  {Caruso}}, \bibinfo {author} {\bibfnamefont {P.}~\bibnamefont {Rinke}},
  \bibinfo {author} {\bibfnamefont {X.}~\bibnamefont {Ren}}, \bibinfo {author}
  {\bibfnamefont {M.}~\bibnamefont {Scheffler}},\ and\ \bibinfo {author}
  {\bibfnamefont {A.}~\bibnamefont {Rubio}},\ }\bibfield  {title} {\bibinfo
  {title} {Unified description of ground and excited states of finite systems:
  The self-consistent {GW} approach},\ }\href
  {https://doi.org/10.1103/PhysRevB.86.081102} {\bibfield  {journal} {\bibinfo
  {journal} {Phys. Rev. B}\ }\textbf {\bibinfo {volume} {86}},\ \bibinfo
  {pages} {081102(R)} (\bibinfo {year} {2012})}\BibitemShut {NoStop}%
\bibitem [{\citenamefont {Caruso}\ \emph {et~al.}(2013)\citenamefont {Caruso},
  \citenamefont {Rinke}, \citenamefont {Ren}, \citenamefont {Rubio},\ and\
  \citenamefont {Scheffler}}]{caruso2013self}%
  \BibitemOpen
  \bibfield  {author} {\bibinfo {author} {\bibfnamefont {F.}~\bibnamefont
  {Caruso}}, \bibinfo {author} {\bibfnamefont {P.}~\bibnamefont {Rinke}},
  \bibinfo {author} {\bibfnamefont {X.}~\bibnamefont {Ren}}, \bibinfo {author}
  {\bibfnamefont {A.}~\bibnamefont {Rubio}},\ and\ \bibinfo {author}
  {\bibfnamefont {M.}~\bibnamefont {Scheffler}},\ }\bibfield  {title} {\bibinfo
  {title} {Self-consistent {GW}: All-electron implementation with localized
  basis functions},\ }\href {https://doi.org/10.1103/PhysRevB.88.075105}
  {\bibfield  {journal} {\bibinfo  {journal} {Phys. Rev. B}\ }\textbf {\bibinfo
  {volume} {88}},\ \bibinfo {pages} {075105} (\bibinfo {year}
  {2013})}\BibitemShut {NoStop}%
\bibitem [{\citenamefont {Golze}\ \emph {et~al.}(2018)\citenamefont {Golze},
  \citenamefont {Wilhelm}, \citenamefont {{van Setten}},\ and\ \citenamefont
  {Rinke}}]{golze2018core}%
  \BibitemOpen
  \bibfield  {author} {\bibinfo {author} {\bibfnamefont {D.}~\bibnamefont
  {Golze}}, \bibinfo {author} {\bibfnamefont {J.}~\bibnamefont {Wilhelm}},
  \bibinfo {author} {\bibfnamefont {M.~J.}\ \bibnamefont {{van Setten}}},\ and\
  \bibinfo {author} {\bibfnamefont {P.}~\bibnamefont {Rinke}},\ }\bibfield
  {title} {\bibinfo {title} {Core-level binding energies from {GW}: An
  efficient full-frequency approach within a localized basis},\ }\href
  {https://doi.org/10.1021/acs.jctc.8b00458} {\bibfield  {journal} {\bibinfo
  {journal} {Journal of Chemical Theory and Computation}\ }\textbf {\bibinfo
  {volume} {14}},\ \bibinfo {pages} {4856} (\bibinfo {year}
  {2018})}\BibitemShut {NoStop}%
\bibitem [{\citenamefont {Golze}\ \emph {et~al.}(2020)\citenamefont {Golze},
  \citenamefont {Keller},\ and\ \citenamefont {Rinke}}]{golze2020accurate}%
  \BibitemOpen
  \bibfield  {author} {\bibinfo {author} {\bibfnamefont {D.}~\bibnamefont
  {Golze}}, \bibinfo {author} {\bibfnamefont {L.}~\bibnamefont {Keller}},\ and\
  \bibinfo {author} {\bibfnamefont {P.}~\bibnamefont {Rinke}},\ }\bibfield
  {title} {\bibinfo {title} {Accurate absolute and relative core-level binding
  energies from {GW}},\ }\href@noop {} {\bibfield  {journal} {\bibinfo
  {journal} {The journal of physical chemistry letters}\ }\textbf {\bibinfo
  {volume} {11}},\ \bibinfo {pages} {1840} (\bibinfo {year}
  {2020})}\BibitemShut {NoStop}%
\bibitem [{\citenamefont {Ping}\ \emph {et~al.}(2013)\citenamefont {Ping},
  \citenamefont {Rocca},\ and\ \citenamefont {Galli}}]{ping2013electronic}%
  \BibitemOpen
  \bibfield  {author} {\bibinfo {author} {\bibfnamefont {Y.}~\bibnamefont
  {Ping}}, \bibinfo {author} {\bibfnamefont {D.}~\bibnamefont {Rocca}},\ and\
  \bibinfo {author} {\bibfnamefont {G.}~\bibnamefont {Galli}},\ }\bibfield
  {title} {\bibinfo {title} {Electronic excitations in light absorbers for
  photoelectrochemical energy conversion: first principles calculations based
  on many body perturbation theory},\ }\href@noop {} {\bibfield  {journal}
  {\bibinfo  {journal} {Chemical Society Reviews}\ }\textbf {\bibinfo {volume}
  {42}},\ \bibinfo {pages} {2437} (\bibinfo {year} {2013})}\BibitemShut
  {NoStop}%
\bibitem [{\citenamefont {H{\"u}ser}\ \emph
  {et~al.}(2013{\natexlab{a}})\citenamefont {H{\"u}ser}, \citenamefont
  {Olsen},\ and\ \citenamefont {Thygesen}}]{huser2013quasiparticle}%
  \BibitemOpen
  \bibfield  {author} {\bibinfo {author} {\bibfnamefont {F.}~\bibnamefont
  {H{\"u}ser}}, \bibinfo {author} {\bibfnamefont {T.}~\bibnamefont {Olsen}},\
  and\ \bibinfo {author} {\bibfnamefont {K.~S.}\ \bibnamefont {Thygesen}},\
  }\bibfield  {title} {\bibinfo {title} {Quasiparticle {GW} calculations for
  solids, molecules, and two-dimensional materials},\ }\href@noop {} {\bibfield
   {journal} {\bibinfo  {journal} {Physical Review B}\ }\textbf {\bibinfo
  {volume} {87}},\ \bibinfo {pages} {235132} (\bibinfo {year}
  {2013}{\natexlab{a}})}\BibitemShut {NoStop}%
\bibitem [{\citenamefont {Marsili}\ \emph {et~al.}(2017)\citenamefont
  {Marsili}, \citenamefont {Mosconi}, \citenamefont {De~Angelis},\ and\
  \citenamefont {Umari}}]{marsili2017large}%
  \BibitemOpen
  \bibfield  {author} {\bibinfo {author} {\bibfnamefont {M.}~\bibnamefont
  {Marsili}}, \bibinfo {author} {\bibfnamefont {E.}~\bibnamefont {Mosconi}},
  \bibinfo {author} {\bibfnamefont {F.}~\bibnamefont {De~Angelis}},\ and\
  \bibinfo {author} {\bibfnamefont {P.}~\bibnamefont {Umari}},\ }\bibfield
  {title} {\bibinfo {title} {Large-scale {$GW$--BSE} calculations with {$N^3$}
  scaling: Excitonic effects in dye-sensitized solar cells},\ }\href@noop {}
  {\bibfield  {journal} {\bibinfo  {journal} {Physical Review B}\ }\textbf
  {\bibinfo {volume} {95}},\ \bibinfo {pages} {075415} (\bibinfo {year}
  {2017})}\BibitemShut {NoStop}%
\bibitem [{\citenamefont {Vorwerk}\ \emph {et~al.}(2019)\citenamefont
  {Vorwerk}, \citenamefont {Aurich}, \citenamefont {Cocchi},\ and\
  \citenamefont {Draxl}}]{vorwerk2019bethe}%
  \BibitemOpen
  \bibfield  {author} {\bibinfo {author} {\bibfnamefont {C.}~\bibnamefont
  {Vorwerk}}, \bibinfo {author} {\bibfnamefont {B.}~\bibnamefont {Aurich}},
  \bibinfo {author} {\bibfnamefont {C.}~\bibnamefont {Cocchi}},\ and\ \bibinfo
  {author} {\bibfnamefont {C.}~\bibnamefont {Draxl}},\ }\bibfield  {title}
  {\bibinfo {title} {{Bethe--Salpeter} equation for absorption and scattering
  spectroscopy: Implementation in the {exciting} code},\ }\href
  {https://doi.org/10.1088/2516-1075/ab3123} {\bibfield  {journal} {\bibinfo
  {journal} {Electronic Structure}\ }\textbf {\bibinfo {volume} {1}},\ \bibinfo
  {pages} {037001} (\bibinfo {year} {2019})}\BibitemShut {NoStop}%
\bibitem [{\citenamefont {Deslippe}\ \emph {et~al.}(2012)\citenamefont
  {Deslippe}, \citenamefont {Samsonidze}, \citenamefont {Strubbe},
  \citenamefont {Jain}, \citenamefont {Cohen},\ and\ \citenamefont
  {Louie}}]{deslippe2012berkeleygw}%
  \BibitemOpen
  \bibfield  {author} {\bibinfo {author} {\bibfnamefont {J.}~\bibnamefont
  {Deslippe}}, \bibinfo {author} {\bibfnamefont {G.}~\bibnamefont
  {Samsonidze}}, \bibinfo {author} {\bibfnamefont {D.~A.}\ \bibnamefont
  {Strubbe}}, \bibinfo {author} {\bibfnamefont {M.}~\bibnamefont {Jain}},
  \bibinfo {author} {\bibfnamefont {M.~L.}\ \bibnamefont {Cohen}},\ and\
  \bibinfo {author} {\bibfnamefont {S.~G.}\ \bibnamefont {Louie}},\ }\bibfield
  {title} {\bibinfo {title} {{BerkeleyGW}: A massively parallel computer
  package for the calculation of the quasiparticle and optical properties of
  materials and nanostructures},\ }\href
  {https://doi.org/10.1016/j.cpc.2011.12.006} {\bibfield  {journal} {\bibinfo
  {journal} {Computer Physics Communications}\ }\textbf {\bibinfo {volume}
  {183}},\ \bibinfo {pages} {1269} (\bibinfo {year} {2012})}\BibitemShut
  {NoStop}%
\bibitem [{\citenamefont {Marini}\ \emph {et~al.}(2009)\citenamefont {Marini},
  \citenamefont {Hogan}, \citenamefont {Gr{\"u}ning},\ and\ \citenamefont
  {Varsano}}]{marini2009yambo}%
  \BibitemOpen
  \bibfield  {author} {\bibinfo {author} {\bibfnamefont {A.}~\bibnamefont
  {Marini}}, \bibinfo {author} {\bibfnamefont {C.}~\bibnamefont {Hogan}},
  \bibinfo {author} {\bibfnamefont {M.}~\bibnamefont {Gr{\"u}ning}},\ and\
  \bibinfo {author} {\bibfnamefont {D.}~\bibnamefont {Varsano}},\ }\bibfield
  {title} {\bibinfo {title} {Yambo: an ab initio tool for excited state
  calculations},\ }\href@noop {} {\bibfield  {journal} {\bibinfo  {journal}
  {Computer Physics Communications}\ }\textbf {\bibinfo {volume} {180}},\
  \bibinfo {pages} {1392} (\bibinfo {year} {2009})}\BibitemShut {NoStop}%
\bibitem [{\citenamefont {Sangalli}\ \emph {et~al.}(2019)\citenamefont
  {Sangalli}, \citenamefont {Ferretti}, \citenamefont {Miranda}, \citenamefont
  {Attaccalite}, \citenamefont {Marri}, \citenamefont {Cannuccia},
  \citenamefont {Melo}, \citenamefont {Marsili}, \citenamefont {Paleari},
  \citenamefont {Marrazzo} \emph {et~al.}}]{sangalli2019many}%
  \BibitemOpen
  \bibfield  {author} {\bibinfo {author} {\bibfnamefont {D.}~\bibnamefont
  {Sangalli}}, \bibinfo {author} {\bibfnamefont {A.}~\bibnamefont {Ferretti}},
  \bibinfo {author} {\bibfnamefont {H.}~\bibnamefont {Miranda}}, \bibinfo
  {author} {\bibfnamefont {C.}~\bibnamefont {Attaccalite}}, \bibinfo {author}
  {\bibfnamefont {I.}~\bibnamefont {Marri}}, \bibinfo {author} {\bibfnamefont
  {E.}~\bibnamefont {Cannuccia}}, \bibinfo {author} {\bibfnamefont
  {P.}~\bibnamefont {Melo}}, \bibinfo {author} {\bibfnamefont {M.}~\bibnamefont
  {Marsili}}, \bibinfo {author} {\bibfnamefont {F.}~\bibnamefont {Paleari}},
  \bibinfo {author} {\bibfnamefont {A.}~\bibnamefont {Marrazzo}}, \emph
  {et~al.},\ }\bibfield  {title} {\bibinfo {title} {Many-body perturbation
  theory calculations using the {Yambo} code},\ }\href@noop {} {\bibfield
  {journal} {\bibinfo  {journal} {Journal of Physics: Condensed Matter}\
  }\textbf {\bibinfo {volume} {31}},\ \bibinfo {pages} {325902} (\bibinfo
  {year} {2019})}\BibitemShut {NoStop}%
\bibitem [{\citenamefont {Schreiber}\ \emph {et~al.}(2008)\citenamefont
  {Schreiber}, \citenamefont {{Silva-Junior}}, \citenamefont {Sauer},\ and\
  \citenamefont {Thiel}}]{Schreiber2008}%
  \BibitemOpen
  \bibfield  {author} {\bibinfo {author} {\bibfnamefont {M.}~\bibnamefont
  {Schreiber}}, \bibinfo {author} {\bibfnamefont {M.~R.}\ \bibnamefont
  {{Silva-Junior}}}, \bibinfo {author} {\bibfnamefont {S.~P.~A.}\ \bibnamefont
  {Sauer}},\ and\ \bibinfo {author} {\bibfnamefont {W.}~\bibnamefont {Thiel}},\
  }\bibfield  {title} {\bibinfo {title} {Benchmarks for electronically excited
  states: {{CASPT2}}, {{CC2}}, {{CCSD}}, and {{CC3}}},\ }\href
  {https://doi.org/10.1063/1.2889385} {\bibfield  {journal} {\bibinfo
  {journal} {J. Chem. Phys.}\ }\textbf {\bibinfo {volume} {128}},\ \bibinfo
  {pages} {134110} (\bibinfo {year} {2008})}\BibitemShut {NoStop}%
\bibitem [{\citenamefont {Bruneval}\ \emph {et~al.}(2015)\citenamefont
  {Bruneval}, \citenamefont {Hamed},\ and\ \citenamefont
  {Neaton}}]{bruneval2015systematic}%
  \BibitemOpen
  \bibfield  {author} {\bibinfo {author} {\bibfnamefont {F.}~\bibnamefont
  {Bruneval}}, \bibinfo {author} {\bibfnamefont {S.~M.}\ \bibnamefont
  {Hamed}},\ and\ \bibinfo {author} {\bibfnamefont {J.~B.}\ \bibnamefont
  {Neaton}},\ }\bibfield  {title} {\bibinfo {title} {A systematic benchmark of
  the ab initio {Bethe-Salpeter} equation approach for low-lying optical
  excitations of small organic molecules},\ }\href
  {https://doi.org/10.1063/1.4922489} {\bibfield  {journal} {\bibinfo
  {journal} {The Journal of Chemical Physics}\ }\textbf {\bibinfo {volume}
  {142}},\ \bibinfo {pages} {244101} (\bibinfo {year} {2015})}\BibitemShut
  {NoStop}%
\bibitem [{\citenamefont {Jacquemin}\ \emph {et~al.}(2015)\citenamefont
  {Jacquemin}, \citenamefont {Duchemin},\ and\ \citenamefont
  {Blase}}]{jacquemin2015benchmarking}%
  \BibitemOpen
  \bibfield  {author} {\bibinfo {author} {\bibfnamefont {D.}~\bibnamefont
  {Jacquemin}}, \bibinfo {author} {\bibfnamefont {I.}~\bibnamefont
  {Duchemin}},\ and\ \bibinfo {author} {\bibfnamefont {X.}~\bibnamefont
  {Blase}},\ }\bibfield  {title} {\bibinfo {title} {Benchmarking the
  {Bethe--Salpeter} formalism on a standard organic molecular set},\ }\href
  {https://doi.org/10.1021/acs.jctc.5b00304} {\bibfield  {journal} {\bibinfo
  {journal} {Journal of Chemical Theory and Computation}\ }\textbf {\bibinfo
  {volume} {11}},\ \bibinfo {pages} {3290} (\bibinfo {year}
  {2015})}\BibitemShut {NoStop}%
\bibitem [{\citenamefont {Jacquemin}\ \emph {et~al.}(2016)\citenamefont
  {Jacquemin}, \citenamefont {Duchemin}, \citenamefont {Blondel},\ and\
  \citenamefont {Blase}}]{jacquemin2016assessment}%
  \BibitemOpen
  \bibfield  {author} {\bibinfo {author} {\bibfnamefont {D.}~\bibnamefont
  {Jacquemin}}, \bibinfo {author} {\bibfnamefont {I.}~\bibnamefont {Duchemin}},
  \bibinfo {author} {\bibfnamefont {A.}~\bibnamefont {Blondel}},\ and\ \bibinfo
  {author} {\bibfnamefont {X.}~\bibnamefont {Blase}},\ }\bibfield  {title}
  {\bibinfo {title} {Assessment of the accuracy of the {Bethe--Salpeter}
  ({BSE/GW}) oscillator strengths},\ }\href@noop {} {\bibfield  {journal}
  {\bibinfo  {journal} {Journal of Chemical Theory and Computation}\ }\textbf
  {\bibinfo {volume} {12}},\ \bibinfo {pages} {3969} (\bibinfo {year}
  {2016})}\BibitemShut {NoStop}%
\bibitem [{\citenamefont {Jacquemin}\ \emph {et~al.}(2017)\citenamefont
  {Jacquemin}, \citenamefont {Duchemin},\ and\ \citenamefont
  {Blase}}]{jacquemin2017jctc}%
  \BibitemOpen
  \bibfield  {author} {\bibinfo {author} {\bibfnamefont {D.}~\bibnamefont
  {Jacquemin}}, \bibinfo {author} {\bibfnamefont {I.}~\bibnamefont
  {Duchemin}},\ and\ \bibinfo {author} {\bibfnamefont {X.}~\bibnamefont
  {Blase}},\ }\bibfield  {title} {\bibinfo {title} {Is the {Bethe--Salpeter}
  formalism accurate for excitation energies? comparisons with {TD-DFT},
  {CASPT2}, and {EOM-CCSD}},\ }\href
  {https://doi.org/10.1021/acs.jpclett.7b00381} {\bibfield  {journal} {\bibinfo
   {journal} {The Journal of Physical Chemistry Letters}\ }\textbf {\bibinfo
  {volume} {8}},\ \bibinfo {pages} {1524} (\bibinfo {year} {2017})}\BibitemShut
  {NoStop}%
\bibitem [{\citenamefont {Loos}\ \emph {et~al.}(2020)\citenamefont {Loos},
  \citenamefont {Scemama},\ and\ \citenamefont {Jacquemin}}]{loos2020quest}%
  \BibitemOpen
  \bibfield  {author} {\bibinfo {author} {\bibfnamefont {P.-F.}\ \bibnamefont
  {Loos}}, \bibinfo {author} {\bibfnamefont {A.}~\bibnamefont {Scemama}},\ and\
  \bibinfo {author} {\bibfnamefont {D.}~\bibnamefont {Jacquemin}},\ }\bibfield
  {title} {\bibinfo {title} {The quest for highly accurate excitation energies:
  A computational perspective},\ }\href
  {https://doi.org/10.1021/acs.jpclett.0c00014} {\bibfield  {journal} {\bibinfo
   {journal} {J. Phys. Chem. Lett.}\ }\textbf {\bibinfo {volume} {11}},\
  \bibinfo {pages} {2374} (\bibinfo {year} {2020})}\BibitemShut {NoStop}%
\bibitem [{\citenamefont {V{\'e}ril}\ \emph {et~al.}(2021)\citenamefont
  {V{\'e}ril}, \citenamefont {Scemama}, \citenamefont {Caffarel}, \citenamefont
  {Lipparini}, \citenamefont {Boggio-Pasqua}, \citenamefont {Jacquemin},\ and\
  \citenamefont {Loos}}]{veril2021questdb}%
  \BibitemOpen
  \bibfield  {author} {\bibinfo {author} {\bibfnamefont {M.}~\bibnamefont
  {V{\'e}ril}}, \bibinfo {author} {\bibfnamefont {A.}~\bibnamefont {Scemama}},
  \bibinfo {author} {\bibfnamefont {M.}~\bibnamefont {Caffarel}}, \bibinfo
  {author} {\bibfnamefont {F.}~\bibnamefont {Lipparini}}, \bibinfo {author}
  {\bibfnamefont {M.}~\bibnamefont {Boggio-Pasqua}}, \bibinfo {author}
  {\bibfnamefont {D.}~\bibnamefont {Jacquemin}},\ and\ \bibinfo {author}
  {\bibfnamefont {P.-F.}\ \bibnamefont {Loos}},\ }\bibfield  {title} {\bibinfo
  {title} {{QUESTDB}: A database of highly accurate excitation energies for the
  electronic structure community},\ }\href {https://doi.org/10.1002/wcms.1517}
  {\bibfield  {journal} {\bibinfo  {journal} {WIREs Comput. Mol. Sci.}\
  }\textbf {\bibinfo {volume} {11}},\ \bibinfo {pages} {e1517} (\bibinfo {year}
  {2021})}\BibitemShut {NoStop}%
\bibitem [{\citenamefont {Loos}\ \emph {et~al.}(2021)\citenamefont {Loos},
  \citenamefont {Comin}, \citenamefont {Blase},\ and\ \citenamefont
  {Jacquemin}}]{loos2021ct}%
  \BibitemOpen
  \bibfield  {author} {\bibinfo {author} {\bibfnamefont {P.-F.}\ \bibnamefont
  {Loos}}, \bibinfo {author} {\bibfnamefont {M.}~\bibnamefont {Comin}},
  \bibinfo {author} {\bibfnamefont {X.}~\bibnamefont {Blase}},\ and\ \bibinfo
  {author} {\bibfnamefont {D.}~\bibnamefont {Jacquemin}},\ }\bibfield  {title}
  {\bibinfo {title} {Reference energies for intramolecular charge-transfer
  excitations},\ }\href {https://doi.org/10.1021/acs.jctc.1c00226} {\bibfield
  {journal} {\bibinfo  {journal} {Journal of Chemical Theory and Computation}\
  }\textbf {\bibinfo {volume} {17}},\ \bibinfo {pages} {3666} (\bibinfo {year}
  {2021})}\BibitemShut {NoStop}%
\bibitem [{\citenamefont {Waide}\ and\ \citenamefont
  {Patterson}(2024)}]{waide2024excited}%
  \BibitemOpen
  \bibfield  {author} {\bibinfo {author} {\bibfnamefont {D.~T.}\ \bibnamefont
  {Waide}}\ and\ \bibinfo {author} {\bibfnamefont {C.~H.}\ \bibnamefont
  {Patterson}},\ }\bibfield  {title} {\bibinfo {title} {Excited states from
  {GW}/{BSE} and {Hartree}--{Fock} theory: Effects of polarizability and
  transition type on accuracy of excited state energies},\ }\href
  {https://doi.org/10.1063/5.0236385} {\bibfield  {journal} {\bibinfo
  {journal} {The Journal of Chemical Physics}\ }\textbf {\bibinfo {volume}
  {161}},\ \bibinfo {pages} {224108} (\bibinfo {year} {2024})}\BibitemShut
  {NoStop}%
\bibitem [{\citenamefont {Faber}\ \emph {et~al.}(2014)\citenamefont {Faber},
  \citenamefont {Boulanger}, \citenamefont {Attaccalite}, \citenamefont
  {Duchemin},\ and\ \citenamefont {Blase}}]{faber2014excited}%
  \BibitemOpen
  \bibfield  {author} {\bibinfo {author} {\bibfnamefont {C.}~\bibnamefont
  {Faber}}, \bibinfo {author} {\bibfnamefont {P.}~\bibnamefont {Boulanger}},
  \bibinfo {author} {\bibfnamefont {C.}~\bibnamefont {Attaccalite}}, \bibinfo
  {author} {\bibfnamefont {I.}~\bibnamefont {Duchemin}},\ and\ \bibinfo
  {author} {\bibfnamefont {X.}~\bibnamefont {Blase}},\ }\bibfield  {title}
  {\bibinfo {title} {Excited states properties of organic molecules: From
  density functional theory to the {GW} and {Bethe--Salpeter} {Green's}
  function formalisms},\ }\href@noop {} {\bibfield  {journal} {\bibinfo
  {journal} {Philosophical Transactions of the Royal Society A: Mathematical,
  Physical and Engineering Sciences}\ }\textbf {\bibinfo {volume} {372}},\
  \bibinfo {pages} {20130271} (\bibinfo {year} {2014})}\BibitemShut {NoStop}%
\bibitem [{\citenamefont {Blase}\ \emph {et~al.}(2018)\citenamefont {Blase},
  \citenamefont {Duchemin},\ and\ \citenamefont {Jacquemin}}]{blase2018bethe}%
  \BibitemOpen
  \bibfield  {author} {\bibinfo {author} {\bibfnamefont {X.}~\bibnamefont
  {Blase}}, \bibinfo {author} {\bibfnamefont {I.}~\bibnamefont {Duchemin}},\
  and\ \bibinfo {author} {\bibfnamefont {D.}~\bibnamefont {Jacquemin}},\
  }\bibfield  {title} {\bibinfo {title} {The {Bethe--Salpeter} equation in
  chemistry: relations with {TD-DFT}, applications and challenges},\
  }\href@noop {} {\bibfield  {journal} {\bibinfo  {journal} {Chemical Society
  Reviews}\ }\textbf {\bibinfo {volume} {47}},\ \bibinfo {pages} {1022}
  (\bibinfo {year} {2018})}\BibitemShut {NoStop}%
\bibitem [{\citenamefont {Casida}(1995)}]{casida1995time}%
  \BibitemOpen
  \bibfield  {author} {\bibinfo {author} {\bibfnamefont {M.~E.}\ \bibnamefont
  {Casida}},\ }\bibfield  {title} {\bibinfo {title} {Time-dependent density
  functional response theory for molecules},\ }in\ \href@noop {} {\emph
  {\bibinfo {booktitle} {Recent Advances In Density Functional Methods: (Part
  I)}}}\ (\bibinfo  {publisher} {World Scientific},\ \bibinfo {year} {1995})\
  pp.\ \bibinfo {pages} {155--192}\BibitemShut {NoStop}%
\bibitem [{\citenamefont {Ullrich}(2011)}]{ullrich2011time}%
  \BibitemOpen
  \bibfield  {author} {\bibinfo {author} {\bibfnamefont {C.~A.}\ \bibnamefont
  {Ullrich}},\ }\href@noop {} {\emph {\bibinfo {title} {Time-dependent
  density-functional theory: concepts and applications}}}\ (\bibinfo
  {publisher} {OUP Oxford},\ \bibinfo {year} {2011})\ pp.\ \bibinfo {pages}
  {124--132}\BibitemShut {NoStop}%
\bibitem [{\citenamefont {Bartlett}(2012)}]{bartlett2012coupled}%
  \BibitemOpen
  \bibfield  {author} {\bibinfo {author} {\bibfnamefont {R.~J.}\ \bibnamefont
  {Bartlett}},\ }\bibfield  {title} {\bibinfo {title} {Coupled-cluster theory
  and its equation-of-motion extensions},\ }\href@noop {} {\bibfield  {journal}
  {\bibinfo  {journal} {Wiley Interdisciplinary Reviews: Computational
  Molecular Science}\ }\textbf {\bibinfo {volume} {2}},\ \bibinfo {pages} {126}
  (\bibinfo {year} {2012})}\BibitemShut {NoStop}%
\bibitem [{\citenamefont {Krylov}(2008)}]{krylov2008equation}%
  \BibitemOpen
  \bibfield  {author} {\bibinfo {author} {\bibfnamefont {A.~I.}\ \bibnamefont
  {Krylov}},\ }\bibfield  {title} {\bibinfo {title} {Equation-of-motion
  coupled-cluster methods for open-shell and electronically excited species:
  The hitchhiker's guide to {Fock} space},\ }\href@noop {} {\bibfield
  {journal} {\bibinfo  {journal} {Annu. Rev. Phys. Chem.}\ }\textbf {\bibinfo
  {volume} {59}},\ \bibinfo {pages} {433} (\bibinfo {year} {2008})}\BibitemShut
  {NoStop}%
\bibitem [{\citenamefont {Wang}\ and\ \citenamefont
  {Berkelbach}(2021)}]{wang2021absorption}%
  \BibitemOpen
  \bibfield  {author} {\bibinfo {author} {\bibfnamefont {X.}~\bibnamefont
  {Wang}}\ and\ \bibinfo {author} {\bibfnamefont {T.~C.}\ \bibnamefont
  {Berkelbach}},\ }\bibfield  {title} {\bibinfo {title} {Absorption spectra of
  solids from periodic equation-of-motion coupled-cluster theory},\ }\href
  {https://doi.org/10.1021/acs.jctc.1c00692} {\bibfield  {journal} {\bibinfo
  {journal} {Journal of Chemical Theory and Computation}\ }\textbf {\bibinfo
  {volume} {17}},\ \bibinfo {pages} {6387} (\bibinfo {year}
  {2021})}\BibitemShut {NoStop}%
\bibitem [{\citenamefont {Vo}\ \emph {et~al.}(2024)\citenamefont {Vo},
  \citenamefont {Wang},\ and\ \citenamefont {Berkelbach}}]{vo2024performance}%
  \BibitemOpen
  \bibfield  {author} {\bibinfo {author} {\bibfnamefont {E.~A.}\ \bibnamefont
  {Vo}}, \bibinfo {author} {\bibfnamefont {X.}~\bibnamefont {Wang}},\ and\
  \bibinfo {author} {\bibfnamefont {T.~C.}\ \bibnamefont {Berkelbach}},\
  }\bibfield  {title} {\bibinfo {title} {Performance of periodic {EOM-CCSD} for
  bandgaps of inorganic semiconductors and insulators},\ }\href
  {https://doi.org/10.1063/5.0187856} {\bibfield  {journal} {\bibinfo
  {journal} {The Journal of Chemical Physics}\ }\textbf {\bibinfo {volume}
  {160}},\ \bibinfo {pages} {044106} (\bibinfo {year} {2024})}\BibitemShut
  {NoStop}%
\bibitem [{\citenamefont {Jensen}\ \emph {et~al.}(2017)\citenamefont {Jensen},
  \citenamefont {Saha}, \citenamefont {Flores-Livas}, \citenamefont {Huhn},
  \citenamefont {Blum}, \citenamefont {Goedecker},\ and\ \citenamefont
  {Frediani}}]{basis_comp}%
  \BibitemOpen
  \bibfield  {author} {\bibinfo {author} {\bibfnamefont {S.~R.}\ \bibnamefont
  {Jensen}}, \bibinfo {author} {\bibfnamefont {S.}~\bibnamefont {Saha}},
  \bibinfo {author} {\bibfnamefont {J.~A.}\ \bibnamefont {Flores-Livas}},
  \bibinfo {author} {\bibfnamefont {W.}~\bibnamefont {Huhn}}, \bibinfo {author}
  {\bibfnamefont {V.}~\bibnamefont {Blum}}, \bibinfo {author} {\bibfnamefont
  {S.}~\bibnamefont {Goedecker}},\ and\ \bibinfo {author} {\bibfnamefont
  {L.}~\bibnamefont {Frediani}},\ }\bibfield  {title} {\bibinfo {title} {The
  elephant in the room of density functional theory calculations},\ }\href
  {https://doi.org/10.1021/acs.jpclett.7b00255} {\bibfield  {journal} {\bibinfo
   {journal} {The Journal of Physical Chemistry Letters}\ }\textbf {\bibinfo
  {volume} {8}},\ \bibinfo {pages} {1449} (\bibinfo {year} {2017})},\ \Eprint
  {https://arxiv.org/abs/https://doi.org/10.1021/acs.jpclett.7b00255}
  {https://doi.org/10.1021/acs.jpclett.7b00255} \BibitemShut {NoStop}%
\bibitem [{\citenamefont {Blase}\ \emph {et~al.}(2011)\citenamefont {Blase},
  \citenamefont {Attaccalite},\ and\ \citenamefont {Olevano}}]{blase2011first}%
  \BibitemOpen
  \bibfield  {author} {\bibinfo {author} {\bibfnamefont {X.}~\bibnamefont
  {Blase}}, \bibinfo {author} {\bibfnamefont {C.}~\bibnamefont {Attaccalite}},\
  and\ \bibinfo {author} {\bibfnamefont {V.}~\bibnamefont {Olevano}},\
  }\bibfield  {title} {\bibinfo {title} {First-principles {GW} calculations for
  fullerenes, porphyrins, phtalocyanine, and other molecules of interest for
  organic photovoltaic applications},\ }\href@noop {} {\bibfield  {journal}
  {\bibinfo  {journal} {Physical Review B}\ }\textbf {\bibinfo {volume} {83}},\
  \bibinfo {pages} {115103} (\bibinfo {year} {2011})}\BibitemShut {NoStop}%
\bibitem [{\citenamefont {Faber}\ \emph {et~al.}(2012)\citenamefont {Faber},
  \citenamefont {Duchemin}, \citenamefont {Deutsch}, \citenamefont
  {Attaccalite}, \citenamefont {Olevano},\ and\ \citenamefont
  {Blase}}]{faber2012electron}%
  \BibitemOpen
  \bibfield  {author} {\bibinfo {author} {\bibfnamefont {C.}~\bibnamefont
  {Faber}}, \bibinfo {author} {\bibfnamefont {I.}~\bibnamefont {Duchemin}},
  \bibinfo {author} {\bibfnamefont {T.}~\bibnamefont {Deutsch}}, \bibinfo
  {author} {\bibfnamefont {C.}~\bibnamefont {Attaccalite}}, \bibinfo {author}
  {\bibfnamefont {V.}~\bibnamefont {Olevano}},\ and\ \bibinfo {author}
  {\bibfnamefont {X.}~\bibnamefont {Blase}},\ }\bibfield  {title} {\bibinfo
  {title} {Electron--phonon coupling and charge-transfer excitations in organic
  systems from many-body perturbation theory: The {Fiesta} code, an efficient
  {Gaussian}-basis implementation of the {GW} and {Bethe--Salpeter}
  formalisms},\ }\href@noop {} {\bibfield  {journal} {\bibinfo  {journal}
  {Journal of Materials Science}\ }\textbf {\bibinfo {volume} {47}},\ \bibinfo
  {pages} {7472} (\bibinfo {year} {2012})}\BibitemShut {NoStop}%
\bibitem [{\citenamefont {Graml}\ and\ \citenamefont
  {Wilhelm}(2026)}]{graml2026optical}%
  \BibitemOpen
  \bibfield  {author} {\bibinfo {author} {\bibfnamefont {M.}~\bibnamefont
  {Graml}}\ and\ \bibinfo {author} {\bibfnamefont {J.}~\bibnamefont
  {Wilhelm}},\ }\bibfield  {title} {\bibinfo {title} {Optical excitations in
  nanographenes from the {Bethe--Salpeter} equation and time-dependent density
  functional theory: Absorption spectra and spatial descriptors},\ }\href
  {https://doi.org/10.1103/38k2-d55h} {\bibfield  {journal} {\bibinfo
  {journal} {Physical Review B}\ }\textbf {\bibinfo {volume} {113}},\ \bibinfo
  {pages} {205152} (\bibinfo {year} {2026})}\BibitemShut {NoStop}%
\bibitem [{\citenamefont {Holzer}\ and\ \citenamefont
  {Klopper}(2019)}]{holzer2019ionized}%
  \BibitemOpen
  \bibfield  {author} {\bibinfo {author} {\bibfnamefont {C.}~\bibnamefont
  {Holzer}}\ and\ \bibinfo {author} {\bibfnamefont {W.}~\bibnamefont
  {Klopper}},\ }\bibfield  {title} {\bibinfo {title} {Ionized,
  electron-attached, and excited states of molecular systems with spin--orbit
  coupling: Two-component {GW} and {Bethe}--{Salpeter} implementations},\
  }\href {https://doi.org/10.1063/1.5094244} {\bibfield  {journal} {\bibinfo
  {journal} {The Journal of Chemical Physics}\ }\textbf {\bibinfo {volume}
  {150}},\ \bibinfo {pages} {204116} (\bibinfo {year} {2019})}\BibitemShut
  {NoStop}%
\bibitem [{\citenamefont {Krause}\ and\ \citenamefont
  {Klopper}(2017)}]{krause2017implementation}%
  \BibitemOpen
  \bibfield  {author} {\bibinfo {author} {\bibfnamefont {K.}~\bibnamefont
  {Krause}}\ and\ \bibinfo {author} {\bibfnamefont {W.}~\bibnamefont
  {Klopper}},\ }\bibfield  {title} {\bibinfo {title} {Implementation of the
  {Bethe--Salpeter} equation in the {TURBOMOLE} program},\ }\href
  {https://doi.org/10.1002/jcc.24688} {\bibfield  {journal} {\bibinfo
  {journal} {Journal of Computational Chemistry}\ }\textbf {\bibinfo {volume}
  {38}},\ \bibinfo {pages} {383} (\bibinfo {year} {2017})}\BibitemShut
  {NoStop}%
\bibitem [{\citenamefont {F{\"o}rster}\ and\ \citenamefont
  {Visscher}(2020)}]{forster2020low}%
  \BibitemOpen
  \bibfield  {author} {\bibinfo {author} {\bibfnamefont {A.}~\bibnamefont
  {F{\"o}rster}}\ and\ \bibinfo {author} {\bibfnamefont {L.}~\bibnamefont
  {Visscher}},\ }\bibfield  {title} {\bibinfo {title} {Low-order scaling
  {$G_0W_0$} by pair atomic density fitting},\ }\href@noop {} {\bibfield
  {journal} {\bibinfo  {journal} {Journal of Chemical Theory and Computation}\
  }\textbf {\bibinfo {volume} {16}},\ \bibinfo {pages} {7381} (\bibinfo {year}
  {2020})}\BibitemShut {NoStop}%
\bibitem [{\citenamefont {F{\"o}rster}\ and\ \citenamefont
  {Visscher}(2022)}]{forster2022quasiparticle}%
  \BibitemOpen
  \bibfield  {author} {\bibinfo {author} {\bibfnamefont {A.}~\bibnamefont
  {F{\"o}rster}}\ and\ \bibinfo {author} {\bibfnamefont {L.}~\bibnamefont
  {Visscher}},\ }\bibfield  {title} {\bibinfo {title} {Quasiparticle
  self-consistent {GW}-{Bethe--Salpeter} equation calculations for large
  chromophoric systems},\ }\href@noop {} {\bibfield  {journal} {\bibinfo
  {journal} {Journal of Chemical Theory and Computation}\ }\textbf {\bibinfo
  {volume} {18}},\ \bibinfo {pages} {6779} (\bibinfo {year}
  {2022})}\BibitemShut {NoStop}%
\bibitem [{\citenamefont {Blum}\ \emph {et~al.}(2009)\citenamefont {Blum},
  \citenamefont {Gehrke}, \citenamefont {Hanke}, \citenamefont {Havu},
  \citenamefont {Havu}, \citenamefont {Ren}, \citenamefont {Reuter},\ and\
  \citenamefont {Scheffler}}]{blum2009ab}%
  \BibitemOpen
  \bibfield  {author} {\bibinfo {author} {\bibfnamefont {V.}~\bibnamefont
  {Blum}}, \bibinfo {author} {\bibfnamefont {R.}~\bibnamefont {Gehrke}},
  \bibinfo {author} {\bibfnamefont {F.}~\bibnamefont {Hanke}}, \bibinfo
  {author} {\bibfnamefont {P.}~\bibnamefont {Havu}}, \bibinfo {author}
  {\bibfnamefont {V.}~\bibnamefont {Havu}}, \bibinfo {author} {\bibfnamefont
  {X.}~\bibnamefont {Ren}}, \bibinfo {author} {\bibfnamefont {K.}~\bibnamefont
  {Reuter}},\ and\ \bibinfo {author} {\bibfnamefont {M.}~\bibnamefont
  {Scheffler}},\ }\bibfield  {title} {\bibinfo {title} {Ab initio molecular
  simulations with numeric atom-centered orbitals},\ }\href
  {https://doi.org/10.1016/j.cpc.2009.06.022} {\bibfield  {journal} {\bibinfo
  {journal} {Comput. Phys. Commun.}\ }\textbf {\bibinfo {volume} {180}},\
  \bibinfo {pages} {2175} (\bibinfo {year} {2009})}\BibitemShut {NoStop}%
\bibitem [{\citenamefont {Havu}\ \emph {et~al.}(2009)\citenamefont {Havu},
  \citenamefont {Blum}, \citenamefont {Havu},\ and\ \citenamefont
  {Scheffler}}]{havu2009efficient}%
  \BibitemOpen
  \bibfield  {author} {\bibinfo {author} {\bibfnamefont {V.}~\bibnamefont
  {Havu}}, \bibinfo {author} {\bibfnamefont {V.}~\bibnamefont {Blum}}, \bibinfo
  {author} {\bibfnamefont {P.}~\bibnamefont {Havu}},\ and\ \bibinfo {author}
  {\bibfnamefont {M.}~\bibnamefont {Scheffler}},\ }\bibfield  {title} {\bibinfo
  {title} {Efficient ${O}({N})$ integration for all-electron electronic
  structure calculation using numeric basis functions},\ }\href
  {https://doi.org/10.1016/j.jcp.2009.08.008} {\bibfield  {journal} {\bibinfo
  {journal} {J. Comput. Phys.}\ }\textbf {\bibinfo {volume} {228}},\ \bibinfo
  {pages} {8367} (\bibinfo {year} {2009})}\BibitemShut {NoStop}%
\bibitem [{\citenamefont {Ren}\ \emph {et~al.}(2021)\citenamefont {Ren},
  \citenamefont {Merz}, \citenamefont {Jiang}, \citenamefont {Yao},
  \citenamefont {Rampp}, \citenamefont {Lederer}, \citenamefont {Blum},\ and\
  \citenamefont {Scheffler}}]{ren2021all}%
  \BibitemOpen
  \bibfield  {author} {\bibinfo {author} {\bibfnamefont {X.}~\bibnamefont
  {Ren}}, \bibinfo {author} {\bibfnamefont {F.}~\bibnamefont {Merz}}, \bibinfo
  {author} {\bibfnamefont {H.}~\bibnamefont {Jiang}}, \bibinfo {author}
  {\bibfnamefont {Y.}~\bibnamefont {Yao}}, \bibinfo {author} {\bibfnamefont
  {M.}~\bibnamefont {Rampp}}, \bibinfo {author} {\bibfnamefont
  {H.}~\bibnamefont {Lederer}}, \bibinfo {author} {\bibfnamefont
  {V.}~\bibnamefont {Blum}},\ and\ \bibinfo {author} {\bibfnamefont
  {M.}~\bibnamefont {Scheffler}},\ }\bibfield  {title} {\bibinfo {title}
  {All-electron periodic {$G_0W_0$} implementation with numerical atomic
  orbital basis functions: Algorithm and benchmarks},\ }\href
  {https://doi.org/10.1103/PhysRevMaterials.5.013807} {\bibfield  {journal}
  {\bibinfo  {journal} {Physical Review Materials}\ }\textbf {\bibinfo {volume}
  {5}},\ \bibinfo {pages} {013807} (\bibinfo {year} {2021})}\BibitemShut
  {NoStop}%
\bibitem [{\citenamefont {Wilhelm}\ and\ \citenamefont
  {Hutter}(2017)}]{wilhelm2017periodic}%
  \BibitemOpen
  \bibfield  {author} {\bibinfo {author} {\bibfnamefont {J.}~\bibnamefont
  {Wilhelm}}\ and\ \bibinfo {author} {\bibfnamefont {J.}~\bibnamefont
  {Hutter}},\ }\bibfield  {title} {\bibinfo {title} {Periodic {GW} calculations
  in the {Gaussian} and plane-waves scheme},\ }\href@noop {} {\bibfield
  {journal} {\bibinfo  {journal} {Physical Review B}\ }\textbf {\bibinfo
  {volume} {95}},\ \bibinfo {pages} {235123} (\bibinfo {year}
  {2017})}\BibitemShut {NoStop}%
\bibitem [{\citenamefont {Zhu}\ and\ \citenamefont {Chan}(2021)}]{zhu2021all}%
  \BibitemOpen
  \bibfield  {author} {\bibinfo {author} {\bibfnamefont {T.}~\bibnamefont
  {Zhu}}\ and\ \bibinfo {author} {\bibfnamefont {G.~K.-L.}\ \bibnamefont
  {Chan}},\ }\bibfield  {title} {\bibinfo {title} {All-electron
  {Gaussian}-based {$G_0W_0$} for valence and core excitation energies of
  periodic systems},\ }\href@noop {} {\bibfield  {journal} {\bibinfo  {journal}
  {Journal of Chemical Theory and Computation}\ }\textbf {\bibinfo {volume}
  {17}},\ \bibinfo {pages} {727} (\bibinfo {year} {2021})}\BibitemShut
  {NoStop}%
\bibitem [{\citenamefont {Lei}\ and\ \citenamefont
  {Zhu}(2022)}]{lei2022gaussian}%
  \BibitemOpen
  \bibfield  {author} {\bibinfo {author} {\bibfnamefont {J.}~\bibnamefont
  {Lei}}\ and\ \bibinfo {author} {\bibfnamefont {T.}~\bibnamefont {Zhu}},\
  }\bibfield  {title} {\bibinfo {title} {{Gaussian}-based quasiparticle
  self-consistent {GW} for periodic systems},\ }\href@noop {} {\bibfield
  {journal} {\bibinfo  {journal} {The Journal of Chemical Physics}\ }\textbf
  {\bibinfo {volume} {157}},\ \bibinfo {pages} {214114} (\bibinfo {year}
  {2022})}\BibitemShut {NoStop}%
\bibitem [{\citenamefont {Yeh}\ \emph {et~al.}(2022)\citenamefont {Yeh},
  \citenamefont {Iskakov}, \citenamefont {Zgid},\ and\ \citenamefont
  {Gull}}]{yeh2022fully}%
  \BibitemOpen
  \bibfield  {author} {\bibinfo {author} {\bibfnamefont {C.-N.}\ \bibnamefont
  {Yeh}}, \bibinfo {author} {\bibfnamefont {S.}~\bibnamefont {Iskakov}},
  \bibinfo {author} {\bibfnamefont {D.}~\bibnamefont {Zgid}},\ and\ \bibinfo
  {author} {\bibfnamefont {E.}~\bibnamefont {Gull}},\ }\bibfield  {title}
  {\bibinfo {title} {Fully self-consistent finite-temperature {GW} in
  {Gaussian} {Bloch} orbitals for solids},\ }\href
  {https://doi.org/10.1103/PhysRevB.106.235104} {\bibfield  {journal} {\bibinfo
   {journal} {Physical Review B}\ }\textbf {\bibinfo {volume} {106}},\ \bibinfo
  {pages} {235104} (\bibinfo {year} {2022})}\BibitemShut {NoStop}%
\bibitem [{\citenamefont {Graml}\ \emph {et~al.}(2024)\citenamefont {Graml},
  \citenamefont {Zollner}, \citenamefont {Hernang{\'o}mez-P{\'e}rez},
  \citenamefont {Faria~Junior},\ and\ \citenamefont {Wilhelm}}]{graml2024low}%
  \BibitemOpen
  \bibfield  {author} {\bibinfo {author} {\bibfnamefont {M.}~\bibnamefont
  {Graml}}, \bibinfo {author} {\bibfnamefont {K.}~\bibnamefont {Zollner}},
  \bibinfo {author} {\bibfnamefont {D.}~\bibnamefont
  {Hernang{\'o}mez-P{\'e}rez}}, \bibinfo {author} {\bibfnamefont {P.~E.}\
  \bibnamefont {Faria~Junior}},\ and\ \bibinfo {author} {\bibfnamefont
  {J.}~\bibnamefont {Wilhelm}},\ }\bibfield  {title} {\bibinfo {title}
  {Low-scaling {$GW$} algorithm applied to twisted transition-metal
  dichalcogenide heterobilayers},\ }\href
  {https://doi.org/10.1021/acs.jctc.3c01230} {\bibfield  {journal} {\bibinfo
  {journal} {Journal of Chemical Theory and Computation}\ }\textbf {\bibinfo
  {volume} {20}},\ \bibinfo {pages} {2202} (\bibinfo {year}
  {2024})}\BibitemShut {NoStop}%
\bibitem [{\citenamefont {Kohn}(1999)}]{nobel_kohn}%
  \BibitemOpen
  \bibfield  {author} {\bibinfo {author} {\bibfnamefont {W.}~\bibnamefont
  {Kohn}},\ }\bibfield  {title} {\bibinfo {title} {{Nobel} lecture: Electronic
  structure of matter---wave functions and density functionals},\ }\href
  {https://doi.org/10.1103/RevModPhys.71.1253} {\bibfield  {journal} {\bibinfo
  {journal} {Rev. Mod. Phys.}\ }\textbf {\bibinfo {volume} {71}},\ \bibinfo
  {pages} {1253} (\bibinfo {year} {1999})}\BibitemShut {NoStop}%
\bibitem [{\citenamefont {Martin}\ \emph {et~al.}(2016)\citenamefont {Martin},
  \citenamefont {Reining},\ and\ \citenamefont
  {Ceperley}}]{martin2016interacting}%
  \BibitemOpen
  \bibfield  {author} {\bibinfo {author} {\bibfnamefont {R.~M.}\ \bibnamefont
  {Martin}}, \bibinfo {author} {\bibfnamefont {L.}~\bibnamefont {Reining}},\
  and\ \bibinfo {author} {\bibfnamefont {D.~M.}\ \bibnamefont {Ceperley}},\
  }\href@noop {} {\emph {\bibinfo {title} {Interacting electrons}}}\ (\bibinfo
  {publisher} {Cambridge University Press},\ \bibinfo {year} {2016})\ pp.\
  \bibinfo {pages} {345--388}\BibitemShut {NoStop}%
\bibitem [{\citenamefont {Reining}(2018)}]{reining2018gw}%
  \BibitemOpen
  \bibfield  {author} {\bibinfo {author} {\bibfnamefont {L.}~\bibnamefont
  {Reining}},\ }\bibfield  {title} {\bibinfo {title} {The {GW} approximation:
  content, successes and limitations},\ }\href@noop {} {\bibfield  {journal}
  {\bibinfo  {journal} {Wiley Interdisciplinary Reviews: Computational
  Molecular Science}\ }\textbf {\bibinfo {volume} {8}},\ \bibinfo {pages}
  {e1344} (\bibinfo {year} {2018})}\BibitemShut {NoStop}%
\bibitem [{\citenamefont {Hedin}(1965)}]{hedin1965new}%
  \BibitemOpen
  \bibfield  {author} {\bibinfo {author} {\bibfnamefont {L.}~\bibnamefont
  {Hedin}},\ }\bibfield  {title} {\bibinfo {title} {New method for calculating
  the one-particle {Green's} function with application to the electron-gas
  problem},\ }\href@noop {} {\bibfield  {journal} {\bibinfo  {journal}
  {Physical Review}\ }\textbf {\bibinfo {volume} {139}},\ \bibinfo {pages}
  {A796} (\bibinfo {year} {1965})}\BibitemShut {NoStop}%
\bibitem [{\citenamefont {Aryasetiawan}\ and\ \citenamefont
  {Gunnarsson}(1998)}]{aryasetiawan1998gw}%
  \BibitemOpen
  \bibfield  {author} {\bibinfo {author} {\bibfnamefont {F.}~\bibnamefont
  {Aryasetiawan}}\ and\ \bibinfo {author} {\bibfnamefont {O.}~\bibnamefont
  {Gunnarsson}},\ }\bibfield  {title} {\bibinfo {title} {The {GW} method},\
  }\href {https://doi.org/10.1088/0034-4885/61/3/002} {\bibfield  {journal}
  {\bibinfo  {journal} {Rep. Prog. Phys.}\ }\textbf {\bibinfo {volume} {61}},\
  \bibinfo {pages} {237} (\bibinfo {year} {1998})}\BibitemShut {NoStop}%
\bibitem [{\citenamefont {Vidberg}\ and\ \citenamefont
  {Serene}(1977)}]{vidberg1977solving}%
  \BibitemOpen
  \bibfield  {author} {\bibinfo {author} {\bibfnamefont {H.}~\bibnamefont
  {Vidberg}}\ and\ \bibinfo {author} {\bibfnamefont {J.}~\bibnamefont
  {Serene}},\ }\bibfield  {title} {\bibinfo {title} {Solving the {Eliashberg}
  equations by means of {$N$}-point {Pad{\'e}} approximants},\ }\href@noop {}
  {\bibfield  {journal} {\bibinfo  {journal} {Journal of Low Temperature
  Physics}\ }\textbf {\bibinfo {volume} {29}},\ \bibinfo {pages} {179}
  (\bibinfo {year} {1977})}\BibitemShut {NoStop}%
\bibitem [{\citenamefont {Panad{\'e}s-Barrueta}\ and\ \citenamefont
  {Golze}(2023)}]{panades2023accelerating}%
  \BibitemOpen
  \bibfield  {author} {\bibinfo {author} {\bibfnamefont {R.~L.}\ \bibnamefont
  {Panad{\'e}s-Barrueta}}\ and\ \bibinfo {author} {\bibfnamefont
  {D.}~\bibnamefont {Golze}},\ }\bibfield  {title} {\bibinfo {title}
  {Accelerating core-level {$GW$} calculations by combining the contour
  deformation approach with the analytic continuation of {$W$}},\ }\href@noop
  {} {\bibfield  {journal} {\bibinfo  {journal} {Journal of Chemical Theory and
  Computation}\ }\textbf {\bibinfo {volume} {19}},\ \bibinfo {pages} {5450}
  (\bibinfo {year} {2023})}\BibitemShut {NoStop}%
\bibitem [{\citenamefont {Rojas}\ \emph {et~al.}(1995)\citenamefont {Rojas},
  \citenamefont {Godby},\ and\ \citenamefont {Needs}}]{rojas1995space}%
  \BibitemOpen
  \bibfield  {author} {\bibinfo {author} {\bibfnamefont {H.~N.}\ \bibnamefont
  {Rojas}}, \bibinfo {author} {\bibfnamefont {R.~W.}\ \bibnamefont {Godby}},\
  and\ \bibinfo {author} {\bibfnamefont {R.~J.}\ \bibnamefont {Needs}},\
  }\bibfield  {title} {\bibinfo {title} {Space-time method for ab initio
  calculations of self-energies and dielectric response functions of solids},\
  }\href {https://doi.org/10.1103/PhysRevLett.74.1827} {\bibfield  {journal}
  {\bibinfo  {journal} {Phys. Rev. Lett.}\ }\textbf {\bibinfo {volume} {74}},\
  \bibinfo {pages} {1827} (\bibinfo {year} {1995})}\BibitemShut {NoStop}%
\bibitem [{\citenamefont {Kaltak}\ \emph {et~al.}(2014)\citenamefont {Kaltak},
  \citenamefont {Klime{\v{s}}},\ and\ \citenamefont {Kresse}}]{Kaltak2014}%
  \BibitemOpen
  \bibfield  {author} {\bibinfo {author} {\bibfnamefont {M.}~\bibnamefont
  {Kaltak}}, \bibinfo {author} {\bibfnamefont {J.}~\bibnamefont
  {Klime{\v{s}}}},\ and\ \bibinfo {author} {\bibfnamefont {G.}~\bibnamefont
  {Kresse}},\ }\bibfield  {title} {\bibinfo {title} {Low {{Scaling Algorithms}}
  for the {{Random Phase Approximation}}: {{Imaginary Time}} and {{Laplace
  Transformations}}},\ }\href {https://doi.org/10.1021/ct5001268} {\bibfield
  {journal} {\bibinfo  {journal} {J. Chem. Theory Comput.}\ }\textbf {\bibinfo
  {volume} {10}},\ \bibinfo {pages} {2498} (\bibinfo {year}
  {2014})}\BibitemShut {NoStop}%
\bibitem [{\citenamefont {Liu}\ \emph {et~al.}(2016)\citenamefont {Liu},
  \citenamefont {Kaltak}, \citenamefont {Klime{\v s}},\ and\ \citenamefont
  {Kresse}}]{Liu2016}%
  \BibitemOpen
  \bibfield  {author} {\bibinfo {author} {\bibfnamefont {P.}~\bibnamefont
  {Liu}}, \bibinfo {author} {\bibfnamefont {M.}~\bibnamefont {Kaltak}},
  \bibinfo {author} {\bibfnamefont {J.}~\bibnamefont {Klime{\v s}}},\ and\
  \bibinfo {author} {\bibfnamefont {G.}~\bibnamefont {Kresse}},\ }\bibfield
  {title} {\bibinfo {title} {Cubic scaling {{GW}} : {{Towards}} fast
  quasiparticle calculations},\ }\href
  {https://doi.org/10.1103/PhysRevB.94.165109} {\bibfield  {journal} {\bibinfo
  {journal} {Phys. Rev. B}\ }\textbf {\bibinfo {volume} {94}},\ \bibinfo
  {pages} {165109} (\bibinfo {year} {2016})}\BibitemShut {NoStop}%
\bibitem [{\citenamefont {Zhang}\ \emph {et~al.}(2026)\citenamefont {Zhang},
  \citenamefont {Lin}, \citenamefont {Shi},\ and\ \citenamefont
  {Ren}}]{Zhang2026}%
  \BibitemOpen
  \bibfield  {author} {\bibinfo {author} {\bibfnamefont {M.-Y.}\ \bibnamefont
  {Zhang}}, \bibinfo {author} {\bibfnamefont {P.}~\bibnamefont {Lin}}, \bibinfo
  {author} {\bibfnamefont {R.}~\bibnamefont {Shi}},\ and\ \bibinfo {author}
  {\bibfnamefont {X.}~\bibnamefont {Ren}},\ }\bibfield  {title} {\bibinfo
  {title} {Low-scaling {{GW}} calculations of quasi-particle energies for
  extended systems within the numerical atomic orbital framework},\ }\href
  {https://doi.org/10.1021/acs.jctc.6c00618} {\bibfield  {journal} {\bibinfo
  {journal} {J. Chem. Theory Comput.}\ }\textbf {\bibinfo {volume} {22}},\
  \bibinfo {pages} {5770} (\bibinfo {year} {2026})}\BibitemShut {NoStop}%
\bibitem [{\citenamefont {Nakanishi}(1969)}]{nakanishi1969general}%
  \BibitemOpen
  \bibfield  {author} {\bibinfo {author} {\bibfnamefont {N.}~\bibnamefont
  {Nakanishi}},\ }\bibfield  {title} {\bibinfo {title} {A general survey of the
  theory of the {Bethe-Salpeter} equation},\ }\href@noop {} {\bibfield
  {journal} {\bibinfo  {journal} {Progress of Theoretical Physics Supplement}\
  }\textbf {\bibinfo {volume} {43}},\ \bibinfo {pages} {1} (\bibinfo {year}
  {1969})}\BibitemShut {NoStop}%
\bibitem [{\citenamefont {Rohlfing}\ and\ \citenamefont
  {Louie}(2000)}]{rohlfing2000electron}%
  \BibitemOpen
  \bibfield  {author} {\bibinfo {author} {\bibfnamefont {M.}~\bibnamefont
  {Rohlfing}}\ and\ \bibinfo {author} {\bibfnamefont {S.~G.}\ \bibnamefont
  {Louie}},\ }\bibfield  {title} {\bibinfo {title} {Electron-hole excitations
  and optical spectra from first principles},\ }\href
  {https://doi.org/10.1103/PhysRevB.62.4927} {\bibfield  {journal} {\bibinfo
  {journal} {Physical Review B}\ }\textbf {\bibinfo {volume} {62}},\ \bibinfo
  {pages} {4927} (\bibinfo {year} {2000})}\BibitemShut {NoStop}%
\bibitem [{\citenamefont {Yamada}\ \emph {et~al.}(2022)\citenamefont {Yamada},
  \citenamefont {Noguchi}, \citenamefont {Ishii}, \citenamefont {Hirose},
  \citenamefont {Sugino},\ and\ \citenamefont {Ohno}}]{yamada2022}%
  \BibitemOpen
  \bibfield  {author} {\bibinfo {author} {\bibfnamefont {S.}~\bibnamefont
  {Yamada}}, \bibinfo {author} {\bibfnamefont {Y.}~\bibnamefont {Noguchi}},
  \bibinfo {author} {\bibfnamefont {K.}~\bibnamefont {Ishii}}, \bibinfo
  {author} {\bibfnamefont {D.}~\bibnamefont {Hirose}}, \bibinfo {author}
  {\bibfnamefont {O.}~\bibnamefont {Sugino}},\ and\ \bibinfo {author}
  {\bibfnamefont {K.}~\bibnamefont {Ohno}},\ }\bibfield  {title} {\bibinfo
  {title} {Development of the {Bethe-Salpeter} method considering second-order
  corrections for a {$GW$} electron-hole interaction kernel},\ }\href
  {https://doi.org/10.1103/PhysRevB.106.045113} {\bibfield  {journal} {\bibinfo
   {journal} {Phys. Rev. B}\ }\textbf {\bibinfo {volume} {106}},\ \bibinfo
  {pages} {045113} (\bibinfo {year} {2022})}\BibitemShut {NoStop}%
\bibitem [{\citenamefont {Romaniello}\ \emph {et~al.}(2009)\citenamefont
  {Romaniello}, \citenamefont {Sangalli}, \citenamefont {Berger}, \citenamefont
  {Sottile}, \citenamefont {Molinari}, \citenamefont {Reining},\ and\
  \citenamefont {Onida}}]{romaniello2009double}%
  \BibitemOpen
  \bibfield  {author} {\bibinfo {author} {\bibfnamefont {P.}~\bibnamefont
  {Romaniello}}, \bibinfo {author} {\bibfnamefont {D.}~\bibnamefont
  {Sangalli}}, \bibinfo {author} {\bibfnamefont {J.}~\bibnamefont {Berger}},
  \bibinfo {author} {\bibfnamefont {F.}~\bibnamefont {Sottile}}, \bibinfo
  {author} {\bibfnamefont {L.~G.}\ \bibnamefont {Molinari}}, \bibinfo {author}
  {\bibfnamefont {L.}~\bibnamefont {Reining}},\ and\ \bibinfo {author}
  {\bibfnamefont {G.}~\bibnamefont {Onida}},\ }\bibfield  {title} {\bibinfo
  {title} {Double excitations in finite systems},\ }\href
  {https://doi.org/10.1063/1.3065669} {\bibfield  {journal} {\bibinfo
  {journal} {The Journal of Chemical Physics}\ }\textbf {\bibinfo {volume}
  {130}},\ \bibinfo {pages} {044108} (\bibinfo {year} {2009})}\BibitemShut
  {NoStop}%
\bibitem [{\citenamefont {Sangalli}\ \emph {et~al.}(2011)\citenamefont
  {Sangalli}, \citenamefont {Romaniello}, \citenamefont {Onida},\ and\
  \citenamefont {Marini}}]{sangalli2011double}%
  \BibitemOpen
  \bibfield  {author} {\bibinfo {author} {\bibfnamefont {D.}~\bibnamefont
  {Sangalli}}, \bibinfo {author} {\bibfnamefont {P.}~\bibnamefont
  {Romaniello}}, \bibinfo {author} {\bibfnamefont {G.}~\bibnamefont {Onida}},\
  and\ \bibinfo {author} {\bibfnamefont {A.}~\bibnamefont {Marini}},\
  }\bibfield  {title} {\bibinfo {title} {Double excitations in correlated
  systems: A many-body approach},\ }\href {https://doi.org/10.1063/1.3518705}
  {\bibfield  {journal} {\bibinfo  {journal} {The Journal of Chemical Physics}\
  }\textbf {\bibinfo {volume} {134}},\ \bibinfo {pages} {034115} (\bibinfo
  {year} {2011})}\BibitemShut {NoStop}%
\bibitem [{\citenamefont {Loos}\ and\ \citenamefont
  {Blase}(2020)}]{loos2020dynamical}%
  \BibitemOpen
  \bibfield  {author} {\bibinfo {author} {\bibfnamefont {P.-F.}\ \bibnamefont
  {Loos}}\ and\ \bibinfo {author} {\bibfnamefont {X.}~\bibnamefont {Blase}},\
  }\bibfield  {title} {\bibinfo {title} {Dynamical correction to the
  {Bethe--Salpeter} equation beyond the plasmon-pole approximation},\ }\href
  {https://doi.org/10.1063/5.0023168} {\bibfield  {journal} {\bibinfo
  {journal} {The Journal of Chemical Physics}\ }\textbf {\bibinfo {volume}
  {153}},\ \bibinfo {pages} {114120} (\bibinfo {year} {2020})}\BibitemShut
  {NoStop}%
\bibitem [{\citenamefont {Bintrim}\ and\ \citenamefont
  {Berkelbach}(2022)}]{bintrim2022full}%
  \BibitemOpen
  \bibfield  {author} {\bibinfo {author} {\bibfnamefont {S.~J.}\ \bibnamefont
  {Bintrim}}\ and\ \bibinfo {author} {\bibfnamefont {T.~C.}\ \bibnamefont
  {Berkelbach}},\ }\bibfield  {title} {\bibinfo {title} {Full-frequency
  dynamical {Bethe--Salpeter} equation without frequency and a study of double
  excitations},\ }\href@noop {} {\bibfield  {journal} {\bibinfo  {journal} {The
  Journal of Chemical Physics}\ }\textbf {\bibinfo {volume} {156}},\ \bibinfo
  {pages} {044114} (\bibinfo {year} {2022})}\BibitemShut {NoStop}%
\bibitem [{\citenamefont {Zhang}\ \emph {et~al.}(2023)\citenamefont {Zhang},
  \citenamefont {Leveillee},\ and\ \citenamefont {Schleife}}]{zhang2023effect}%
  \BibitemOpen
  \bibfield  {author} {\bibinfo {author} {\bibfnamefont {X.}~\bibnamefont
  {Zhang}}, \bibinfo {author} {\bibfnamefont {J.~A.}\ \bibnamefont
  {Leveillee}},\ and\ \bibinfo {author} {\bibfnamefont {A.}~\bibnamefont
  {Schleife}},\ }\bibfield  {title} {\bibinfo {title} {Effect of dynamical
  screening in the {Bethe-Salpeter} framework: Excitons in crystalline
  naphthalene},\ }\href {https://doi.org/10.1103/PhysRevB.107.235205}
  {\bibfield  {journal} {\bibinfo  {journal} {Phys. Rev. B}\ }\textbf {\bibinfo
  {volume} {107}},\ \bibinfo {pages} {235205} (\bibinfo {year}
  {2023})}\BibitemShut {NoStop}%
\bibitem [{\citenamefont {Fuchs}\ \emph {et~al.}(2008)\citenamefont {Fuchs},
  \citenamefont {R{\"o}dl}, \citenamefont {Schleife},\ and\ \citenamefont
  {Bechstedt}}]{fuchs2008efficient}%
  \BibitemOpen
  \bibfield  {author} {\bibinfo {author} {\bibfnamefont {F.}~\bibnamefont
  {Fuchs}}, \bibinfo {author} {\bibfnamefont {C.}~\bibnamefont {R{\"o}dl}},
  \bibinfo {author} {\bibfnamefont {A.}~\bibnamefont {Schleife}},\ and\
  \bibinfo {author} {\bibfnamefont {F.}~\bibnamefont {Bechstedt}},\ }\bibfield
  {title} {\bibinfo {title} {Efficient {$\mathcal{O}(N^2)$} approach to solve
  the {Bethe--Salpeter} equation for excitonic bound states},\ }\href@noop {}
  {\bibfield  {journal} {\bibinfo  {journal} {Physical Review B}\ }\textbf
  {\bibinfo {volume} {78}},\ \bibinfo {pages} {085103} (\bibinfo {year}
  {2008})}\BibitemShut {NoStop}%
\bibitem [{\citenamefont {Ljungberg}\ \emph {et~al.}(2015)\citenamefont
  {Ljungberg}, \citenamefont {Koval}, \citenamefont {Ferrari}, \citenamefont
  {Foerster},\ and\ \citenamefont {Sanchez-Portal}}]{ljungberg2015cubic}%
  \BibitemOpen
  \bibfield  {author} {\bibinfo {author} {\bibfnamefont {M.~P.}\ \bibnamefont
  {Ljungberg}}, \bibinfo {author} {\bibfnamefont {P.}~\bibnamefont {Koval}},
  \bibinfo {author} {\bibfnamefont {F.}~\bibnamefont {Ferrari}}, \bibinfo
  {author} {\bibfnamefont {D.}~\bibnamefont {Foerster}},\ and\ \bibinfo
  {author} {\bibfnamefont {D.}~\bibnamefont {Sanchez-Portal}},\ }\bibfield
  {title} {\bibinfo {title} {Cubic-scaling iterative solution of the
  {Bethe-Salpeter} equation for finite systems},\ }\href@noop {} {\bibfield
  {journal} {\bibinfo  {journal} {Physical Review B}\ }\textbf {\bibinfo
  {volume} {92}},\ \bibinfo {pages} {075422} (\bibinfo {year}
  {2015})}\BibitemShut {NoStop}%
\bibitem [{\citenamefont {Shao}\ \emph {et~al.}(2016)\citenamefont {Shao},
  \citenamefont {{da Jornada}}, \citenamefont {Yang}, \citenamefont
  {Deslippe},\ and\ \citenamefont {Louie}}]{shao2016bsepack}%
  \BibitemOpen
  \bibfield  {author} {\bibinfo {author} {\bibfnamefont {M.}~\bibnamefont
  {Shao}}, \bibinfo {author} {\bibfnamefont {F.~H.}\ \bibnamefont {{da
  Jornada}}}, \bibinfo {author} {\bibfnamefont {C.}~\bibnamefont {Yang}},
  \bibinfo {author} {\bibfnamefont {J.}~\bibnamefont {Deslippe}},\ and\
  \bibinfo {author} {\bibfnamefont {S.~G.}\ \bibnamefont {Louie}},\ }\bibfield
  {title} {\bibinfo {title} {Structure preserving parallel algorithms for
  solving the {Bethe--Salpeter} eigenvalue problem},\ }\href
  {https://doi.org/10.1016/j.laa.2015.09.036} {\bibfield  {journal} {\bibinfo
  {journal} {Linear Algebra and its Applications}\ }\textbf {\bibinfo {volume}
  {488}},\ \bibinfo {pages} {148} (\bibinfo {year} {2016})}\BibitemShut
  {NoStop}%
\bibitem [{\citenamefont {Benner}\ \emph {et~al.}(2017)\citenamefont {Benner},
  \citenamefont {Dolgov}, \citenamefont {Khoromskaia},\ and\ \citenamefont
  {Khoromskij}}]{benner2017fast}%
  \BibitemOpen
  \bibfield  {author} {\bibinfo {author} {\bibfnamefont {P.}~\bibnamefont
  {Benner}}, \bibinfo {author} {\bibfnamefont {S.}~\bibnamefont {Dolgov}},
  \bibinfo {author} {\bibfnamefont {V.}~\bibnamefont {Khoromskaia}},\ and\
  \bibinfo {author} {\bibfnamefont {B.~N.}\ \bibnamefont {Khoromskij}},\
  }\bibfield  {title} {\bibinfo {title} {Fast iterative solution of the
  {Bethe--Salpeter} eigenvalue problem using low-rank and {QTT} tensor
  approximation},\ }\href@noop {} {\bibfield  {journal} {\bibinfo  {journal}
  {Journal of computational physics}\ }\textbf {\bibinfo {volume} {334}},\
  \bibinfo {pages} {221} (\bibinfo {year} {2017})}\BibitemShut {NoStop}%
\bibitem [{\citenamefont {Benner}\ \emph {et~al.}(2018)\citenamefont {Benner},
  \citenamefont {Marek},\ and\ \citenamefont {Penke}}]{benner2018improving}%
  \BibitemOpen
  \bibfield  {author} {\bibinfo {author} {\bibfnamefont {P.}~\bibnamefont
  {Benner}}, \bibinfo {author} {\bibfnamefont {A.}~\bibnamefont {Marek}},\ and\
  \bibinfo {author} {\bibfnamefont {C.}~\bibnamefont {Penke}},\ }\bibfield
  {title} {\bibinfo {title} {Improving the performance of numerical algorithms
  for the {Bethe-Salpeter} eigenvalue problem},\ }\href@noop {} {\bibfield
  {journal} {\bibinfo  {journal} {PAMM}\ }\textbf {\bibinfo {volume} {18}},\
  \bibinfo {pages} {e201800255} (\bibinfo {year} {2018})}\BibitemShut {NoStop}%
\bibitem [{\citenamefont {Rocca}\ \emph {et~al.}(2014)\citenamefont {Rocca},
  \citenamefont {V{\"o}r{\"o}s}, \citenamefont {Gali},\ and\ \citenamefont
  {Galli}}]{rocca2014ab}%
  \BibitemOpen
  \bibfield  {author} {\bibinfo {author} {\bibfnamefont {D.}~\bibnamefont
  {Rocca}}, \bibinfo {author} {\bibfnamefont {M.}~\bibnamefont
  {V{\"o}r{\"o}s}}, \bibinfo {author} {\bibfnamefont {A.}~\bibnamefont
  {Gali}},\ and\ \bibinfo {author} {\bibfnamefont {G.}~\bibnamefont {Galli}},\
  }\bibfield  {title} {\bibinfo {title} {Ab initio optoelectronic properties of
  silicon nanoparticles: Excitation energies, sum rules, and {Tamm--Dancoff}
  approximation},\ }\href@noop {} {\bibfield  {journal} {\bibinfo  {journal}
  {Journal of Chemical Theory and Computation}\ }\textbf {\bibinfo {volume}
  {10}},\ \bibinfo {pages} {3290} (\bibinfo {year} {2014})}\BibitemShut
  {NoStop}%
\bibitem [{\citenamefont {Sander}\ \emph {et~al.}(2015)\citenamefont {Sander},
  \citenamefont {Maggio},\ and\ \citenamefont {Kresse}}]{sander2015beyond}%
  \BibitemOpen
  \bibfield  {author} {\bibinfo {author} {\bibfnamefont {T.}~\bibnamefont
  {Sander}}, \bibinfo {author} {\bibfnamefont {E.}~\bibnamefont {Maggio}},\
  and\ \bibinfo {author} {\bibfnamefont {G.}~\bibnamefont {Kresse}},\
  }\bibfield  {title} {\bibinfo {title} {Beyond the {Tamm-Dancoff}
  approximation for extended systems using exact diagonalization},\ }\href
  {https://doi.org/10.1103/PhysRevB.92.045209} {\bibfield  {journal} {\bibinfo
  {journal} {Physical Review B}\ }\textbf {\bibinfo {volume} {92}},\ \bibinfo
  {pages} {045209} (\bibinfo {year} {2015})}\BibitemShut {NoStop}%
\bibitem [{\citenamefont {Hirata}\ and\ \citenamefont
  {Head-Gordon}(1999)}]{hirata1999time}%
  \BibitemOpen
  \bibfield  {author} {\bibinfo {author} {\bibfnamefont {S.}~\bibnamefont
  {Hirata}}\ and\ \bibinfo {author} {\bibfnamefont {M.}~\bibnamefont
  {Head-Gordon}},\ }\bibfield  {title} {\bibinfo {title} {Time-dependent
  density functional theory within the {Tamm--Dancoff} approximation},\
  }\href@noop {} {\bibfield  {journal} {\bibinfo  {journal} {Chemical Physics
  Letters}\ }\textbf {\bibinfo {volume} {314}},\ \bibinfo {pages} {291}
  (\bibinfo {year} {1999})}\BibitemShut {NoStop}%
\bibitem [{\citenamefont {Chantzis}\ \emph {et~al.}(2013)\citenamefont
  {Chantzis}, \citenamefont {Laurent}, \citenamefont {Adamo},\ and\
  \citenamefont {Jacquemin}}]{chantzis2013tamm}%
  \BibitemOpen
  \bibfield  {author} {\bibinfo {author} {\bibfnamefont {A.}~\bibnamefont
  {Chantzis}}, \bibinfo {author} {\bibfnamefont {A.~D.}\ \bibnamefont
  {Laurent}}, \bibinfo {author} {\bibfnamefont {C.}~\bibnamefont {Adamo}},\
  and\ \bibinfo {author} {\bibfnamefont {D.}~\bibnamefont {Jacquemin}},\
  }\bibfield  {title} {\bibinfo {title} {Is the {Tamm-Dancoff} approximation
  reliable for the calculation of absorption and fluorescence band shapes?},\
  }\href@noop {} {\bibfield  {journal} {\bibinfo  {journal} {Journal of
  chemical theory and computation}\ }\textbf {\bibinfo {volume} {9}},\ \bibinfo
  {pages} {4517} (\bibinfo {year} {2013})}\BibitemShut {NoStop}%
\bibitem [{\citenamefont {Shi}\ \emph {et~al.}(2025)\citenamefont {Shi},
  \citenamefont {Zhang}, \citenamefont {Lin}, \citenamefont {He},\ and\
  \citenamefont {Ren}}]{Shi2025}%
  \BibitemOpen
  \bibfield  {author} {\bibinfo {author} {\bibfnamefont {R.}~\bibnamefont
  {Shi}}, \bibinfo {author} {\bibfnamefont {M.-Y.}\ \bibnamefont {Zhang}},
  \bibinfo {author} {\bibfnamefont {P.}~\bibnamefont {Lin}}, \bibinfo {author}
  {\bibfnamefont {L.}~\bibnamefont {He}},\ and\ \bibinfo {author}
  {\bibfnamefont {X.}~\bibnamefont {Ren}},\ }\bibfield  {title} {\bibinfo
  {title} {{{LibRPA}}: {{A}} software package for low-scaling first-principles
  calculations of random phase approximation electron correlation energy based
  on numerical atomic orbitals},\ }\href
  {https://doi.org/10.1016/j.cpc.2024.109496} {\bibfield  {journal} {\bibinfo
  {journal} {Comput. Phys. Commun.}\ }\textbf {\bibinfo {volume} {309}},\
  \bibinfo {pages} {109496} (\bibinfo {year} {2025})}\BibitemShut {NoStop}%
\bibitem [{lib(2026{\natexlab{a}})}]{librpa-repo}%
  \BibitemOpen
  \href@noop {} {\bibinfo {title} {{LibRPA repository}:
  \url{https://github.com/AESM-Group/LibRPA}}} (\bibinfo {year}
  {2026}{\natexlab{a}})\BibitemShut {NoStop}%
\bibitem [{\citenamefont {Liu}\ \emph {et~al.}(2026)\citenamefont {Liu},
  \citenamefont {Guan}, \citenamefont {Xu}, \citenamefont {Zhang},
  \citenamefont {Zhou}, \citenamefont {Ren},\ and\ \citenamefont
  {Kanai}}]{libbse_paper}%
  \BibitemOpen
  \bibfield  {author} {\bibinfo {author} {\bibfnamefont {S.}~\bibnamefont
  {Liu}}, \bibinfo {author} {\bibfnamefont {Z.}~\bibnamefont {Guan}}, \bibinfo
  {author} {\bibfnamefont {J.}~\bibnamefont {Xu}}, \bibinfo {author}
  {\bibfnamefont {M.-Y.}\ \bibnamefont {Zhang}}, \bibinfo {author}
  {\bibfnamefont {R.}~\bibnamefont {Zhou}}, \bibinfo {author} {\bibfnamefont
  {X.}~\bibnamefont {Ren}},\ and\ \bibinfo {author} {\bibfnamefont
  {Y.}~\bibnamefont {Kanai}},\ }\href@noop {} {\bibinfo {title} {{LibBSE}}}
  (\bibinfo {year} {2026}),\ \bibinfo {note} {in preparation}\BibitemShut
  {NoStop}%
\bibitem [{lib(2026{\natexlab{b}})}]{libbse-repo}%
  \BibitemOpen
  \href@noop {} {\bibinfo {title} {{LibBSE repository}:
  \url{https://github.com/HGAQ/LibBSE}}} (\bibinfo {year}
  {2026}{\natexlab{b}})\BibitemShut {NoStop}%
\bibitem [{\citenamefont {Abbott}\ \emph {et~al.}(2026)\citenamefont {Abbott},
  \citenamefont {Mera~Acosta}, \citenamefont {Akkoush}, \citenamefont
  {Ambrosetti}, \citenamefont {Atalla}, \citenamefont {Bagrets}, \citenamefont
  {Behler}, \citenamefont {Berger}, \citenamefont {Bertschi}, \citenamefont
  {Bieniek}, \citenamefont {Bj\"ork}, \citenamefont {Blum}, \citenamefont
  {Bohloul}, \citenamefont {Box}, \citenamefont {Boyer}, \citenamefont
  {Brambila}, \citenamefont {Bramley}, \citenamefont {Bryenton}, \citenamefont
  {Camarasa-G\'omez}, \citenamefont {Carbogno}, \citenamefont {Caruso},
  \citenamefont {Chutia}, \citenamefont {Ceriotti}, \citenamefont {Cs\'anyi},
  \citenamefont {Dawson}, \citenamefont {Delesma}, \citenamefont {Della~Sala},
  \citenamefont {Delley}, \citenamefont {DiStasio}, \citenamefont {Dragoumi},
  \citenamefont {Driessen}, \citenamefont {Dvorak}, \citenamefont {Erker},
  \citenamefont {Evers}, \citenamefont {Fabiano}, \citenamefont {Farrow},
  \citenamefont {Fiebig}, \citenamefont {Filser}, \citenamefont {Foppa},
  \citenamefont {Gallandi}, \citenamefont {Garcia}, \citenamefont {Gehrke},
  \citenamefont {Ghan}, \citenamefont {Ghiringhelli}, \citenamefont {Glass},
  \citenamefont {Goedecker}, \citenamefont {Golze}, \citenamefont {Gramzow},
  \citenamefont {Green}, \citenamefont {Grisafi}, \citenamefont {Gr\"uneis},
  \citenamefont {G\"unzl}, \citenamefont {Gutzeit}, \citenamefont {Hall},
  \citenamefont {Hanke}, \citenamefont {Havu}, \citenamefont {He},
  \citenamefont {Hekele}, \citenamefont {Hellman}, \citenamefont {Herath},
  \citenamefont {Hermann}, \citenamefont {Hernang\'omez-P\'erez}, \citenamefont
  {Hofmann}, \citenamefont {Hoja}, \citenamefont {Hollweger}, \citenamefont
  {H\"ormann}, \citenamefont {Hourahine}, \citenamefont {How}, \citenamefont
  {Huhn}, \citenamefont {H\"ulsberg}, \citenamefont {Jacob}, \citenamefont
  {Panahian~Jand}, \citenamefont {Jiang}, \citenamefont {Johnson},
  \citenamefont {J\"urgens}, \citenamefont {Kahk}, \citenamefont {Kanai},
  \citenamefont {Kang}, \citenamefont {Karpov}, \citenamefont {Keller},
  \citenamefont {Kempt}, \citenamefont {Khan}, \citenamefont {Kick},
  \citenamefont {Klein}, \citenamefont {Kloppenburg}, \citenamefont {Knoll},
  \citenamefont {Knoop}, \citenamefont {Knuth}, \citenamefont {K\"ocher},
  \citenamefont {Kockl\"auner}, \citenamefont {Kokott}, \citenamefont
  {K\"orzd\"orfer}, \citenamefont {Kowalski}, \citenamefont {Kratzer},
  \citenamefont {Kus}, \citenamefont {Laasner}, \citenamefont {Lang},
  \citenamefont {Lange}, \citenamefont {Langer}, \citenamefont {Larsen},
  \citenamefont {Lederer}, \citenamefont {Lehtola}, \citenamefont
  {Lenz-Himmer}, \citenamefont {Leucke}, \citenamefont {Levchenko},
  \citenamefont {Lewis}, \citenamefont {von Lilienfeld}, \citenamefont {Lion},
  \citenamefont {Lipsunen}, \citenamefont {Lischner}, \citenamefont {Litman},
  \citenamefont {Liu}, \citenamefont {Liu}, \citenamefont {Liu}, \citenamefont
  {Logsdail}, \citenamefont {Lorke}, \citenamefont {Lou}, \citenamefont
  {Mandzhieva}, \citenamefont {Marek}, \citenamefont {Margraf}, \citenamefont
  {Maurer}, \citenamefont {Melson}, \citenamefont {Merz}, \citenamefont
  {Meyer}, \citenamefont {Michelitsch}, \citenamefont {Mizoguchi},
  \citenamefont {Moerman}, \citenamefont {Morgan}, \citenamefont {Morgenstein},
  \citenamefont {Moussa}, \citenamefont {Nair}, \citenamefont {Nemec},
  \citenamefont {Oberhofer}, \citenamefont {Otero-de-la Roza}, \citenamefont
  {Panad\'es-Barrueta}, \citenamefont {Patlolla}, \citenamefont {Pogodaeva},
  \citenamefont {P{\"o}ppl}, \citenamefont {Price}, \citenamefont {Purcell},
  \citenamefont {Quan}, \citenamefont {Raimbault}, \citenamefont {Rampp},
  \citenamefont {Rasim}, \citenamefont {Redmer}, \citenamefont {Ren},
  \citenamefont {Reuter}, \citenamefont {Richter}, \citenamefont {Ringe},
  \citenamefont {Rinke}, \citenamefont {Rittmeyer}, \citenamefont
  {Rivera-Arrieta}, \citenamefont {Ropo}, \citenamefont {Rossi}, \citenamefont
  {Ruiz}, \citenamefont {Rybin}, \citenamefont {Sanfilippo}, \citenamefont
  {Scheffler}, \citenamefont {Scheurer}, \citenamefont {Schober}, \citenamefont
  {Schubert}, \citenamefont {Shen}, \citenamefont {Shepard}, \citenamefont
  {Shang}, \citenamefont {Shibata}, \citenamefont {Sobolev}, \citenamefont
  {Song}, \citenamefont {Soon}, \citenamefont {Speckhard}, \citenamefont
  {Stishenko}, \citenamefont {Stocco}, \citenamefont {Tahir}, \citenamefont
  {Takahara}, \citenamefont {Tang}, \citenamefont {Tang}, \citenamefont
  {Theis}, \citenamefont {Theiss}, \citenamefont {Tkatchenko}, \citenamefont
  {Todorovi\'c}, \citenamefont {Trenins}, \citenamefont {Unke}, \citenamefont
  {V{\'a}zquez-Mayagoitia}, \citenamefont {van Vuren}, \citenamefont
  {Waldschmidt}, \citenamefont {Wang}, \citenamefont {Wang}, \citenamefont
  {Wieferink}, \citenamefont {Wilhelm}, \citenamefont {Woodley}, \citenamefont
  {Xu}, \citenamefont {Xu}, \citenamefont {Yao}, \citenamefont {Yao},
  \citenamefont {Yoon}, \citenamefont {Yu}, \citenamefont {Yuan}, \citenamefont
  {Zacharias}, \citenamefont {Zhang}, \citenamefont {Zhang}, \citenamefont
  {Zhang}, \citenamefont {Zhang}, \citenamefont {Zhao}, \citenamefont {Zhao},
  \citenamefont {Zhou}, \citenamefont {Zhou},\ and\ \citenamefont
  {Zhu}}]{blum2026roadmap}%
  \BibitemOpen
  \bibfield  {author} {\bibinfo {author} {\bibfnamefont {J.~W.}\ \bibnamefont
  {Abbott}}, \bibinfo {author} {\bibfnamefont {C.}~\bibnamefont {Mera~Acosta}},
  \bibinfo {author} {\bibfnamefont {A.}~\bibnamefont {Akkoush}}, \bibinfo
  {author} {\bibfnamefont {A.}~\bibnamefont {Ambrosetti}}, \bibinfo {author}
  {\bibfnamefont {V.}~\bibnamefont {Atalla}}, \bibinfo {author} {\bibfnamefont
  {A.}~\bibnamefont {Bagrets}}, \bibinfo {author} {\bibfnamefont
  {J.}~\bibnamefont {Behler}}, \bibinfo {author} {\bibfnamefont
  {D.}~\bibnamefont {Berger}}, \bibinfo {author} {\bibfnamefont
  {H.}~\bibnamefont {Bertschi}}, \bibinfo {author} {\bibfnamefont
  {B.}~\bibnamefont {Bieniek}}, \bibinfo {author} {\bibfnamefont
  {J.}~\bibnamefont {Bj\"ork}}, \bibinfo {author} {\bibfnamefont
  {V.}~\bibnamefont {Blum}}, \bibinfo {author} {\bibfnamefont {S.}~\bibnamefont
  {Bohloul}}, \bibinfo {author} {\bibfnamefont {C.~L.}\ \bibnamefont {Box}},
  \bibinfo {author} {\bibfnamefont {N.~J.}\ \bibnamefont {Boyer}}, \bibinfo
  {author} {\bibfnamefont {D.~S.}\ \bibnamefont {Brambila}}, \bibinfo {author}
  {\bibfnamefont {G.~A.}\ \bibnamefont {Bramley}}, \bibinfo {author}
  {\bibfnamefont {K.~R.}\ \bibnamefont {Bryenton}}, \bibinfo {author}
  {\bibfnamefont {M.}~\bibnamefont {Camarasa-G\'omez}}, \bibinfo {author}
  {\bibfnamefont {C.}~\bibnamefont {Carbogno}}, \bibinfo {author}
  {\bibfnamefont {F.}~\bibnamefont {Caruso}}, \bibinfo {author} {\bibfnamefont
  {S.}~\bibnamefont {Chutia}}, \bibinfo {author} {\bibfnamefont
  {M.}~\bibnamefont {Ceriotti}}, \bibinfo {author} {\bibfnamefont
  {G.}~\bibnamefont {Cs\'anyi}}, \bibinfo {author} {\bibfnamefont
  {W.}~\bibnamefont {Dawson}}, \bibinfo {author} {\bibfnamefont {F.~A.}\
  \bibnamefont {Delesma}}, \bibinfo {author} {\bibfnamefont {F.}~\bibnamefont
  {Della~Sala}}, \bibinfo {author} {\bibfnamefont {B.}~\bibnamefont {Delley}},
  \bibinfo {author} {\bibfnamefont {R.}~\bibnamefont {DiStasio}}, \bibinfo
  {author} {\bibfnamefont {M.}~\bibnamefont {Dragoumi}}, \bibinfo {author}
  {\bibfnamefont {S.}~\bibnamefont {Driessen}}, \bibinfo {author}
  {\bibfnamefont {M.}~\bibnamefont {Dvorak}}, \bibinfo {author} {\bibfnamefont
  {S.}~\bibnamefont {Erker}}, \bibinfo {author} {\bibfnamefont
  {F.}~\bibnamefont {Evers}}, \bibinfo {author} {\bibfnamefont
  {E.}~\bibnamefont {Fabiano}}, \bibinfo {author} {\bibfnamefont {M.~R.}\
  \bibnamefont {Farrow}}, \bibinfo {author} {\bibfnamefont {F.}~\bibnamefont
  {Fiebig}}, \bibinfo {author} {\bibfnamefont {J.}~\bibnamefont {Filser}},
  \bibinfo {author} {\bibfnamefont {L.}~\bibnamefont {Foppa}}, \bibinfo
  {author} {\bibfnamefont {L.}~\bibnamefont {Gallandi}}, \bibinfo {author}
  {\bibfnamefont {A.}~\bibnamefont {Garcia}}, \bibinfo {author} {\bibfnamefont
  {R.}~\bibnamefont {Gehrke}}, \bibinfo {author} {\bibfnamefont
  {S.}~\bibnamefont {Ghan}}, \bibinfo {author} {\bibfnamefont {L.}~\bibnamefont
  {Ghiringhelli}}, \bibinfo {author} {\bibfnamefont {M.}~\bibnamefont {Glass}},
  \bibinfo {author} {\bibfnamefont {S.}~\bibnamefont {Goedecker}}, \bibinfo
  {author} {\bibfnamefont {D.}~\bibnamefont {Golze}}, \bibinfo {author}
  {\bibfnamefont {M.}~\bibnamefont {Gramzow}}, \bibinfo {author} {\bibfnamefont
  {J.~A.}\ \bibnamefont {Green}}, \bibinfo {author} {\bibfnamefont
  {A.}~\bibnamefont {Grisafi}}, \bibinfo {author} {\bibfnamefont
  {A.}~\bibnamefont {Gr\"uneis}}, \bibinfo {author} {\bibfnamefont {J.~J.}\
  \bibnamefont {G\"unzl}}, \bibinfo {author} {\bibfnamefont {S.}~\bibnamefont
  {Gutzeit}}, \bibinfo {author} {\bibfnamefont {S.~J.}\ \bibnamefont {Hall}},
  \bibinfo {author} {\bibfnamefont {F.}~\bibnamefont {Hanke}}, \bibinfo
  {author} {\bibfnamefont {V.}~\bibnamefont {Havu}}, \bibinfo {author}
  {\bibfnamefont {X.}~\bibnamefont {He}}, \bibinfo {author} {\bibfnamefont
  {J.}~\bibnamefont {Hekele}}, \bibinfo {author} {\bibfnamefont
  {O.}~\bibnamefont {Hellman}}, \bibinfo {author} {\bibfnamefont
  {U.}~\bibnamefont {Herath}}, \bibinfo {author} {\bibfnamefont
  {J.}~\bibnamefont {Hermann}}, \bibinfo {author} {\bibfnamefont
  {D.}~\bibnamefont {Hernang\'omez-P\'erez}}, \bibinfo {author} {\bibfnamefont
  {O.~T.}\ \bibnamefont {Hofmann}}, \bibinfo {author} {\bibfnamefont
  {J.}~\bibnamefont {Hoja}}, \bibinfo {author} {\bibfnamefont {S.}~\bibnamefont
  {Hollweger}}, \bibinfo {author} {\bibfnamefont {L.}~\bibnamefont
  {H\"ormann}}, \bibinfo {author} {\bibfnamefont {B.}~\bibnamefont
  {Hourahine}}, \bibinfo {author} {\bibfnamefont {W.~B.}\ \bibnamefont {How}},
  \bibinfo {author} {\bibfnamefont {W.~P.}\ \bibnamefont {Huhn}}, \bibinfo
  {author} {\bibfnamefont {M.}~\bibnamefont {H\"ulsberg}}, \bibinfo {author}
  {\bibfnamefont {T.}~\bibnamefont {Jacob}}, \bibinfo {author} {\bibfnamefont
  {S.}~\bibnamefont {Panahian~Jand}}, \bibinfo {author} {\bibfnamefont
  {H.}~\bibnamefont {Jiang}}, \bibinfo {author} {\bibfnamefont
  {E.}~\bibnamefont {Johnson}}, \bibinfo {author} {\bibfnamefont
  {W.}~\bibnamefont {J\"urgens}}, \bibinfo {author} {\bibfnamefont {J.~M.}\
  \bibnamefont {Kahk}}, \bibinfo {author} {\bibfnamefont {Y.}~\bibnamefont
  {Kanai}}, \bibinfo {author} {\bibfnamefont {K.}~\bibnamefont {Kang}},
  \bibinfo {author} {\bibfnamefont {P.}~\bibnamefont {Karpov}}, \bibinfo
  {author} {\bibfnamefont {E.}~\bibnamefont {Keller}}, \bibinfo {author}
  {\bibfnamefont {R.}~\bibnamefont {Kempt}}, \bibinfo {author} {\bibfnamefont
  {D.}~\bibnamefont {Khan}}, \bibinfo {author} {\bibfnamefont {M.}~\bibnamefont
  {Kick}}, \bibinfo {author} {\bibfnamefont {B.~P.}\ \bibnamefont {Klein}},
  \bibinfo {author} {\bibfnamefont {J.}~\bibnamefont {Kloppenburg}}, \bibinfo
  {author} {\bibfnamefont {A.}~\bibnamefont {Knoll}}, \bibinfo {author}
  {\bibfnamefont {F.}~\bibnamefont {Knoop}}, \bibinfo {author} {\bibfnamefont
  {F.}~\bibnamefont {Knuth}}, \bibinfo {author} {\bibfnamefont {S.~S.}\
  \bibnamefont {K\"ocher}}, \bibinfo {author} {\bibfnamefont {J.}~\bibnamefont
  {Kockl\"auner}}, \bibinfo {author} {\bibfnamefont {S.}~\bibnamefont
  {Kokott}}, \bibinfo {author} {\bibfnamefont {T.}~\bibnamefont
  {K\"orzd\"orfer}}, \bibinfo {author} {\bibfnamefont {H.-H.}\ \bibnamefont
  {Kowalski}}, \bibinfo {author} {\bibfnamefont {P.}~\bibnamefont {Kratzer}},
  \bibinfo {author} {\bibfnamefont {P.}~\bibnamefont {Kus}}, \bibinfo {author}
  {\bibfnamefont {R.}~\bibnamefont {Laasner}}, \bibinfo {author} {\bibfnamefont
  {B.}~\bibnamefont {Lang}}, \bibinfo {author} {\bibfnamefont {B.}~\bibnamefont
  {Lange}}, \bibinfo {author} {\bibfnamefont {M.~F.}\ \bibnamefont {Langer}},
  \bibinfo {author} {\bibfnamefont {A.~H.}\ \bibnamefont {Larsen}}, \bibinfo
  {author} {\bibfnamefont {H.}~\bibnamefont {Lederer}}, \bibinfo {author}
  {\bibfnamefont {S.}~\bibnamefont {Lehtola}}, \bibinfo {author} {\bibfnamefont
  {M.-O.}\ \bibnamefont {Lenz-Himmer}}, \bibinfo {author} {\bibfnamefont
  {M.}~\bibnamefont {Leucke}}, \bibinfo {author} {\bibfnamefont
  {S.}~\bibnamefont {Levchenko}}, \bibinfo {author} {\bibfnamefont
  {A.}~\bibnamefont {Lewis}}, \bibinfo {author} {\bibfnamefont {O.~A.}\
  \bibnamefont {von Lilienfeld}}, \bibinfo {author} {\bibfnamefont
  {K.}~\bibnamefont {Lion}}, \bibinfo {author} {\bibfnamefont {W.}~\bibnamefont
  {Lipsunen}}, \bibinfo {author} {\bibfnamefont {J.}~\bibnamefont {Lischner}},
  \bibinfo {author} {\bibfnamefont {Y.}~\bibnamefont {Litman}}, \bibinfo
  {author} {\bibfnamefont {C.}~\bibnamefont {Liu}}, \bibinfo {author}
  {\bibfnamefont {Q.-L.}\ \bibnamefont {Liu}}, \bibinfo {author} {\bibfnamefont
  {S.}~\bibnamefont {Liu}}, \bibinfo {author} {\bibfnamefont {A.~J.}\
  \bibnamefont {Logsdail}}, \bibinfo {author} {\bibfnamefont {M.}~\bibnamefont
  {Lorke}}, \bibinfo {author} {\bibfnamefont {Z.}~\bibnamefont {Lou}}, \bibinfo
  {author} {\bibfnamefont {I.}~\bibnamefont {Mandzhieva}}, \bibinfo {author}
  {\bibfnamefont {A.}~\bibnamefont {Marek}}, \bibinfo {author} {\bibfnamefont
  {J.~T.}\ \bibnamefont {Margraf}}, \bibinfo {author} {\bibfnamefont {R.~J.}\
  \bibnamefont {Maurer}}, \bibinfo {author} {\bibfnamefont {T.}~\bibnamefont
  {Melson}}, \bibinfo {author} {\bibfnamefont {F.}~\bibnamefont {Merz}},
  \bibinfo {author} {\bibfnamefont {J.}~\bibnamefont {Meyer}}, \bibinfo
  {author} {\bibfnamefont {G.~S.}\ \bibnamefont {Michelitsch}}, \bibinfo
  {author} {\bibfnamefont {T.}~\bibnamefont {Mizoguchi}}, \bibinfo {author}
  {\bibfnamefont {E.}~\bibnamefont {Moerman}}, \bibinfo {author} {\bibfnamefont
  {D.}~\bibnamefont {Morgan}}, \bibinfo {author} {\bibfnamefont
  {J.}~\bibnamefont {Morgenstein}}, \bibinfo {author} {\bibfnamefont
  {J.}~\bibnamefont {Moussa}}, \bibinfo {author} {\bibfnamefont {A.~S.}\
  \bibnamefont {Nair}}, \bibinfo {author} {\bibfnamefont {L.}~\bibnamefont
  {Nemec}}, \bibinfo {author} {\bibfnamefont {H.}~\bibnamefont {Oberhofer}},
  \bibinfo {author} {\bibfnamefont {A.}~\bibnamefont {Otero-de-la Roza}},
  \bibinfo {author} {\bibfnamefont {R.~L.}\ \bibnamefont {Panad\'es-Barrueta}},
  \bibinfo {author} {\bibfnamefont {T.}~\bibnamefont {Patlolla}}, \bibinfo
  {author} {\bibfnamefont {M.}~\bibnamefont {Pogodaeva}}, \bibinfo {author}
  {\bibfnamefont {A.}~\bibnamefont {P{\"o}ppl}}, \bibinfo {author}
  {\bibfnamefont {A.~J.~A.}\ \bibnamefont {Price}}, \bibinfo {author}
  {\bibfnamefont {T.~A.~R.}\ \bibnamefont {Purcell}}, \bibinfo {author}
  {\bibfnamefont {J.}~\bibnamefont {Quan}}, \bibinfo {author} {\bibfnamefont
  {N.}~\bibnamefont {Raimbault}}, \bibinfo {author} {\bibfnamefont
  {M.}~\bibnamefont {Rampp}}, \bibinfo {author} {\bibfnamefont
  {K.}~\bibnamefont {Rasim}}, \bibinfo {author} {\bibfnamefont
  {R.}~\bibnamefont {Redmer}}, \bibinfo {author} {\bibfnamefont
  {X.}~\bibnamefont {Ren}}, \bibinfo {author} {\bibfnamefont {K.}~\bibnamefont
  {Reuter}}, \bibinfo {author} {\bibfnamefont {N.~A.}\ \bibnamefont {Richter}},
  \bibinfo {author} {\bibfnamefont {S.}~\bibnamefont {Ringe}}, \bibinfo
  {author} {\bibfnamefont {P.}~\bibnamefont {Rinke}}, \bibinfo {author}
  {\bibfnamefont {S.~P.}\ \bibnamefont {Rittmeyer}}, \bibinfo {author}
  {\bibfnamefont {H.~I.}\ \bibnamefont {Rivera-Arrieta}}, \bibinfo {author}
  {\bibfnamefont {M.}~\bibnamefont {Ropo}}, \bibinfo {author} {\bibfnamefont
  {M.}~\bibnamefont {Rossi}}, \bibinfo {author} {\bibfnamefont
  {V.}~\bibnamefont {Ruiz}}, \bibinfo {author} {\bibfnamefont {N.}~\bibnamefont
  {Rybin}}, \bibinfo {author} {\bibfnamefont {A.}~\bibnamefont {Sanfilippo}},
  \bibinfo {author} {\bibfnamefont {M.}~\bibnamefont {Scheffler}}, \bibinfo
  {author} {\bibfnamefont {C.}~\bibnamefont {Scheurer}}, \bibinfo {author}
  {\bibfnamefont {C.}~\bibnamefont {Schober}}, \bibinfo {author} {\bibfnamefont
  {F.}~\bibnamefont {Schubert}}, \bibinfo {author} {\bibfnamefont
  {T.}~\bibnamefont {Shen}}, \bibinfo {author} {\bibfnamefont {C.}~\bibnamefont
  {Shepard}}, \bibinfo {author} {\bibfnamefont {H.}~\bibnamefont {Shang}},
  \bibinfo {author} {\bibfnamefont {K.}~\bibnamefont {Shibata}}, \bibinfo
  {author} {\bibfnamefont {A.}~\bibnamefont {Sobolev}}, \bibinfo {author}
  {\bibfnamefont {R.}~\bibnamefont {Song}}, \bibinfo {author} {\bibfnamefont
  {A.}~\bibnamefont {Soon}}, \bibinfo {author} {\bibfnamefont {D.~T.}\
  \bibnamefont {Speckhard}}, \bibinfo {author} {\bibfnamefont {P.~V.}\
  \bibnamefont {Stishenko}}, \bibinfo {author} {\bibfnamefont {E.}~\bibnamefont
  {Stocco}}, \bibinfo {author} {\bibfnamefont {M.~N.}\ \bibnamefont {Tahir}},
  \bibinfo {author} {\bibfnamefont {I.}~\bibnamefont {Takahara}}, \bibinfo
  {author} {\bibfnamefont {J.}~\bibnamefont {Tang}}, \bibinfo {author}
  {\bibfnamefont {Z.}~\bibnamefont {Tang}}, \bibinfo {author} {\bibfnamefont
  {T.}~\bibnamefont {Theis}}, \bibinfo {author} {\bibfnamefont
  {F.}~\bibnamefont {Theiss}}, \bibinfo {author} {\bibfnamefont
  {A.}~\bibnamefont {Tkatchenko}}, \bibinfo {author} {\bibfnamefont
  {M.}~\bibnamefont {Todorovi\'c}}, \bibinfo {author} {\bibfnamefont
  {G.}~\bibnamefont {Trenins}}, \bibinfo {author} {\bibfnamefont {O.~T.}\
  \bibnamefont {Unke}}, \bibinfo {author} {\bibfnamefont {A.}~\bibnamefont
  {V{\'a}zquez-Mayagoitia}}, \bibinfo {author} {\bibfnamefont {O.}~\bibnamefont
  {van Vuren}}, \bibinfo {author} {\bibfnamefont {D.}~\bibnamefont
  {Waldschmidt}}, \bibinfo {author} {\bibfnamefont {H.}~\bibnamefont {Wang}},
  \bibinfo {author} {\bibfnamefont {Y.}~\bibnamefont {Wang}}, \bibinfo {author}
  {\bibfnamefont {J.}~\bibnamefont {Wieferink}}, \bibinfo {author}
  {\bibfnamefont {J.}~\bibnamefont {Wilhelm}}, \bibinfo {author} {\bibfnamefont
  {S.}~\bibnamefont {Woodley}}, \bibinfo {author} {\bibfnamefont
  {J.}~\bibnamefont {Xu}}, \bibinfo {author} {\bibfnamefont {Y.}~\bibnamefont
  {Xu}}, \bibinfo {author} {\bibfnamefont {Y.}~\bibnamefont {Yao}}, \bibinfo
  {author} {\bibfnamefont {Y.}~\bibnamefont {Yao}}, \bibinfo {author}
  {\bibfnamefont {M.}~\bibnamefont {Yoon}}, \bibinfo {author} {\bibfnamefont
  {V.~W.-z.}\ \bibnamefont {Yu}}, \bibinfo {author} {\bibfnamefont
  {Z.}~\bibnamefont {Yuan}}, \bibinfo {author} {\bibfnamefont {M.}~\bibnamefont
  {Zacharias}}, \bibinfo {author} {\bibfnamefont {I.~Y.}\ \bibnamefont
  {Zhang}}, \bibinfo {author} {\bibfnamefont {M.-Y.}\ \bibnamefont {Zhang}},
  \bibinfo {author} {\bibfnamefont {W.}~\bibnamefont {Zhang}}, \bibinfo
  {author} {\bibfnamefont {X.}~\bibnamefont {Zhang}}, \bibinfo {author}
  {\bibfnamefont {R.}~\bibnamefont {Zhao}}, \bibinfo {author} {\bibfnamefont
  {S.}~\bibnamefont {Zhao}}, \bibinfo {author} {\bibfnamefont {R.}~\bibnamefont
  {Zhou}}, \bibinfo {author} {\bibfnamefont {Y.}~\bibnamefont {Zhou}},\ and\
  \bibinfo {author} {\bibfnamefont {T.}~\bibnamefont {Zhu}},\ }\bibfield
  {title} {\bibinfo {title} {Roadmap on advancements of the {{FHI-aims}}
  software package},\ }\bibfield  {journal} {\bibinfo  {journal} {Electron.
  Struct.}\ }\href {https://doi.org/10.1088/2516-1075/ae8067}
  {10.1088/2516-1075/ae8067} (\bibinfo {year} {2026}),\ \bibinfo {note} {in
  press}\BibitemShut {NoStop}%
\bibitem [{\citenamefont {Bloch}(1929)}]{bloch1929quantenmechanik}%
  \BibitemOpen
  \bibfield  {author} {\bibinfo {author} {\bibfnamefont {F.}~\bibnamefont
  {Bloch}},\ }\bibfield  {title} {\bibinfo {title} {{{\"U}ber die
  Quantenmechanik der Elektronen in Kristallgittern}},\ }\href@noop {}
  {\bibfield  {journal} {\bibinfo  {journal} {Zeitschrift f{\"u}r Physik}\
  }\textbf {\bibinfo {volume} {52}},\ \bibinfo {pages} {555} (\bibinfo {year}
  {1929})}\BibitemShut {NoStop}%
\bibitem [{\citenamefont {Adler}(1962)}]{adler1962quantum}%
  \BibitemOpen
  \bibfield  {author} {\bibinfo {author} {\bibfnamefont {S.~L.}\ \bibnamefont
  {Adler}},\ }\bibfield  {title} {\bibinfo {title} {Quantum theory of the
  dielectric constant in real solids},\ }\href@noop {} {\bibfield  {journal}
  {\bibinfo  {journal} {Physical Review}\ }\textbf {\bibinfo {volume} {126}},\
  \bibinfo {pages} {413} (\bibinfo {year} {1962})}\BibitemShut {NoStop}%
\bibitem [{\citenamefont {Wiser}(1963)}]{wiser1963dielectric}%
  \BibitemOpen
  \bibfield  {author} {\bibinfo {author} {\bibfnamefont {N.}~\bibnamefont
  {Wiser}},\ }\bibfield  {title} {\bibinfo {title} {Dielectric constant with
  local field effects included},\ }\href@noop {} {\bibfield  {journal}
  {\bibinfo  {journal} {Physical Review}\ }\textbf {\bibinfo {volume} {129}},\
  \bibinfo {pages} {62} (\bibinfo {year} {1963})}\BibitemShut {NoStop}%
\bibitem [{\citenamefont {Liu}\ \emph {et~al.}(2020)\citenamefont {Liu},
  \citenamefont {Kloppenburg}, \citenamefont {Yao}, \citenamefont {Ren},
  \citenamefont {Appel}, \citenamefont {Kanai},\ and\ \citenamefont
  {Blum}}]{liu2020all}%
  \BibitemOpen
  \bibfield  {author} {\bibinfo {author} {\bibfnamefont {C.}~\bibnamefont
  {Liu}}, \bibinfo {author} {\bibfnamefont {J.}~\bibnamefont {Kloppenburg}},
  \bibinfo {author} {\bibfnamefont {Y.}~\bibnamefont {Yao}}, \bibinfo {author}
  {\bibfnamefont {X.}~\bibnamefont {Ren}}, \bibinfo {author} {\bibfnamefont
  {H.}~\bibnamefont {Appel}}, \bibinfo {author} {\bibfnamefont
  {Y.}~\bibnamefont {Kanai}},\ and\ \bibinfo {author} {\bibfnamefont
  {V.}~\bibnamefont {Blum}},\ }\bibfield  {title} {\bibinfo {title}
  {All-electron ab initio {Bethe-Salpeter} equation approach to neutral
  excitations in molecules with numeric atom-centered orbitals},\ }\href
  {https://doi.org/10.1063/1.5123290} {\bibfield  {journal} {\bibinfo
  {journal} {The Journal of Chemical Physics}\ }\textbf {\bibinfo {volume}
  {152}},\ \bibinfo {pages} {044105} (\bibinfo {year} {2020})}\BibitemShut
  {NoStop}%
\bibitem [{\citenamefont {Sun}\ \emph {et~al.}(2017)\citenamefont {Sun},
  \citenamefont {Berkelbach}, \citenamefont {McClain},\ and\ \citenamefont
  {Chan}}]{sun2017gaussian}%
  \BibitemOpen
  \bibfield  {author} {\bibinfo {author} {\bibfnamefont {Q.}~\bibnamefont
  {Sun}}, \bibinfo {author} {\bibfnamefont {T.~C.}\ \bibnamefont {Berkelbach}},
  \bibinfo {author} {\bibfnamefont {J.~D.}\ \bibnamefont {McClain}},\ and\
  \bibinfo {author} {\bibfnamefont {G.~K.-L.}\ \bibnamefont {Chan}},\
  }\bibfield  {title} {\bibinfo {title} {{Gaussian} and plane-wave mixed
  density fitting for periodic systems},\ }\href
  {https://doi.org/10.1063/1.4998644} {\bibfield  {journal} {\bibinfo
  {journal} {The Journal of chemical physics}\ }\textbf {\bibinfo {volume}
  {147}},\ \bibinfo {pages} {164119} (\bibinfo {year} {2017})}\BibitemShut
  {NoStop}%
\bibitem [{\citenamefont {Ye}\ and\ \citenamefont
  {Berkelbach}(2021)}]{ye2021fast}%
  \BibitemOpen
  \bibfield  {author} {\bibinfo {author} {\bibfnamefont {H.-Z.}\ \bibnamefont
  {Ye}}\ and\ \bibinfo {author} {\bibfnamefont {T.~C.}\ \bibnamefont
  {Berkelbach}},\ }\bibfield  {title} {\bibinfo {title} {Fast periodic
  {Gaussian} density fitting by range separation},\ }\href
  {https://doi.org/10.1063/5.0046617} {\bibfield  {journal} {\bibinfo
  {journal} {The Journal of Chemical Physics}\ }\textbf {\bibinfo {volume}
  {154}},\ \bibinfo {pages} {131104} (\bibinfo {year} {2021})}\BibitemShut
  {NoStop}%
\bibitem [{\citenamefont {Ihrig}\ \emph {et~al.}(2015)\citenamefont {Ihrig},
  \citenamefont {Wieferink}, \citenamefont {Zhang}, \citenamefont {Ropo},
  \citenamefont {Ren}, \citenamefont {Rinke}, \citenamefont {Scheffler},\ and\
  \citenamefont {Blum}}]{ihrig2015accurate}%
  \BibitemOpen
  \bibfield  {author} {\bibinfo {author} {\bibfnamefont {A.~C.}\ \bibnamefont
  {Ihrig}}, \bibinfo {author} {\bibfnamefont {J.}~\bibnamefont {Wieferink}},
  \bibinfo {author} {\bibfnamefont {I.~Y.}\ \bibnamefont {Zhang}}, \bibinfo
  {author} {\bibfnamefont {M.}~\bibnamefont {Ropo}}, \bibinfo {author}
  {\bibfnamefont {X.}~\bibnamefont {Ren}}, \bibinfo {author} {\bibfnamefont
  {P.}~\bibnamefont {Rinke}}, \bibinfo {author} {\bibfnamefont
  {M.}~\bibnamefont {Scheffler}},\ and\ \bibinfo {author} {\bibfnamefont
  {V.}~\bibnamefont {Blum}},\ }\bibfield  {title} {\bibinfo {title} {Accurate
  localized resolution of identity approach for linear-scaling hybrid density
  functionals and for many-body perturbation theory},\ }\href
  {https://doi.org/10.1088/1367-2630/17/9/093020} {\bibfield  {journal}
  {\bibinfo  {journal} {New Journal of Physics}\ }\textbf {\bibinfo {volume}
  {17}},\ \bibinfo {pages} {093020} (\bibinfo {year} {2015})}\BibitemShut
  {NoStop}%
\bibitem [{\citenamefont {Merlot}\ \emph {et~al.}(2013)\citenamefont {Merlot},
  \citenamefont {Kj{\ae}rgaard}, \citenamefont {Helgaker}, \citenamefont
  {Lindh}, \citenamefont {Aquilante}, \citenamefont {Reine},\ and\
  \citenamefont {Pedersen}}]{merlot2013attractive}%
  \BibitemOpen
  \bibfield  {author} {\bibinfo {author} {\bibfnamefont {P.}~\bibnamefont
  {Merlot}}, \bibinfo {author} {\bibfnamefont {T.}~\bibnamefont
  {Kj{\ae}rgaard}}, \bibinfo {author} {\bibfnamefont {T.}~\bibnamefont
  {Helgaker}}, \bibinfo {author} {\bibfnamefont {R.}~\bibnamefont {Lindh}},
  \bibinfo {author} {\bibfnamefont {F.}~\bibnamefont {Aquilante}}, \bibinfo
  {author} {\bibfnamefont {S.}~\bibnamefont {Reine}},\ and\ \bibinfo {author}
  {\bibfnamefont {T.~B.}\ \bibnamefont {Pedersen}},\ }\bibfield  {title}
  {\bibinfo {title} {Attractive electron--electron interactions within robust
  local fitting approximations},\ }\href@noop {} {\bibfield  {journal}
  {\bibinfo  {journal} {Journal of Computational Chemistry}\ }\textbf {\bibinfo
  {volume} {34}},\ \bibinfo {pages} {1486} (\bibinfo {year}
  {2013})}\BibitemShut {NoStop}%
\bibitem [{\citenamefont {Wirz}\ \emph {et~al.}(2017)\citenamefont {Wirz},
  \citenamefont {Reine},\ and\ \citenamefont {Pedersen}}]{wirz2017resolution}%
  \BibitemOpen
  \bibfield  {author} {\bibinfo {author} {\bibfnamefont {L.~N.}\ \bibnamefont
  {Wirz}}, \bibinfo {author} {\bibfnamefont {S.~S.}\ \bibnamefont {Reine}},\
  and\ \bibinfo {author} {\bibfnamefont {T.~B.}\ \bibnamefont {Pedersen}},\
  }\bibfield  {title} {\bibinfo {title} {On resolution-of-the-identity electron
  repulsion integral approximations and variational stability},\ }\href@noop {}
  {\bibfield  {journal} {\bibinfo  {journal} {Journal of Chemical Theory and
  Computation}\ }\textbf {\bibinfo {volume} {13}},\ \bibinfo {pages} {4897}
  (\bibinfo {year} {2017})}\BibitemShut {NoStop}%
\bibitem [{\citenamefont {Zhou}\ \emph {et~al.}(2025)\citenamefont {Zhou},
  \citenamefont {Yao}, \citenamefont {Blum}, \citenamefont {Ren},\ and\
  \citenamefont {Kanai}}]{Zhou2025}%
  \BibitemOpen
  \bibfield  {author} {\bibinfo {author} {\bibfnamefont {R.}~\bibnamefont
  {Zhou}}, \bibinfo {author} {\bibfnamefont {Y.}~\bibnamefont {Yao}}, \bibinfo
  {author} {\bibfnamefont {V.}~\bibnamefont {Blum}}, \bibinfo {author}
  {\bibfnamefont {X.}~\bibnamefont {Ren}},\ and\ \bibinfo {author}
  {\bibfnamefont {Y.}~\bibnamefont {Kanai}},\ }\bibfield  {title} {\bibinfo
  {title} {All-{{Electron BSE}}@{{GW Method}} with {{Numeric Atom-Centered
  Orbitals}} for {{Extended Periodic Systems}}},\ }\href
  {https://doi.org/10.1021/acs.jctc.4c01245} {\bibfield  {journal} {\bibinfo
  {journal} {J. Chem. Theory Comput.}\ }\textbf {\bibinfo {volume} {21}},\
  \bibinfo {pages} {291} (\bibinfo {year} {2025})}\BibitemShut {NoStop}%
\bibitem [{\citenamefont {Levchenko}\ \emph {et~al.}(2015)\citenamefont
  {Levchenko}, \citenamefont {Ren}, \citenamefont {Wieferink}, \citenamefont
  {Johanni}, \citenamefont {Rinke}, \citenamefont {Blum},\ and\ \citenamefont
  {Scheffler}}]{levchenko2015hybrid}%
  \BibitemOpen
  \bibfield  {author} {\bibinfo {author} {\bibfnamefont {S.~V.}\ \bibnamefont
  {Levchenko}}, \bibinfo {author} {\bibfnamefont {X.}~\bibnamefont {Ren}},
  \bibinfo {author} {\bibfnamefont {J.}~\bibnamefont {Wieferink}}, \bibinfo
  {author} {\bibfnamefont {R.}~\bibnamefont {Johanni}}, \bibinfo {author}
  {\bibfnamefont {P.}~\bibnamefont {Rinke}}, \bibinfo {author} {\bibfnamefont
  {V.}~\bibnamefont {Blum}},\ and\ \bibinfo {author} {\bibfnamefont
  {M.}~\bibnamefont {Scheffler}},\ }\bibfield  {title} {\bibinfo {title}
  {Hybrid functionals for large periodic systems in an all-electron, numeric
  atom-centered basis framework},\ }\href
  {https://doi.org/10.1016/j.cpc.2015.02.021} {\bibfield  {journal} {\bibinfo
  {journal} {Computer Physics Communications}\ }\textbf {\bibinfo {volume}
  {192}},\ \bibinfo {pages} {60} (\bibinfo {year} {2015})}\BibitemShut
  {NoStop}%
\bibitem [{\citenamefont {Zhang}\ \emph {et~al.}(2019)\citenamefont {Zhang},
  \citenamefont {Logsdail}, \citenamefont {Ren}, \citenamefont {Levchenko},
  \citenamefont {Ghiringhelli},\ and\ \citenamefont
  {Scheffler}}]{zhang2019main}%
  \BibitemOpen
  \bibfield  {author} {\bibinfo {author} {\bibfnamefont {I.~Y.}\ \bibnamefont
  {Zhang}}, \bibinfo {author} {\bibfnamefont {A.~J.}\ \bibnamefont {Logsdail}},
  \bibinfo {author} {\bibfnamefont {X.}~\bibnamefont {Ren}}, \bibinfo {author}
  {\bibfnamefont {S.~V.}\ \bibnamefont {Levchenko}}, \bibinfo {author}
  {\bibfnamefont {L.}~\bibnamefont {Ghiringhelli}},\ and\ \bibinfo {author}
  {\bibfnamefont {M.}~\bibnamefont {Scheffler}},\ }\bibfield  {title} {\bibinfo
  {title} {Main-group test set for materials science and engineering with
  user-friendly graphical tools for error analysis: systematic benchmark of the
  numerical and intrinsic errors in state-of-the-art electronic-structure
  approximations},\ }\href@noop {} {\bibfield  {journal} {\bibinfo  {journal}
  {New Journal of Physics}\ }\textbf {\bibinfo {volume} {21}},\ \bibinfo
  {pages} {013025} (\bibinfo {year} {2019})}\BibitemShut {NoStop}%
\bibitem [{\citenamefont {Shi}\ \emph {et~al.}(2024)\citenamefont {Shi},
  \citenamefont {Lin}, \citenamefont {Zhang}, \citenamefont {He},\ and\
  \citenamefont {Ren}}]{shi2024subquadratic}%
  \BibitemOpen
  \bibfield  {author} {\bibinfo {author} {\bibfnamefont {R.}~\bibnamefont
  {Shi}}, \bibinfo {author} {\bibfnamefont {P.}~\bibnamefont {Lin}}, \bibinfo
  {author} {\bibfnamefont {M.-Y.}\ \bibnamefont {Zhang}}, \bibinfo {author}
  {\bibfnamefont {L.}~\bibnamefont {He}},\ and\ \bibinfo {author}
  {\bibfnamefont {X.}~\bibnamefont {Ren}},\ }\bibfield  {title} {\bibinfo
  {title} {Subquadratic-scaling real-space random phase approximation
  correlation energy calculations for periodic systems with numerical atomic
  orbitals},\ }\href {https://doi.org/10.1103/PhysRevB.109.035103} {\bibfield
  {journal} {\bibinfo  {journal} {Physical Review B}\ }\textbf {\bibinfo
  {volume} {109}},\ \bibinfo {pages} {035103} (\bibinfo {year}
  {2024})}\BibitemShut {NoStop}%
\bibitem [{\citenamefont {Kokott}\ \emph {et~al.}(2024)\citenamefont {Kokott},
  \citenamefont {Merz}, \citenamefont {Yao}, \citenamefont {Carbogno},
  \citenamefont {Rossi}, \citenamefont {Havu}, \citenamefont {Rampp},
  \citenamefont {Scheffler},\ and\ \citenamefont {Blum}}]{kokott2024efficient}%
  \BibitemOpen
  \bibfield  {author} {\bibinfo {author} {\bibfnamefont {S.}~\bibnamefont
  {Kokott}}, \bibinfo {author} {\bibfnamefont {F.}~\bibnamefont {Merz}},
  \bibinfo {author} {\bibfnamefont {Y.}~\bibnamefont {Yao}}, \bibinfo {author}
  {\bibfnamefont {C.}~\bibnamefont {Carbogno}}, \bibinfo {author}
  {\bibfnamefont {M.}~\bibnamefont {Rossi}}, \bibinfo {author} {\bibfnamefont
  {V.}~\bibnamefont {Havu}}, \bibinfo {author} {\bibfnamefont {M.}~\bibnamefont
  {Rampp}}, \bibinfo {author} {\bibfnamefont {M.}~\bibnamefont {Scheffler}},\
  and\ \bibinfo {author} {\bibfnamefont {V.}~\bibnamefont {Blum}},\ }\bibfield
  {title} {\bibinfo {title} {Efficient all-electron hybrid density functionals
  for atomistic simulations beyond 10 000 atoms},\ }\href
  {https://doi.org/10.1063/5.0208103} {\bibfield  {journal} {\bibinfo
  {journal} {The Journal of Chemical Physics}\ }\textbf {\bibinfo {volume}
  {161}},\ \bibinfo {pages} {024112} (\bibinfo {year} {2024})}\BibitemShut
  {NoStop}%
\bibitem [{\citenamefont {Gygi}\ and\ \citenamefont
  {Baldereschi}(1986)}]{gygi1986self}%
  \BibitemOpen
  \bibfield  {author} {\bibinfo {author} {\bibfnamefont {F.}~\bibnamefont
  {Gygi}}\ and\ \bibinfo {author} {\bibfnamefont {A.}~\bibnamefont
  {Baldereschi}},\ }\bibfield  {title} {\bibinfo {title} {Self-consistent
  {Hartree-Fock} and screened-exchange calculations in solids: Application to
  silicon},\ }\href@noop {} {\bibfield  {journal} {\bibinfo  {journal}
  {Physical Review B}\ }\textbf {\bibinfo {volume} {34}},\ \bibinfo {pages}
  {4405} (\bibinfo {year} {1986})}\BibitemShut {NoStop}%
\bibitem [{\citenamefont {Broqvist}\ \emph {et~al.}(2009)\citenamefont
  {Broqvist}, \citenamefont {Alkauskas},\ and\ \citenamefont
  {Pasquarello}}]{broqvist2009hybrid}%
  \BibitemOpen
  \bibfield  {author} {\bibinfo {author} {\bibfnamefont {P.}~\bibnamefont
  {Broqvist}}, \bibinfo {author} {\bibfnamefont {A.}~\bibnamefont
  {Alkauskas}},\ and\ \bibinfo {author} {\bibfnamefont {A.}~\bibnamefont
  {Pasquarello}},\ }\bibfield  {title} {\bibinfo {title} {Hybrid-functional
  calculations with plane-wave basis sets: Effect of singularity correction on
  total energies, energy eigenvalues, and defect energy levels},\ }\href
  {https://doi.org/10.1103/PhysRevB.80.085114} {\bibfield  {journal} {\bibinfo
  {journal} {Phys. Rev. B}\ }\textbf {\bibinfo {volume} {80}},\ \bibinfo
  {pages} {085114} (\bibinfo {year} {2009})}\BibitemShut {NoStop}%
\bibitem [{\citenamefont {Ismail-Beigi}(2006)}]{ismail2006truncation}%
  \BibitemOpen
  \bibfield  {author} {\bibinfo {author} {\bibfnamefont {S.}~\bibnamefont
  {Ismail-Beigi}},\ }\bibfield  {title} {\bibinfo {title} {Truncation of
  periodic image interactions for confined systems},\ }\href
  {https://doi.org/10.1103/PhysRevB.73.233103} {\bibfield  {journal} {\bibinfo
  {journal} {Physical Review B}\ }\textbf {\bibinfo {volume} {73}},\ \bibinfo
  {pages} {233103} (\bibinfo {year} {2006})}\BibitemShut {NoStop}%
\bibitem [{\citenamefont {Rozzi}\ \emph {et~al.}(2006)\citenamefont {Rozzi},
  \citenamefont {Varsano}, \citenamefont {Marini}, \citenamefont {Gross},\ and\
  \citenamefont {Rubio}}]{rozzi2006exact}%
  \BibitemOpen
  \bibfield  {author} {\bibinfo {author} {\bibfnamefont {C.~A.}\ \bibnamefont
  {Rozzi}}, \bibinfo {author} {\bibfnamefont {D.}~\bibnamefont {Varsano}},
  \bibinfo {author} {\bibfnamefont {A.}~\bibnamefont {Marini}}, \bibinfo
  {author} {\bibfnamefont {E.~K.~U.}\ \bibnamefont {Gross}},\ and\ \bibinfo
  {author} {\bibfnamefont {A.}~\bibnamefont {Rubio}},\ }\bibfield  {title}
  {\bibinfo {title} {Exact {Coulomb} cutoff technique for supercell
  calculations},\ }\href {https://doi.org/10.1103/PhysRevB.73.205119}
  {\bibfield  {journal} {\bibinfo  {journal} {Physical Review B}\ }\textbf
  {\bibinfo {volume} {73}},\ \bibinfo {pages} {205119} (\bibinfo {year}
  {2006})}\BibitemShut {NoStop}%
\bibitem [{\citenamefont {Spencer}\ and\ \citenamefont
  {Alavi}(2008)}]{spencer2008efficient}%
  \BibitemOpen
  \bibfield  {author} {\bibinfo {author} {\bibfnamefont {J.}~\bibnamefont
  {Spencer}}\ and\ \bibinfo {author} {\bibfnamefont {A.}~\bibnamefont
  {Alavi}},\ }\bibfield  {title} {\bibinfo {title} {Efficient calculation of
  the exact exchange energy in periodic systems using a truncated {Coulomb}
  potential},\ }\href {https://doi.org/10.1103/PhysRevB.77.193110} {\bibfield
  {journal} {\bibinfo  {journal} {Physical Review B}\ }\textbf {\bibinfo
  {volume} {77}},\ \bibinfo {pages} {193110} (\bibinfo {year}
  {2008})}\BibitemShut {NoStop}%
\bibitem [{\citenamefont {H{\"u}ser}\ \emph
  {et~al.}(2013{\natexlab{b}})\citenamefont {H{\"u}ser}, \citenamefont
  {Olsen},\ and\ \citenamefont {Thygesen}}]{huser2013dielectric}%
  \BibitemOpen
  \bibfield  {author} {\bibinfo {author} {\bibfnamefont {F.}~\bibnamefont
  {H{\"u}ser}}, \bibinfo {author} {\bibfnamefont {T.}~\bibnamefont {Olsen}},\
  and\ \bibinfo {author} {\bibfnamefont {K.~S.}\ \bibnamefont {Thygesen}},\
  }\bibfield  {title} {\bibinfo {title} {How dielectric screening in
  two-dimensional crystals affects the convergence of excited-state
  calculations: Monolayer {MoS$_2$}},\ }\href
  {https://doi.org/10.1103/PhysRevB.88.245309} {\bibfield  {journal} {\bibinfo
  {journal} {Physical Review B}\ }\textbf {\bibinfo {volume} {88}},\ \bibinfo
  {pages} {245309} (\bibinfo {year} {2013}{\natexlab{b}})}\BibitemShut
  {NoStop}%
\bibitem [{\citenamefont {Gong}\ \emph
  {et~al.}(2026{\natexlab{a}})\citenamefont {Gong}, \citenamefont {Zhang},
  \citenamefont {Lin}, \citenamefont {Jia}, \citenamefont {Guan}, \citenamefont
  {He},\ and\ \citenamefont {Ren}}]{gong2026}%
  \BibitemOpen
  \bibfield  {author} {\bibinfo {author} {\bibfnamefont {H.}~\bibnamefont
  {Gong}}, \bibinfo {author} {\bibfnamefont {M.-Y.}\ \bibnamefont {Zhang}},
  \bibinfo {author} {\bibfnamefont {P.}~\bibnamefont {Lin}}, \bibinfo {author}
  {\bibfnamefont {B.}~\bibnamefont {Jia}}, \bibinfo {author} {\bibfnamefont
  {Z.}~\bibnamefont {Guan}}, \bibinfo {author} {\bibfnamefont {L.}~\bibnamefont
  {He}},\ and\ \bibinfo {author} {\bibfnamefont {X.}~\bibnamefont {Ren}},\
  }\bibfield  {title} {\bibinfo {title} {{$G^0W^0$} implementation based on the
  pseudopotential and numerical-atomic-orbital basis-set framework: Algorithms
  and benchmarks},\ }\href {https://doi.org/10.1103/47j8-8kll} {\bibfield
  {journal} {\bibinfo  {journal} {Phys. Rev. B}\ }\textbf {\bibinfo {volume}
  {114}},\ \bibinfo {pages} {175139} (\bibinfo {year}
  {2026}{\natexlab{a}})}\BibitemShut {NoStop}%
\bibitem [{\citenamefont {{Lew Yan Voon}}\ and\ \citenamefont
  {Willatzen}(2009)}]{lewyanvoon2009}%
  \BibitemOpen
  \bibfield  {author} {\bibinfo {author} {\bibfnamefont {L.~C.}\ \bibnamefont
  {{Lew Yan Voon}}}\ and\ \bibinfo {author} {\bibfnamefont {M.}~\bibnamefont
  {Willatzen}},\ }\href {https://doi.org/10.1007/978-3-540-92872-0} {\emph
  {\bibinfo {title} {The $k \cdot p$ Method: Electronic Properties of
  Semiconductors}}}\ (\bibinfo  {publisher} {Springer},\ \bibinfo {address}
  {Berlin, Heidelberg},\ \bibinfo {year} {2009})\BibitemShut {NoStop}%
\bibitem [{\citenamefont {Freysoldt}\ \emph {et~al.}(2007)\citenamefont
  {Freysoldt}, \citenamefont {Eggert}, \citenamefont {Rinke}, \citenamefont
  {Schindlmayr}, \citenamefont {Godby},\ and\ \citenamefont
  {Scheffler}}]{freysoldt2007dielectric}%
  \BibitemOpen
  \bibfield  {author} {\bibinfo {author} {\bibfnamefont {C.}~\bibnamefont
  {Freysoldt}}, \bibinfo {author} {\bibfnamefont {P.}~\bibnamefont {Eggert}},
  \bibinfo {author} {\bibfnamefont {P.}~\bibnamefont {Rinke}}, \bibinfo
  {author} {\bibfnamefont {A.}~\bibnamefont {Schindlmayr}}, \bibinfo {author}
  {\bibfnamefont {R.~W.}\ \bibnamefont {Godby}},\ and\ \bibinfo {author}
  {\bibfnamefont {M.}~\bibnamefont {Scheffler}},\ }\bibfield  {title} {\bibinfo
  {title} {Dielectric anisotropy in the {GW} space--time method},\ }\href
  {https://doi.org/10.1016/j.cpc.2006.07.018} {\bibfield  {journal} {\bibinfo
  {journal} {Comput. Phys. Commun.}\ }\textbf {\bibinfo {volume} {176}},\
  \bibinfo {pages} {1} (\bibinfo {year} {2007})}\BibitemShut {NoStop}%
\bibitem [{\citenamefont {Azizi}\ \emph {et~al.}(2023)\citenamefont {Azizi},
  \citenamefont {Wilhelm}, \citenamefont {Golze}, \citenamefont {Giantomassi},
  \citenamefont {Panad\'es-Barrueta}, \citenamefont {Delesma}, \citenamefont
  {Buccheri}, \citenamefont {Gulans}, \citenamefont {Rinke}, \citenamefont
  {Draxl},\ and\ \citenamefont {Gonze}}]{AziziM2023}%
  \BibitemOpen
  \bibfield  {author} {\bibinfo {author} {\bibfnamefont {M.}~\bibnamefont
  {Azizi}}, \bibinfo {author} {\bibfnamefont {J.}~\bibnamefont {Wilhelm}},
  \bibinfo {author} {\bibfnamefont {D.}~\bibnamefont {Golze}}, \bibinfo
  {author} {\bibfnamefont {M.}~\bibnamefont {Giantomassi}}, \bibinfo {author}
  {\bibfnamefont {R.~L.}\ \bibnamefont {Panad\'es-Barrueta}}, \bibinfo {author}
  {\bibfnamefont {F.~A.}\ \bibnamefont {Delesma}}, \bibinfo {author}
  {\bibfnamefont {A.}~\bibnamefont {Buccheri}}, \bibinfo {author}
  {\bibfnamefont {A.}~\bibnamefont {Gulans}}, \bibinfo {author} {\bibfnamefont
  {P.}~\bibnamefont {Rinke}}, \bibinfo {author} {\bibfnamefont
  {C.}~\bibnamefont {Draxl}},\ and\ \bibinfo {author} {\bibfnamefont
  {X.}~\bibnamefont {Gonze}},\ }\bibfield  {title} {\bibinfo {title}
  {Time-frequency component of the {{GreenX}} library: {{Minimax}} grids for
  efficient {{RPA}} and {{GW}} calculations},\ }\href
  {https://doi.org/10.21105/joss.05570} {\bibfield  {journal} {\bibinfo
  {journal} {J. Open Source Softw.}\ }\textbf {\bibinfo {volume} {8}},\
  \bibinfo {pages} {5570} (\bibinfo {year} {2023})}\BibitemShut {NoStop}%
\bibitem [{lib(2026{\natexlab{c}})}]{libri-repo}%
  \BibitemOpen
  \href@noop {} {\bibinfo {title} {{LibRI repository}:
  \url{https://github.com/abacusmodeling/LibRI}}} (\bibinfo {year}
  {2026}{\natexlab{c}})\BibitemShut {NoStop}%
\bibitem [{\citenamefont {Kammerlander}\ \emph {et~al.}(2012)\citenamefont
  {Kammerlander}, \citenamefont {Botti}, \citenamefont {Marques}, \citenamefont
  {Marini},\ and\ \citenamefont {Attaccalite}}]{kammerlander2012speeding}%
  \BibitemOpen
  \bibfield  {author} {\bibinfo {author} {\bibfnamefont {D.}~\bibnamefont
  {Kammerlander}}, \bibinfo {author} {\bibfnamefont {S.}~\bibnamefont {Botti}},
  \bibinfo {author} {\bibfnamefont {M.~A.}\ \bibnamefont {Marques}}, \bibinfo
  {author} {\bibfnamefont {A.}~\bibnamefont {Marini}},\ and\ \bibinfo {author}
  {\bibfnamefont {C.}~\bibnamefont {Attaccalite}},\ }\bibfield  {title}
  {\bibinfo {title} {Speeding up the solution of the {Bethe-Salpeter} equation
  by a double-grid method and {Wannier} interpolation},\ }\href
  {https://doi.org/10.1103/PhysRevB.86.125203} {\bibfield  {journal} {\bibinfo
  {journal} {Physical Review B}\ }\textbf {\bibinfo {volume} {86}},\ \bibinfo
  {pages} {125203} (\bibinfo {year} {2012})}\BibitemShut {NoStop}%
\bibitem [{\citenamefont {Gillet}\ \emph {et~al.}(2016)\citenamefont {Gillet},
  \citenamefont {Giantomassi},\ and\ \citenamefont
  {Gonze}}]{gillet2016efficient}%
  \BibitemOpen
  \bibfield  {author} {\bibinfo {author} {\bibfnamefont {Y.}~\bibnamefont
  {Gillet}}, \bibinfo {author} {\bibfnamefont {M.}~\bibnamefont
  {Giantomassi}},\ and\ \bibinfo {author} {\bibfnamefont {X.}~\bibnamefont
  {Gonze}},\ }\bibfield  {title} {\bibinfo {title} {Efficient on-the-fly
  interpolation technique for {Bethe--Salpeter} calculations of optical
  spectra},\ }\href {https://doi.org/10.1016/j.cpc.2016.02.008} {\bibfield
  {journal} {\bibinfo  {journal} {Computer Physics Communications}\ }\textbf
  {\bibinfo {volume} {203}},\ \bibinfo {pages} {83} (\bibinfo {year}
  {2016})}\BibitemShut {NoStop}%
\bibitem [{\citenamefont {Cao}\ \emph {et~al.}(2025)\citenamefont {Cao},
  \citenamefont {Zhang}, \citenamefont {Lin}, \citenamefont {Chen},\ and\
  \citenamefont {Ren}}]{cao2025applying}%
  \BibitemOpen
  \bibfield  {author} {\bibinfo {author} {\bibfnamefont {Y.}~\bibnamefont
  {Cao}}, \bibinfo {author} {\bibfnamefont {M.-Y.}\ \bibnamefont {Zhang}},
  \bibinfo {author} {\bibfnamefont {P.}~\bibnamefont {Lin}}, \bibinfo {author}
  {\bibfnamefont {M.}~\bibnamefont {Chen}},\ and\ \bibinfo {author}
  {\bibfnamefont {X.}~\bibnamefont {Ren}},\ }\bibfield  {title} {\bibinfo
  {title} {Applying space-group symmetry to speed up hybrid-functional
  calculations within the framework of numerical atomic orbitals},\ }\href
  {https://doi.org/10.1021/acs.jctc.5c00537} {\bibfield  {journal} {\bibinfo
  {journal} {Journal of Chemical Theory and Computation}\ }\textbf {\bibinfo
  {volume} {21}},\ \bibinfo {pages} {8086} (\bibinfo {year}
  {2025})}\BibitemShut {NoStop}%
\bibitem [{\citenamefont {Guan}\ \emph {et~al.}(2026)\citenamefont {Guan},
  \citenamefont {Cao}, \citenamefont {Zhang}, \citenamefont {Lin},
  \citenamefont {Zhou},\ and\ \citenamefont {Ren}}]{guan2026efficient}%
  \BibitemOpen
  \bibfield  {author} {\bibinfo {author} {\bibfnamefont {Z.}~\bibnamefont
  {Guan}}, \bibinfo {author} {\bibfnamefont {Y.}~\bibnamefont {Cao}}, \bibinfo
  {author} {\bibfnamefont {M.-Y.}\ \bibnamefont {Zhang}}, \bibinfo {author}
  {\bibfnamefont {P.}~\bibnamefont {Lin}}, \bibinfo {author} {\bibfnamefont
  {R.}~\bibnamefont {Zhou}},\ and\ \bibinfo {author} {\bibfnamefont
  {X.}~\bibnamefont {Ren}},\ }\href@noop {} {\bibinfo {title} {Efficient
  {Bethe--Salpeter} equation calculations based on numerical atomic orbitals
  and norm-conserving pseudopotentials: Dual-{$\mathbf{k}$}-mesh strategy}}
  (\bibinfo {year} {2026}),\ \Eprint {https://arxiv.org/abs/2607.05853}
  {arXiv:2607.05853 [cond-mat.mtrl-sci]} \BibitemShut {NoStop}%
\bibitem [{\citenamefont {Zhou}\ \emph {et~al.}(2026)\citenamefont {Zhou},
  \citenamefont {Liu}, \citenamefont {Xu}, \citenamefont {Yao},\ and\
  \citenamefont {Kanai}}]{zhou2026all}%
  \BibitemOpen
  \bibfield  {author} {\bibinfo {author} {\bibfnamefont {R.}~\bibnamefont
  {Zhou}}, \bibinfo {author} {\bibfnamefont {S.}~\bibnamefont {Liu}}, \bibinfo
  {author} {\bibfnamefont {J.}~\bibnamefont {Xu}}, \bibinfo {author}
  {\bibfnamefont {Y.}~\bibnamefont {Yao}},\ and\ \bibinfo {author}
  {\bibfnamefont {Y.}~\bibnamefont {Kanai}},\ }\bibfield  {title} {\bibinfo
  {title} {All-electron dynamical {Bethe--Salpeter} equation for extended
  systems with atom-centered orbital basis},\ }\bibfield  {journal} {\bibinfo
  {journal} {Journal of Chemical Theory and Computation}\ }\href
  {https://doi.org/10.1021/acs.jctc.6c01133} {10.1021/acs.jctc.6c01133}
  (\bibinfo {year} {2026})\BibitemShut {NoStop}%
\bibitem [{\citenamefont {Yao}\ \emph {et~al.}(2022)\citenamefont {Yao},
  \citenamefont {Golze}, \citenamefont {Rinke}, \citenamefont {Blum},\ and\
  \citenamefont {Kanai}}]{yao2022all}%
  \BibitemOpen
  \bibfield  {author} {\bibinfo {author} {\bibfnamefont {Y.}~\bibnamefont
  {Yao}}, \bibinfo {author} {\bibfnamefont {D.}~\bibnamefont {Golze}}, \bibinfo
  {author} {\bibfnamefont {P.}~\bibnamefont {Rinke}}, \bibinfo {author}
  {\bibfnamefont {V.}~\bibnamefont {Blum}},\ and\ \bibinfo {author}
  {\bibfnamefont {Y.}~\bibnamefont {Kanai}},\ }\bibfield  {title} {\bibinfo
  {title} {All-electron {BSE@$GW$} method for {K}-edge core electron excitation
  energies},\ }\href {https://doi.org/10.1021/acs.jctc.1c01180} {\bibfield
  {journal} {\bibinfo  {journal} {Journal of Chemical Theory and Computation}\
  }\textbf {\bibinfo {volume} {18}},\ \bibinfo {pages} {1569} (\bibinfo {year}
  {2022})}\BibitemShut {NoStop}%
\bibitem [{\citenamefont {Zhang}\ \emph {et~al.}(2013)\citenamefont {Zhang},
  \citenamefont {Ren}, \citenamefont {Rinke}, \citenamefont {Blum},\ and\
  \citenamefont {Scheffler}}]{zhang2013numeric}%
  \BibitemOpen
  \bibfield  {author} {\bibinfo {author} {\bibfnamefont {I.~Y.}\ \bibnamefont
  {Zhang}}, \bibinfo {author} {\bibfnamefont {X.}~\bibnamefont {Ren}}, \bibinfo
  {author} {\bibfnamefont {P.}~\bibnamefont {Rinke}}, \bibinfo {author}
  {\bibfnamefont {V.}~\bibnamefont {Blum}},\ and\ \bibinfo {author}
  {\bibfnamefont {M.}~\bibnamefont {Scheffler}},\ }\bibfield  {title} {\bibinfo
  {title} {Numeric atom-centered-orbital basis sets with valence-correlation
  consistency from {H} to {Ar}},\ }\href@noop {} {\bibfield  {journal}
  {\bibinfo  {journal} {New Journal of Physics}\ }\textbf {\bibinfo {volume}
  {15}},\ \bibinfo {pages} {123033} (\bibinfo {year} {2013})}\BibitemShut
  {NoStop}%
\bibitem [{\citenamefont {Friedrich}\ \emph {et~al.}(2010)\citenamefont
  {Friedrich}, \citenamefont {Bl{\"u}gel},\ and\ \citenamefont
  {Schindlmayr}}]{friedrich2010efficient}%
  \BibitemOpen
  \bibfield  {author} {\bibinfo {author} {\bibfnamefont {C.}~\bibnamefont
  {Friedrich}}, \bibinfo {author} {\bibfnamefont {S.}~\bibnamefont
  {Bl{\"u}gel}},\ and\ \bibinfo {author} {\bibfnamefont {A.}~\bibnamefont
  {Schindlmayr}},\ }\bibfield  {title} {\bibinfo {title} {Efficient
  implementation of the {$GW$} approximation within the all-electron {FLAPW}
  method},\ }\href@noop {} {\bibfield  {journal} {\bibinfo  {journal} {Physical
  Review B}\ }\textbf {\bibinfo {volume} {81}},\ \bibinfo {pages} {125102}
  (\bibinfo {year} {2010})}\BibitemShut {NoStop}%
\bibitem [{\citenamefont {Jiang}\ \emph {et~al.}(2013)\citenamefont {Jiang},
  \citenamefont {G{\'o}mez-Abal}, \citenamefont {Li}, \citenamefont
  {Meisenbichler}, \citenamefont {Ambrosch-Draxl},\ and\ \citenamefont
  {Scheffler}}]{jiang2013fhi}%
  \BibitemOpen
  \bibfield  {author} {\bibinfo {author} {\bibfnamefont {H.}~\bibnamefont
  {Jiang}}, \bibinfo {author} {\bibfnamefont {R.~I.}\ \bibnamefont
  {G{\'o}mez-Abal}}, \bibinfo {author} {\bibfnamefont {X.-Z.}\ \bibnamefont
  {Li}}, \bibinfo {author} {\bibfnamefont {C.}~\bibnamefont {Meisenbichler}},
  \bibinfo {author} {\bibfnamefont {C.}~\bibnamefont {Ambrosch-Draxl}},\ and\
  \bibinfo {author} {\bibfnamefont {M.}~\bibnamefont {Scheffler}},\ }\bibfield
  {title} {\bibinfo {title} {{FHI-gap}: A {$GW$} code based on the all-electron
  augmented plane wave method},\ }\href@noop {} {\bibfield  {journal} {\bibinfo
   {journal} {Computer Physics Communications}\ }\textbf {\bibinfo {volume}
  {184}},\ \bibinfo {pages} {348} (\bibinfo {year} {2013})}\BibitemShut
  {NoStop}%
\bibitem [{\citenamefont {Jia}\ \emph {et~al.}(2026)\citenamefont {Jia},
  \citenamefont {Zhang}, \citenamefont {Guan}, \citenamefont {Gong},\ and\
  \citenamefont {Ren}}]{jia2026}%
  \BibitemOpen
  \bibfield  {author} {\bibinfo {author} {\bibfnamefont {B.}~\bibnamefont
  {Jia}}, \bibinfo {author} {\bibfnamefont {M.-Y.}\ \bibnamefont {Zhang}},
  \bibinfo {author} {\bibfnamefont {Z.}~\bibnamefont {Guan}}, \bibinfo {author}
  {\bibfnamefont {H.}~\bibnamefont {Gong}},\ and\ \bibinfo {author}
  {\bibfnamefont {X.}~\bibnamefont {Ren}},\ }\bibfield  {title} {\bibinfo
  {title} {All-electron quasiparticle self-consistent {{GW}} for molecules and
  periodic systems within the numerical atomic orbital framework},\ }\href
  {https://doi.org/10.1063/5.0332586} {\bibfield  {journal} {\bibinfo
  {journal} {J. Chem. Phys.}\ }\textbf {\bibinfo {volume} {164}},\ \bibinfo
  {pages} {194115} (\bibinfo {year} {2026})}\BibitemShut {NoStop}%
\bibitem [{\citenamefont {Giannozzi}\ \emph {et~al.}(2009)\citenamefont
  {Giannozzi}, \citenamefont {Baroni}, \citenamefont {Bonini}, \citenamefont
  {Calandra}, \citenamefont {Car}, \citenamefont {Cavazzoni}, \citenamefont
  {Ceresoli}, \citenamefont {Chiarotti}, \citenamefont {Cococcioni},
  \citenamefont {Dabo} \emph {et~al.}}]{giannozzi2009quantum}%
  \BibitemOpen
  \bibfield  {author} {\bibinfo {author} {\bibfnamefont {P.}~\bibnamefont
  {Giannozzi}}, \bibinfo {author} {\bibfnamefont {S.}~\bibnamefont {Baroni}},
  \bibinfo {author} {\bibfnamefont {N.}~\bibnamefont {Bonini}}, \bibinfo
  {author} {\bibfnamefont {M.}~\bibnamefont {Calandra}}, \bibinfo {author}
  {\bibfnamefont {R.}~\bibnamefont {Car}}, \bibinfo {author} {\bibfnamefont
  {C.}~\bibnamefont {Cavazzoni}}, \bibinfo {author} {\bibfnamefont
  {D.}~\bibnamefont {Ceresoli}}, \bibinfo {author} {\bibfnamefont {G.~L.}\
  \bibnamefont {Chiarotti}}, \bibinfo {author} {\bibfnamefont {M.}~\bibnamefont
  {Cococcioni}}, \bibinfo {author} {\bibfnamefont {I.}~\bibnamefont {Dabo}},
  \emph {et~al.},\ }\bibfield  {title} {\bibinfo {title} {{QUANTUM ESPRESSO}: a
  modular and open-source software project for quantum simulations of
  materials},\ }\href@noop {} {\bibfield  {journal} {\bibinfo  {journal}
  {Journal of physics: Condensed matter}\ }\textbf {\bibinfo {volume} {21}},\
  \bibinfo {pages} {395502} (\bibinfo {year} {2009})}\BibitemShut {NoStop}%
\bibitem [{\citenamefont {Begum}\ \emph {et~al.}(2021)\citenamefont {Begum},
  \citenamefont {Gruner}, \citenamefont {Vorwerk}, \citenamefont {Draxl},\ and\
  \citenamefont {Pentcheva}}]{begum2021theoretical}%
  \BibitemOpen
  \bibfield  {author} {\bibinfo {author} {\bibfnamefont {V.}~\bibnamefont
  {Begum}}, \bibinfo {author} {\bibfnamefont {M.~E.}\ \bibnamefont {Gruner}},
  \bibinfo {author} {\bibfnamefont {C.}~\bibnamefont {Vorwerk}}, \bibinfo
  {author} {\bibfnamefont {C.}~\bibnamefont {Draxl}},\ and\ \bibinfo {author}
  {\bibfnamefont {R.}~\bibnamefont {Pentcheva}},\ }\bibfield  {title} {\bibinfo
  {title} {Theoretical description of optical and {X}-ray absorption spectra of
  {MgO} including many-body effects},\ }\href
  {https://doi.org/10.1103/PhysRevB.103.195128} {\bibfield  {journal} {\bibinfo
   {journal} {Physical Review B}\ }\textbf {\bibinfo {volume} {103}},\ \bibinfo
  {pages} {195128} (\bibinfo {year} {2021})}\BibitemShut {NoStop}%
\bibitem [{\citenamefont {Huhn}\ and\ \citenamefont {Blum}(2017)}]{Huhn2017}%
  \BibitemOpen
  \bibfield  {author} {\bibinfo {author} {\bibfnamefont {W.~P.}\ \bibnamefont
  {Huhn}}\ and\ \bibinfo {author} {\bibfnamefont {V.}~\bibnamefont {Blum}},\
  }\bibfield  {title} {\bibinfo {title} {One-hundred-three compound
  band-structure benchmark of post-self-consistent spin-orbit coupling
  treatments in density functional theory},\ }\href
  {https://doi.org/10.1103/PhysRevMaterials.1.033803} {\bibfield  {journal}
  {\bibinfo  {journal} {Phys. Rev. Mater.}\ }\textbf {\bibinfo {volume} {1}},\
  \bibinfo {pages} {033803} (\bibinfo {year} {2017})}\BibitemShut {NoStop}%
\bibitem [{\citenamefont {Gui}\ \emph {et~al.}(2018)\citenamefont {Gui},
  \citenamefont {Holzer},\ and\ \citenamefont {Klopper}}]{gui2018accuracy}%
  \BibitemOpen
  \bibfield  {author} {\bibinfo {author} {\bibfnamefont {X.}~\bibnamefont
  {Gui}}, \bibinfo {author} {\bibfnamefont {C.}~\bibnamefont {Holzer}},\ and\
  \bibinfo {author} {\bibfnamefont {W.}~\bibnamefont {Klopper}},\ }\bibfield
  {title} {\bibinfo {title} {Accuracy assessment of {GW} starting points for
  calculating molecular excitation energies using the {Bethe--Salpeter}
  formalism},\ }\href@noop {} {\bibfield  {journal} {\bibinfo  {journal}
  {Journal of Chemical Theory and Computation}\ }\textbf {\bibinfo {volume}
  {14}},\ \bibinfo {pages} {2127} (\bibinfo {year} {2018})}\BibitemShut
  {NoStop}%
\bibitem [{\citenamefont {Baym}\ and\ \citenamefont
  {Kadanoff}(1961)}]{baym1961conservation}%
  \BibitemOpen
  \bibfield  {author} {\bibinfo {author} {\bibfnamefont {G.}~\bibnamefont
  {Baym}}\ and\ \bibinfo {author} {\bibfnamefont {L.~P.}\ \bibnamefont
  {Kadanoff}},\ }\bibfield  {title} {\bibinfo {title} {Conservation laws and
  correlation functions},\ }\href@noop {} {\bibfield  {journal} {\bibinfo
  {journal} {Physical Review}\ }\textbf {\bibinfo {volume} {124}},\ \bibinfo
  {pages} {287} (\bibinfo {year} {1961})}\BibitemShut {NoStop}%
\bibitem [{\citenamefont {Baym}(1962)}]{baym1962self}%
  \BibitemOpen
  \bibfield  {author} {\bibinfo {author} {\bibfnamefont {G.}~\bibnamefont
  {Baym}},\ }\bibfield  {title} {\bibinfo {title} {Self-consistent
  approximations in many-body systems},\ }\href@noop {} {\bibfield  {journal}
  {\bibinfo  {journal} {Physical review}\ }\textbf {\bibinfo {volume} {127}},\
  \bibinfo {pages} {1391} (\bibinfo {year} {1962})}\BibitemShut {NoStop}%
\bibitem [{\citenamefont {Cunningham}\ \emph {et~al.}(2023)\citenamefont
  {Cunningham}, \citenamefont {Gr{\"u}ning}, \citenamefont {Pashov},\ and\
  \citenamefont {van Schilfgaarde}}]{Cunningham2023}%
  \BibitemOpen
  \bibfield  {author} {\bibinfo {author} {\bibfnamefont {B.}~\bibnamefont
  {Cunningham}}, \bibinfo {author} {\bibfnamefont {M.}~\bibnamefont
  {Gr{\"u}ning}}, \bibinfo {author} {\bibfnamefont {D.}~\bibnamefont
  {Pashov}},\ and\ \bibinfo {author} {\bibfnamefont {M.}~\bibnamefont {van
  Schilfgaarde}},\ }\bibfield  {title} {\bibinfo {title} {{QS$G\hat{W}$}:
  Quasiparticle self-consistent {$GW$} with ladder diagrams in {$W$}},\ }\href
  {https://doi.org/10.1103/PhysRevB.108.165104} {\bibfield  {journal} {\bibinfo
   {journal} {Physical Review B}\ }\textbf {\bibinfo {volume} {108}},\ \bibinfo
  {pages} {165104} (\bibinfo {year} {2023})}\BibitemShut {NoStop}%
\bibitem [{\citenamefont {Shishkin}\ \emph {et~al.}(2007)\citenamefont
  {Shishkin}, \citenamefont {Marsman},\ and\ \citenamefont
  {Kresse}}]{shishkin2007accurate}%
  \BibitemOpen
  \bibfield  {author} {\bibinfo {author} {\bibfnamefont {M.}~\bibnamefont
  {Shishkin}}, \bibinfo {author} {\bibfnamefont {M.}~\bibnamefont {Marsman}},\
  and\ \bibinfo {author} {\bibfnamefont {G.}~\bibnamefont {Kresse}},\
  }\bibfield  {title} {\bibinfo {title} {Accurate quasiparticle spectra from
  self-consistent {GW} calculations with vertex corrections},\ }\href
  {https://doi.org/10.1103/PhysRevLett.99.246403} {\bibfield  {journal}
  {\bibinfo  {journal} {Phys. Rev. Lett.}\ }\textbf {\bibinfo {volume} {99}},\
  \bibinfo {pages} {246403} (\bibinfo {year} {2007})}\BibitemShut {NoStop}%
\bibitem [{\citenamefont {Ren}\ \emph {et~al.}(2015)\citenamefont {Ren},
  \citenamefont {Marom}, \citenamefont {Caruso}, \citenamefont {Scheffler},\
  and\ \citenamefont {Rinke}}]{ren2015beyond}%
  \BibitemOpen
  \bibfield  {author} {\bibinfo {author} {\bibfnamefont {X.}~\bibnamefont
  {Ren}}, \bibinfo {author} {\bibfnamefont {N.}~\bibnamefont {Marom}}, \bibinfo
  {author} {\bibfnamefont {F.}~\bibnamefont {Caruso}}, \bibinfo {author}
  {\bibfnamefont {M.}~\bibnamefont {Scheffler}},\ and\ \bibinfo {author}
  {\bibfnamefont {P.}~\bibnamefont {Rinke}},\ }\bibfield  {title} {\bibinfo
  {title} {Beyond the {GW} approximation: A second-order screened exchange
  correction},\ }\href {https://doi.org/10.1103/PhysRevB.92.081104} {\bibfield
  {journal} {\bibinfo  {journal} {Phys. Rev. B}\ }\textbf {\bibinfo {volume}
  {92}},\ \bibinfo {pages} {081104(R)} (\bibinfo {year} {2015})}\BibitemShut
  {NoStop}%
\bibitem [{\citenamefont {Wang}\ \emph {et~al.}(2021)\citenamefont {Wang},
  \citenamefont {Rinke},\ and\ \citenamefont {Ren}}]{wang2021assessing}%
  \BibitemOpen
  \bibfield  {author} {\bibinfo {author} {\bibfnamefont {Y.}~\bibnamefont
  {Wang}}, \bibinfo {author} {\bibfnamefont {P.}~\bibnamefont {Rinke}},\ and\
  \bibinfo {author} {\bibfnamefont {X.}~\bibnamefont {Ren}},\ }\bibfield
  {title} {\bibinfo {title} {Assessing the ${G_0W_0\Gamma_0^{(1)}}$ approach:
  Beyond ${G_0W_0}$ with {H}edin's full second-order self-energy
  contribution},\ }\href {https://doi.org/10.1021/acs.jctc.1c00488} {\bibfield
  {journal} {\bibinfo  {journal} {J. Chem. Theory Comput.}\ }\textbf {\bibinfo
  {volume} {17}},\ \bibinfo {pages} {5140} (\bibinfo {year}
  {2021})}\BibitemShut {NoStop}%
\bibitem [{\citenamefont {Kuwahara}\ \emph {et~al.}(2016)\citenamefont
  {Kuwahara}, \citenamefont {Noguchi},\ and\ \citenamefont
  {Ohno}}]{Kuwahara2016}%
  \BibitemOpen
  \bibfield  {author} {\bibinfo {author} {\bibfnamefont {R.}~\bibnamefont
  {Kuwahara}}, \bibinfo {author} {\bibfnamefont {Y.}~\bibnamefont {Noguchi}},\
  and\ \bibinfo {author} {\bibfnamefont {K.}~\bibnamefont {Ohno}},\ }\bibfield
  {title} {\bibinfo {title} {{$GW\Gamma$ + Bethe--Salpeter equation approach
  for photoabsorption spectra: Importance of self-consistent $GW\Gamma$
  calculations in small atomic systems}},\ }\href
  {https://doi.org/10.1103/PhysRevB.94.121116} {\bibfield  {journal} {\bibinfo
  {journal} {Phys. Rev. B}\ }\textbf {\bibinfo {volume} {94}},\ \bibinfo
  {pages} {121116(R)} (\bibinfo {year} {2016})},\ \Eprint
  {https://arxiv.org/abs/1609.05298} {arXiv:1609.05298} \BibitemShut {NoStop}%
\bibitem [{\citenamefont {Jin}\ \emph {et~al.}(2019)\citenamefont {Jin},
  \citenamefont {Su},\ and\ \citenamefont {Yang}}]{jin2019renormalized}%
  \BibitemOpen
  \bibfield  {author} {\bibinfo {author} {\bibfnamefont {Y.}~\bibnamefont
  {Jin}}, \bibinfo {author} {\bibfnamefont {N.~Q.}\ \bibnamefont {Su}},\ and\
  \bibinfo {author} {\bibfnamefont {W.}~\bibnamefont {Yang}},\ }\bibfield
  {title} {\bibinfo {title} {Renormalized singles {Green's} function for
  quasi-particle calculations beyond the {$G_0W_0$} approximation},\ }\href
  {https://doi.org/10.1021/acs.jpclett.8b03337} {\bibfield  {journal} {\bibinfo
   {journal} {J. Phys. Chem. Lett.}\ }\textbf {\bibinfo {volume} {10}},\
  \bibinfo {pages} {447} (\bibinfo {year} {2019})}\BibitemShut {NoStop}%
\bibitem [{\citenamefont {Li}\ \emph {et~al.}(2022)\citenamefont {Li},
  \citenamefont {Golze},\ and\ \citenamefont {Yang}}]{Li2022}%
  \BibitemOpen
  \bibfield  {author} {\bibinfo {author} {\bibfnamefont {J.}~\bibnamefont
  {Li}}, \bibinfo {author} {\bibfnamefont {D.}~\bibnamefont {Golze}},\ and\
  \bibinfo {author} {\bibfnamefont {W.}~\bibnamefont {Yang}},\ }\bibfield
  {title} {\bibinfo {title} {Combining {{Renormalized Singles GW Methods}} with
  the {{Bethe}}--{{Salpeter Equation}} for {{Accurate Neutral Excitation
  Energies}}},\ }\href {https://doi.org/10.1021/acs.jctc.2c00686} {\bibfield
  {journal} {\bibinfo  {journal} {J. Chem. Theory Comput.}\ }\textbf {\bibinfo
  {volume} {18}},\ \bibinfo {pages} {6637} (\bibinfo {year}
  {2022})}\BibitemShut {NoStop}%
\bibitem [{\citenamefont {Bhattacharya}\ \emph {et~al.}(2024)\citenamefont
  {Bhattacharya}, \citenamefont {Li}, \citenamefont {Yang},\ and\ \citenamefont
  {Kanai}}]{Bhattacharya2024}%
  \BibitemOpen
  \bibfield  {author} {\bibinfo {author} {\bibfnamefont {S.}~\bibnamefont
  {Bhattacharya}}, \bibinfo {author} {\bibfnamefont {J.}~\bibnamefont {Li}},
  \bibinfo {author} {\bibfnamefont {W.}~\bibnamefont {Yang}},\ and\ \bibinfo
  {author} {\bibfnamefont {Y.}~\bibnamefont {Kanai}},\ }\bibfield  {title}
  {\bibinfo {title} {{BSE@GW} prediction of charge transfer exciton in
  molecular complexes: Assessment of self-energy and exchange-correlation
  dependence},\ }\href {https://doi.org/10.1021/acs.jpca.4c02898} {\bibfield
  {journal} {\bibinfo  {journal} {J. Phys. Chem. A}\ }\textbf {\bibinfo
  {volume} {128}},\ \bibinfo {pages} {6072} (\bibinfo {year}
  {2024})}\BibitemShut {NoStop}%
\bibitem [{\citenamefont {Ammar}\ \emph {et~al.}(2024)\citenamefont {Ammar},
  \citenamefont {Marie}, \citenamefont {Rodr{\'i}guez-Mayorga}, \citenamefont
  {Burton},\ and\ \citenamefont {Loos}}]{ammar2024multireference}%
  \BibitemOpen
  \bibfield  {author} {\bibinfo {author} {\bibfnamefont {A.}~\bibnamefont
  {Ammar}}, \bibinfo {author} {\bibfnamefont {A.}~\bibnamefont {Marie}},
  \bibinfo {author} {\bibfnamefont {M.}~\bibnamefont {Rodr{\'i}guez-Mayorga}},
  \bibinfo {author} {\bibfnamefont {H.~G.~A.}\ \bibnamefont {Burton}},\ and\
  \bibinfo {author} {\bibfnamefont {P.-F.}\ \bibnamefont {Loos}},\ }\bibfield
  {title} {\bibinfo {title} {Can {$GW$} handle multireference systems?},\
  }\href {https://doi.org/10.1063/5.0196561} {\bibfield  {journal} {\bibinfo
  {journal} {J. Chem. Phys.}\ }\textbf {\bibinfo {volume} {160}},\ \bibinfo
  {pages} {114101} (\bibinfo {year} {2024})}\BibitemShut {NoStop}%
\bibitem [{\citenamefont {Wang}\ \emph {et~al.}(2026)\citenamefont {Wang},
  \citenamefont {Fang},\ and\ \citenamefont {Li}}]{wang2026diagrammatic}%
  \BibitemOpen
  \bibfield  {author} {\bibinfo {author} {\bibfnamefont {Y.}~\bibnamefont
  {Wang}}, \bibinfo {author} {\bibfnamefont {W.-H.}\ \bibnamefont {Fang}},\
  and\ \bibinfo {author} {\bibfnamefont {Z.}~\bibnamefont {Li}},\ }\bibfield
  {title} {\bibinfo {title} {Diagrammatic route to multireference {GW} for
  strongly correlated molecules},\ }\href {https://doi.org/10.1103/y5vk-b5xg}
  {\bibfield  {journal} {\bibinfo  {journal} {Physical Review Letters}\
  }\textbf {\bibinfo {volume} {137}},\ \bibinfo {pages} {176402} (\bibinfo
  {year} {2026})}\BibitemShut {NoStop}%
\bibitem [{\citenamefont {Gr{\"u}ning}\ \emph {et~al.}(2009)\citenamefont
  {Gr{\"u}ning}, \citenamefont {Marini},\ and\ \citenamefont
  {Gonze}}]{Gruning2009}%
  \BibitemOpen
  \bibfield  {author} {\bibinfo {author} {\bibfnamefont {M.}~\bibnamefont
  {Gr{\"u}ning}}, \bibinfo {author} {\bibfnamefont {A.}~\bibnamefont
  {Marini}},\ and\ \bibinfo {author} {\bibfnamefont {X.}~\bibnamefont
  {Gonze}},\ }\bibfield  {title} {\bibinfo {title} {Exciton-plasmon states in
  nanoscale materials: breakdown of the {Tamm-Dancoff} approximation},\ }\href
  {https://doi.org/10.1021/nl803717g} {\bibfield  {journal} {\bibinfo
  {journal} {Nano Letters}\ }\textbf {\bibinfo {volume} {9}},\ \bibinfo {pages}
  {2820} (\bibinfo {year} {2009})}\BibitemShut {NoStop}%
\bibitem [{\citenamefont {Rangel}\ \emph {et~al.}(2017)\citenamefont {Rangel},
  \citenamefont {Hamed}, \citenamefont {Bruneval},\ and\ \citenamefont
  {Neaton}}]{rangel2017assessment}%
  \BibitemOpen
  \bibfield  {author} {\bibinfo {author} {\bibfnamefont {T.}~\bibnamefont
  {Rangel}}, \bibinfo {author} {\bibfnamefont {S.~M.}\ \bibnamefont {Hamed}},
  \bibinfo {author} {\bibfnamefont {F.}~\bibnamefont {Bruneval}},\ and\
  \bibinfo {author} {\bibfnamefont {J.~B.}\ \bibnamefont {Neaton}},\ }\bibfield
   {title} {\bibinfo {title} {An assessment of low-lying excitation energies
  and triplet instabilities of organic molecules with an ab initio
  {Bethe-Salpeter} equation approach and the {Tamm-Dancoff} approximation},\
  }\href@noop {} {\bibfield  {journal} {\bibinfo  {journal} {The Journal of
  Chemical Physics}\ }\textbf {\bibinfo {volume} {146}},\ \bibinfo {pages}
  {194108} (\bibinfo {year} {2017})}\BibitemShut {NoStop}%
\bibitem [{\citenamefont {Bechstedt}\ \emph {et~al.}(1997)\citenamefont
  {Bechstedt}, \citenamefont {Tenelsen}, \citenamefont {Adolph},\ and\
  \citenamefont {Del~Sole}}]{Bechstedt1997}%
  \BibitemOpen
  \bibfield  {author} {\bibinfo {author} {\bibfnamefont {F.}~\bibnamefont
  {Bechstedt}}, \bibinfo {author} {\bibfnamefont {K.}~\bibnamefont {Tenelsen}},
  \bibinfo {author} {\bibfnamefont {B.}~\bibnamefont {Adolph}},\ and\ \bibinfo
  {author} {\bibfnamefont {R.}~\bibnamefont {Del~Sole}},\ }\bibfield  {title}
  {\bibinfo {title} {Compensation of dynamical quasiparticle and vertex
  corrections in optical spectra},\ }\href
  {https://doi.org/10.1103/PhysRevLett.78.1528} {\bibfield  {journal} {\bibinfo
   {journal} {Physical Review Letters}\ }\textbf {\bibinfo {volume} {78}},\
  \bibinfo {pages} {1528} (\bibinfo {year} {1997})}\BibitemShut {NoStop}%
\bibitem [{\citenamefont {Marini}\ and\ \citenamefont
  {Del~Sole}(2003)}]{Marini2003}%
  \BibitemOpen
  \bibfield  {author} {\bibinfo {author} {\bibfnamefont {A.}~\bibnamefont
  {Marini}}\ and\ \bibinfo {author} {\bibfnamefont {R.}~\bibnamefont
  {Del~Sole}},\ }\bibfield  {title} {\bibinfo {title} {Dynamical excitonic
  effects in metals and semiconductors},\ }\href
  {https://doi.org/10.1103/PhysRevLett.91.176402} {\bibfield  {journal}
  {\bibinfo  {journal} {Physical Review Letters}\ }\textbf {\bibinfo {volume}
  {91}},\ \bibinfo {pages} {176402} (\bibinfo {year} {2003})}\BibitemShut
  {NoStop}%
\bibitem [{\citenamefont {Strinati}(1988)}]{Strinati1988}%
  \BibitemOpen
  \bibfield  {author} {\bibinfo {author} {\bibfnamefont {G.}~\bibnamefont
  {Strinati}},\ }\bibfield  {title} {\bibinfo {title} {Application of the
  {{Green}}'s functions method to the study of the optical properties of
  semiconductors},\ }\href {https://doi.org/10.1007/BF02725962} {\bibfield
  {journal} {\bibinfo  {journal} {Riv. Nuovo Cimento}\ }\textbf {\bibinfo
  {volume} {11}},\ \bibinfo {pages} {1} (\bibinfo {year} {1988})}\BibitemShut
  {NoStop}%
\bibitem [{\citenamefont {Bechstedt}(2015)}]{bechstedt2015}%
  \BibitemOpen
  \bibfield  {author} {\bibinfo {author} {\bibfnamefont {F.}~\bibnamefont
  {Bechstedt}},\ }\href {https://doi.org/10.1007/978-3-662-44593-8} {\emph
  {\bibinfo {title} {Many-Body Approach to Electronic Excitations: Concepts and
  Applications}}},\ \bibinfo {series} {Springer Series in Solid-State
  Sciences}, Vol.\ \bibinfo {volume} {181}\ (\bibinfo  {publisher} {Springer},\
  \bibinfo {address} {Berlin, Heidelberg},\ \bibinfo {year} {2015})\BibitemShut
  {NoStop}%
\bibitem [{\citenamefont {Gao}\ \emph {et~al.}(2016)\citenamefont {Gao},
  \citenamefont {Liang}, \citenamefont {Spataru},\ and\ \citenamefont
  {Yang}}]{gao2016dynamical}%
  \BibitemOpen
  \bibfield  {author} {\bibinfo {author} {\bibfnamefont {S.}~\bibnamefont
  {Gao}}, \bibinfo {author} {\bibfnamefont {Y.}~\bibnamefont {Liang}}, \bibinfo
  {author} {\bibfnamefont {C.~D.}\ \bibnamefont {Spataru}},\ and\ \bibinfo
  {author} {\bibfnamefont {L.}~\bibnamefont {Yang}},\ }\bibfield  {title}
  {\bibinfo {title} {Dynamical excitonic effects in doped two-dimensional
  semiconductors},\ }\href {https://doi.org/10.1021/acs.nanolett.6b02118}
  {\bibfield  {journal} {\bibinfo  {journal} {Nano Letters}\ }\textbf {\bibinfo
  {volume} {16}},\ \bibinfo {pages} {5568} (\bibinfo {year}
  {2016})}\BibitemShut {NoStop}%
\bibitem [{\citenamefont {Gatti}\ and\ \citenamefont
  {Sottile}(2013)}]{GattiSottile2013}%
  \BibitemOpen
  \bibfield  {author} {\bibinfo {author} {\bibfnamefont {M.}~\bibnamefont
  {Gatti}}\ and\ \bibinfo {author} {\bibfnamefont {F.}~\bibnamefont
  {Sottile}},\ }\bibfield  {title} {\bibinfo {title} {Exciton dispersion from
  first principles},\ }\href {https://doi.org/10.1103/PhysRevB.88.155113}
  {\bibfield  {journal} {\bibinfo  {journal} {Phys. Rev. B}\ }\textbf {\bibinfo
  {volume} {88}},\ \bibinfo {pages} {155113} (\bibinfo {year}
  {2013})}\BibitemShut {NoStop}%
\bibitem [{\citenamefont {Nicolaou}\ \emph {et~al.}(2025)\citenamefont
  {Nicolaou}, \citenamefont {Ruotsalainen}, \citenamefont {Susana},
  \citenamefont {Por\'ee}, \citenamefont {Tizei}, \citenamefont {Koskelo},
  \citenamefont {Taniguchi}, \citenamefont {Watanabe}, \citenamefont
  {Zobelli},\ and\ \citenamefont {Gatti}}]{Nicolaou2025}%
  \BibitemOpen
  \bibfield  {author} {\bibinfo {author} {\bibfnamefont {A.}~\bibnamefont
  {Nicolaou}}, \bibinfo {author} {\bibfnamefont {K.}~\bibnamefont
  {Ruotsalainen}}, \bibinfo {author} {\bibfnamefont {L.}~\bibnamefont
  {Susana}}, \bibinfo {author} {\bibfnamefont {V.}~\bibnamefont {Por\'ee}},
  \bibinfo {author} {\bibfnamefont {L.~G.}\ \bibnamefont {Tizei}}, \bibinfo
  {author} {\bibfnamefont {J.}~\bibnamefont {Koskelo}}, \bibinfo {author}
  {\bibfnamefont {T.}~\bibnamefont {Taniguchi}}, \bibinfo {author}
  {\bibfnamefont {K.}~\bibnamefont {Watanabe}}, \bibinfo {author}
  {\bibfnamefont {A.}~\bibnamefont {Zobelli}},\ and\ \bibinfo {author}
  {\bibfnamefont {M.}~\bibnamefont {Gatti}},\ }\bibfield  {title} {\bibinfo
  {title} {Direct measurement of the longitudinal exciton dispersion in
  {$h$-BN} by resonant inelastic {X}-ray scattering},\ }\href
  {https://doi.org/10.1103/wn39-b2sh} {\bibfield  {journal} {\bibinfo
  {journal} {Phys. Rev. B}\ }\textbf {\bibinfo {volume} {112}},\ \bibinfo
  {pages} {085207} (\bibinfo {year} {2025})}\BibitemShut {NoStop}%
\bibitem [{\citenamefont {Urquiza}\ \emph {et~al.}(2024)\citenamefont
  {Urquiza}, \citenamefont {Gatti},\ and\ \citenamefont
  {Sottile}}]{Urquiza2024}%
  \BibitemOpen
  \bibfield  {author} {\bibinfo {author} {\bibfnamefont {L.}~\bibnamefont
  {Urquiza}}, \bibinfo {author} {\bibfnamefont {M.}~\bibnamefont {Gatti}},\
  and\ \bibinfo {author} {\bibfnamefont {F.}~\bibnamefont {Sottile}},\
  }\bibfield  {title} {\bibinfo {title} {Connections between resonant inelastic
  {X}-ray scattering and complementary {X}-ray spectroscopies: {P}robing
  excitons at the {Al} {K} and {$L_1$} edges of {$\alpha$-Al$_2$O$_3$}},\
  }\href {https://doi.org/10.1103/PhysRevB.109.115157} {\bibfield  {journal}
  {\bibinfo  {journal} {Phys. Rev. B}\ }\textbf {\bibinfo {volume} {109}},\
  \bibinfo {pages} {115157} (\bibinfo {year} {2024})}\BibitemShut {NoStop}%
\bibitem [{\citenamefont {Qiu}\ \emph {et~al.}(2015)\citenamefont {Qiu},
  \citenamefont {Cao},\ and\ \citenamefont {Louie}}]{qiu2015nonanalyticity}%
  \BibitemOpen
  \bibfield  {author} {\bibinfo {author} {\bibfnamefont {D.~Y.}\ \bibnamefont
  {Qiu}}, \bibinfo {author} {\bibfnamefont {T.}~\bibnamefont {Cao}},\ and\
  \bibinfo {author} {\bibfnamefont {S.~G.}\ \bibnamefont {Louie}},\ }\bibfield
  {title} {\bibinfo {title} {Nonanalyticity, valley quantum phases, and
  lightlike exciton dispersion in monolayer transition metal dichalcogenides:
  Theory and first-principles calculations},\ }\href@noop {} {\bibfield
  {journal} {\bibinfo  {journal} {Physical review letters}\ }\textbf {\bibinfo
  {volume} {115}},\ \bibinfo {pages} {176801} (\bibinfo {year}
  {2015})}\BibitemShut {NoStop}%
\bibitem [{\citenamefont {Cudazzo}\ \emph {et~al.}(2016)\citenamefont
  {Cudazzo}, \citenamefont {Sponza}, \citenamefont {Giorgetti}, \citenamefont
  {Reining}, \citenamefont {Sottile},\ and\ \citenamefont
  {Gatti}}]{cudazzo2016exciton}%
  \BibitemOpen
  \bibfield  {author} {\bibinfo {author} {\bibfnamefont {P.}~\bibnamefont
  {Cudazzo}}, \bibinfo {author} {\bibfnamefont {L.}~\bibnamefont {Sponza}},
  \bibinfo {author} {\bibfnamefont {C.}~\bibnamefont {Giorgetti}}, \bibinfo
  {author} {\bibfnamefont {L.}~\bibnamefont {Reining}}, \bibinfo {author}
  {\bibfnamefont {F.}~\bibnamefont {Sottile}},\ and\ \bibinfo {author}
  {\bibfnamefont {M.}~\bibnamefont {Gatti}},\ }\bibfield  {title} {\bibinfo
  {title} {Exciton band structure in two-dimensional materials},\ }\href@noop
  {} {\bibfield  {journal} {\bibinfo  {journal} {Physical review letters}\
  }\textbf {\bibinfo {volume} {116}},\ \bibinfo {pages} {066803} (\bibinfo
  {year} {2016})}\BibitemShut {NoStop}%
\bibitem [{\citenamefont {Marsili}\ \emph {et~al.}(2021)\citenamefont
  {Marsili}, \citenamefont {Molina-S{\'a}nchez}, \citenamefont {Palummo},
  \citenamefont {Sangalli},\ and\ \citenamefont
  {Marini}}]{marsili2021spinorial}%
  \BibitemOpen
  \bibfield  {author} {\bibinfo {author} {\bibfnamefont {M.}~\bibnamefont
  {Marsili}}, \bibinfo {author} {\bibfnamefont {A.}~\bibnamefont
  {Molina-S{\'a}nchez}}, \bibinfo {author} {\bibfnamefont {M.}~\bibnamefont
  {Palummo}}, \bibinfo {author} {\bibfnamefont {D.}~\bibnamefont {Sangalli}},\
  and\ \bibinfo {author} {\bibfnamefont {A.}~\bibnamefont {Marini}},\
  }\bibfield  {title} {\bibinfo {title} {Spinorial formulation of the
  {$GW$--BSE} equations and spin properties of excitons in two-dimensional
  transition metal dichalcogenides},\ }\href
  {https://doi.org/10.1103/PhysRevB.103.155152} {\bibfield  {journal} {\bibinfo
   {journal} {Physical Review B}\ }\textbf {\bibinfo {volume} {103}},\ \bibinfo
  {pages} {155152} (\bibinfo {year} {2021})}\BibitemShut {NoStop}%
\bibitem [{\citenamefont {Marie}\ \emph {et~al.}(2025)\citenamefont {Marie},
  \citenamefont {Romaniello}, \citenamefont {Blase},\ and\ \citenamefont
  {Loos}}]{marie2025anomalous}%
  \BibitemOpen
  \bibfield  {author} {\bibinfo {author} {\bibfnamefont {A.}~\bibnamefont
  {Marie}}, \bibinfo {author} {\bibfnamefont {P.}~\bibnamefont {Romaniello}},
  \bibinfo {author} {\bibfnamefont {X.}~\bibnamefont {Blase}},\ and\ \bibinfo
  {author} {\bibfnamefont {P.-F.}\ \bibnamefont {Loos}},\ }\bibfield  {title}
  {\bibinfo {title} {Anomalous propagators and the particle--particle channel:
  {Bethe--Salpeter} equation},\ }\href {https://doi.org/10.1063/5.0250155}
  {\bibfield  {journal} {\bibinfo  {journal} {The Journal of Chemical Physics}\
  }\textbf {\bibinfo {volume} {162}},\ \bibinfo {pages} {134105} (\bibinfo
  {year} {2025})}\BibitemShut {NoStop}%
\bibitem [{\citenamefont {Hu}\ \emph {et~al.}(2017)\citenamefont {Hu},
  \citenamefont {Lin},\ and\ \citenamefont {Yang}}]{hu2017interpolative}%
  \BibitemOpen
  \bibfield  {author} {\bibinfo {author} {\bibfnamefont {W.}~\bibnamefont
  {Hu}}, \bibinfo {author} {\bibfnamefont {L.}~\bibnamefont {Lin}},\ and\
  \bibinfo {author} {\bibfnamefont {C.}~\bibnamefont {Yang}},\ }\bibfield
  {title} {\bibinfo {title} {Interpolative separable density fitting
  decomposition for accelerating hybrid density functional calculations with
  applications to defects in silicon},\ }\href@noop {} {\bibfield  {journal}
  {\bibinfo  {journal} {Journal of Chemical Theory and Computation}\ }\textbf
  {\bibinfo {volume} {13}},\ \bibinfo {pages} {5420} (\bibinfo {year}
  {2017})}\BibitemShut {NoStop}%
\bibitem [{\citenamefont {Yeh}\ and\ \citenamefont
  {Morales}(2024)}]{yeh2024low}%
  \BibitemOpen
  \bibfield  {author} {\bibinfo {author} {\bibfnamefont {C.-N.}\ \bibnamefont
  {Yeh}}\ and\ \bibinfo {author} {\bibfnamefont {M.~A.}\ \bibnamefont
  {Morales}},\ }\bibfield  {title} {\bibinfo {title} {Low-scaling algorithms
  for {GW} and constrained random phase approximation using symmetry-adapted
  interpolative separable density fitting},\ }\href
  {https://doi.org/10.1021/acs.jctc.4c00085} {\bibfield  {journal} {\bibinfo
  {journal} {Journal of Chemical Theory and Computation}\ }\textbf {\bibinfo
  {volume} {20}},\ \bibinfo {pages} {3184} (\bibinfo {year}
  {2024})}\BibitemShut {NoStop}%
\bibitem [{\citenamefont {Wilhelm}\ \emph {et~al.}(2018)\citenamefont
  {Wilhelm}, \citenamefont {Golze}, \citenamefont {Talirz}, \citenamefont
  {Hutter},\ and\ \citenamefont {Pignedoli}}]{wilhelm2018toward}%
  \BibitemOpen
  \bibfield  {author} {\bibinfo {author} {\bibfnamefont {J.}~\bibnamefont
  {Wilhelm}}, \bibinfo {author} {\bibfnamefont {D.}~\bibnamefont {Golze}},
  \bibinfo {author} {\bibfnamefont {L.}~\bibnamefont {Talirz}}, \bibinfo
  {author} {\bibfnamefont {J.}~\bibnamefont {Hutter}},\ and\ \bibinfo {author}
  {\bibfnamefont {C.~A.}\ \bibnamefont {Pignedoli}},\ }\bibfield  {title}
  {\bibinfo {title} {Toward {GW} calculations on thousands of atoms},\
  }\href@noop {} {\bibfield  {journal} {\bibinfo  {journal} {The Journal of
  Physical Chemistry Letters}\ }\textbf {\bibinfo {volume} {9}},\ \bibinfo
  {pages} {306} (\bibinfo {year} {2018})}\BibitemShut {NoStop}%
\bibitem [{\citenamefont {Duchemin}\ and\ \citenamefont
  {Blase}(2021)}]{duchemin2021cubic}%
  \BibitemOpen
  \bibfield  {author} {\bibinfo {author} {\bibfnamefont {I.}~\bibnamefont
  {Duchemin}}\ and\ \bibinfo {author} {\bibfnamefont {X.}~\bibnamefont
  {Blase}},\ }\bibfield  {title} {\bibinfo {title} {Cubic-scaling all-electron
  {GW} calculations with a separable density-fitting space--time approach},\
  }\href@noop {} {\bibfield  {journal} {\bibinfo  {journal} {Journal of
  Chemical Theory and Computation}\ }\textbf {\bibinfo {volume} {17}},\
  \bibinfo {pages} {2383} (\bibinfo {year} {2021})}\BibitemShut {NoStop}%
\bibitem [{\citenamefont {Venturella}\ \emph {et~al.}(2026)\citenamefont
  {Venturella}, \citenamefont {Li},\ and\ \citenamefont
  {Zhu}}]{venturella2026low}%
  \BibitemOpen
  \bibfield  {author} {\bibinfo {author} {\bibfnamefont {C.}~\bibnamefont
  {Venturella}}, \bibinfo {author} {\bibfnamefont {J.}~\bibnamefont {Li}},\
  and\ \bibinfo {author} {\bibfnamefont {T.}~\bibnamefont {Zhu}},\ }\bibfield
  {title} {\bibinfo {title} {Low-scaling many-body {Green's} function
  calculations for molecular systems via interacting-bath dynamical embedding
  theory},\ }\href {https://doi.org/10.1021/acs.jctc.6c00663} {\bibfield
  {journal} {\bibinfo  {journal} {Journal of Chemical Theory and Computation}\
  }\textbf {\bibinfo {volume} {22}},\ \bibinfo {pages} {6599} (\bibinfo {year}
  {2026})}\BibitemShut {NoStop}%
\bibitem [{\citenamefont {Govoni}\ and\ \citenamefont
  {Galli}(2015)}]{govoni2015large}%
  \BibitemOpen
  \bibfield  {author} {\bibinfo {author} {\bibfnamefont {M.}~\bibnamefont
  {Govoni}}\ and\ \bibinfo {author} {\bibfnamefont {G.}~\bibnamefont {Galli}},\
  }\bibfield  {title} {\bibinfo {title} {Large scale {GW} calculations},\
  }\href@noop {} {\bibfield  {journal} {\bibinfo  {journal} {Journal of
  Chemical Theory and Computation}\ }\textbf {\bibinfo {volume} {11}},\
  \bibinfo {pages} {2680} (\bibinfo {year} {2015})}\BibitemShut {NoStop}%
\bibitem [{\citenamefont {Neuhauser}\ \emph {et~al.}(2014)\citenamefont
  {Neuhauser}, \citenamefont {Gao}, \citenamefont {Arntsen}, \citenamefont
  {Karshenas}, \citenamefont {Rabani},\ and\ \citenamefont
  {Baer}}]{neuhauser2014breaking}%
  \BibitemOpen
  \bibfield  {author} {\bibinfo {author} {\bibfnamefont {D.}~\bibnamefont
  {Neuhauser}}, \bibinfo {author} {\bibfnamefont {Y.}~\bibnamefont {Gao}},
  \bibinfo {author} {\bibfnamefont {C.}~\bibnamefont {Arntsen}}, \bibinfo
  {author} {\bibfnamefont {C.}~\bibnamefont {Karshenas}}, \bibinfo {author}
  {\bibfnamefont {E.}~\bibnamefont {Rabani}},\ and\ \bibinfo {author}
  {\bibfnamefont {R.}~\bibnamefont {Baer}},\ }\bibfield  {title} {\bibinfo
  {title} {Breaking the theoretical scaling limit for predicting quasiparticle
  energies: the stochastic {GW} approach},\ }\href@noop {} {\bibfield
  {journal} {\bibinfo  {journal} {Physical Review Letters}\ }\textbf {\bibinfo
  {volume} {113}},\ \bibinfo {pages} {076402} (\bibinfo {year}
  {2014})}\BibitemShut {NoStop}%
\bibitem [{\citenamefont {Vl{\v{c}}ek}\ \emph {et~al.}(2018)\citenamefont
  {Vl{\v{c}}ek}, \citenamefont {Li}, \citenamefont {Baer}, \citenamefont
  {Rabani},\ and\ \citenamefont {Neuhauser}}]{vlcek2018swift}%
  \BibitemOpen
  \bibfield  {author} {\bibinfo {author} {\bibfnamefont {V.}~\bibnamefont
  {Vl{\v{c}}ek}}, \bibinfo {author} {\bibfnamefont {W.}~\bibnamefont {Li}},
  \bibinfo {author} {\bibfnamefont {R.}~\bibnamefont {Baer}}, \bibinfo {author}
  {\bibfnamefont {E.}~\bibnamefont {Rabani}},\ and\ \bibinfo {author}
  {\bibfnamefont {D.}~\bibnamefont {Neuhauser}},\ }\bibfield  {title} {\bibinfo
  {title} {Swift {GW} beyond 10,000 electrons using sparse stochastic
  compression},\ }\href@noop {} {\bibfield  {journal} {\bibinfo  {journal}
  {Physical Review B}\ }\textbf {\bibinfo {volume} {98}},\ \bibinfo {pages}
  {075107} (\bibinfo {year} {2018})}\BibitemShut {NoStop}%
\bibitem [{\citenamefont {Thomas}\ \emph {et~al.}(2026)\citenamefont {Thomas},
  \citenamefont {Nguyen}, \citenamefont {Bazile}, \citenamefont {Allen},
  \citenamefont {Li}, \citenamefont {Li}, \citenamefont {Del~Ben},
  \citenamefont {Deslippe},\ and\ \citenamefont
  {Neuhauser}}]{thomas2026stochasticgw}%
  \BibitemOpen
  \bibfield  {author} {\bibinfo {author} {\bibfnamefont {P.~S.}\ \bibnamefont
  {Thomas}}, \bibinfo {author} {\bibfnamefont {M.}~\bibnamefont {Nguyen}},
  \bibinfo {author} {\bibfnamefont {D.}~\bibnamefont {Bazile}}, \bibinfo
  {author} {\bibfnamefont {T.}~\bibnamefont {Allen}}, \bibinfo {author}
  {\bibfnamefont {B.~Y.}\ \bibnamefont {Li}}, \bibinfo {author} {\bibfnamefont
  {W.}~\bibnamefont {Li}}, \bibinfo {author} {\bibfnamefont {M.}~\bibnamefont
  {Del~Ben}}, \bibinfo {author} {\bibfnamefont {J.}~\bibnamefont {Deslippe}},\
  and\ \bibinfo {author} {\bibfnamefont {D.}~\bibnamefont {Neuhauser}},\
  }\bibfield  {title} {\bibinfo {title} {{StochasticGW-GPU}: Rapid
  quasiparticle energies for molecules beyond 10\,000 atoms},\ }\href
  {https://doi.org/10.1021/acs.jctc.6c00116} {\bibfield  {journal} {\bibinfo
  {journal} {Journal of Chemical Theory and Computation}\ }\textbf {\bibinfo
  {volume} {22}},\ \bibinfo {pages} {3960} (\bibinfo {year}
  {2026})}\BibitemShut {NoStop}%
\bibitem [{\citenamefont {Vl{\v{c}}ek}(2019)}]{vlcek2019stochastic}%
  \BibitemOpen
  \bibfield  {author} {\bibinfo {author} {\bibfnamefont {V.}~\bibnamefont
  {Vl{\v{c}}ek}},\ }\bibfield  {title} {\bibinfo {title} {Stochastic vertex
  corrections: Linear scaling methods for accurate quasiparticle energies},\
  }\href@noop {} {\bibfield  {journal} {\bibinfo  {journal} {Journal of
  chemical theory and computation}\ }\textbf {\bibinfo {volume} {15}},\
  \bibinfo {pages} {6254} (\bibinfo {year} {2019})}\BibitemShut {NoStop}%
\bibitem [{\citenamefont {Liu}\ \emph {et~al.}(2019)\citenamefont {Liu},
  \citenamefont {da~Jornada}, \citenamefont {Louie},\ and\ \citenamefont
  {Neaton}}]{liu2019accelerating}%
  \BibitemOpen
  \bibfield  {author} {\bibinfo {author} {\bibfnamefont {Z.-F.}\ \bibnamefont
  {Liu}}, \bibinfo {author} {\bibfnamefont {F.~H.}\ \bibnamefont {da~Jornada}},
  \bibinfo {author} {\bibfnamefont {S.~G.}\ \bibnamefont {Louie}},\ and\
  \bibinfo {author} {\bibfnamefont {J.~B.}\ \bibnamefont {Neaton}},\ }\bibfield
   {title} {\bibinfo {title} {Accelerating {GW}-based energy level alignment
  calculations for molecule--metal interfaces using a substrate screening
  approach},\ }\href {https://doi.org/10.1021/acs.jctc.9b00326} {\bibfield
  {journal} {\bibinfo  {journal} {Journal of Chemical Theory and Computation}\
  }\textbf {\bibinfo {volume} {15}},\ \bibinfo {pages} {4218} (\bibinfo {year}
  {2019})}\BibitemShut {NoStop}%
\bibitem [{\citenamefont {Liu}(2020)}]{liu2020dielectric}%
  \BibitemOpen
  \bibfield  {author} {\bibinfo {author} {\bibfnamefont {Z.-F.}\ \bibnamefont
  {Liu}},\ }\bibfield  {title} {\bibinfo {title} {Dielectric embedding {GW} for
  weakly coupled molecule-metal interfaces},\ }\href
  {https://doi.org/10.1063/1.5140972} {\bibfield  {journal} {\bibinfo
  {journal} {The Journal of Chemical Physics}\ }\textbf {\bibinfo {volume}
  {152}},\ \bibinfo {pages} {054103} (\bibinfo {year} {2020})}\BibitemShut
  {NoStop}%
\bibitem [{\citenamefont {Guo}\ \emph {et~al.}(2020)\citenamefont {Guo},
  \citenamefont {Xu}, \citenamefont {Rocca},\ and\ \citenamefont
  {Ping}}]{guo2020substrate}%
  \BibitemOpen
  \bibfield  {author} {\bibinfo {author} {\bibfnamefont {C.}~\bibnamefont
  {Guo}}, \bibinfo {author} {\bibfnamefont {J.}~\bibnamefont {Xu}}, \bibinfo
  {author} {\bibfnamefont {D.}~\bibnamefont {Rocca}},\ and\ \bibinfo {author}
  {\bibfnamefont {Y.}~\bibnamefont {Ping}},\ }\bibfield  {title} {\bibinfo
  {title} {Substrate screening approach for quasiparticle energies of
  two-dimensional interfaces with lattice mismatch},\ }\href
  {https://doi.org/10.1103/PhysRevB.102.205113} {\bibfield  {journal} {\bibinfo
   {journal} {Physical Review B}\ }\textbf {\bibinfo {volume} {102}},\ \bibinfo
  {pages} {205113} (\bibinfo {year} {2020})}\BibitemShut {NoStop}%
\bibitem [{\citenamefont {Li}\ \emph {et~al.}(2023)\citenamefont {Li},
  \citenamefont {Liu},\ and\ \citenamefont {Yang}}]{li2023accelerating}%
  \BibitemOpen
  \bibfield  {author} {\bibinfo {author} {\bibfnamefont {D.}~\bibnamefont
  {Li}}, \bibinfo {author} {\bibfnamefont {Z.-F.}\ \bibnamefont {Liu}},\ and\
  \bibinfo {author} {\bibfnamefont {L.}~\bibnamefont {Yang}},\ }\bibfield
  {title} {\bibinfo {title} {Accelerating {GW} calculations of point defects
  with the defect-patched screening approximation},\ }\href
  {https://doi.org/10.1021/acs.jctc.3c01032} {\bibfield  {journal} {\bibinfo
  {journal} {Journal of Chemical Theory and Computation}\ }\textbf {\bibinfo
  {volume} {19}},\ \bibinfo {pages} {9435} (\bibinfo {year}
  {2023})}\BibitemShut {NoStop}%
\bibitem [{\citenamefont {Rocca}\ \emph {et~al.}(2012)\citenamefont {Rocca},
  \citenamefont {Ping}, \citenamefont {Gebauer},\ and\ \citenamefont
  {Galli}}]{rocca2012solution}%
  \BibitemOpen
  \bibfield  {author} {\bibinfo {author} {\bibfnamefont {D.}~\bibnamefont
  {Rocca}}, \bibinfo {author} {\bibfnamefont {Y.}~\bibnamefont {Ping}},
  \bibinfo {author} {\bibfnamefont {R.}~\bibnamefont {Gebauer}},\ and\ \bibinfo
  {author} {\bibfnamefont {G.}~\bibnamefont {Galli}},\ }\bibfield  {title}
  {\bibinfo {title} {Solution of the {Bethe-Salpeter} equation without empty
  electronic states: Application to the absorption spectra of bulk systems},\
  }\href@noop {} {\bibfield  {journal} {\bibinfo  {journal} {Physical Review
  B}\ }\textbf {\bibinfo {volume} {85}},\ \bibinfo {pages} {045116} (\bibinfo
  {year} {2012})}\BibitemShut {NoStop}%
\bibitem [{\citenamefont {Bradbury}\ \emph {et~al.}(2023)\citenamefont
  {Bradbury}, \citenamefont {Allen}, \citenamefont {Nguyen}, \citenamefont
  {Ibrahim},\ and\ \citenamefont {Neuhauser}}]{Bradbury2023}%
  \BibitemOpen
  \bibfield  {author} {\bibinfo {author} {\bibfnamefont {N.~C.}\ \bibnamefont
  {Bradbury}}, \bibinfo {author} {\bibfnamefont {T.}~\bibnamefont {Allen}},
  \bibinfo {author} {\bibfnamefont {M.}~\bibnamefont {Nguyen}}, \bibinfo
  {author} {\bibfnamefont {K.~Z.}\ \bibnamefont {Ibrahim}},\ and\ \bibinfo
  {author} {\bibfnamefont {D.}~\bibnamefont {Neuhauser}},\ }\bibfield  {title}
  {\bibinfo {title} {Optimized attenuated interaction: {{Enabling}} stochastic
  {{Bethe}}--{{Salpeter}} spectra for large systems},\ }\href
  {https://doi.org/10.1063/5.0146555} {\bibfield  {journal} {\bibinfo
  {journal} {J. Chem. Phys.}\ }\textbf {\bibinfo {volume} {158}},\ \bibinfo
  {pages} {154104} (\bibinfo {year} {2023})}\BibitemShut {NoStop}%
\bibitem [{\citenamefont {Hillenbrand}\ \emph {et~al.}(2025)\citenamefont
  {Hillenbrand}, \citenamefont {Li},\ and\ \citenamefont
  {Zhu}}]{Hillenbrand2025}%
  \BibitemOpen
  \bibfield  {author} {\bibinfo {author} {\bibfnamefont {C.}~\bibnamefont
  {Hillenbrand}}, \bibinfo {author} {\bibfnamefont {J.}~\bibnamefont {Li}},\
  and\ \bibinfo {author} {\bibfnamefont {T.}~\bibnamefont {Zhu}},\ }\bibfield
  {title} {\bibinfo {title} {Energy-specific {{Bethe}}--{{Salpeter}} equation
  implementation for efficient optical spectrum calculations},\ }\href
  {https://doi.org/10.1063/5.0260895} {\bibfield  {journal} {\bibinfo
  {journal} {J. Chem. Phys.}\ }\textbf {\bibinfo {volume} {162}},\ \bibinfo
  {pages} {174117} (\bibinfo {year} {2025})}\BibitemShut {NoStop}%
\bibitem [{\citenamefont {Penke}\ \emph {et~al.}(2020)\citenamefont {Penke},
  \citenamefont {Marek}, \citenamefont {Vorwerk}, \citenamefont {Draxl},\ and\
  \citenamefont {Benner}}]{Penke2020}%
  \BibitemOpen
  \bibfield  {author} {\bibinfo {author} {\bibfnamefont {C.}~\bibnamefont
  {Penke}}, \bibinfo {author} {\bibfnamefont {A.}~\bibnamefont {Marek}},
  \bibinfo {author} {\bibfnamefont {C.}~\bibnamefont {Vorwerk}}, \bibinfo
  {author} {\bibfnamefont {C.}~\bibnamefont {Draxl}},\ and\ \bibinfo {author}
  {\bibfnamefont {P.}~\bibnamefont {Benner}},\ }\bibfield  {title} {\bibinfo
  {title} {High performance solution of skew-symmetric eigenvalue problems with
  applications in solving the {{Bethe-Salpeter}} eigenvalue problem},\ }\href
  {https://doi.org/10.1016/j.parco.2020.102639} {\bibfield  {journal} {\bibinfo
   {journal} {Parallel Comput.}\ }\textbf {\bibinfo {volume} {96}},\ \bibinfo
  {pages} {102639} (\bibinfo {year} {2020})}\BibitemShut {NoStop}%
\bibitem [{\citenamefont {Yu}\ \emph {et~al.}(2024)\citenamefont {Yu},
  \citenamefont {Jin}, \citenamefont {Galli},\ and\ \citenamefont
  {Govoni}}]{Yu2024}%
  \BibitemOpen
  \bibfield  {author} {\bibinfo {author} {\bibfnamefont {V.~W.-z.}\
  \bibnamefont {Yu}}, \bibinfo {author} {\bibfnamefont {Y.}~\bibnamefont
  {Jin}}, \bibinfo {author} {\bibfnamefont {G.}~\bibnamefont {Galli}},\ and\
  \bibinfo {author} {\bibfnamefont {M.}~\bibnamefont {Govoni}},\ }\bibfield
  {title} {\bibinfo {title} {{{GPU}}-accelerated solution of the
  {{Bethe}}--{{Salpeter}} equation for large and heterogeneous systems},\
  }\href {https://doi.org/10.1021/acs.jctc.4c01253} {\bibfield  {journal}
  {\bibinfo  {journal} {J. Chem. Theory Comput.}\ }\textbf {\bibinfo {volume}
  {20}},\ \bibinfo {pages} {5319} (\bibinfo {year} {2024})}\BibitemShut
  {NoStop}%
\bibitem [{\citenamefont {Merkel}\ and\ \citenamefont
  {Ortmann}(2024)}]{merkel2024linear}%
  \BibitemOpen
  \bibfield  {author} {\bibinfo {author} {\bibfnamefont {K.}~\bibnamefont
  {Merkel}}\ and\ \bibinfo {author} {\bibfnamefont {F.}~\bibnamefont
  {Ortmann}},\ }\bibfield  {title} {\bibinfo {title} {Linear scaling approach
  for optical excitations using maximally localized {Wannier} functions},\
  }\href@noop {} {\bibfield  {journal} {\bibinfo  {journal} {Journal of
  Physics: Materials}\ }\textbf {\bibinfo {volume} {7}},\ \bibinfo {pages}
  {015001} (\bibinfo {year} {2024})}\BibitemShut {NoStop}%
\bibitem [{\citenamefont {St{\"o}hler}\ \emph {et~al.}(2026)\citenamefont
  {St{\"o}hler}, \citenamefont {Bl{\"u}gel},\ and\ \citenamefont
  {Friedrich}}]{stoehler2026}%
  \BibitemOpen
  \bibfield  {author} {\bibinfo {author} {\bibfnamefont {J.}~\bibnamefont
  {St{\"o}hler}}, \bibinfo {author} {\bibfnamefont {S.}~\bibnamefont
  {Bl{\"u}gel}},\ and\ \bibinfo {author} {\bibfnamefont {C.}~\bibnamefont
  {Friedrich}},\ }\bibfield  {title} {\bibinfo {title} {Efficient all-electron
  {Bethe-Salpeter} implementation using crystal symmetries},\ }\href
  {https://doi.org/10.1103/zvb7-htlc} {\bibfield  {journal} {\bibinfo
  {journal} {Physical Review B}\ }\textbf {\bibinfo {volume} {114}},\ \bibinfo
  {pages} {285127} (\bibinfo {year} {2026})}\BibitemShut {NoStop}%
\bibitem [{\citenamefont {Hamann}\ and\ \citenamefont
  {Vanderbilt}(2009)}]{hamann2009maximally}%
  \BibitemOpen
  \bibfield  {author} {\bibinfo {author} {\bibfnamefont {D.}~\bibnamefont
  {Hamann}}\ and\ \bibinfo {author} {\bibfnamefont {D.}~\bibnamefont
  {Vanderbilt}},\ }\bibfield  {title} {\bibinfo {title} {Maximally localized
  {Wannier} functions for {GW} quasiparticles},\ }\href@noop {} {\bibfield
  {journal} {\bibinfo  {journal} {Physical Review B}\ }\textbf {\bibinfo
  {volume} {79}},\ \bibinfo {pages} {045109} (\bibinfo {year}
  {2009})}\BibitemShut {NoStop}%
\bibitem [{\citenamefont {Alliati}\ \emph {et~al.}(2022)\citenamefont
  {Alliati}, \citenamefont {Sangalli},\ and\ \citenamefont
  {Gr{\"u}ning}}]{Alliati2022}%
  \BibitemOpen
  \bibfield  {author} {\bibinfo {author} {\bibfnamefont {I.~M.}\ \bibnamefont
  {Alliati}}, \bibinfo {author} {\bibfnamefont {D.}~\bibnamefont {Sangalli}},\
  and\ \bibinfo {author} {\bibfnamefont {M.}~\bibnamefont {Gr{\"u}ning}},\
  }\bibfield  {title} {\bibinfo {title} {Double k-grid method for solving the
  {{Bethe-Salpeter}} equation via {Lanczos} approaches},\ }\href
  {https://doi.org/10.3389/fchem.2021.763946} {\bibfield  {journal} {\bibinfo
  {journal} {Front. Chem.}\ }\textbf {\bibinfo {volume} {9}},\ \bibinfo {pages}
  {763946} (\bibinfo {year} {2022})}\BibitemShut {NoStop}%
\bibitem [{\citenamefont {Haber}\ \emph {et~al.}(2023)\citenamefont {Haber},
  \citenamefont {Qiu}, \citenamefont {da~Jornada},\ and\ \citenamefont
  {Neaton}}]{haber2023maximally}%
  \BibitemOpen
  \bibfield  {author} {\bibinfo {author} {\bibfnamefont {J.~B.}\ \bibnamefont
  {Haber}}, \bibinfo {author} {\bibfnamefont {D.~Y.}\ \bibnamefont {Qiu}},
  \bibinfo {author} {\bibfnamefont {F.~H.}\ \bibnamefont {da~Jornada}},\ and\
  \bibinfo {author} {\bibfnamefont {J.~B.}\ \bibnamefont {Neaton}},\ }\bibfield
   {title} {\bibinfo {title} {Maximally localized exciton {Wannier} functions
  for solids},\ }\href@noop {} {\bibfield  {journal} {\bibinfo  {journal}
  {Physical Review B}\ }\textbf {\bibinfo {volume} {108}},\ \bibinfo {pages}
  {125118} (\bibinfo {year} {2023})}\BibitemShut {NoStop}%
\bibitem [{\citenamefont {Henneke}\ \emph {et~al.}(2020)\citenamefont
  {Henneke}, \citenamefont {Lin}, \citenamefont {Vorwerk}, \citenamefont
  {Draxl}, \citenamefont {Klein},\ and\ \citenamefont
  {Yang}}]{henneke2020fast}%
  \BibitemOpen
  \bibfield  {author} {\bibinfo {author} {\bibfnamefont {F.}~\bibnamefont
  {Henneke}}, \bibinfo {author} {\bibfnamefont {L.}~\bibnamefont {Lin}},
  \bibinfo {author} {\bibfnamefont {C.}~\bibnamefont {Vorwerk}}, \bibinfo
  {author} {\bibfnamefont {C.}~\bibnamefont {Draxl}}, \bibinfo {author}
  {\bibfnamefont {R.}~\bibnamefont {Klein}},\ and\ \bibinfo {author}
  {\bibfnamefont {C.}~\bibnamefont {Yang}},\ }\bibfield  {title} {\bibinfo
  {title} {Fast optical absorption spectra calculations for periodic solid
  state systems},\ }\href@noop {} {\bibfield  {journal} {\bibinfo  {journal}
  {Communications in Applied Mathematics and Computational Science}\ }\textbf
  {\bibinfo {volume} {15}},\ \bibinfo {pages} {89} (\bibinfo {year}
  {2020})}\BibitemShut {NoStop}%
\bibitem [{\citenamefont {Maurer}\ and\ \citenamefont
  {Draxl}(2026)}]{maurer2026low}%
  \BibitemOpen
  \bibfield  {author} {\bibinfo {author} {\bibfnamefont {B.}~\bibnamefont
  {Maurer}}\ and\ \bibinfo {author} {\bibfnamefont {C.}~\bibnamefont {Draxl}},\
  }\bibfield  {title} {\bibinfo {title} {Low scaling {BSE} implementation in
  the exciting code},\ }\href@noop {} {\bibfield  {journal} {\bibinfo
  {journal} {Journal of Open Source Software}\ }\textbf {\bibinfo {volume}
  {11}},\ \bibinfo {pages} {8866} (\bibinfo {year} {2026})}\BibitemShut
  {NoStop}%
\bibitem [{\citenamefont {{da Jornada}}\ \emph {et~al.}(2017)\citenamefont {{da
  Jornada}}, \citenamefont {Qiu},\ and\ \citenamefont
  {Louie}}]{dajornada2017nonuniform}%
  \BibitemOpen
  \bibfield  {author} {\bibinfo {author} {\bibfnamefont {F.~H.}\ \bibnamefont
  {{da Jornada}}}, \bibinfo {author} {\bibfnamefont {D.~Y.}\ \bibnamefont
  {Qiu}},\ and\ \bibinfo {author} {\bibfnamefont {S.~G.}\ \bibnamefont
  {Louie}},\ }\bibfield  {title} {\bibinfo {title} {Nonuniform sampling schemes
  of the {Brillouin} zone for many-electron perturbation-theory calculations in
  reduced dimensionality},\ }\href {https://doi.org/10.1103/PhysRevB.95.035109}
  {\bibfield  {journal} {\bibinfo  {journal} {Physical Review B}\ }\textbf
  {\bibinfo {volume} {95}},\ \bibinfo {pages} {035109} (\bibinfo {year}
  {2017})}\BibitemShut {NoStop}%
\bibitem [{\citenamefont {Alvertis}\ \emph {et~al.}(2023)\citenamefont
  {Alvertis}, \citenamefont {Champagne}, \citenamefont {Del~Ben}, \citenamefont
  {Da~Jornada}, \citenamefont {Qiu}, \citenamefont {Filip},\ and\ \citenamefont
  {Neaton}}]{Alvertis2023}%
  \BibitemOpen
  \bibfield  {author} {\bibinfo {author} {\bibfnamefont {A.~M.}\ \bibnamefont
  {Alvertis}}, \bibinfo {author} {\bibfnamefont {A.}~\bibnamefont {Champagne}},
  \bibinfo {author} {\bibfnamefont {M.}~\bibnamefont {Del~Ben}}, \bibinfo
  {author} {\bibfnamefont {F.~H.}\ \bibnamefont {Da~Jornada}}, \bibinfo
  {author} {\bibfnamefont {D.~Y.}\ \bibnamefont {Qiu}}, \bibinfo {author}
  {\bibfnamefont {M.~R.}\ \bibnamefont {Filip}},\ and\ \bibinfo {author}
  {\bibfnamefont {J.~B.}\ \bibnamefont {Neaton}},\ }\bibfield  {title}
  {\bibinfo {title} {Importance of nonuniform {{Brillouin}} zone sampling for
  ab initio {{Bethe-Salpeter}} equation calculations of exciton binding
  energies in crystalline solids},\ }\href
  {https://doi.org/10.1103/PhysRevB.108.235117} {\bibfield  {journal} {\bibinfo
   {journal} {Phys. Rev. B}\ }\textbf {\bibinfo {volume} {108}},\ \bibinfo
  {pages} {235117} (\bibinfo {year} {2023})}\BibitemShut {NoStop}%
\bibitem [{\citenamefont {Zauchner}\ \emph {et~al.}(2023)\citenamefont
  {Zauchner}, \citenamefont {Horsfield},\ and\ \citenamefont
  {Lischner}}]{zauchner2023accelerating}%
  \BibitemOpen
  \bibfield  {author} {\bibinfo {author} {\bibfnamefont {M.~G.}\ \bibnamefont
  {Zauchner}}, \bibinfo {author} {\bibfnamefont {A.}~\bibnamefont
  {Horsfield}},\ and\ \bibinfo {author} {\bibfnamefont {J.}~\bibnamefont
  {Lischner}},\ }\bibfield  {title} {\bibinfo {title} {Accelerating {GW}
  calculations through machine-learned dielectric matrices},\ }\href
  {https://doi.org/10.1038/s41524-023-01136-y} {\bibfield  {journal} {\bibinfo
  {journal} {npj Computational Materials}\ }\textbf {\bibinfo {volume} {9}},\
  \bibinfo {pages} {184} (\bibinfo {year} {2023})}\BibitemShut {NoStop}%
\bibitem [{\citenamefont {Dong}\ \emph {et~al.}(2021)\citenamefont {Dong},
  \citenamefont {Govoni},\ and\ \citenamefont {Galli}}]{dong2021machine}%
  \BibitemOpen
  \bibfield  {author} {\bibinfo {author} {\bibfnamefont {S.~S.}\ \bibnamefont
  {Dong}}, \bibinfo {author} {\bibfnamefont {M.}~\bibnamefont {Govoni}},\ and\
  \bibinfo {author} {\bibfnamefont {G.}~\bibnamefont {Galli}},\ }\bibfield
  {title} {\bibinfo {title} {Machine learning dielectric screening for the
  simulation of excited state properties of molecules and materials},\ }\href
  {https://doi.org/10.1039/D1SC00503K} {\bibfield  {journal} {\bibinfo
  {journal} {Chemical Science}\ }\textbf {\bibinfo {volume} {12}},\ \bibinfo
  {pages} {4970} (\bibinfo {year} {2021})}\BibitemShut {NoStop}%
\bibitem [{\citenamefont {Tirimb{\'o}}\ \emph {et~al.}(2020)\citenamefont
  {Tirimb{\'o}}, \citenamefont {{\c C}aylak},\ and\ \citenamefont
  {Baumeier}}]{tirimbo2020machine}%
  \BibitemOpen
  \bibfield  {author} {\bibinfo {author} {\bibfnamefont {G.}~\bibnamefont
  {Tirimb{\'o}}}, \bibinfo {author} {\bibfnamefont {O.}~\bibnamefont {{\c
  C}aylak}},\ and\ \bibinfo {author} {\bibfnamefont {B.}~\bibnamefont
  {Baumeier}},\ }\href@noop {} {\bibinfo {title} {A kernel-based machine
  learning approach to computing quasiparticle energies within many-body
  {Green}'s functions theory}} (\bibinfo {year} {2020}),\ \bibinfo {note}
  {{Machine Learning for Molecules Workshop at NeurIPS 2020}},\ \Eprint
  {https://arxiv.org/abs/2012.01787} {arXiv:2012.01787 [physics.comp-ph]}
  \BibitemShut {NoStop}%
\bibitem [{\citenamefont {Venturella}\ \emph {et~al.}(2024)\citenamefont
  {Venturella}, \citenamefont {Hillenbrand}, \citenamefont {Li},\ and\
  \citenamefont {Zhu}}]{venturella2024machine}%
  \BibitemOpen
  \bibfield  {author} {\bibinfo {author} {\bibfnamefont {C.}~\bibnamefont
  {Venturella}}, \bibinfo {author} {\bibfnamefont {C.}~\bibnamefont
  {Hillenbrand}}, \bibinfo {author} {\bibfnamefont {J.}~\bibnamefont {Li}},\
  and\ \bibinfo {author} {\bibfnamefont {T.}~\bibnamefont {Zhu}},\ }\bibfield
  {title} {\bibinfo {title} {Machine learning many-body {Green}'s functions for
  molecular excitation spectra},\ }\href
  {https://doi.org/10.1021/acs.jctc.3c01146} {\bibfield  {journal} {\bibinfo
  {journal} {Journal of Chemical Theory and Computation}\ }\textbf {\bibinfo
  {volume} {20}},\ \bibinfo {pages} {143} (\bibinfo {year} {2024})}\BibitemShut
  {NoStop}%
\bibitem [{\citenamefont {Venturella}\ \emph {et~al.}(2025)\citenamefont
  {Venturella}, \citenamefont {Li}, \citenamefont {Hillenbrand}, \citenamefont
  {{Leyva Peralta}}, \citenamefont {Liu},\ and\ \citenamefont
  {Zhu}}]{venturella2025unified}%
  \BibitemOpen
  \bibfield  {author} {\bibinfo {author} {\bibfnamefont {C.}~\bibnamefont
  {Venturella}}, \bibinfo {author} {\bibfnamefont {J.}~\bibnamefont {Li}},
  \bibinfo {author} {\bibfnamefont {C.}~\bibnamefont {Hillenbrand}}, \bibinfo
  {author} {\bibfnamefont {X.}~\bibnamefont {{Leyva Peralta}}}, \bibinfo
  {author} {\bibfnamefont {J.}~\bibnamefont {Liu}},\ and\ \bibinfo {author}
  {\bibfnamefont {T.}~\bibnamefont {Zhu}},\ }\bibfield  {title} {\bibinfo
  {title} {Unified deep learning framework for many-body quantum chemistry via
  {Green}'s functions},\ }\href {https://doi.org/10.1038/s43588-025-00810-z}
  {\bibfield  {journal} {\bibinfo  {journal} {Nature Computational Science}\
  }\textbf {\bibinfo {volume} {5}},\ \bibinfo {pages} {502} (\bibinfo {year}
  {2025})}\BibitemShut {NoStop}%
\bibitem [{\citenamefont {Gong}\ \emph
  {et~al.}(2026{\natexlab{b}})\citenamefont {Gong}, \citenamefont {Tang},
  \citenamefont {Kim}, \citenamefont {Li}, \citenamefont {Duan}, \citenamefont
  {Xu},\ and\ \citenamefont {Louie}}]{gong2026deephgw}%
  \BibitemOpen
  \bibfield  {author} {\bibinfo {author} {\bibfnamefont {X.}~\bibnamefont
  {Gong}}, \bibinfo {author} {\bibfnamefont {Z.}~\bibnamefont {Tang}}, \bibinfo
  {author} {\bibfnamefont {W.}~\bibnamefont {Kim}}, \bibinfo {author}
  {\bibfnamefont {Y.}~\bibnamefont {Li}}, \bibinfo {author} {\bibfnamefont
  {W.}~\bibnamefont {Duan}}, \bibinfo {author} {\bibfnamefont {Y.}~\bibnamefont
  {Xu}},\ and\ \bibinfo {author} {\bibfnamefont {S.~G.}\ \bibnamefont
  {Louie}},\ }\href@noop {} {\bibinfo {title} {Deep learning {$GW$}
  quasiparticle {Hamiltonians} for many-body excited-state electronic structure
  at scale}} (\bibinfo {year} {2026}{\natexlab{b}}),\ \Eprint
  {https://arxiv.org/abs/2609.36962} {arXiv:2609.36962 [cond-mat.mes-hall]}
  \BibitemShut {NoStop}%
\bibitem [{\citenamefont {Baum}\ \emph
  {et~al.}(2026{\natexlab{a}})\citenamefont {Baum}, \citenamefont
  {F{\"o}rster},\ and\ \citenamefont {Visscher}}]{baum2026transfer}%
  \BibitemOpen
  \bibfield  {author} {\bibinfo {author} {\bibfnamefont {D.}~\bibnamefont
  {Baum}}, \bibinfo {author} {\bibfnamefont {A.}~\bibnamefont {F{\"o}rster}},\
  and\ \bibinfo {author} {\bibfnamefont {L.}~\bibnamefont {Visscher}},\
  }\bibfield  {title} {\bibinfo {title} {Transfer learning of {$GW$}
  {Bethe}--{Salpeter} equation excitation energies},\ }\href
  {https://doi.org/10.1039/D5SC09780K} {\bibfield  {journal} {\bibinfo
  {journal} {Chemical Science}\ }\textbf {\bibinfo {volume} {17}},\ \bibinfo
  {pages} {8090} (\bibinfo {year} {2026}{\natexlab{a}})}\BibitemShut {NoStop}%
\bibitem [{\citenamefont {Biswas}\ \emph {et~al.}(2025)\citenamefont {Biswas},
  \citenamefont {Gupta},\ and\ \citenamefont {Singh}}]{biswas2025manybody}%
  \BibitemOpen
  \bibfield  {author} {\bibinfo {author} {\bibfnamefont {T.}~\bibnamefont
  {Biswas}}, \bibinfo {author} {\bibfnamefont {A.}~\bibnamefont {Gupta}},\ and\
  \bibinfo {author} {\bibfnamefont {A.~K.}\ \bibnamefont {Singh}},\ }\bibfield
  {title} {\bibinfo {title} {Many-body physics and machine learning enabled
  discovery of promising solar materials},\ }\href
  {https://doi.org/10.1039/D5RA01285F} {\bibfield  {journal} {\bibinfo
  {journal} {RSC Advances}\ }\textbf {\bibinfo {volume} {15}},\ \bibinfo
  {pages} {8253} (\bibinfo {year} {2025})}\BibitemShut {NoStop}%
\bibitem [{\citenamefont {Golze}\ \emph {et~al.}(2022)\citenamefont {Golze},
  \citenamefont {Hirvensalo}, \citenamefont {Hern{\'a}ndez-Le{\'o}n},
  \citenamefont {Aarva}, \citenamefont {Etula}, \citenamefont {Susi},
  \citenamefont {Rinke}, \citenamefont {Laurila},\ and\ \citenamefont
  {Caro}}]{golze2022machine}%
  \BibitemOpen
  \bibfield  {author} {\bibinfo {author} {\bibfnamefont {D.}~\bibnamefont
  {Golze}}, \bibinfo {author} {\bibfnamefont {M.}~\bibnamefont {Hirvensalo}},
  \bibinfo {author} {\bibfnamefont {P.}~\bibnamefont {Hern{\'a}ndez-Le{\'o}n}},
  \bibinfo {author} {\bibfnamefont {A.}~\bibnamefont {Aarva}}, \bibinfo
  {author} {\bibfnamefont {J.}~\bibnamefont {Etula}}, \bibinfo {author}
  {\bibfnamefont {T.}~\bibnamefont {Susi}}, \bibinfo {author} {\bibfnamefont
  {P.}~\bibnamefont {Rinke}}, \bibinfo {author} {\bibfnamefont
  {T.}~\bibnamefont {Laurila}},\ and\ \bibinfo {author} {\bibfnamefont {M.~A.}\
  \bibnamefont {Caro}},\ }\bibfield  {title} {\bibinfo {title} {Accurate
  computational prediction of core-electron binding energies in carbon-based
  materials: A machine-learning model combining density-functional theory and
  {$GW$}},\ }\href {https://doi.org/10.1021/acs.chemmater.1c04279} {\bibfield
  {journal} {\bibinfo  {journal} {Chemistry of Materials}\ }\textbf {\bibinfo
  {volume} {34}},\ \bibinfo {pages} {6240} (\bibinfo {year}
  {2022})}\BibitemShut {NoStop}%
\bibitem [{\citenamefont {Baum}\ \emph
  {et~al.}(2026{\natexlab{b}})\citenamefont {Baum}, \citenamefont
  {F{\"o}rster},\ and\ \citenamefont {Visscher}}]{baum2026qsgw}%
  \BibitemOpen
  \bibfield  {author} {\bibinfo {author} {\bibfnamefont {D.}~\bibnamefont
  {Baum}}, \bibinfo {author} {\bibfnamefont {A.}~\bibnamefont {F{\"o}rster}},\
  and\ \bibinfo {author} {\bibfnamefont {L.}~\bibnamefont {Visscher}},\
  }\bibfield  {title} {\bibinfo {title} {qs{GW} quasiparticle and {GW}-{BSE}
  excitation energies of 133,885 molecules},\ }\href
  {https://doi.org/10.1038/s41597-026-07018-4} {\bibfield  {journal} {\bibinfo
  {journal} {Scientific Data}\ }\textbf {\bibinfo {volume} {13}},\ \bibinfo
  {pages} {643} (\bibinfo {year} {2026}{\natexlab{b}})}\BibitemShut {NoStop}%
\bibitem [{\citenamefont {Car}\ and\ \citenamefont
  {Parrinello}(1985)}]{cpmd1985}%
  \BibitemOpen
  \bibfield  {author} {\bibinfo {author} {\bibfnamefont {R.}~\bibnamefont
  {Car}}\ and\ \bibinfo {author} {\bibfnamefont {M.}~\bibnamefont
  {Parrinello}},\ }\bibfield  {title} {\bibinfo {title} {Unified approach for
  molecular dynamics and density-functional theory},\ }\href
  {https://doi.org/10.1103/PhysRevLett.55.2471} {\bibfield  {journal} {\bibinfo
   {journal} {Phys. Rev. Lett.}\ }\textbf {\bibinfo {volume} {55}},\ \bibinfo
  {pages} {2471} (\bibinfo {year} {1985})}\BibitemShut {NoStop}%
\bibitem [{\citenamefont {Baroni}\ \emph {et~al.}(2001)\citenamefont {Baroni},
  \citenamefont {de~Gironcoli}, \citenamefont {Dal~Corso},\ and\ \citenamefont
  {Giannozzi}}]{dfpt_rmp}%
  \BibitemOpen
  \bibfield  {author} {\bibinfo {author} {\bibfnamefont {S.}~\bibnamefont
  {Baroni}}, \bibinfo {author} {\bibfnamefont {S.}~\bibnamefont
  {de~Gironcoli}}, \bibinfo {author} {\bibfnamefont {A.}~\bibnamefont
  {Dal~Corso}},\ and\ \bibinfo {author} {\bibfnamefont {P.}~\bibnamefont
  {Giannozzi}},\ }\bibfield  {title} {\bibinfo {title} {Phonons and related
  crystal properties from density-functional perturbation theory},\ }\href
  {https://doi.org/10.1103/RevModPhys.73.515} {\bibfield  {journal} {\bibinfo
  {journal} {Rev. Mod. Phys.}\ }\textbf {\bibinfo {volume} {73}},\ \bibinfo
  {pages} {515} (\bibinfo {year} {2001})}\BibitemShut {NoStop}%
\bibitem [{\citenamefont {Marini}(2008)}]{marini2008ab}%
  \BibitemOpen
  \bibfield  {author} {\bibinfo {author} {\bibfnamefont {A.}~\bibnamefont
  {Marini}},\ }\bibfield  {title} {\bibinfo {title} {Ab initio
  finite-temperature excitons},\ }\href
  {https://doi.org/10.1103/PhysRevLett.101.106405} {\bibfield  {journal}
  {\bibinfo  {journal} {Physical Review Letters}\ }\textbf {\bibinfo {volume}
  {101}},\ \bibinfo {pages} {106405} (\bibinfo {year} {2008})}\BibitemShut
  {NoStop}%
\bibitem [{\citenamefont {Zacharias}\ and\ \citenamefont
  {Giustino}(2016)}]{zacharias2016one}%
  \BibitemOpen
  \bibfield  {author} {\bibinfo {author} {\bibfnamefont {M.}~\bibnamefont
  {Zacharias}}\ and\ \bibinfo {author} {\bibfnamefont {F.}~\bibnamefont
  {Giustino}},\ }\bibfield  {title} {\bibinfo {title} {One-shot calculation of
  temperature-dependent optical spectra and phonon-induced band-gap
  renormalization},\ }\href {https://doi.org/10.1103/PhysRevB.94.075125}
  {\bibfield  {journal} {\bibinfo  {journal} {Physical Review B}\ }\textbf
  {\bibinfo {volume} {94}},\ \bibinfo {pages} {075125} (\bibinfo {year}
  {2016})}\BibitemShut {NoStop}%
\bibitem [{\citenamefont {Antonius}\ and\ \citenamefont
  {Louie}(2022)}]{antonius2022theory}%
  \BibitemOpen
  \bibfield  {author} {\bibinfo {author} {\bibfnamefont {G.}~\bibnamefont
  {Antonius}}\ and\ \bibinfo {author} {\bibfnamefont {S.~G.}\ \bibnamefont
  {Louie}},\ }\bibfield  {title} {\bibinfo {title} {Theory of exciton-phonon
  coupling},\ }\href {https://doi.org/10.1103/PhysRevB.105.085111} {\bibfield
  {journal} {\bibinfo  {journal} {Physical Review B}\ }\textbf {\bibinfo
  {volume} {105}},\ \bibinfo {pages} {085111} (\bibinfo {year}
  {2022})}\BibitemShut {NoStop}%
\bibitem [{\citenamefont {Filip}\ \emph {et~al.}(2021)\citenamefont {Filip},
  \citenamefont {Haber},\ and\ \citenamefont {Neaton}}]{filip2021phonon}%
  \BibitemOpen
  \bibfield  {author} {\bibinfo {author} {\bibfnamefont {M.~R.}\ \bibnamefont
  {Filip}}, \bibinfo {author} {\bibfnamefont {J.~B.}\ \bibnamefont {Haber}},\
  and\ \bibinfo {author} {\bibfnamefont {J.~B.}\ \bibnamefont {Neaton}},\
  }\bibfield  {title} {\bibinfo {title} {Phonon screening of excitons in
  semiconductors: Halide perovskites and beyond},\ }\href
  {https://doi.org/10.1103/PhysRevLett.127.067401} {\bibfield  {journal}
  {\bibinfo  {journal} {Physical Review Letters}\ }\textbf {\bibinfo {volume}
  {127}},\ \bibinfo {pages} {067401} (\bibinfo {year} {2021})}\BibitemShut
  {NoStop}%
\bibitem [{\citenamefont {Alvertis}\ \emph {et~al.}(2024)\citenamefont
  {Alvertis}, \citenamefont {Haber}, \citenamefont {Li}, \citenamefont
  {Coveney}, \citenamefont {Louie}, \citenamefont {Filip},\ and\ \citenamefont
  {Neaton}}]{alvertis2024phonon}%
  \BibitemOpen
  \bibfield  {author} {\bibinfo {author} {\bibfnamefont {A.~M.}\ \bibnamefont
  {Alvertis}}, \bibinfo {author} {\bibfnamefont {J.~B.}\ \bibnamefont {Haber}},
  \bibinfo {author} {\bibfnamefont {Z.}~\bibnamefont {Li}}, \bibinfo {author}
  {\bibfnamefont {C.~J.~N.}\ \bibnamefont {Coveney}}, \bibinfo {author}
  {\bibfnamefont {S.~G.}\ \bibnamefont {Louie}}, \bibinfo {author}
  {\bibfnamefont {M.~R.}\ \bibnamefont {Filip}},\ and\ \bibinfo {author}
  {\bibfnamefont {J.~B.}\ \bibnamefont {Neaton}},\ }\bibfield  {title}
  {\bibinfo {title} {Phonon screening and dissociation of excitons at finite
  temperatures from first principles},\ }\href
  {https://doi.org/10.1073/pnas.2403434121} {\bibfield  {journal} {\bibinfo
  {journal} {Proceedings of the National Academy of Sciences}\ }\textbf
  {\bibinfo {volume} {121}},\ \bibinfo {pages} {e2403434121} (\bibinfo {year}
  {2024})}\BibitemShut {NoStop}%
\bibitem [{\citenamefont {Dai}\ \emph {et~al.}(2024)\citenamefont {Dai},
  \citenamefont {Lian}, \citenamefont {Lafuente-Bartolome},\ and\ \citenamefont
  {Giustino}}]{dai2024excitonic}%
  \BibitemOpen
  \bibfield  {author} {\bibinfo {author} {\bibfnamefont {Z.}~\bibnamefont
  {Dai}}, \bibinfo {author} {\bibfnamefont {C.}~\bibnamefont {Lian}}, \bibinfo
  {author} {\bibfnamefont {J.}~\bibnamefont {Lafuente-Bartolome}},\ and\
  \bibinfo {author} {\bibfnamefont {F.}~\bibnamefont {Giustino}},\ }\bibfield
  {title} {\bibinfo {title} {Excitonic polarons and self-trapped excitons from
  first-principles exciton-phonon couplings},\ }\href
  {https://doi.org/10.1103/PhysRevLett.132.036902} {\bibfield  {journal}
  {\bibinfo  {journal} {Physical Review Letters}\ }\textbf {\bibinfo {volume}
  {132}},\ \bibinfo {pages} {036902} (\bibinfo {year} {2024})}\BibitemShut
  {NoStop}%
\bibitem [{\citenamefont {Tang}\ \emph {et~al.}(2021)\citenamefont {Tang},
  \citenamefont {Xu}, \citenamefont {Qiu},\ and\ \citenamefont
  {Wu}}]{tang2021nuclear}%
  \BibitemOpen
  \bibfield  {author} {\bibinfo {author} {\bibfnamefont {F.}~\bibnamefont
  {Tang}}, \bibinfo {author} {\bibfnamefont {J.}~\bibnamefont {Xu}}, \bibinfo
  {author} {\bibfnamefont {D.~Y.}\ \bibnamefont {Qiu}},\ and\ \bibinfo {author}
  {\bibfnamefont {X.}~\bibnamefont {Wu}},\ }\bibfield  {title} {\bibinfo
  {title} {Nuclear quantum effects on the quasiparticle properties of the
  chloride anion aqueous solution within the {GW} approximation},\ }\href@noop
  {} {\bibfield  {journal} {\bibinfo  {journal} {Physical Review B}\ }\textbf
  {\bibinfo {volume} {104}},\ \bibinfo {pages} {035117} (\bibinfo {year}
  {2021})}\BibitemShut {NoStop}%
\bibitem [{\citenamefont {Tang}\ \emph {et~al.}(2022)\citenamefont {Tang},
  \citenamefont {Li}, \citenamefont {Zhang}, \citenamefont {Louie},
  \citenamefont {Car}, \citenamefont {Qiu},\ and\ \citenamefont
  {Wu}}]{tang2022many}%
  \BibitemOpen
  \bibfield  {author} {\bibinfo {author} {\bibfnamefont {F.}~\bibnamefont
  {Tang}}, \bibinfo {author} {\bibfnamefont {Z.}~\bibnamefont {Li}}, \bibinfo
  {author} {\bibfnamefont {C.}~\bibnamefont {Zhang}}, \bibinfo {author}
  {\bibfnamefont {S.~G.}\ \bibnamefont {Louie}}, \bibinfo {author}
  {\bibfnamefont {R.}~\bibnamefont {Car}}, \bibinfo {author} {\bibfnamefont
  {D.~Y.}\ \bibnamefont {Qiu}},\ and\ \bibinfo {author} {\bibfnamefont
  {X.}~\bibnamefont {Wu}},\ }\bibfield  {title} {\bibinfo {title} {Many-body
  effects in the {X-ray} absorption spectra of liquid water},\ }\href@noop {}
  {\bibfield  {journal} {\bibinfo  {journal} {Proceedings of the National
  Academy of Sciences}\ }\textbf {\bibinfo {volume} {119}},\ \bibinfo {pages}
  {e2201258119} (\bibinfo {year} {2022})}\BibitemShut {NoStop}%
\bibitem [{\citenamefont {Gorelov}\ \emph {et~al.}(2024)\citenamefont
  {Gorelov}, \citenamefont {Holzmann}, \citenamefont {Ceperley},\ and\
  \citenamefont {Pierleoni}}]{gorelov2024prb}%
  \BibitemOpen
  \bibfield  {author} {\bibinfo {author} {\bibfnamefont {V.}~\bibnamefont
  {Gorelov}}, \bibinfo {author} {\bibfnamefont {M.}~\bibnamefont {Holzmann}},
  \bibinfo {author} {\bibfnamefont {D.~M.}\ \bibnamefont {Ceperley}},\ and\
  \bibinfo {author} {\bibfnamefont {C.}~\bibnamefont {Pierleoni}},\ }\bibfield
  {title} {\bibinfo {title} {Electronic excitation spectra of molecular
  hydrogen in phase {I} from quantum {Monte Carlo} and many-body perturbation
  methods},\ }\href {https://doi.org/10.1103/PhysRevB.109.L241111} {\bibfield
  {journal} {\bibinfo  {journal} {Phys. Rev. B}\ }\textbf {\bibinfo {volume}
  {109}},\ \bibinfo {pages} {L241111} (\bibinfo {year} {2024})}\BibitemShut
  {NoStop}%
\bibitem [{\citenamefont {Webb}\ \emph {et~al.}(2002)\citenamefont {Webb},
  \citenamefont {Iordanov},\ and\ \citenamefont
  {Hammes-Schiffer}}]{webb2002multiconfigurational}%
  \BibitemOpen
  \bibfield  {author} {\bibinfo {author} {\bibfnamefont {S.~P.}\ \bibnamefont
  {Webb}}, \bibinfo {author} {\bibfnamefont {T.}~\bibnamefont {Iordanov}},\
  and\ \bibinfo {author} {\bibfnamefont {S.}~\bibnamefont {Hammes-Schiffer}},\
  }\bibfield  {title} {\bibinfo {title} {Multiconfigurational
  nuclear-electronic orbital approach: Incorporation of nuclear quantum effects
  in electronic structure calculations},\ }\href@noop {} {\bibfield  {journal}
  {\bibinfo  {journal} {The Journal of chemical physics}\ }\textbf {\bibinfo
  {volume} {117}},\ \bibinfo {pages} {4106} (\bibinfo {year}
  {2002})}\BibitemShut {NoStop}%
\bibitem [{\citenamefont {Hammes-Schiffer}(2021)}]{hammes2021nuclear}%
  \BibitemOpen
  \bibfield  {author} {\bibinfo {author} {\bibfnamefont {S.}~\bibnamefont
  {Hammes-Schiffer}},\ }\bibfield  {title} {\bibinfo {title}
  {Nuclear--electronic orbital methods: Foundations and prospects},\ }\href
  {https://doi.org/10.1063/5.0053576} {\bibfield  {journal} {\bibinfo
  {journal} {The Journal of Chemical Physics}\ }\textbf {\bibinfo {volume}
  {155}},\ \bibinfo {pages} {030901} (\bibinfo {year} {2021})}\BibitemShut
  {NoStop}%
\bibitem [{\citenamefont {Xu}\ \emph {et~al.}(2022)\citenamefont {Xu},
  \citenamefont {Zhou}, \citenamefont {Tao}, \citenamefont {Malbon},
  \citenamefont {Blum}, \citenamefont {Hammes-Schiffer},\ and\ \citenamefont
  {Kanai}}]{xu2022nuclear}%
  \BibitemOpen
  \bibfield  {author} {\bibinfo {author} {\bibfnamefont {J.}~\bibnamefont
  {Xu}}, \bibinfo {author} {\bibfnamefont {R.}~\bibnamefont {Zhou}}, \bibinfo
  {author} {\bibfnamefont {Z.}~\bibnamefont {Tao}}, \bibinfo {author}
  {\bibfnamefont {C.}~\bibnamefont {Malbon}}, \bibinfo {author} {\bibfnamefont
  {V.}~\bibnamefont {Blum}}, \bibinfo {author} {\bibfnamefont {S.}~\bibnamefont
  {Hammes-Schiffer}},\ and\ \bibinfo {author} {\bibfnamefont {Y.}~\bibnamefont
  {Kanai}},\ }\bibfield  {title} {\bibinfo {title} {Nuclear--electronic orbital
  approach to quantization of protons in periodic electronic structure
  calculations},\ }\href {https://doi.org/10.1063/5.0088427} {\bibfield
  {journal} {\bibinfo  {journal} {The Journal of Chemical Physics}\ }\textbf
  {\bibinfo {volume} {156}},\ \bibinfo {pages} {224111} (\bibinfo {year}
  {2022})}\BibitemShut {NoStop}%
\bibitem [{\citenamefont {Xu}\ \emph {et~al.}(2023)\citenamefont {Xu},
  \citenamefont {Zhou}, \citenamefont {Blum}, \citenamefont {Li}, \citenamefont
  {Hammes-Schiffer},\ and\ \citenamefont {Kanai}}]{xu2023first}%
  \BibitemOpen
  \bibfield  {author} {\bibinfo {author} {\bibfnamefont {J.}~\bibnamefont
  {Xu}}, \bibinfo {author} {\bibfnamefont {R.}~\bibnamefont {Zhou}}, \bibinfo
  {author} {\bibfnamefont {V.}~\bibnamefont {Blum}}, \bibinfo {author}
  {\bibfnamefont {T.~E.}\ \bibnamefont {Li}}, \bibinfo {author} {\bibfnamefont
  {S.}~\bibnamefont {Hammes-Schiffer}},\ and\ \bibinfo {author} {\bibfnamefont
  {Y.}~\bibnamefont {Kanai}},\ }\bibfield  {title} {\bibinfo {title}
  {First-principles approach for coupled quantum dynamics of electrons and
  protons in heterogeneous systems},\ }\href@noop {} {\bibfield  {journal}
  {\bibinfo  {journal} {Physical review letters}\ }\textbf {\bibinfo {volume}
  {131}},\ \bibinfo {pages} {238002} (\bibinfo {year} {2023})}\BibitemShut
  {NoStop}%
\bibitem [{\citenamefont {Bhattacharya}\ \emph {et~al.}(2026)\citenamefont
  {Bhattacharya}, \citenamefont {Xu}, \citenamefont {Zhou},\ and\ \citenamefont
  {Kanai}}]{bhattacharya2026proton}%
  \BibitemOpen
  \bibfield  {author} {\bibinfo {author} {\bibfnamefont {S.}~\bibnamefont
  {Bhattacharya}}, \bibinfo {author} {\bibfnamefont {J.}~\bibnamefont {Xu}},
  \bibinfo {author} {\bibfnamefont {R.}~\bibnamefont {Zhou}},\ and\ \bibinfo
  {author} {\bibfnamefont {Y.}~\bibnamefont {Kanai}},\ }\bibfield  {title}
  {\bibinfo {title} {Proton quantum effects on electronic excitation in
  hydrogen-bonded organic solid: A first-principles {Green's} function theory
  study},\ }\href@noop {} {\bibfield  {journal} {\bibinfo  {journal} {The
  Journal of Physical Chemistry Letters}\ }\textbf {\bibinfo {volume} {17}},\
  \bibinfo {pages} {1419} (\bibinfo {year} {2026})}\BibitemShut {NoStop}%
\bibitem [{\citenamefont {Tully}(1990)}]{tully1990molecular}%
  \BibitemOpen
  \bibfield  {author} {\bibinfo {author} {\bibfnamefont {J.~C.}\ \bibnamefont
  {Tully}},\ }\bibfield  {title} {\bibinfo {title} {Molecular dynamics with
  electronic transitions},\ }\href@noop {} {\bibfield  {journal} {\bibinfo
  {journal} {The Journal of Chemical Physics}\ }\textbf {\bibinfo {volume}
  {93}},\ \bibinfo {pages} {1061} (\bibinfo {year} {1990})}\BibitemShut
  {NoStop}%
\bibitem [{\citenamefont {Ismail-Beigi}\ and\ \citenamefont
  {Louie}(2003)}]{ismail2003excited}%
  \BibitemOpen
  \bibfield  {author} {\bibinfo {author} {\bibfnamefont {S.}~\bibnamefont
  {Ismail-Beigi}}\ and\ \bibinfo {author} {\bibfnamefont {S.~G.}\ \bibnamefont
  {Louie}},\ }\bibfield  {title} {\bibinfo {title} {Excited-state forces within
  a first-principles {Green's} function formalism},\ }\href@noop {} {\bibfield
  {journal} {\bibinfo  {journal} {Physical review letters}\ }\textbf {\bibinfo
  {volume} {90}},\ \bibinfo {pages} {076401} (\bibinfo {year}
  {2003})}\BibitemShut {NoStop}%
\bibitem [{\citenamefont {Villalobos-Castro}\ \emph {et~al.}(2023)\citenamefont
  {Villalobos-Castro}, \citenamefont {Knysh}, \citenamefont {Jacquemin},
  \citenamefont {Duchemin},\ and\ \citenamefont
  {Blase}}]{villalobos2023lagrangian}%
  \BibitemOpen
  \bibfield  {author} {\bibinfo {author} {\bibfnamefont {J.}~\bibnamefont
  {Villalobos-Castro}}, \bibinfo {author} {\bibfnamefont {I.}~\bibnamefont
  {Knysh}}, \bibinfo {author} {\bibfnamefont {D.}~\bibnamefont {Jacquemin}},
  \bibinfo {author} {\bibfnamefont {I.}~\bibnamefont {Duchemin}},\ and\
  \bibinfo {author} {\bibfnamefont {X.}~\bibnamefont {Blase}},\ }\bibfield
  {title} {\bibinfo {title} {Lagrangian {Z-vector} approach to
  {Bethe--Salpeter} analytic gradients: Assessing approximations},\ }\href
  {https://doi.org/10.1063/5.0156687} {\bibfield  {journal} {\bibinfo
  {journal} {The Journal of Chemical Physics}\ }\textbf {\bibinfo {volume}
  {159}},\ \bibinfo {pages} {024116} (\bibinfo {year} {2023})}\BibitemShut
  {NoStop}%
\bibitem [{\citenamefont {T{\"o}lle}(2025)}]{toelle2025g0w0}%
  \BibitemOpen
  \bibfield  {author} {\bibinfo {author} {\bibfnamefont {J.}~\bibnamefont
  {T{\"o}lle}},\ }\bibfield  {title} {\bibinfo {title} {Fully analytic
  {$G_0W_0$} nuclear gradients},\ }\href@noop {} {\bibfield  {journal}
  {\bibinfo  {journal} {The Journal of Physical Chemistry Letters}\ }\textbf
  {\bibinfo {volume} {16}},\ \bibinfo {pages} {3672} (\bibinfo {year}
  {2025})}\BibitemShut {NoStop}%
\bibitem [{\citenamefont {T{\"o}lle}\ \emph {et~al.}(2025)\citenamefont
  {T{\"o}lle}, \citenamefont {Kitsaras},\ and\ \citenamefont
  {Loos}}]{toelle2025bse}%
  \BibitemOpen
  \bibfield  {author} {\bibinfo {author} {\bibfnamefont {J.}~\bibnamefont
  {T{\"o}lle}}, \bibinfo {author} {\bibfnamefont {M.-P.}\ \bibnamefont
  {Kitsaras}},\ and\ \bibinfo {author} {\bibfnamefont {P.-F.}\ \bibnamefont
  {Loos}},\ }\bibfield  {title} {\bibinfo {title} {Fully analytic nuclear
  gradients for the {Bethe--Salpeter} equation},\ }\href@noop {} {\bibfield
  {journal} {\bibinfo  {journal} {The Journal of Physical Chemistry Letters}\
  }\textbf {\bibinfo {volume} {16}},\ \bibinfo {pages} {11134} (\bibinfo {year}
  {2025})}\BibitemShut {NoStop}%
\bibitem [{\citenamefont {Kitsaras}\ \emph {et~al.}(2026)\citenamefont
  {Kitsaras}, \citenamefont {T{\"o}lle},\ and\ \citenamefont
  {Loos}}]{kitsaras2026analytic}%
  \BibitemOpen
  \bibfield  {author} {\bibinfo {author} {\bibfnamefont {M.-P.}\ \bibnamefont
  {Kitsaras}}, \bibinfo {author} {\bibfnamefont {J.}~\bibnamefont
  {T{\"o}lle}},\ and\ \bibinfo {author} {\bibfnamefont {P.-F.}\ \bibnamefont
  {Loos}},\ }\bibfield  {title} {\bibinfo {title} {Analytic {$G_0W_0$}
  gradients based on a double-similarity transformation equation-of-motion
  coupled-cluster treatment},\ }\href {https://doi.org/10.1063/5.0309945}
  {\bibfield  {journal} {\bibinfo  {journal} {The Journal of Chemical Physics}\
  }\textbf {\bibinfo {volume} {164}},\ \bibinfo {pages} {044122} (\bibinfo
  {year} {2026})}\BibitemShut {NoStop}%
\bibitem [{\citenamefont {Alrahamneh}\ \emph {et~al.}(2025)\citenamefont
  {Alrahamneh}, \citenamefont {Tolbatov},\ and\ \citenamefont
  {Umari}}]{alrahamneh2025excited}%
  \BibitemOpen
  \bibfield  {author} {\bibinfo {author} {\bibfnamefont {M.~J.}\ \bibnamefont
  {Alrahamneh}}, \bibinfo {author} {\bibfnamefont {I.}~\bibnamefont
  {Tolbatov}},\ and\ \bibinfo {author} {\bibfnamefont {P.}~\bibnamefont
  {Umari}},\ }\bibfield  {title} {\bibinfo {title} {Excited-state forces with
  {GW-BSE} through the {Hellmann--Feynman} theorem},\ }\href@noop {} {\bibfield
   {journal} {\bibinfo  {journal} {International Journal of Molecular
  Sciences}\ }\textbf {\bibinfo {volume} {26}},\ \bibinfo {pages} {2306}
  (\bibinfo {year} {2025})}\BibitemShut {NoStop}%
\bibitem [{\citenamefont {Tirimb{\`o}}\ and\ \citenamefont
  {Baumeier}(2024)}]{tirimbo2024non}%
  \BibitemOpen
  \bibfield  {author} {\bibinfo {author} {\bibfnamefont {G.}~\bibnamefont
  {Tirimb{\`o}}}\ and\ \bibinfo {author} {\bibfnamefont {B.}~\bibnamefont
  {Baumeier}},\ }\bibfield  {title} {\bibinfo {title} {Electronic couplings and
  conversion dynamics between localized and charge transfer excitations from
  many-body {Green's} functions theory},\ }\href
  {https://doi.org/10.1021/acs.jctc.4c00142} {\bibfield  {journal} {\bibinfo
  {journal} {J. Chem. Theory Comput.}\ }\textbf {\bibinfo {volume} {20}},\
  \bibinfo {pages} {4605} (\bibinfo {year} {2024})}\BibitemShut {NoStop}%
\bibitem [{\citenamefont {Chen}\ \emph {et~al.}(2021)\citenamefont {Chen},
  \citenamefont {Sun}, \citenamefont {Fang}, \citenamefont {Liu},\ and\
  \citenamefont {Cui}}]{chen2021gw}%
  \BibitemOpen
  \bibfield  {author} {\bibinfo {author} {\bibfnamefont {W.-k.}\ \bibnamefont
  {Chen}}, \bibinfo {author} {\bibfnamefont {X.-w.}\ \bibnamefont {Sun}},
  \bibinfo {author} {\bibfnamefont {Q.}~\bibnamefont {Fang}}, \bibinfo {author}
  {\bibfnamefont {X.-y.}\ \bibnamefont {Liu}},\ and\ \bibinfo {author}
  {\bibfnamefont {G.-l.}\ \bibnamefont {Cui}},\ }\bibfield  {title} {\bibinfo
  {title} {{GW/BSE} nonadiabatic dynamics simulations on excited-state
  relaxation processes of zinc phthalocyanine-fullerene dyads: Roles of
  bridging chemical bonds},\ }\href@noop {} {\bibfield  {journal} {\bibinfo
  {journal} {Chinese Journal of Chemical Physics}\ }\textbf {\bibinfo {volume}
  {34}},\ \bibinfo {pages} {704} (\bibinfo {year} {2021})}\BibitemShut
  {NoStop}%
\bibitem [{\citenamefont {Lin}\ \emph {et~al.}(2025)\citenamefont {Lin},
  \citenamefont {Ji}, \citenamefont {He},\ and\ \citenamefont
  {Ren}}]{lin2025efficient}%
  \BibitemOpen
  \bibfield  {author} {\bibinfo {author} {\bibfnamefont {P.}~\bibnamefont
  {Lin}}, \bibinfo {author} {\bibfnamefont {Y.}~\bibnamefont {Ji}}, \bibinfo
  {author} {\bibfnamefont {L.}~\bibnamefont {He}},\ and\ \bibinfo {author}
  {\bibfnamefont {X.}~\bibnamefont {Ren}},\ }\bibfield  {title} {\bibinfo
  {title} {Efficient hybrid-functional-based force and stress calculations for
  periodic systems with thousands of atoms},\ }\href@noop {} {\bibfield
  {journal} {\bibinfo  {journal} {Journal of Chemical Theory and Computation}\
  }\textbf {\bibinfo {volume} {21}},\ \bibinfo {pages} {3394} (\bibinfo {year}
  {2025})}\BibitemShut {NoStop}%
\bibitem [{\citenamefont {Attaccalite}\ \emph {et~al.}(2011)\citenamefont
  {Attaccalite}, \citenamefont {Gr\"uning},\ and\ \citenamefont
  {Marini}}]{Attaccalite2011}%
  \BibitemOpen
  \bibfield  {author} {\bibinfo {author} {\bibfnamefont {C.}~\bibnamefont
  {Attaccalite}}, \bibinfo {author} {\bibfnamefont {M.}~\bibnamefont
  {Gr\"uning}},\ and\ \bibinfo {author} {\bibfnamefont {A.}~\bibnamefont
  {Marini}},\ }\bibfield  {title} {\bibinfo {title} {Real-time approach to the
  optical properties of solids and nanostructures: {Time-dependent
  Bethe-Salpeter} equation},\ }\href
  {https://doi.org/10.1103/PhysRevB.84.245110} {\bibfield  {journal} {\bibinfo
  {journal} {Phys. Rev. B}\ }\textbf {\bibinfo {volume} {84}},\ \bibinfo
  {pages} {245110} (\bibinfo {year} {2011})}\BibitemShut {NoStop}%
\bibitem [{\citenamefont {Marek}\ and\ \citenamefont
  {Wilhelm}(2025)}]{Marek2025}%
  \BibitemOpen
  \bibfield  {author} {\bibinfo {author} {\bibfnamefont {{\v S}.}\ \bibnamefont
  {Marek}}\ and\ \bibinfo {author} {\bibfnamefont {J.}~\bibnamefont
  {Wilhelm}},\ }\bibfield  {title} {\bibinfo {title} {Linear and nonlinear
  optical properties of molecules from real-time propagation based on the
  {{Bethe}}--{{Salpeter}} equation},\ }\href
  {https://doi.org/10.1021/acs.jctc.5c01246} {\bibfield  {journal} {\bibinfo
  {journal} {J. Chem. Theory Comput.}\ }\textbf {\bibinfo {volume} {21}},\
  \bibinfo {pages} {9814} (\bibinfo {year} {2025})}\BibitemShut {NoStop}%
\bibitem [{\citenamefont {Chan}\ \emph {et~al.}(2021)\citenamefont {Chan},
  \citenamefont {Qiu}, \citenamefont {da~Jornada},\ and\ \citenamefont
  {Louie}}]{Chan2021}%
  \BibitemOpen
  \bibfield  {author} {\bibinfo {author} {\bibfnamefont {Y.-H.}\ \bibnamefont
  {Chan}}, \bibinfo {author} {\bibfnamefont {D.~Y.}\ \bibnamefont {Qiu}},
  \bibinfo {author} {\bibfnamefont {F.~H.}\ \bibnamefont {da~Jornada}},\ and\
  \bibinfo {author} {\bibfnamefont {S.~G.}\ \bibnamefont {Louie}},\ }\bibfield
  {title} {\bibinfo {title} {Giant exciton-enhanced shift currents and direct
  current conduction with subbandgap photo excitations produced by
  many-electron interactions},\ }\href
  {https://doi.org/10.1073/pnas.1906938118} {\bibfield  {journal} {\bibinfo
  {journal} {Proc. Natl. Acad. Sci. U.S.A.}\ }\textbf {\bibinfo {volume}
  {118}},\ \bibinfo {pages} {e1906938118} (\bibinfo {year} {2021})}\BibitemShut
  {NoStop}%
\bibitem [{\citenamefont {Hu}\ \emph {et~al.}(2023)\citenamefont {Hu},
  \citenamefont {Naik}, \citenamefont {Chan}, \citenamefont {Ruan},\ and\
  \citenamefont {Louie}}]{Hu2023}%
  \BibitemOpen
  \bibfield  {author} {\bibinfo {author} {\bibfnamefont {C.}~\bibnamefont
  {Hu}}, \bibinfo {author} {\bibfnamefont {M.~H.}\ \bibnamefont {Naik}},
  \bibinfo {author} {\bibfnamefont {Y.-H.}\ \bibnamefont {Chan}}, \bibinfo
  {author} {\bibfnamefont {J.}~\bibnamefont {Ruan}},\ and\ \bibinfo {author}
  {\bibfnamefont {S.~G.}\ \bibnamefont {Louie}},\ }\bibfield  {title} {\bibinfo
  {title} {Light-induced shift current vortex crystals in moir{\'e}
  heterobilayers},\ }\href {https://doi.org/10.1073/pnas.2314775120} {\bibfield
   {journal} {\bibinfo  {journal} {Proc. Natl. Acad. Sci. U.S.A.}\ }\textbf
  {\bibinfo {volume} {120}},\ \bibinfo {pages} {e2314775120} (\bibinfo {year}
  {2023})}\BibitemShut {NoStop}%
\bibitem [{\citenamefont {Chang~Lee}\ \emph {et~al.}(2024)\citenamefont
  {Chang~Lee}, \citenamefont {Yue}, \citenamefont {Gaarde}, \citenamefont
  {Chan},\ and\ \citenamefont {Qiu}}]{ChangLee2024}%
  \BibitemOpen
  \bibfield  {author} {\bibinfo {author} {\bibfnamefont {V.}~\bibnamefont
  {Chang~Lee}}, \bibinfo {author} {\bibfnamefont {L.}~\bibnamefont {Yue}},
  \bibinfo {author} {\bibfnamefont {M.~B.}\ \bibnamefont {Gaarde}}, \bibinfo
  {author} {\bibfnamefont {Y.-h.}\ \bibnamefont {Chan}},\ and\ \bibinfo
  {author} {\bibfnamefont {D.~Y.}\ \bibnamefont {Qiu}},\ }\bibfield  {title}
  {\bibinfo {title} {Many-body enhancement of high-harmonic generation in
  monolayer {{MoS2}}},\ }\href {https://doi.org/10.1038/s41467-024-50534-3}
  {\bibfield  {journal} {\bibinfo  {journal} {Nat. Commun.}\ }\textbf {\bibinfo
  {volume} {15}},\ \bibinfo {pages} {6228} (\bibinfo {year}
  {2024})}\BibitemShut {NoStop}%
\bibitem [{\citenamefont {Zheng}\ \emph {et~al.}(2026)\citenamefont {Zheng},
  \citenamefont {Zhang}, \citenamefont {Ruan}, \citenamefont {Hsu},
  \citenamefont {Zhu}, \citenamefont {Pokawanvit}, \citenamefont {{da
  Jornada}}, \citenamefont {Hsueh}, \citenamefont {Cao}, \citenamefont
  {Del~Ben}, \citenamefont {Chan}, \citenamefont {Louie},\ and\ \citenamefont
  {Li}}]{zheng2026ab}%
  \BibitemOpen
  \bibfield  {author} {\bibinfo {author} {\bibfnamefont {Z.}~\bibnamefont
  {Zheng}}, \bibinfo {author} {\bibfnamefont {B.}~\bibnamefont {Zhang}},
  \bibinfo {author} {\bibfnamefont {J.}~\bibnamefont {Ruan}}, \bibinfo {author}
  {\bibfnamefont {C.-E.}\ \bibnamefont {Hsu}}, \bibinfo {author} {\bibfnamefont
  {Z.}~\bibnamefont {Zhu}}, \bibinfo {author} {\bibfnamefont {S.}~\bibnamefont
  {Pokawanvit}}, \bibinfo {author} {\bibfnamefont {F.~H.}\ \bibnamefont {{da
  Jornada}}}, \bibinfo {author} {\bibfnamefont {H.-C.}\ \bibnamefont {Hsueh}},
  \bibinfo {author} {\bibfnamefont {T.}~\bibnamefont {Cao}}, \bibinfo {author}
  {\bibfnamefont {M.}~\bibnamefont {Del~Ben}}, \bibinfo {author} {\bibfnamefont
  {Y.-H.}\ \bibnamefont {Chan}}, \bibinfo {author} {\bibfnamefont {S.~G.}\
  \bibnamefont {Louie}},\ and\ \bibinfo {author} {\bibfnamefont
  {Z.}~\bibnamefont {Li}},\ }\href@noop {} {\bibinfo {title} {Ab initio
  time-dependent {$GW$} approach for nonequilibrium exciton-phonon coupled
  dynamics across momentum space}} (\bibinfo {year} {2026}),\ \Eprint
  {https://arxiv.org/abs/2607.15411} {arXiv:2607.15411 [cond-mat.mtrl-sci]}
  \BibitemShut {NoStop}%
\bibitem [{\citenamefont {Sun}\ \emph {et~al.}(2021)\citenamefont {Sun},
  \citenamefont {Lee}, \citenamefont {Kononov}, \citenamefont {Schleife},\ and\
  \citenamefont {Ullrich}}]{sun2021real}%
  \BibitemOpen
  \bibfield  {author} {\bibinfo {author} {\bibfnamefont {J.}~\bibnamefont
  {Sun}}, \bibinfo {author} {\bibfnamefont {C.-W.}\ \bibnamefont {Lee}},
  \bibinfo {author} {\bibfnamefont {A.}~\bibnamefont {Kononov}}, \bibinfo
  {author} {\bibfnamefont {A.}~\bibnamefont {Schleife}},\ and\ \bibinfo
  {author} {\bibfnamefont {C.~A.}\ \bibnamefont {Ullrich}},\ }\bibfield
  {title} {\bibinfo {title} {Real-time exciton dynamics with time-dependent
  density-functional theory},\ }\href
  {https://doi.org/10.1103/PhysRevLett.127.077401} {\bibfield  {journal}
  {\bibinfo  {journal} {Physical Review Letters}\ }\textbf {\bibinfo {volume}
  {127}},\ \bibinfo {pages} {077401} (\bibinfo {year} {2021})}\BibitemShut
  {NoStop}%
\bibitem [{\citenamefont {Xu}\ \emph {et~al.}(2021)\citenamefont {Xu},
  \citenamefont {Habib}, \citenamefont {Sundararaman},\ and\ \citenamefont
  {Ping}}]{xu2021ab}%
  \BibitemOpen
  \bibfield  {author} {\bibinfo {author} {\bibfnamefont {J.}~\bibnamefont
  {Xu}}, \bibinfo {author} {\bibfnamefont {A.}~\bibnamefont {Habib}}, \bibinfo
  {author} {\bibfnamefont {R.}~\bibnamefont {Sundararaman}},\ and\ \bibinfo
  {author} {\bibfnamefont {Y.}~\bibnamefont {Ping}},\ }\bibfield  {title}
  {\bibinfo {title} {Ab initio ultrafast spin dynamics in solids},\ }\href
  {https://doi.org/10.1103/PhysRevB.104.184418} {\bibfield  {journal} {\bibinfo
   {journal} {Physical Review B}\ }\textbf {\bibinfo {volume} {104}},\ \bibinfo
  {pages} {184418} (\bibinfo {year} {2021})}\BibitemShut {NoStop}%
\bibitem [{\citenamefont {Lipavsk{\'y}}\ \emph {et~al.}(1986)\citenamefont
  {Lipavsk{\'y}}, \citenamefont {{\v{S}}pi{\v{c}}ka},\ and\ \citenamefont
  {Velick{\'y}}}]{lipavsky1986generalized}%
  \BibitemOpen
  \bibfield  {author} {\bibinfo {author} {\bibfnamefont {P.}~\bibnamefont
  {Lipavsk{\'y}}}, \bibinfo {author} {\bibfnamefont {V.}~\bibnamefont
  {{\v{S}}pi{\v{c}}ka}},\ and\ \bibinfo {author} {\bibfnamefont
  {B.}~\bibnamefont {Velick{\'y}}},\ }\bibfield  {title} {\bibinfo {title}
  {Generalized {Kadanoff-Baym} ansatz for deriving quantum transport
  equations},\ }\href@noop {} {\bibfield  {journal} {\bibinfo  {journal}
  {Physical Review B}\ }\textbf {\bibinfo {volume} {34}},\ \bibinfo {pages}
  {6933} (\bibinfo {year} {1986})}\BibitemShut {NoStop}%
\bibitem [{\citenamefont {Schl{\"u}nzen}\ \emph {et~al.}(2020)\citenamefont
  {Schl{\"u}nzen}, \citenamefont {Joost},\ and\ \citenamefont
  {Bonitz}}]{schlunzen2020achieving}%
  \BibitemOpen
  \bibfield  {author} {\bibinfo {author} {\bibfnamefont {N.}~\bibnamefont
  {Schl{\"u}nzen}}, \bibinfo {author} {\bibfnamefont {J.-P.}\ \bibnamefont
  {Joost}},\ and\ \bibinfo {author} {\bibfnamefont {M.}~\bibnamefont
  {Bonitz}},\ }\bibfield  {title} {\bibinfo {title} {Achieving the scaling
  limit for nonequilibrium {Green} functions simulations},\ }\href@noop {}
  {\bibfield  {journal} {\bibinfo  {journal} {Physical review letters}\
  }\textbf {\bibinfo {volume} {124}},\ \bibinfo {pages} {076601} (\bibinfo
  {year} {2020})}\BibitemShut {NoStop}%
\bibitem [{\citenamefont {Perfetto}\ \emph {et~al.}(2022)\citenamefont
  {Perfetto}, \citenamefont {Pavlyukh},\ and\ \citenamefont
  {Stefanucci}}]{perfetto2022real}%
  \BibitemOpen
  \bibfield  {author} {\bibinfo {author} {\bibfnamefont {E.}~\bibnamefont
  {Perfetto}}, \bibinfo {author} {\bibfnamefont {Y.}~\bibnamefont {Pavlyukh}},\
  and\ \bibinfo {author} {\bibfnamefont {G.}~\bibnamefont {Stefanucci}},\
  }\bibfield  {title} {\bibinfo {title} {Real-time {GW}: toward an ab initio
  description of the ultrafast carrier and exciton dynamics in two-dimensional
  materials},\ }\href@noop {} {\bibfield  {journal} {\bibinfo  {journal}
  {Physical Review Letters}\ }\textbf {\bibinfo {volume} {128}},\ \bibinfo
  {pages} {016801} (\bibinfo {year} {2022})}\BibitemShut {NoStop}%
\end{thebibliography}%

\end{document}